\documentclass{jfm}
\usepackage{graphicx}
\usepackage{epstopdf,epsfig}
\usepackage{lipsum}  
\usepackage{newtxmath}
\usepackage{amsmath}
 \usepackage{floatrow}
\usepackage{natbib}
 \usepackage{wrapfig}
 \usepackage{makecell}
\usepackage{hyperref}
\usepackage{longtable,tabularx}
\usepackage{subfigure}
 \usepackage[version=4]{mhchem}
 \usepackage{amssymb} 
\hypersetup{
    colorlinks = true,
    urlcolor   = blue,
    citecolor  = black,
}

\newcommand{\RomanNumeralCaps}[1]
\linenumbers

\title{Passive stabilization of Mack's first and second modes through phonon-based variable amplitude and phase control}

\author{Connor W. Klauss \aff{1}\corresp{\email{cwklauss@gmail.com}},
   Mahmoud I. Hussein \aff{2,3},
 \and Christoph Brehm \aff{1}\corresp{\email{cbrehm1@umd.edu}}}

\affiliation{\aff{1}Department of Aerospace Engineering, University of Maryland, College Park, MD 20742, USA

\aff{2}Department of Aerospace Engineering Sciences, University of Colorado Boulder, Boulder, CO 80309, USA

\aff{3}Department of Physics, University of Colorado Boulder, Boulder, CO 80309, USA
}

\begin{document}

\raggedbottom

\maketitle

\begin{abstract}

\noindent A variety of passive flow-control technologies have been studied to control Mack's second mode in hypersonic flows. Originally characterized by \citet{mack1969boundary}, \citet{morkovin1987nasareport} described the mode as an acoustic wave trapped between the wall and the sonic streamline, subsequently motivating research on acoustic-type metasurfaces based on surface cavities for mode suppression. While generally successful at stabilizing the second mode, these metasurfaces are limited to narrow frequency ranges and consistently destabilize Mack's first mode, an oblique inflectional instability in hypersonic boundary layers. An emerging technology for disturbance control is phononic subsurfaces (PSubs), which have previously demonstrated success in passively reducing the growth rate of low-Mach-number Tollmien–Schlichting waves. Here, we investigate the response of Mack's two- and three-dimensional first modes and the second mode to the presence of PSubs and provide a rigorous energy-budget analysis to elucidate the underlying flow mechanisms. Particular emphasis is placed on treating the PSub's phase and amplitude as free design variables, with the phonon phase space continuously explored across an extended $0^\circ$--$360^\circ$ range. We consider both narrowband and broadband disturbance environments. Our analysis demonstrates unprecedented phonon-mediated control utility, achieved primarily through modification of the disturbance production.  
\end{abstract}

\section{Introduction}
\label{sec:intro}
Boundary-layer transition prediction and control in high-speed boundary layer remains an open problem in the fluid dynamics community. Relative to their laminar counterparts, turbulent boundary layers in hypersonic flows are associated with significantly larger heat flux values and wall shear stress which are detrimental to the vehicle's performance (\citet{hamilton1992nasa}). Further, there is a great degree of uncertainty in predicting the location of transition onset as it is highly sensitive to vehicle design and flow conditions. It is therefore of great interest to the aerospace community to investigate technologies which offer robust control over laminar-to-turbulent boundary-layer transition. 
\\
\subsection{Hypersonic boundary-layer instabilities and control}
\indent The current work is restricted to two types of disturbances, namely, the the first and second Mack modes (\citet{mack1969boundary}). These disturbances will be referred to as `first mode' and `second mode' disturbances throughout this work. The first mode exists as both a two-dimensional (2-D) ($\beta=0$) and three-dimensional (3-D) ($\beta\neq0$) disturbance, where $\beta$ is the spanwise wavenumber. The 2-D first mode is driven primarily by viscous mechanisms and may be viewed as the compressible extension of the Tollmien–Schlichting (\cite{schlichting2016boundary}) waves in incompressible flows. As $\beta$ and the obliqueness of the wave are increased, anotheranother mechanisms is introduced that is linked to theis introduced that is linked to the generalized inflection point (\citet{ng1992instabilities}). In this work, both 2-D and 3-D first modes are examined, although the 3-D mode tends to  amplify more significantly than the 2-D mode. The value for $\beta$ that results in the largest amplification is not known \textit{a priori} and must be determined iteratively.
\\
\indent In hypersonic flat plate boundary layer flows ($M \gtrsim 5 $), the most unstable disturbance is Mack's second mode. The second mode is an inviscid acoustic disturbance that oscillates between the wall and the sonic line within the boundary layer (\citet{fedorov2011transition}). 
The second mode, unlike the first, is strongly localized  meaning that large amplification is observed within a relatively narrow range of frequencies due to the trapped acoustic nature of the instability wave. This produces the classic `thumb curve' growth-rate representation, where the resonant location shifts progressively upstream with increasing frequency. An inviscid thermoacoustic interpretation of the disturbance reported by \citet{kuehlh2018thermoacoustic} revealed that the driving mechanisms of the second mode are the thermoacoustic Reynolds stresses, arising from disturbance products $<\tilde{T}\tilde{v}>$ and $<\tilde{\rho}\tilde{v}>$, where $<\cdot>$ represents the time average and $\tilde{T}$, $\tilde{v}$, and $\tilde{\rho}$ are the disturbance flow temperature, wall-normal velocity and density, respectively. These disturbances exist within a higher frequency band than the first mode.
\\
\indent Methods for controlling the onset of transition, referred to as laminar flow control (LFC) technologies, have been studied extensively in the past. LFC methodologies generally fall into one of three categories: active, passive, or hybrid control. Active flow control methods utilize an external energy source, with examples including suction and blowing strips (\citet{hwang2004microblowing,zhuang2024suctionblowing}), plasma-actuators (\citet{yates2020plasmaLFC}), and reactive approaches (\citet{nibourel2026robust}). Passive flow control methods require no energy input and rely on the design and surface characteristics of the vehicle to delay transition. Several examples include surface roughness elements  (\citet{holloway1964,klauss2022vgs}), and incorporated design elements to maximize natural laminar flow (NLF) (\citet{selig1995nlfairfoil}). Hybrid flow control utilizes both active and passive components.
\\
\indent Passive LFC strategies targeting the first mode remain relatively limited in the literature. Recent work includes first mode breakdown control using induced boundary-layer streaks by \citet{sharma2019oblique}, as well as an optimal heat flux distribution to postpone transition with engineered amplification of freestream forcing (\citet{jahanbakhshi2021heatflux}). \citet{zhao2022broadband} employed an acoustic metasurface optimized to target first-mode suppression with minimal second- mode excitation. `Acoustic metasurfaces' encompass a variety of engineered surfaces including porous media, microstructures, absorptive coatings, among others; a thorough summary may be found in \citet{zhao2022acousticmetasurfacereview}. A recent study by \citet{lu2026firstmode} suggests wall cooling, suction, and baseflow distortion to affect the first mode. 
\\
\indent Significantly more effort has been put forth for stabilizing the second mode due to its acoustic nature, specifically through the application of acoustic metasurfaces. Two types of metasurfaces are shown in figure \ref{AcousticMetasurfaces}: porous media \ref{porousLFC}, in which the energy of the second mode is dissipated through the acoustic admittance of the wall, and reflection-controlled \ref{reflectionLFC}, in which the reflection angle and pore-to-pore modal interaction is altered for an incident wave. The concept of a porous surface as one of the earliest methods for stabilizing the second mode was proposed by \citet{malmuth1998control}, where they assumed that the second mode could be stabilized by an ultrasonically absorptive coating (UAC). An inviscid model for the UAC was developed for linear stability theory (LST), assuming normal incidence over equispaced blind micropores. \citet{fedorov2001porous} subsequently extended the model to account for viscothermal effects. Direct numerical simulations (DNS) validation of second-mode suppression by porous media was performed by \citet{wartemann1998microporous} and \citet{hader2013porous}. \citet{zhao2018optimalporous} proposed the use of a reflection-controlled metasurface, and extended the porous model through the plane-wave expansion method (\cite{wu2000profileddiffuser}, \cite{schwan2017dispersionrelation}, and \cite{liu2017absorptive}) to account for high-order refracted waves and mode interaction between adjacent pores. The model was subsequently extended for 3-D circular and square pores by \citet{zhao2020theoretical}, and used in conjunction with the generalized Snell's law to design a surface based on the reflection angle of incident waves (\citet{zhao2021controlreflectedwaves}). The model was used in 2-D and 3-D DNS by \citet{lim2023porous}, which demonstrated successful second-mode reduction, although the first mode was untargeted and higher-order modes remained unattenuated. Relatively short-wavelength grooves have also been demonstrated to be stabilize the second mode (\citet{saikia2025parametric}). The flow control approaches discussed above have all only targeted the first and second modes independently. 
\\
\subsection{Phononic subsurfaces for flow stabilization}
\begin{figure}[]
\begin{center}
\vspace{-0.2cm}
\subfigure[Porous Media]{
\includegraphics[trim=0.0in 0.0in 0.0in 3.0in, clip,width=0.45\textwidth]{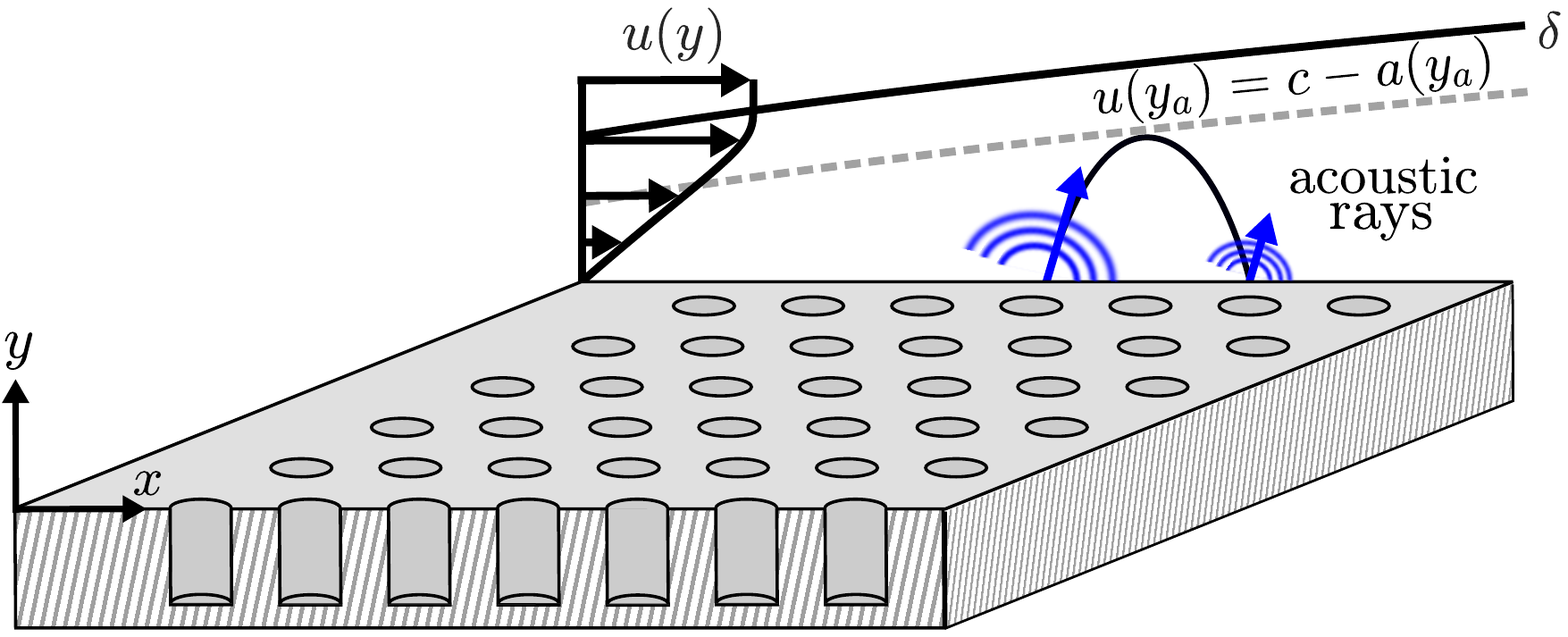}
\label{porousLFC}
}
\subfigure[Reflection-controlled]{
\includegraphics[width=0.45\textwidth]{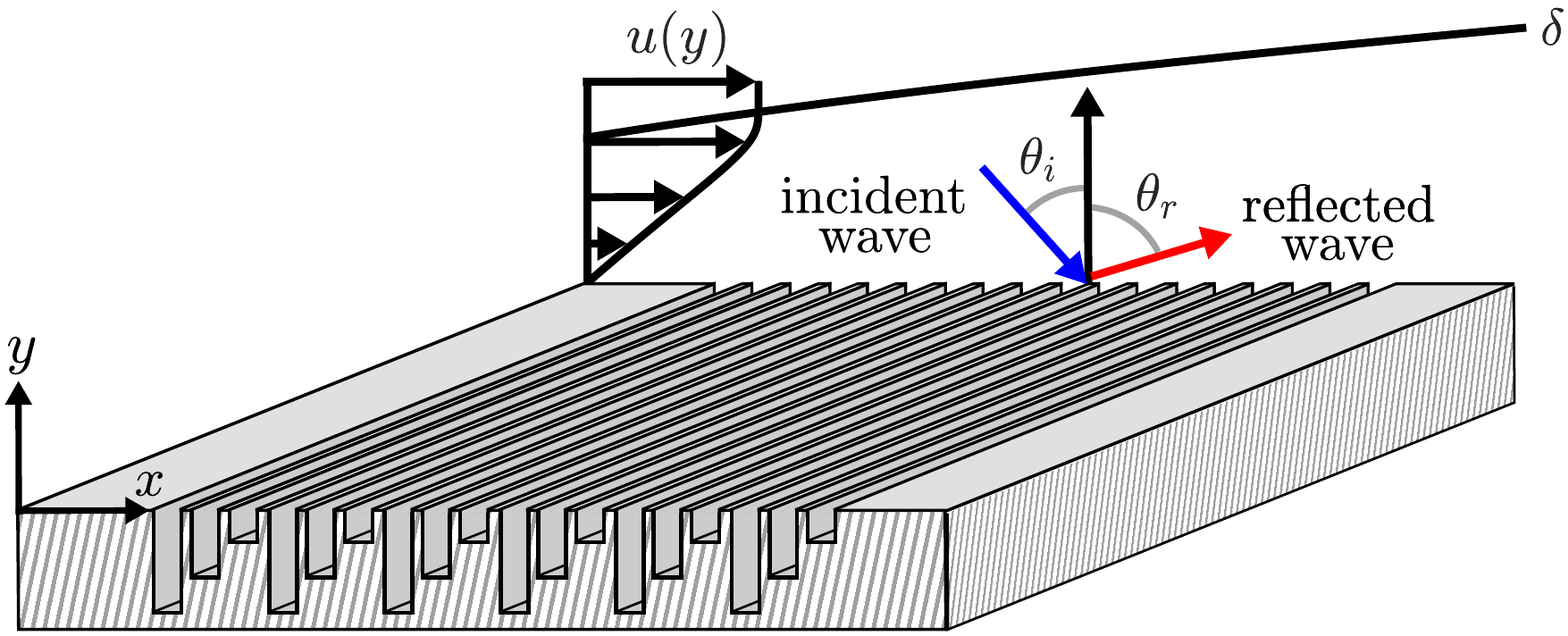}
\label{reflectionLFC}
}
\subfigure[Phononic subsurface]{
\centering
\includegraphics[trim=0.0in 0.0in 0.0in 1.0in, clip,width=0.45\textwidth]{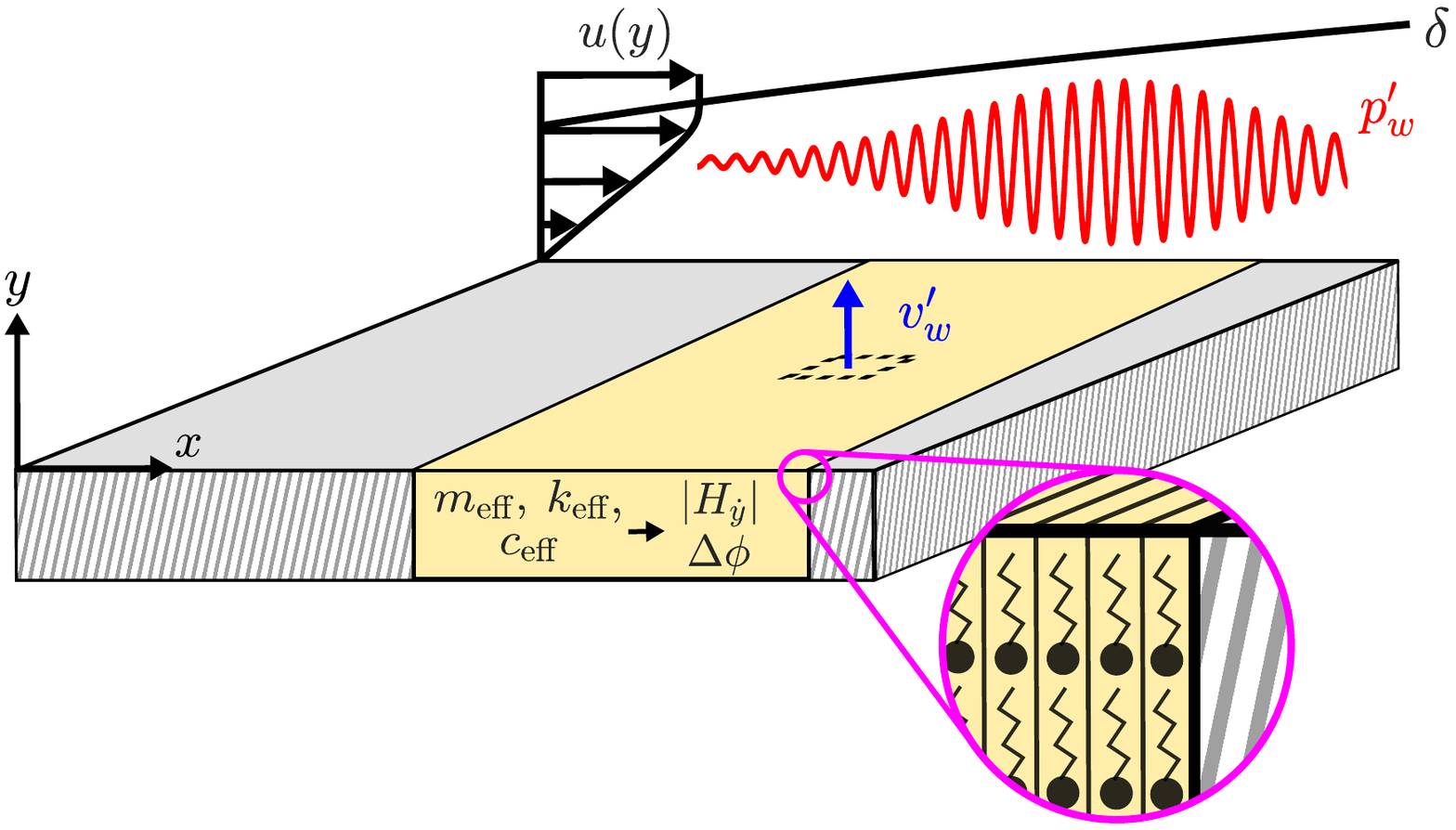}
\label{psubLFC}}
\end{center}
\caption{Three types of metasurfaces: (a) porous wall, (b) reflection-controlled, and (c) phononic subsurface.}
\label{AcousticMetasurfaces}
\end{figure}

\indent Phononic materials are relative newcomers to the realm of flow stabilization. Strictly, a phonon is a quantum of vibration in an atomic lattice; however, the underlying concepts of phonon dispersion and intrinsic wave propagation properties have long been extended to classical elastic continua through architected phononic materials \citep{deymier2013acoustic,hussein2014phononicsreview,jin2021physics}. In the context of flow control, phonons are frequency- and wave-vector-dependent relatively small-scale vibrations intrinsic to the local properties of the material, in contrast to globally distributed large deformations associated with vibrations of an engineering structure as a whole \citep{rosa2023material}. Such materials are engineered to exhibit highly tunable dynamical characteristics, enabling control over the amplitude, phase, polarization, and propagation direction of elastic waves. For example, phononic materials may be designed to exhibit broad and highly tailorable band gaps in which elastic wave propagation is strongly attenuated \citep{sigmund2003systematic,bilal2011ultrawide,jia2024maxacousticbandgap}. 
\\
\indent The first demonstration of flow-phonon interaction (FPI) was provided by \citet{hussein2015flowstab}, who introduced the concept of a phononic subsurface (PSub) for flow control. In this approach, the elastic properties beneath the surface are engineered so that a targeted vibratory motion at the fluid--structure interface (FSI) is passively generated with point-wise precision; see figure \ref{psubLFC}. The original study considered an incompressible channel flow containing an unstable monochromatic Tollmien–Schlichting wave forced upstream. A phononic crystal (PnC-type) PSub placed mid-channel was shown to substantially  reduce the disturbance kinetic energy. That work also examined the flow energetics and showed that PSub-induced surface motion at either in-phase or out-of-phase conditions modifies the perturbation-energy flux and production, thereby providing an interpretation of the stabilization process on the basis coupled flow-phonon interactions. A more compact realization was subsequently introduced by \citet{kianfar2023subwavelength_metamaterials} in the form of a locally resonant metamaterial-type (MM-type) PSub operating in the subwavelength regime. In addition to greatly reducing the required subsurface length, that study further quantified the exchange of energy between the instability and the mean flow and demonstrated explicitly that stabilization is associated with suppression of the perturbation kinetic-energy production rate. Other types of PSubs have since been investigated for a range of low-Mach-number disturbance-control configurations \citep{barnes2021initial,michelis2023attenuation,schmidt2025perturbation,ramakrishnan2026framework}. Other research
that also utilizes subsurface phonons includes the use of phononic compliant surfaces for
traveling-wave flutter suppression (\citet{fabbiane2025phononic}).
\\
\indent Subsequent developments have expanded the PSub concept along several complementary directions. \citet{hussein2025scatterless} introduced a lattice of PSub units that induces `scatterless interference' in the overlying flow-instability field, enabling sustained reduction of perturbation kinetic energy downstream of the control region and thereby delaying laminar-to-turbulent transition. Through a Bloch-wave formulation for the flow perturbations, this approach extended PSub control from isolated or streamwise-contiguous units to spatially distributed subsurface lattices capable of accommodating variations in disturbance wavenumber and direction of propagation. More recently, \citet{harris2026superresonance} introduced the concept of super-resonance, in which multiple internal structural energy pathways converging at an effectively single FSI location are used to extend the out-of-phase response of a resonant PSub far beyond its conventional bandwidth. Applied to flow control, the resulting coiled PSub was shown to passively suppress multiple TS-wave instabilities over a frequency range more than five times broader than that attainable using a corresponding conventional resonant structure, thereby addressing a central limitation of resonance-based PSub control.
\\
\indent In parallel with these developments, the accessible phase space of PSub designs has also been expanded. Earlier PSub implementations were organized primarily around fully in-phase or out-of-phase structural responses associated with conventional single-input single-output (SISO) configurations, where the input/output (I/O) junctions of the system are at the same interface location. The phase difference between the forcing and response has also been intrinsically limited to $\Delta\phi\in[0^\circ,180^\circ]$. Multi-input multi-output (MIMO) architectures, in which the I/O locations are spatially separated by a fixed distance along the streamwise direction, were introduced by \citet{willey2023mimophononicsubsurfaces}. These provide controlled access to coupled FPI based on both a continuous and broader range of phase values, opening another avenue for downstream control. In all the aforementioned studies, PSubs had focused predominantly on low-Mach-number flows and Tollmien–Schlichting-wave suppression. The furthest PSubs had ventured into high-speed flows was through their application to stochastic low-frequency unsteadiness in shockwave--boundary-layer interaction (SBLI) \citep{navarro2025sbli}. 
\\
\subsection{Scope and objectives of the present study}
\indent Building on these developments, \citet{brehm2026phonon} extended the PSub concept to hypersonic boundary layers by treating the amplitude and phase relationship between wall pressure and wall-normal velocity as a selectable continuous design variable for simultaneously controlling Mack’s first- and second-mode instabilities. In contrast to earlier PSub implementations, for which the structural response was designed primarily around extreme in-phase or out-of-phase limits, or using MIMO configurations over two spatial locations along the streamwise direction, that study treated the amplitude and phase relation between wall-pressure and wall-normal velocity fluctuation as a control knob spanning an extended \(0^\circ\)–\(360^\circ\) range while doing so within a SISO setting. The resulting PSub designs were shown to suppress both first- and second-mode disturbances under monochromatic and broadband forcing, with disturbance-energy analysis indicating that stabilization arises predominantly through modification of energy production, accompanied by modest changes in dissipation. More recently, the \(0^\circ\)–\(360^\circ\) formalism has been extended by~\citet{klauss2026energetic} and~\citet{yousef2026deep} to mapping phase-amplitude relations for Tollmien–Schlichting wave growth in subsonic boundary-layer flows. The latter study further broadened the design space by considering streamwise, in addition to wall-normal, PSub-induced surface motion~\citep{yousef2026deep}.
\\
\indent The present study provides a substantially more detailed examination of the underlying physics of this variable amplitude/phase controlled interaction for hypersonic boundary-layer flows. We systematically investigate the response of 2-D and 3-D first modes and the second mode across the accessible amplitude and phase design space, combining linear stability analysis with DNS and a detailed decomposition of the disturbance-energy budget. Particular attention is given to how specific values of wall phase and amplitude alter the modal growth characteristics and the individual production and dissipation pathways governing stabilization and destabilization. In this paper, we analyze the spectral eigenmode characteristics of the flow-phonon coupled system, and precisely isolate the energy pathway mechanisms employing detailed energy budget analysis. From this viewpoint, we also provide a reasoning as to why porous surfaces have historically only been able to stabilize the second mode and are unable to stabilize the first mode. 
This in-depth analysis establishes the fundamental physical mechanisms by which PSub amplitude and phase control modifies hypersonic boundary-layer instability growth, and provides a basis for rational PSub design across competing first- and second-mode disturbances.
\\
\indent A summary of the flow conditions and governing equations is presented in \S\ref{mean_and_dist_flow}. The PSub mechanics and implementation are discussed in section \S\ref{psubDesignAndModeling}, and an introduction to the energy budget analysis framework used is given in \S\ref{EnergyF}. Validation of the LST is presented in \S\ref{LSTValidation}. The application of PSubs to fully 2-D boundary layers is presented in \S\ref{psubBoundaryLayer}. A thorough disucssion of the energetics and underlying mechanisms of PSub-induced stabilization or destabilization are discussed in \S\ref{AmpPhaseProduction} and \S\ref{psubEnergetics}. Results are summarized in \S\ref{conclusions}.

\section {Simulation Setup \& Numerical Methods}
 \label{mean_and_dist_flow}
The present study provides a detailed investigation of PSubs as a passive means of controlling first- and second-mode disturbances in hypersonic boundary layers. The analysis combines DNS with linear stability theory (LST) calculations to characterize the interaction between the PSubs and the different instability waves. The numerical framework used to solve the governing equations is summarized briefly below. The nonlinear disturbance equations (NLDE) are solved to obtain the disturbance flow field. A detailed derivation of the nonlinear disturbance equations (NLDE) is provided by \citet{browne2022nonlinear} and only the aspects relevant to the present study are summarized here. The steady base flow is obtained using post-shock conditions corresponding to experiments performed in Purdue University's Boeing/AFOSR Mach-6 Quiet-Flow Ludwieg Tube over a $7^\circ$ sharp cone. The post-shock freestream has a Mach number of 5.35, a temperature of 64.316 K, and a unit Reynolds number of $14.356\times10^6$ m$^{-1}$. These conditions are imposed over a flat plate spanning $x\in[0.1,1.0]$ m considering an adiabatic wall boundary condition. The same flow conditions have been employed in previous investigations of high-speed boundary-layer transition by \citet{haas2020time}, \citet{browne2022nonlinear}, and \citet{sivasubramanian2011transitioninitiatedbylocaldisturbance}, and are particularly well suited to the present study because the first- and second-mode instabilities attain comparable $N$-factors---thereby providing a useful configuration for assessing the effectiveness of PSubs in controlling both instability mechanisms.

\subsection {Governing Equations of the Mean Flow}
\label{govEqnMeanDist}
\indent The steady base flow solution is obtained by solving the compressible Navier-Stokes equations for air, modeled as a calorically perfect gas,
\begin{equation}
\label{LDEeq1}
\frac{\partial \mathbf{U}}{\partial t}
+ \frac{\partial \mathbf{F}_{c,i}}{\partial x_i}
+ \frac{\partial \mathbf{F}_{v,i}}{\partial x_i}
= \mathbf{0},
\end{equation}

\noindent where the conservative state vector and the inviscid and viscous flux vectors are 
\begin{equation}
\label{nse_components}
\mathbf{U} =
\begin{bmatrix}
\rho \\
\rho u \\
\rho v \\
\rho w \\
E
\end{bmatrix},
\qquad
\mathbf{F}_{c,i} =
\begin{bmatrix}
\rho u_i \\
\rho u u_i + p\delta_{1i} \\
\rho v u_i + p\delta_{2i} \\
\rho w u_i + p\delta_{3i} \\
(E+p)u_i
\end{bmatrix},
\qquad
\mathbf{F}_{v,i} =
\begin{bmatrix}
0 \\
-\tau_{1i} \\
-\tau_{2i} \\
-\tau_{3i} \\
-\kappa \dfrac{\partial T}{\partial x_i} - \tau_{ij}u_j
\end{bmatrix}.
\end{equation}

\noindent Here, $\mathbf{U}$ denotes the vector of conservative variables, $\rho$ is the density, $p$ is the pressure, $u_i$ denotes the velocity components $(u,v,w)$, $\tau_{ij}$ is the viscous stress tensor, and $\delta_{ij}$ is the Kronecker delta. $\mathbf{F_i}$ and $\mathbf{F_{\mathit{v}}}$ denote the inviscid and viscous fluxes, respectively. Repeated indices imply summation over the three spatial directions. The total energy per unit volume is
\begin{equation}
E=\rho\left(\frac{u_i u_i}{2}+\frac{RT}{\gamma-1}\right),
\end{equation}
where $T$ is the temperature, $R$ is the specific gas constant and $\gamma=1.4$ is the ratio of specific heats. The dynamic viscosity is evaluated using Sutherland's law and heeat conduction is modelled using Fourier's law. The thermal conductivity, $\kappa$, is determined assuming a constant Prandtl number of $Pr=0.72$. The system is closed by the ideal-gas equation of state,
\begin{equation}
p=\rho RT.
\end{equation}

The convective fluxes are discretized using a fifth-order weighted essentially non-oscillatory (WENO) scheme in conjunction with a modified Rusanov flux-vector-splitting method \citep{brehm2017_bndyWENO,Brehm2015CAF}. The viscous terms are discretized using a second-order central-difference scheme. The steady base-flow solution is obtained by pseudo-time integration using a first-order backward-difference scheme. Convergence to a steady base flow is obtained is assessed but monitoring the residuals and flow quantities (\cite{mcquaid2024heat}).

\subsection{Governing Equations for Disturbance Flow Analysis}
\label{LDEderivation}
\indent The linear disturbance equations (LDE) are derived by expressing the Navier--Stokes equations in terms of the primitive variables $\mathbf{Q}=[p,u,v,w,T]^T$ and decomposing the flow into a steady base state and an unsteady disturbance,
\begin{equation}
    \mathbf{Q}(x,y,z,t)
    =
    \mathbf{\bar{Q}}(x,y,z)
    +
    \mathbf{\tilde{Q}}(x,y,z,t),
\end{equation}
where the base flow state vector is $\overline{\mathbf{Q}} =[\bar{p},\bar{u},\bar{v},\bar{w},\bar{T}]^T$ and the disturbance flow state vector is $\tilde{\mathbf{Q}} =[\tilde{p},\tilde{u},\tilde{v},\tilde{w},\tilde{T}]^T$. 
Substitution of this decomposition into the governing equations, subtraction of the equations satisfied by the steady base flow, and retention of only terms that are linear in the disturbances yield the LDE. These equations describe the evolution of sufficiently small-amplitude disturbances while retaining the spatial variation of the base flow, allowing non-parallel effects, modal instability growth and non-modal amplification to be captured.

In absence of external forcing, the resulting LDE are written as
\begin{align}
\label{LDEeq}
\frac{\partial \mathbf{\tilde{U}}}{\partial \mathbf{\tilde{Q}}}
\frac{\partial \mathbf{\tilde{Q}}}{\partial t}
+
\frac{\partial \mathbf{\tilde{F}}_{c_i}}{\partial x_i}
+
\frac{\partial \mathbf{\tilde{F}}_{v_i}}{\partial x_i}
&= \mathbf{0},
\end{align}
where
\begin{equation}
\mathbf{M}=\left. \frac{\partial \mathbf{U}}{\partial \mathbf{Q}} \right|_{\mathbf{Q}=\overline{\mathbf{Q}}}
\end{equation}
is the transformation matrix evaluated at the base state, such that
$\tilde{\mathbf{U}}=\mathbf{M}\tilde{\mathbf{Q}}$.

\noindent The conservative disturbance vector and the inviscid and viscous disturbance fluxes are
\begin{equation}
\tilde{\mathbf{U}}
=
\begin{bmatrix}
\tilde{\rho} \\
\tilde{\rho}\bar{u}+\bar{\rho}\tilde{u} \\
\tilde{\rho}\bar{v}+\bar{\rho}\tilde{v} \\
\tilde{\rho}\bar{w}+\bar{\rho}\tilde{w} \\
\tilde{E}
\end{bmatrix},
\end{equation}
\begin{equation}
\tilde{\mathbf{F}}_{c,i}
=
\begin{bmatrix}
\tilde{\rho}\bar{u}_i+\bar{\rho}\tilde{u}_i \\
\bar{\rho}\bar{u}\tilde{u}_i
+\bar{\rho}\bar{u}_i\tilde{u}
+\tilde{\rho}\bar{u}\bar{u}_i
+\tilde{p}\delta_{1i} \\
\bar{\rho}\bar{v}\tilde{u}_i
+\bar{\rho}\bar{u}_i\tilde{v}
+\tilde{\rho}\bar{v}\bar{u}_i
+\tilde{p}\delta_{2i} \\
\bar{\rho}\bar{w}\tilde{u}_i
+\bar{\rho}\bar{u}_i\tilde{w}
+\tilde{\rho}\bar{w}\bar{u}_i
+\tilde{p}\delta_{3i} \\
(\bar{E}+\bar{p})\tilde{u}_i
+(\tilde{E}+\tilde{p})\bar{u}_i
\end{bmatrix},
\end{equation}
and
\begin{equation}
\tilde{\mathbf{F}}_{v,i}
=
\begin{bmatrix}
0 \\
-\tilde{\tau}_{1i} \\
-\tilde{\tau}_{2i} \\
-\tilde{\tau}_{3i} \\
-\tilde{\kappa}\dfrac{\partial \bar{T}}{\partial x_i}
-\bar{\kappa}\dfrac{\partial \tilde{T}}{\partial x_i}
-\tilde{\tau}_{ij}\bar{u}_j
-\bar{\tau}_{ij}\tilde{u}_j
\end{bmatrix}.
\end{equation}
Here, overbars and tildes denote base flow and disturbance flow quantities, respectively, and $\delta_{ij}$ is the Kronecker delta. Repeated indices imply summation over the three spatial directions. The disturbance in total energy per unit volume is
\begin{equation}
\tilde{E} = \bar{\rho}C_v\tilde{T} + \tilde{\rho}C_v\bar{T} + \bar{\rho}\bar{u}_j\tilde{u}_j + \frac{1}{2}\tilde{\rho}\bar{u}_j\bar{u}_j,
\end{equation}
where $C_v=R/(\gamma-1)$ is the specific heat at constant volume. The density disturbance follows from the linearized ideal-gas equation of state,
\begin{equation}
\tilde{\rho} = \frac{\tilde{p}}{R\bar{T}} - \frac{\bar{\rho}}{\bar{T}}\tilde{T}.
\end{equation}
The viscous-stress and thermal-conductivity disturbances are obtained by linearizing the corresponding constitutive relations about the base state.

\begin{figure}[]
\begin{center}
\vspace{-0.2cm}
\subfigure[]
{
\hspace{-0.15cm}
\includegraphics[width=0.4\linewidth]{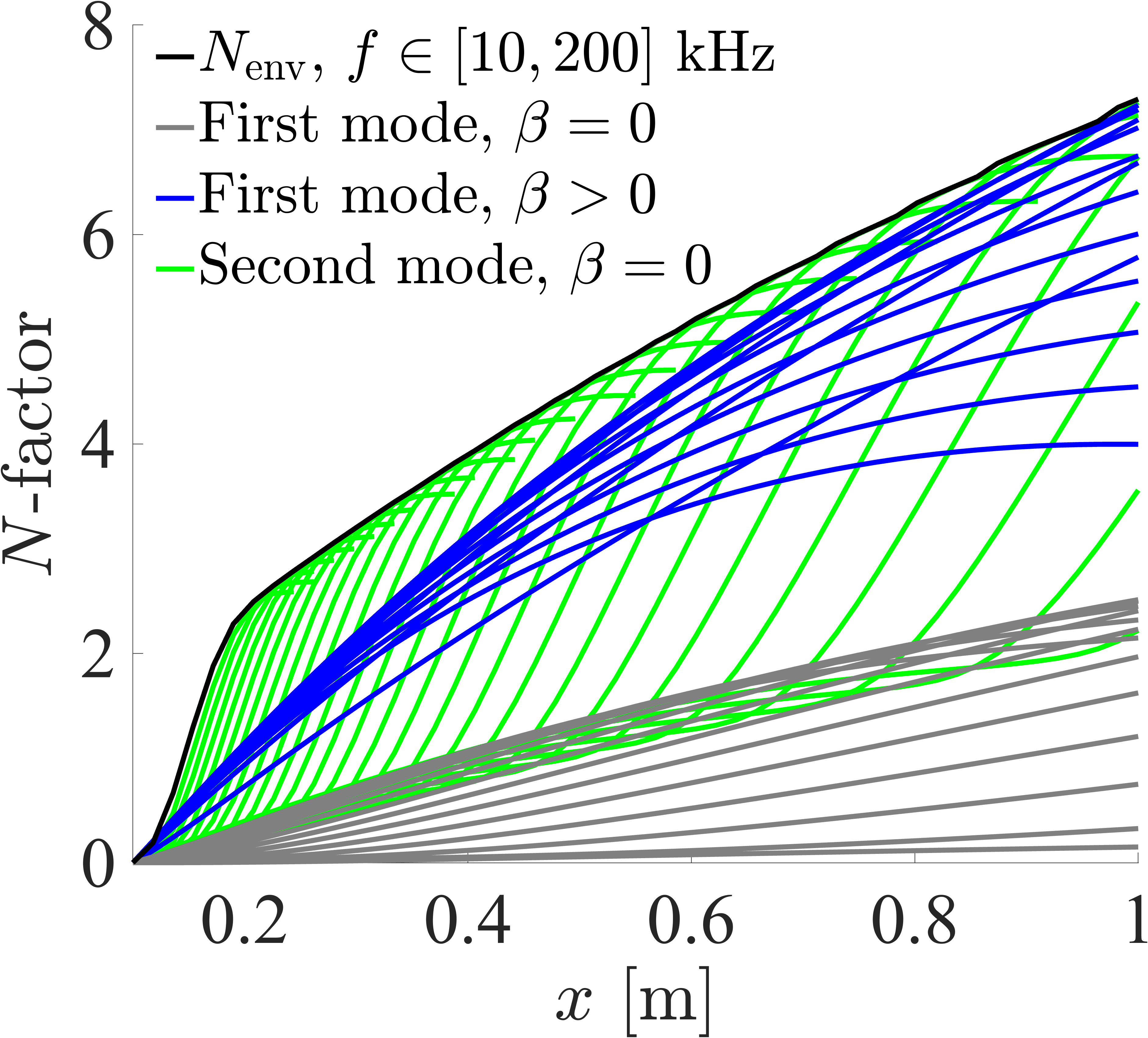}
\label{SW_Envelope}
}
\hspace{0.5cm}
\subfigure[]{
\centering 
\includegraphics[width=0.4\linewidth]{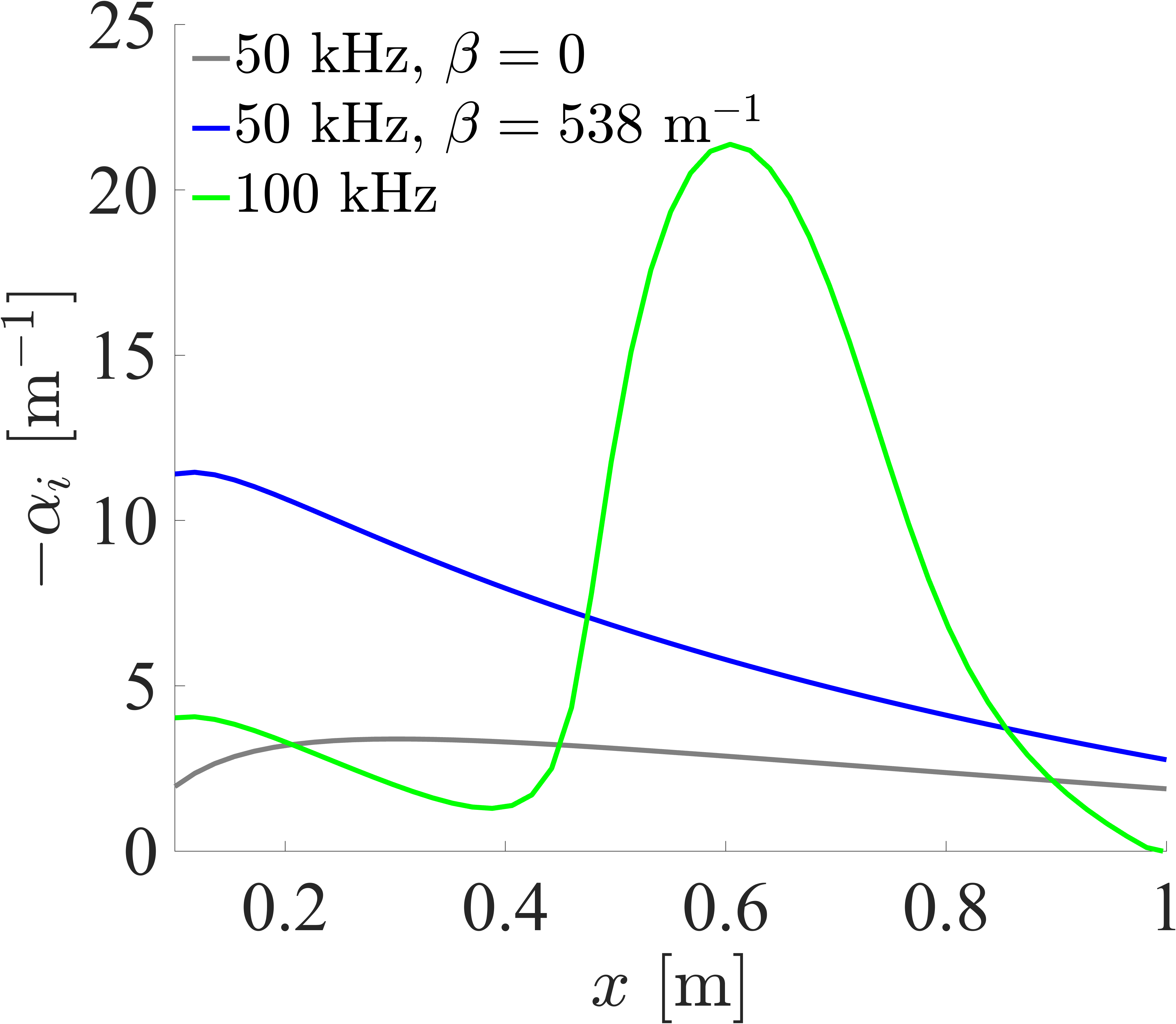}
\label{growthRatesRW}
} 
\end{center}
\caption{Stability characteristics of the Mach~5.35 flat-plate boundary layer obtained using LST: (a) $N$-factor curves for two- and three-dimensional disturbances and their envelope. (b) Streamwise distributions of the spatial growth rate, $-\alpha_i$, for the three representative disturbances. 
}
\label{stabChar}
\end{figure}

\indent Boundary-layer disturbances are excited using time-periodic volume forcing applied within a localized near-wall region upstream of the first neutral branch of the targeted instability. The forcing function, $S$, is defined as
\begin{align}
\label{volume}
S(x,y,z,t)
&=
A
\sin\left(\frac{2\pi(x-x_0)}{\Delta x_w}\right)
\exp\left[-\frac{(y-y_0)^2}{\sigma_y}\right]
\cos(\beta z)
\cos(\omega t),
\end{align}
where $A$ is the forcing amplitude, $\omega$ is the angular frequency, and $\beta$ is the spanwise wavenumber. The parameters $x_0$ and $\Delta x_w$ denote specify the upstream edge and streamwise width of the forcing region, respectively. This expression is applied for $x_0\leq x\leq x_0+\Delta x_w$, with $S=0$ outside this interval. The parameter $y_0$ specifies the wall-normal centre of the forcing, while $\sigma_y$ controls its wall-normal extent.
\\
\indent The LDE analysis is complemented by linear stability theory (LST), which assumes a locally parallel base flow. At each streamwise station, the disturbance quantities are represented using the normal-mode ansatz
\begin{equation}
\label{LSTansatz}
q(x,y,z,t)
=
\breve{q}(y)
\exp\left[\mathrm{i}
\left(\alpha x+\beta z-\omega t\right)\right],
\end{equation}
\
where $\breve{q}(y)$ is the complex wall-normal eigenfunction and the physical disturbance is given by the real part of this expression. In the spatial stability formulation considered here, $\omega$ and $\beta$ are prescribed real quantities, while $\alpha=\alpha_r+\mathrm{i}\alpha_i$ is the complex
streamwise wavenumber. With this convention, $\alpha_i<0$ corresponds to spatial amplification and $\alpha_i>0$ to spatial decay.
\\
\indent 
The amplification predicted by LST is quantified using the $N$-factor,
\begin{equation}
N(x,\omega,\beta) = \int_{x_n}^{x} -\alpha_i(\xi,\omega,\beta)\,\mathrm{d}\xi,
\end{equation}
which measures the logarithmic amplification relative to a reference location $x_n$, typically chosen at the first neutral branch for the disturbance under consideration. Figure~\ref{SW_Envelope} shows the $N$-factor curves for the two- and three-dimensional disturbances. The second-mode curves are shown in green, the two-dimensional first-mode curves in grey, and the three-dimensional first-mode curves in blue.

The corresponding envelope,
\begin{equation}
N_{\mathrm{env}}(x)
=
\max_{\omega,\beta}
\left\{N(x,\omega,\beta)\right\},
\end{equation}
is shown in black, with the maximum taken over the frequencies and spanwise wavenumbers considered.

The LST results for the rigid-wall (RW) configuration guide the selection of three representative disturbances for the LDE analysis. The two- and three-dimensional first-mode disturbances have a frequency of $f=\omega/(2\pi)=50~\mathrm{kHz}$, with $\beta=0$ and $\beta=\beta_{\max(N)}$, respectively. The two-dimensional second-mode disturbance has a frequency of $f=100~\mathrm{kHz}$ and $\beta=0$. These frequencies yield the largest $N$-factors within their respective instability families over the frequency range considered. The spanwise wavenumber $\beta_{\max(N)}$ is selected to maximize the $N$-factor of the three-dimensional first mode. The corresponding spatial growth rates are shown in figure~\ref{growthRatesRW}. The discussion focuses on these disturbances, whose behaviour is representative of the instability spectrum examined. Additional frequencies are not discussed, as the behavior of the selected disturbances is representative of the broader instability spectrum.

\section{PSub Design and Modeling}
\label{psubDesignAndModeling}

\begin{figure}[h]
\begin{center}
\includegraphics[width=0.9\textwidth]{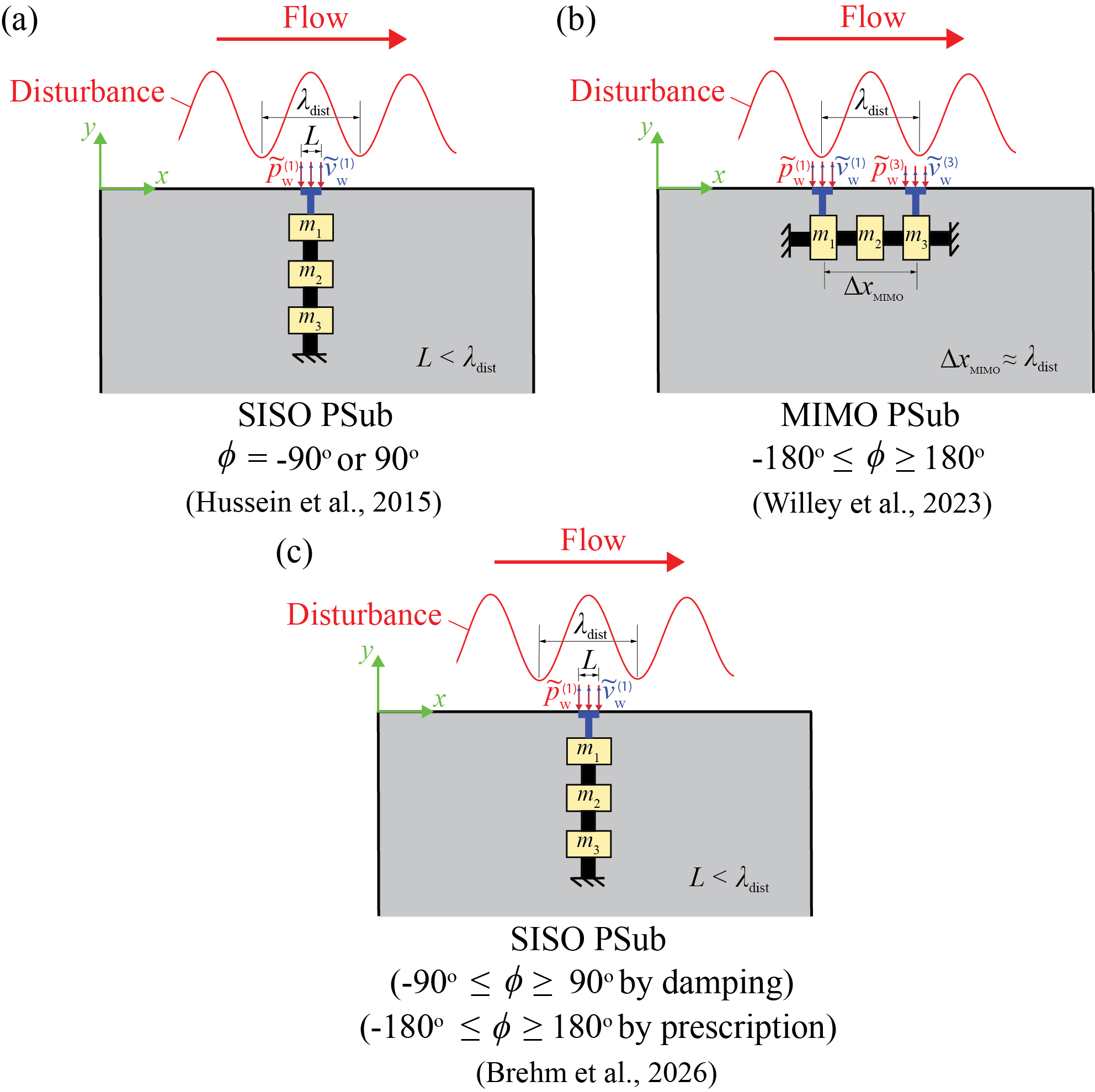}
\end{center}
\caption{PSub configurations and their interface phase responses relative to the flow disturbance: (a) SISO PSub configuration whereby the phonon motion at the surface is designed to be either fully in-phase or fully out-of-phase with the flow disturbance. (b) MIMO PSub configuration featuring two spatially-separated I/O locations along the streamwise direction for FPI; effectively enabling continuous phase variation over the full \(0^\circ\)–\(360^\circ\) interval. (c) SISO PSub configuration whereby the surface phonon motion spans either the full $0^\circ$--$180^\circ$ range (e.g., through engineered damping of the PSub) or the full $0^\circ$--$360^\circ$ range. All configurations may employ PnC-type or MM-type subsurfaces.}
\label{MIMOandSISOPSubs}
\end{figure}

Within a CFD framework, either SISO or MIMO PSubs may be employed through two-way coupling between the flow and the subsurface structure to simulate the FPI. Schematics of three configurations investigated in the literature are shown in figure~\ref{MIMOandSISOPSubs}. 
\\
\indent The present study considers the configuration shown in figure~\ref{MIMOandSISOPSubs}(c), comprising an array of adjacent SISO PSub units. Each computational grid point on the fluid--PSub interface is independently coupled to a PSub unit. The interface of each unit is flush with the wall and extends over a streamwise interaction length $L$, chosen to be smaller than the disturbance wavelength $\lambda_{\mathrm{dist}}$. Pressure disturbances passing over the interface excite the subsurface structure, which responds passively with a wall-normal velocity determined by its material and structural properties. The relationship between the input pressure (or force) and the output velocity (or displacement), both evaluated at the fluid–PSub interface, together with the spatial locations of the interaction, governs the behavior of the flow disturbances within the interaction region and downstream.

Much of the existing literature characterizes the PSub response in terms of its wall-normal displacement. Here, the analysis focuses on the wall-normal interface velocity, which couples directly to the wall-normal flow disturbance velocity $\tilde{v}$. This formulation facilitates direct analysis of the relationship between the PSub dynamics and the flow disturbance components $\tilde{u}$, $\tilde{v}$ and $\tilde{w}$, as well as the thermodynamic disturbances $\tilde{p}$, $\tilde{\rho}$ and $\tilde{T}$. At the fluid--PSub interface, the kinematic coupling condition requires
\begin{equation}
    \tilde{v} = \dot{y},
\end{equation}
where $\dot{y}$ is the wall-normal velocity of the PSub interface.

\indent The actual structural design of a SISO PSub may vary, for example it may be based on a PnC-type or a MM-type; see \citet{kianfar2023subwavelength_metamaterials} for a contrast between the two types demonstrated in the context of subsonic flows. Either way, what concerns us in the present study is to ensure the presence of a PSub vibration mode that coincides with the frequency range of interest for the flow disturbance, and to ensure that this mode exhibits the target frequency-dependent amplitude and phase response. For ease of exposition, in this work, we consider a single degree of freedom (SDOF) PSub whose vibration response is characterized by a choice of values for the  masses $m$, stiffness constant $k$, and damping constant $c$. Alternatively, the PSub can be represented as a multi-DOF system (MDOF), as done in \citet{hussein2015flowstab}, and consider modal motion that represents a series of uncoupled SDOF systems in the space of principal coordinates \citep{hussein2009theory}. In either case, the structural dynamics of a given mode are described by a SDOF ordinary differential equation. For a SDOF system subjected to harmonic forcing, the governing equation is
\begin{equation}
m\ddot{y}(t)+c\dot{y}(t)+ky(t) = F_0\exp(\mathrm{i}\omega t),
\label{springmassdamp}
\end{equation}
\noindent where here $y(t)$ is the wall-normal displacement, $\omega$ is the forcing frequency, and $F_0$ is the forcing amplitude. The physical forcing and displacement are given by the real parts of their complex representations. We will refer to this configuration as the \textit{single-DOF PSub}, or SDOF PSub. The solution to the ODE takes the form of a complex transfer function $H_{\dot{y}}=H_{\dot{y},\mathrm{r}}+iH_{\dot{y},\mathrm{i}}$, where $\mathrm{i}^2=-1$, through which $m$, $k$, and $c$ govern the relationship between the pressure forcing $\tilde{p}_w=F_0/A_{\mathrm{int}}$ and the wall-normal velocity response $\tilde{v}_w=\dot{y}$ of the surface. Here, $A_{\mathrm{int}}$ denotes the fluid-structure interaction area for a single PSub.

The interface response is expressed using the non-dimensional harmonic amplitudes $\hat{v}_w^*=\hat{v}_w/u_\infty$ and $\hat{p}_w^*=\hat{p}_w/(\rho_\infty u_\infty^2)$, where $\hat{v}$ and $\hat{p}$ are the complex (temporal) Fourier amplitudes. The resulting non-dimensional admittance is
\begin{equation}
\frac{\left|\hat{v}_w^*\right|}{\left|\hat{p}_w^*\right|} = \rho_\infty u_\infty A_{\mathrm{int}} \left|H_{\dot{y}}(\omega)\right| = \frac{\rho_\infty u_\infty A_{\mathrm{int}}}{k} \frac{\omega}{\sqrt{
\left(1-\omega^2/\omega_n^2\right)^2 + \left(2\zeta\omega/\omega_n\right)^2}},
\label{Hdottransfer}
\end{equation}
where $\omega_n=\sqrt{k/m}$ is the undamped natural angular frequency and $\zeta=c/(2\sqrt{km})$ is the damping ratio. Here, the dimensional force-to-velocity transfer function is
\begin{equation}
H_{\dot{y}}(\omega)
= \frac{\hat{\dot{y}}}{F_0}
= \frac{i\omega}{k}
\frac{1}{1-\omega^2/\omega_n^2+i\,2\zeta\omega/\omega_n}.
\end{equation}

\noindent The phase response $\Delta\phi$ of the system is

\vspace{-0.1cm}
\begin{equation}
\Delta\phi_{\hat{p}_w,\hat{v}_w} = \arg\left(\frac{\hat{v}_w}{\hat{p}_w}\right),
 \label{dphi}
\end{equation}
\vspace{0.1cm}

\noindent which is restricted to $\Delta\phi\in[-90^\circ,90^\circ]$, spanning a total range of $180^\circ$. For $\omega/\omega_n<1$, the phase lies within $\Delta\phi\in[90^\circ,0^\circ]$, whereas for $\omega/\omega_n>1$, it lies within $\Delta\phi\in[0^\circ,-90^\circ]$.

\begin{figure}[]
\begin{center}
\vspace{-0.2cm}
\subfigure[]
{
\hspace{-0.15cm}
\includegraphics[width=0.31\linewidth]{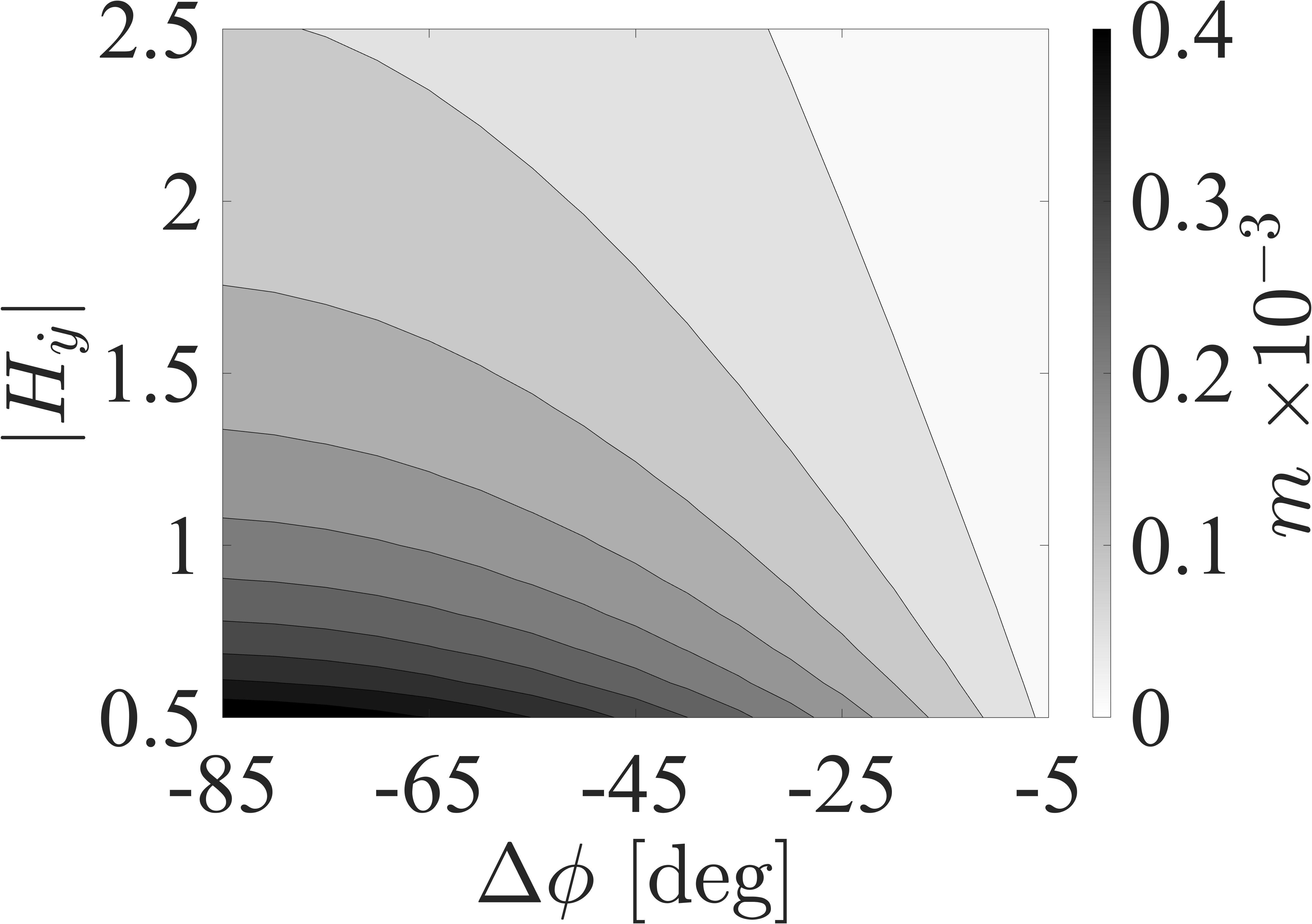}
\label{aaa}
}
\subfigure[]{
\centering 
\includegraphics[width=0.31\linewidth]{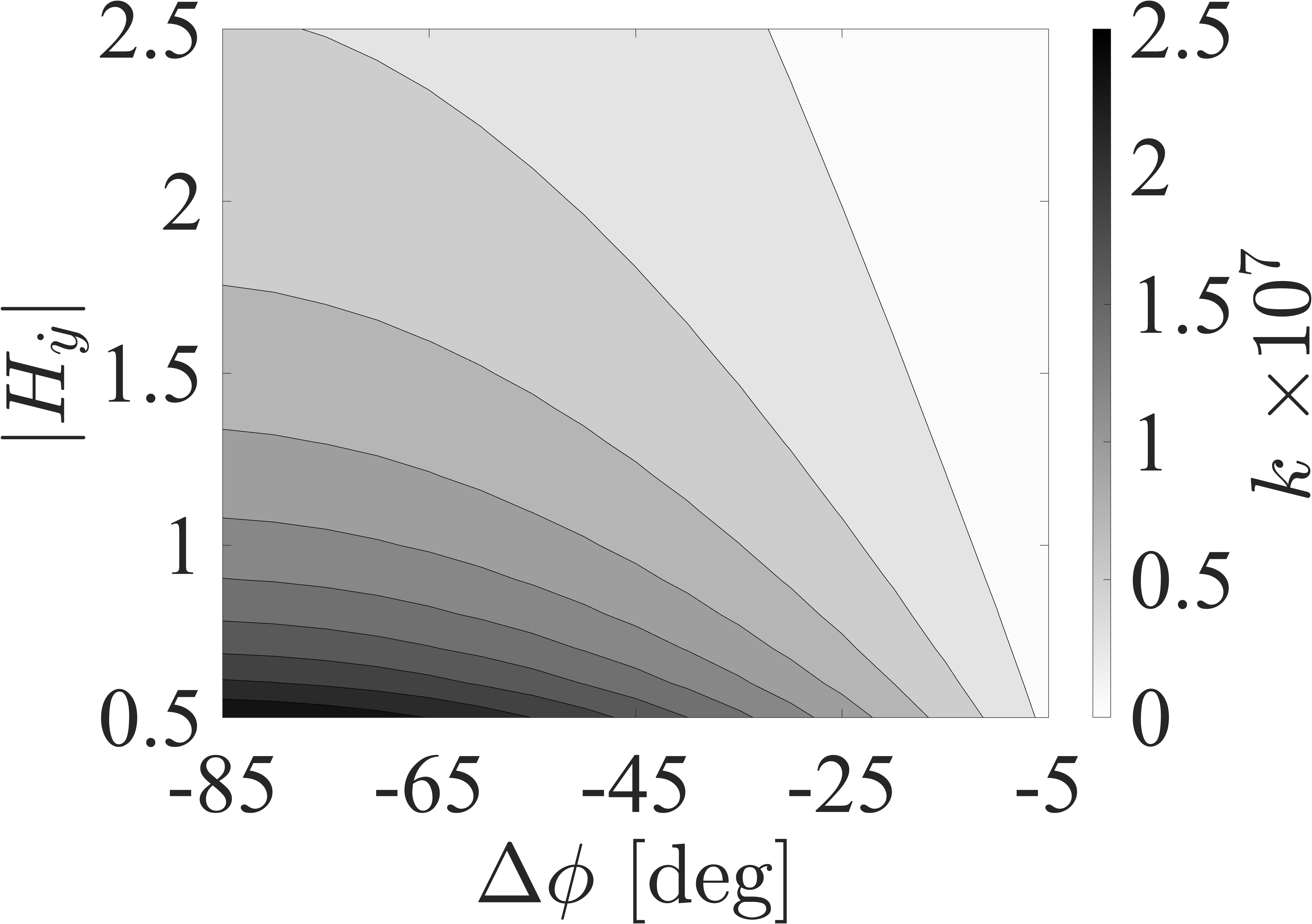}
\label{mass_flux_air_CO2}
} 
\subfigure[]{
\centering
\includegraphics[width=.3\linewidth]{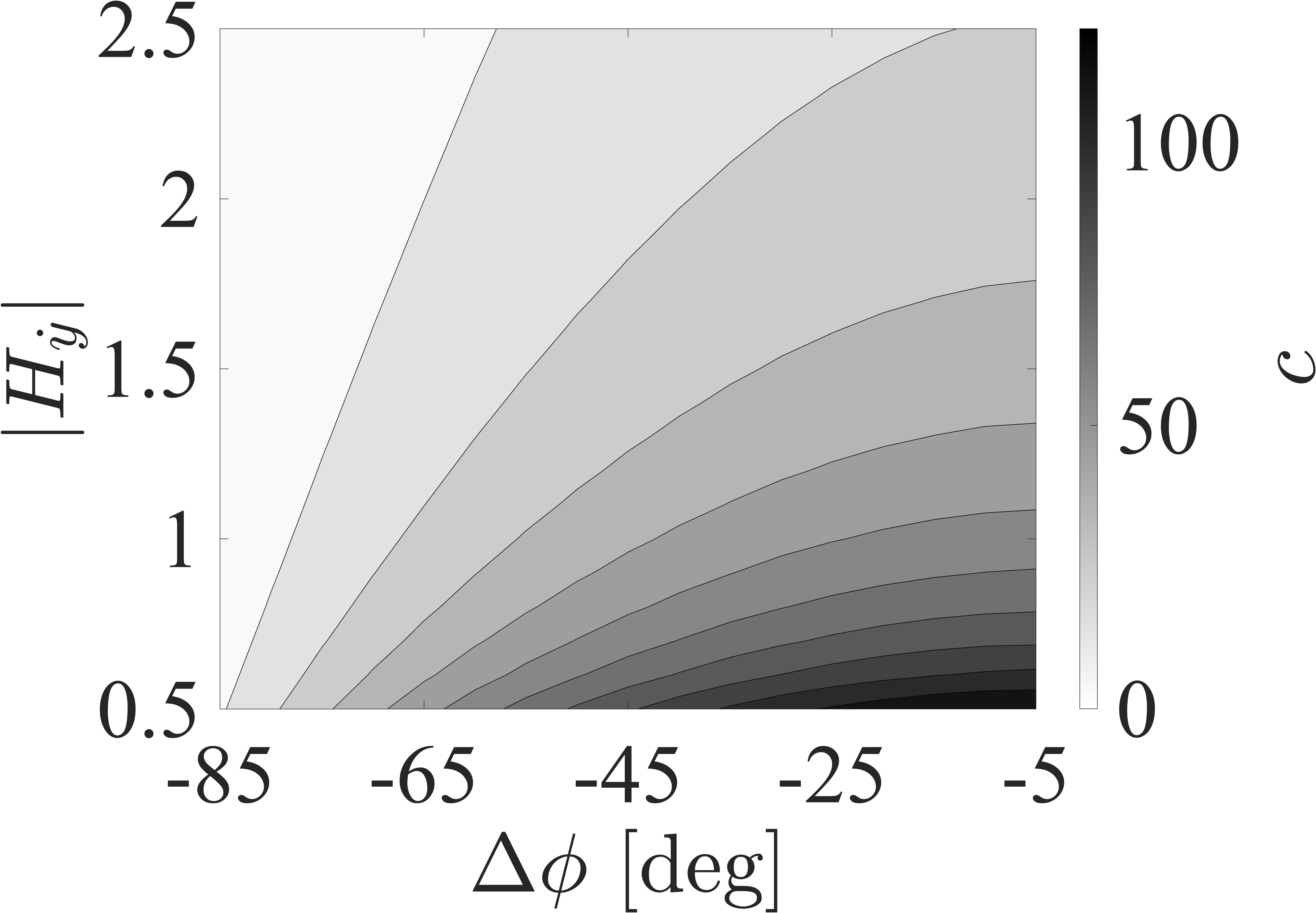}
\label{aaa}}
\vspace{-0.2cm}
\subfigure[]
{
\hspace{-0.15cm}
\includegraphics[width=0.31\linewidth]{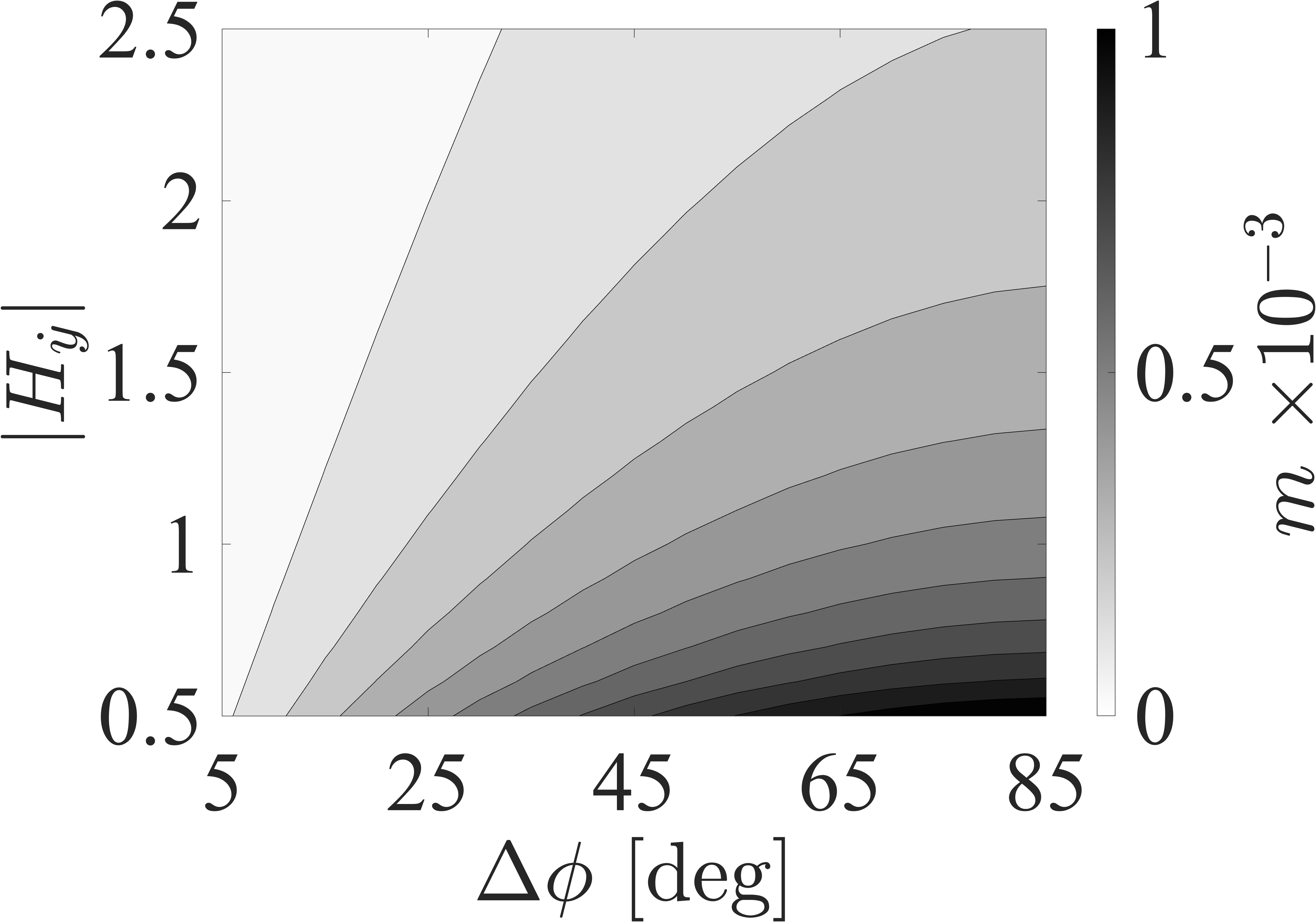}
\label{aaa}
}
\subfigure[]{
\centering 
\includegraphics[width=0.31\linewidth]{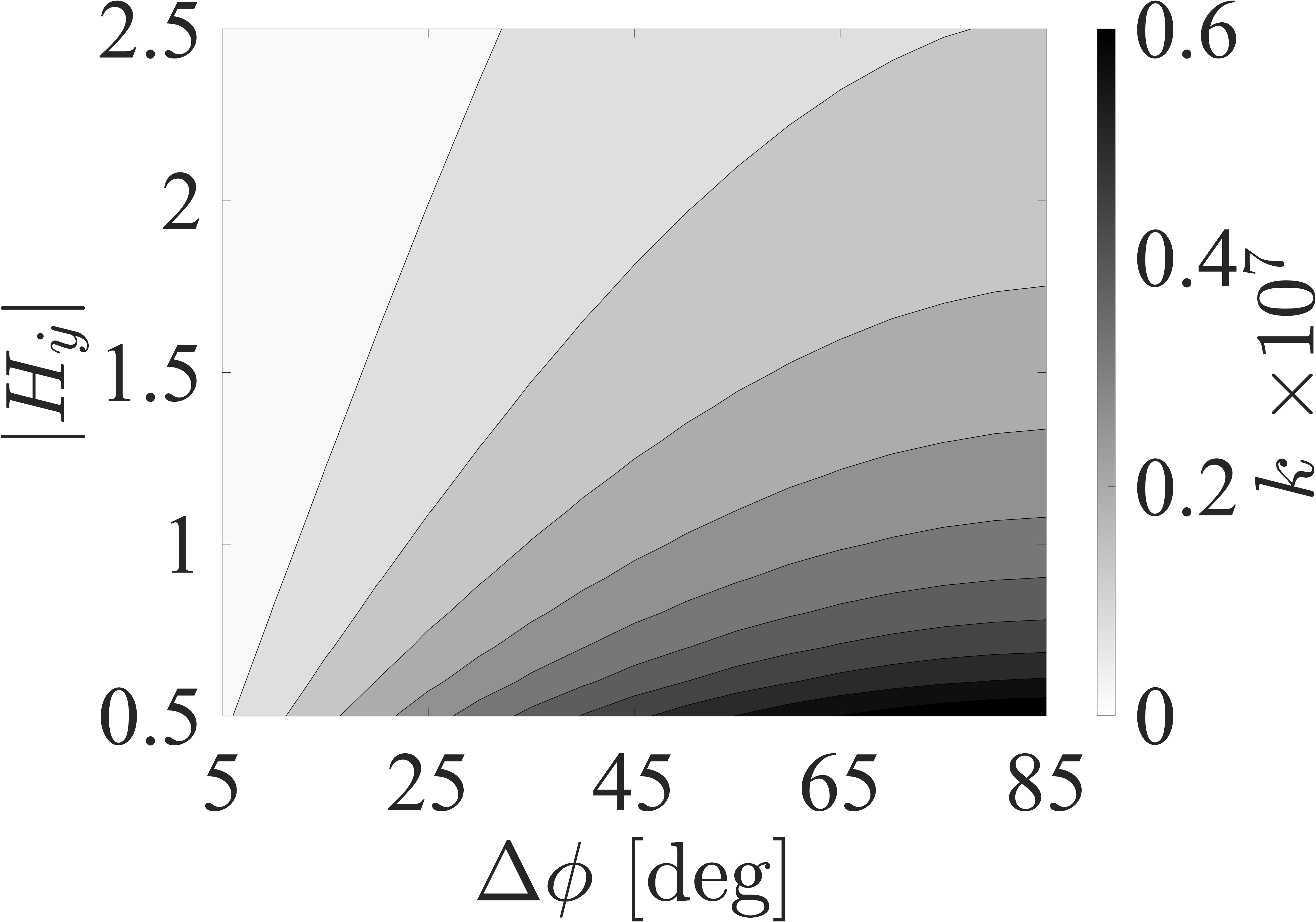}
\label{mass_flux_air_CO2}
} 
\subfigure[]{
\centering
\includegraphics[width=.31\linewidth]{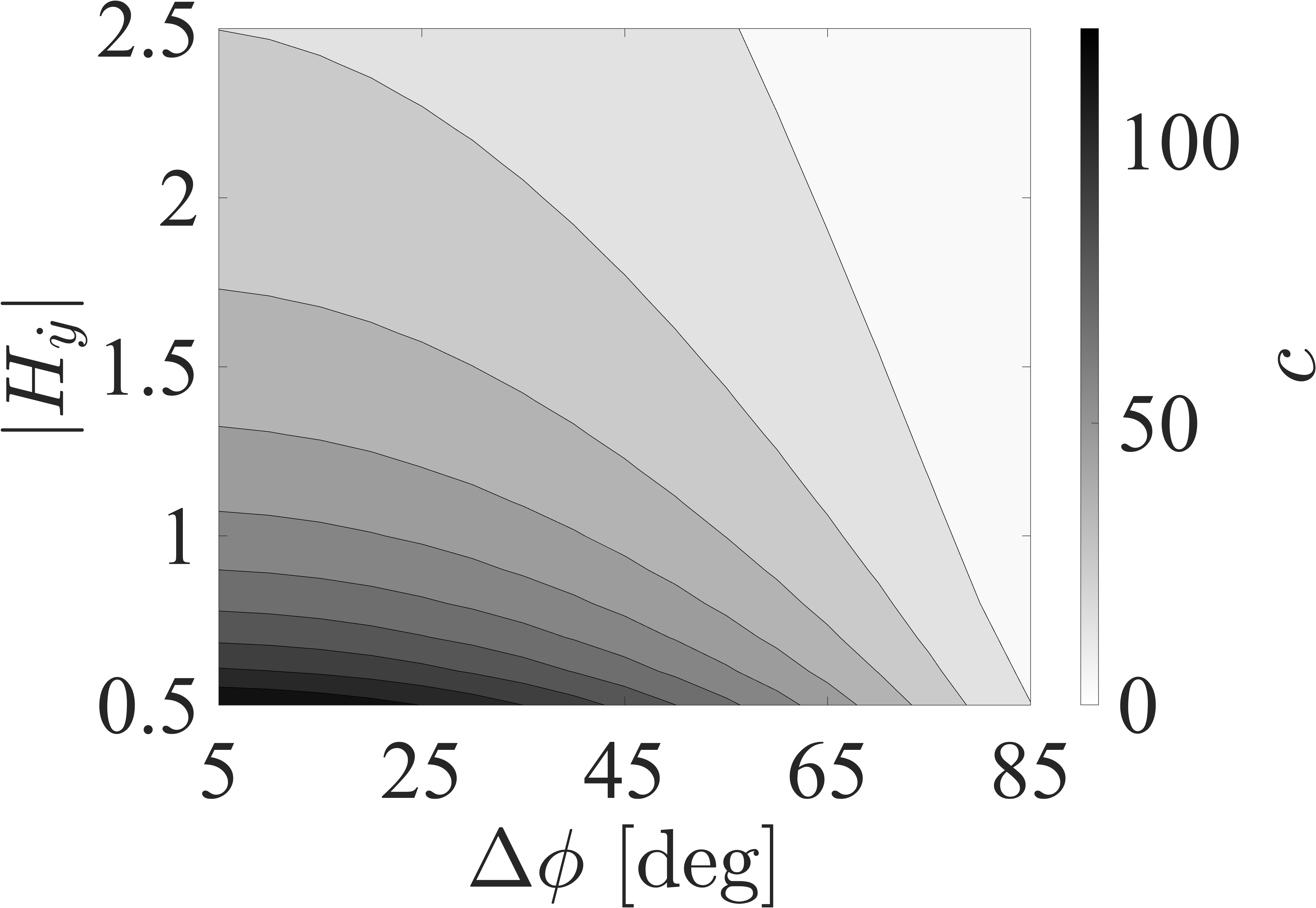}
\label{aaa}}
\end{center}
\caption{Columns left to right: non-dimensional mass, spring, and damping coefficients for a 100 kHz disturbance (top row) and a 50 kHz disturbance (bottom row). The natural frequency $\omega_n$ is arbitrarily set to 120 kHz and 40 kHz for the 100 kHz and 50 kHz cases, respectively.}
\label{mkcValues}
\end{figure}

In this work, combinations of $m$, $k$ and $c$ are selected to produce prescribed values of the response amplitude $|H_{\dot{y}}|$ and phase difference $\Delta\phi$ at each forcing frequency. The undamped natural frequency, $f_n=\omega_n/(2\pi)$, is prescribed as $120~\mathrm{kHz}$ for the $100~\mathrm{kHz}$ forcing and $40~\mathrm{kHz}$ for the $50~\mathrm{kHz}$ forcing, corresponding to frequency ratios $\omega_n/\omega=1.2$ and $0.8$, respectively. Figure~\ref{mkcValues} presents contours of the mass, stiffness, and damping coefficients as functions of the target response amplitude and phase difference. The upper and lower rows correspond to forcing frequencies of $100~\mathrm{kHz}$ and $50~\mathrm{kHz}$, respectively.

\indent  To investigate the influence of the PSub response on the flow over the full $0^\circ$--$360^\circ$ phase range, we consider an artificial SISO PSub whose response amplitude and phase are prescribed \textit{a priori}. This phase range was previously explored using a MIMO PSub by~\citet{willey2023mimophononicsubsurfaces}. We refer to the present model as a \textit{prescription PSub} and vary the phase difference over the equivalent interval $\Delta\phi\in[-180^\circ,180^\circ]$. Determining which of these prescribed responses can be physically realized within a SISO configuration is beyond the scope of the present study and is left for future investigation.

The prescription PSub is represented by a complex wall-admittance boundary condition,
\begin{equation}
\mathcal{Y}_w(\omega) = \rho_\infty u_\infty \frac{\hat{v}_w}{\hat{p}_w} = |\mathcal{Y}_w(\omega)| \exp(\mathrm{i}\Delta\phi),
\end{equation}
where $\hat{v}_w$ and $\hat{p}_w$ are the dimensional complex amplitudes of the wall-normal velocity and pressure disturbances, respectively. The non-dimensional admittance magnitude $|\mathcal{Y}_w|$ and phase difference $\Delta\phi$ are prescribed as independent design parameters. This formulation is validated against LDE results in \S\ref{LSTValidation}. Both the DNS and LST solvers implement the SDOF and prescription PSub boundary conditions. Hereafter, phase differences are reported over the interval $[0^\circ,360^\circ]$. Accordingly, SISO PSub responses with $\Delta\phi\in[-90^\circ,0^\circ]$ are equivalently expressed as $\Delta\phi\in[270^\circ,360^\circ]$. The full phase range considered for the prescription PSubs is represented by $\Delta\phi\in[0^\circ,360^\circ]$.

\section{Energy budget analysis framework}
\label{EnergyF}

\subsection{Energy Budget Decomposition}
\label{EBA}

An energy-budget decomposition is performed to identify the physical mechanisms governing the interaction between the PSub and the flow disturbances. The analysis follows the approaches of \citet{saikia2021parametric} and \citet{russo2024stability}, who examined instability mechanisms over wavy walls and in boundary layers subject to transpiration cooling, respectively. The local disturbance-energy density is defined using the quadratic form associated with the Chu energy norm \citep{chu1965energy},

\begin{equation}
\label{ChuEnergy}
\hat{E} = \frac{\bar{p}}{\bar{\rho}^{2}}\hat{\rho}\hat{\rho}^{*} + \bar{\rho}\hat{u}_{i}\hat{u}_{i}^{*} + \frac{\bar{p}}{(\gamma-1)\bar{T}^{2}}\hat{T}\hat{T}^{*}.
\end{equation}
Here, hatted quantities denote the complex Fourier coefficients of the disturbance variables following transformation in time, the superscript $*$ denotes complex conjugation, and repeated velocity indices imply summation over the three spatial directions. This quadratic measure is distinct from the linear perturbation of total energy per unit volume, $\tilde{E}$, introduced in \S\ref{LDEderivation}.

The same energy measure has also been used to characterize spatially evolving disturbances \citep{al2023biorthogonal}. In deriving the corresponding spatial energy budget, the spatial variation of the base-flow-dependent weighting coefficients must be accounted for. The budget is constructed by expressing the LDE introduced in \S\ref{LDEderivation} in terms of density, velocity and temperature disturbances and multiplying the Fourier-transformed equations by the appropriate weighted complex conjugates. Specifically, the continuity equation is multiplied by $R\bar{T}\hat{\rho}^{*}/\bar{\rho}$, the three momentum equations by $\hat{u}_i^{*}$, and the internal-energy equation, written in temperature form, by $\hat{T}^{*}/\bar{T}$. The weighted equations are then summed and their complex conjugates added to obtain a real disturbance-energy balance. The resulting terms are grouped into production, transport and dissipation contributions, which describe the mechanisms governing disturbance-energy growth, redistribution and decay. In the spatial framework, additional terms arise in the corresponding energy budget, however, these contributions have been shown to be negligible for the present application and therefore do not significantly affect the interpretation of the dominant energy-transfer mechanisms.

The individual budget terms are normalized by
\begin{equation}
\mathcal{I}_E(x,f,\beta) = \int_0^\infty 2\bar{u}\hat{E}\,\mathrm{d}y.
\end{equation}
The normalized production, transport and dissipation terms are defined as
\begin{equation}
\mathcal{P}_{\mathrm{tot}} = \frac{\hat{\mathcal{P}}_{\mathrm{tot}}}{\mathcal{I}_E}, \qquad \mathcal{F}_{\mathrm{tot}} = \frac{\hat{\mathcal{F}}_{\mathrm{tot}}}{\mathcal{I}_E}, \qquad \mathcal{D}_{\mathrm{tot}} = \frac{\hat{\mathcal{D}}_{\mathrm{tot}}}{\mathcal{I}_E},
\end{equation}
where the hatted budget terms denote unnormalized, wall-normal integrals. All terms use the same normalization convention as the energy density in \eqref{ChuEnergy}.

For a locally modal disturbance, and when the additional spatial-budget terms are negligible, the decomposition becomes
\begin{equation}
\begin{aligned}
-\alpha_i(x,f,\beta) &\simeq \frac{\hat{\mathcal{P}}_{\mathrm{tot}} + \hat{\mathcal{F}}_{\mathrm{tot}} + \hat{\mathcal{D}}_{\mathrm{tot}}}{\mathcal{I}_E}
= \mathcal{P}_{\mathrm{tot}} + \mathcal{F}_{\mathrm{tot}} + \mathcal{D}_{\mathrm{tot}}.
\end{aligned}
\label{eq::alpha_budgets}
\end{equation}
Thus, positive normalized contributions provide spatial amplification, whereas negative contributions lead to disturbance attenuation.

The total production comprises contributions associated with Reynolds stresses, $\mathcal{P}_{\mathrm{RS}}$, momentum convection, $\mathcal{P}_{\mathrm{Mom}}$, entropy fluctuations, $\mathcal{P}_{\mathrm{En}}$,  pressure work, $\mathcal{P}_{\mathrm{PW}}$, base-flow dilatation, $\mathcal{P}_{\mathrm{Dila}}$, internal-energy fluctuations, $\mathcal{P}_{\mathrm{IE}}$, and transport-property variations, $\mathcal{P}_{\mathrm{TP}}$. The dissipation terms arise from viscous stresses and heat conduction, while the transport terms describe energy redistribution through the corresponding fluxes. These contributions are grouped as
\begin{equation}
\begin{aligned}
\mathcal{P}_{\mathrm{tot}} &= \mathcal{P}_{\mathrm{RS}} +\mathcal{P}_{\mathrm{Mom}} +\mathcal{P}_{\mathrm{En}} +\mathcal{P}_{\mathrm{PW}} +\mathcal{P}_{\mathrm{Dila}} +\mathcal{P}_{\mathrm{IE}} +\mathcal{P}_{\mathrm{TP}},\\
\mathcal{D}_{\mathrm{tot}} &= \mathcal{D}_{\mathrm{HF}} +\mathcal{D}_{\mathrm{SW}},\\
\mathcal{F}_{\mathrm{tot}} &= \mathcal{F}_{\mathrm{TP}} +\mathcal{F}_{\mathrm{HF}} +\mathcal{F}_{\mathrm{PW}} +\mathcal{F}_{\mathrm{SW}}.
\end{aligned}
\end{equation}
Although the PSub interface is impermeable, its wall-normal motion permits energy exchange with the fluid through pressure work. The associated wall contribution depends on $\operatorname{Re}[\hat{p}_w\hat{v}_w^*]$ and therefore does not need to vanish in the absence of mass transfer across the interface.

For the three cases examined here, the Reynolds-stress and entropy-related terms dominate the total production. The remaining production terms are at least an order of magnitude smaller and are not discussed further. The dominant normalized production and dissipation terms are
\begin{align}
\mathcal{P}_{\mathrm{RS}} &= \frac{1}{\mathcal{I}_E} \int_0^\infty \varphi_{\mathrm{RS}}\,\mathrm{d}y \nonumber\\
&= -\frac{2}{\mathcal{I}_E} \int_0^\infty\bar{\rho}\,\operatorname{Re}\left[\hat{u}_i\hat{u}_j^*\right]
\frac{\partial\bar{u}_i}{\partial x_j}\,\mathrm{d}y,\\
\mathcal{P}_{\mathrm{En}} &=\frac{1}{\mathcal{I}_E} \int_0^\infty \varphi_{\mathrm{En}}\,\mathrm{d}y \nonumber\\
&= -\frac{2}{\mathcal{I}_E} \int_0^\infty \bar{\rho}R\, \operatorname{Re}\left[ \left( \frac{\hat{T}}{(\gamma-1)\bar{T}} - \frac{\hat{\rho}}{\bar{\rho}} \right)\hat{u}_i^* \right] \frac{\partial\bar{T}}{\partial x_i} \,\mathrm{d}y, \\
\mathcal{D}_{\mathrm{SW}} &= \frac{1}{\mathcal{I}_E} \int_0^\infty \delta_{\mathrm{SW}}\,\mathrm{d}y \nonumber\\ &= -\frac{2}{\mathcal{I}_E} \int_0^\infty \operatorname{Re}\left[ \hat{\tau}_{ij}^{(1)} \frac{\partial\hat{u}_i^*}{\partial x_j} \right] \,\mathrm{d}y, \\
\mathcal{D}_{\mathrm{HF}} &= \frac{1}{\mathcal{I}_E} \int_0^\infty \delta_{\mathrm{HF}}\,\mathrm{d}y \nonumber\\
&= -\frac{2}{\mathcal{I}_E} \int_0^\infty \frac{\bar{\kappa}}{\bar{T}}\, \frac{\partial\hat{T}}{\partial x_i} \frac{\partial\hat{T}^*}{\partial x_i} \,\mathrm{d}y.
\end{align}
Here, $\varphi_{\mathrm{RS}}$, $\varphi_{\mathrm{En}}$, $\delta_{\mathrm{SW}}$ and $\delta_{\mathrm{HF}}$ denote the corresponding local, unnormalized budget densities, and $\bar{\kappa}$ is the base-flow thermal conductivity.

The stress contribution appearing in $\mathcal{D}_{\mathrm{SW}}$ contains the disturbance velocity gradients evaluated using the base-flow viscosity coefficients:
\begin{equation}
\hat{\tau}_{ij}^{(1)} = \bar{\mu} \left( \frac{\partial\hat{u}_i}{\partial x_j} + \frac{\partial\hat{u}_j} {\partial x_i} \right) + \bar{\lambda}\delta_{ij} \frac{\partial\hat{u}_{\ell}}{\partial x_{\ell}},
\end{equation}
where $\bar{\mu}$ and $\bar{\lambda}$ are the base-flow dynamic viscosity and second coefficient of viscosity, respectively. This expression includes all three-dimensional stress components. Contributions involving perturbations of the viscosity coefficients are treated separately in the transport-property terms.

The dependence of Reynolds-stress production on the relative phase of the disturbance components follows from the
component-wise identity
\begin{equation}
\operatorname{Re}\left[ \hat{u}_i\hat{u}_j^* \right] = |\hat{u}_i||\hat{u}_j| \cos\left( \Delta\phi_{\hat{u}_i,\hat{u}_j} \right),
\label{geometricproduct}
\end{equation}
where $\Delta\phi_{\hat{u}_i,\hat{u}_j} =\arg(\hat{u}_i)-\arg(\hat{u}_j)$, with no summation over $i$ or $j$ in this identity.

Consistent with the PSub design approach introduced earlier, the interface response primarily modifies the near-wall disturbance field while leaving the base flow unchanged. Changes in the disturbance amplitude profiles, spatial gradients and relative phases can therefore modify energy production and dissipation. Together with energy exchange at the interface, these effects determine the change in spatial disturbance amplification.

\subsection{Rigid Wall Energetic Analysis}
\label{RWEA}
\begin{figure}[h]
\begin{center}
\vspace{-0.2cm}
\subfigure[Total terms]
{
\hspace{-0.15cm}
\includegraphics[width=0.31\linewidth]{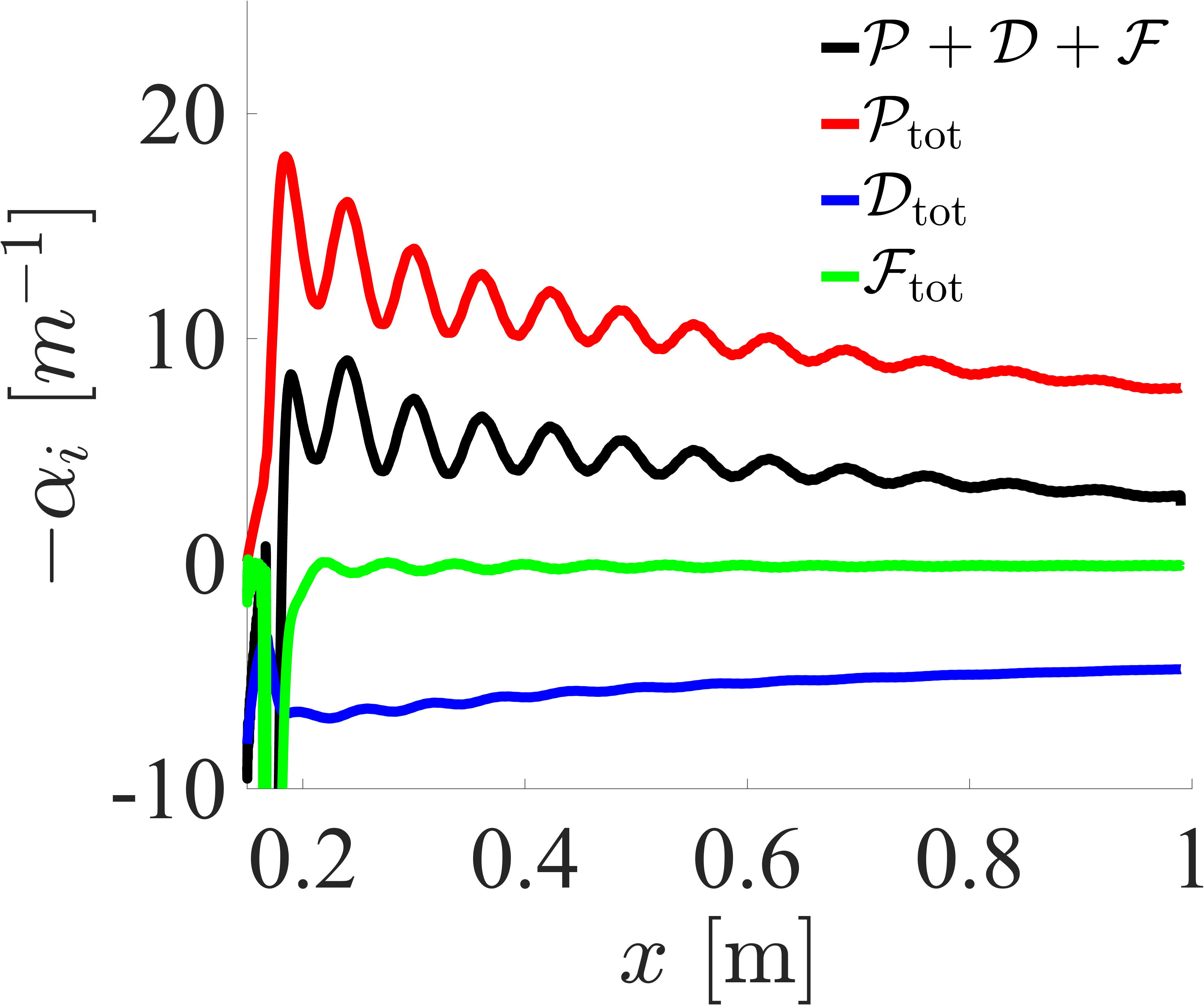}
\label{50kHzb0_RWtotalTerms}
}
\subfigure[Production terms]{
\centering 
\includegraphics[width=0.31\linewidth]{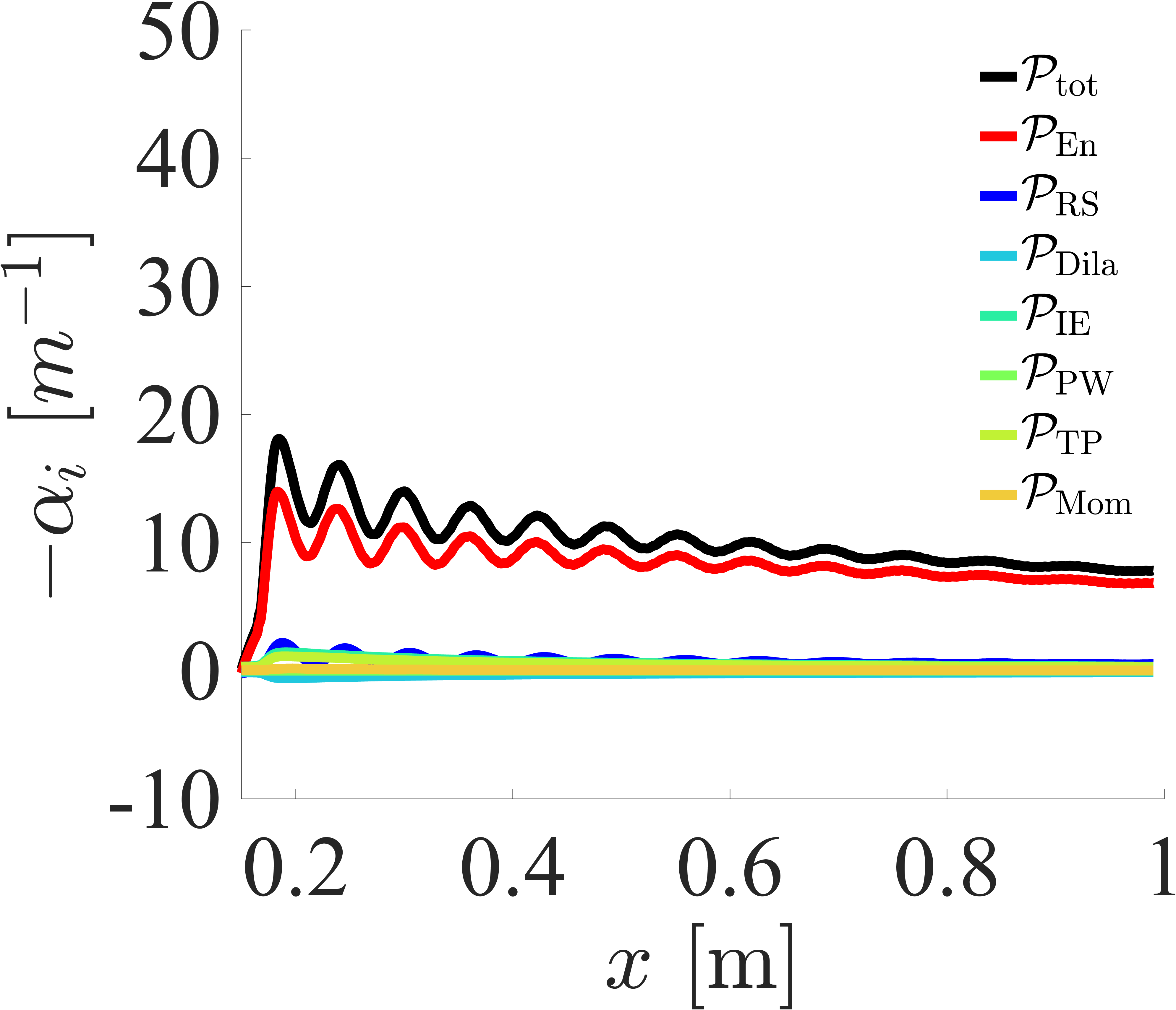}
\label{50kHzb0_RWprodTerms}
} 
\subfigure[Dissipation terms]{
\centering
\includegraphics[width=.31\linewidth]{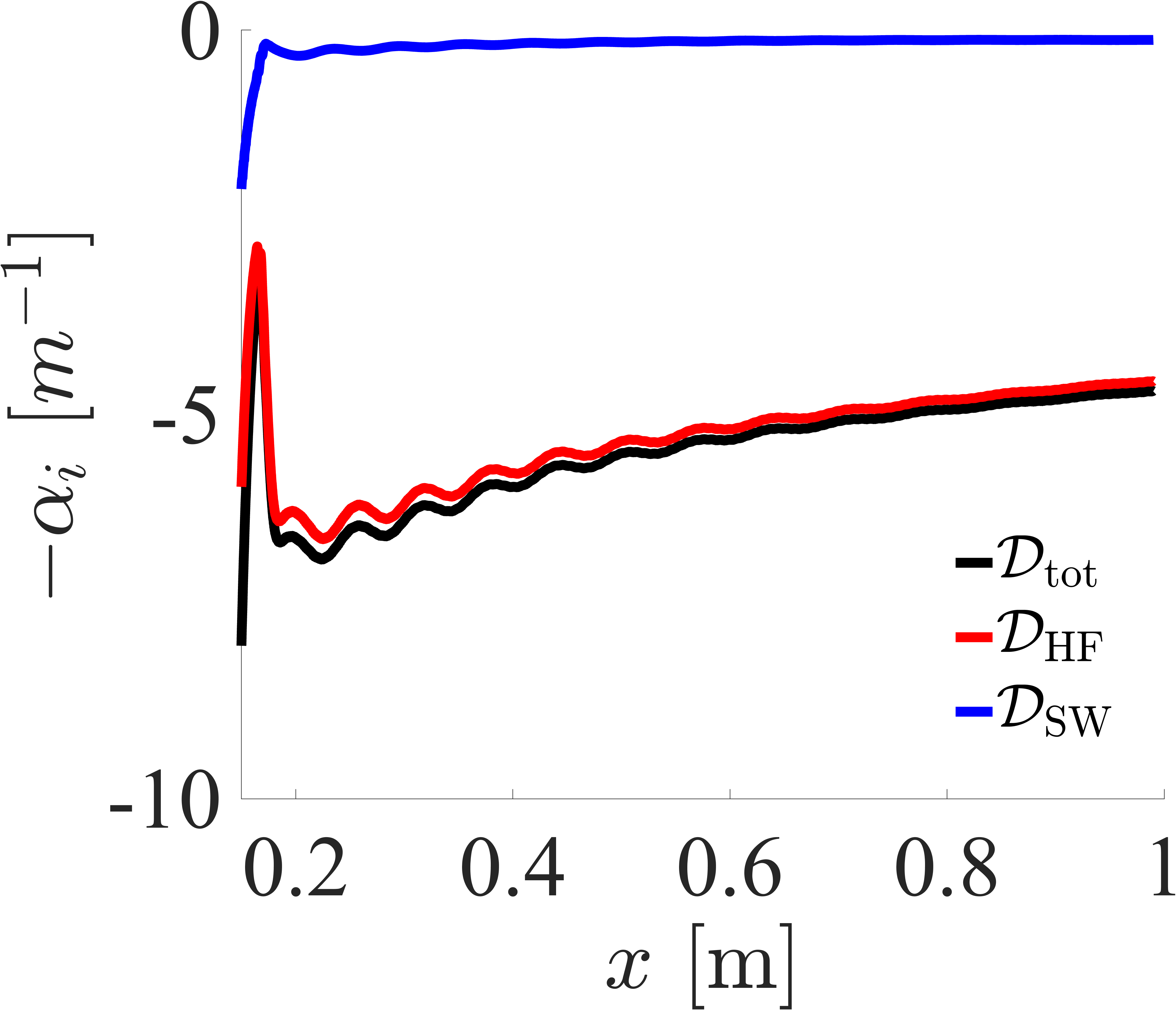}
\label{50kHzb0_RWdissTerms}
}
\subfigure[Total terms]{
\hspace{-0.15cm}
\includegraphics[width=0.31\linewidth]{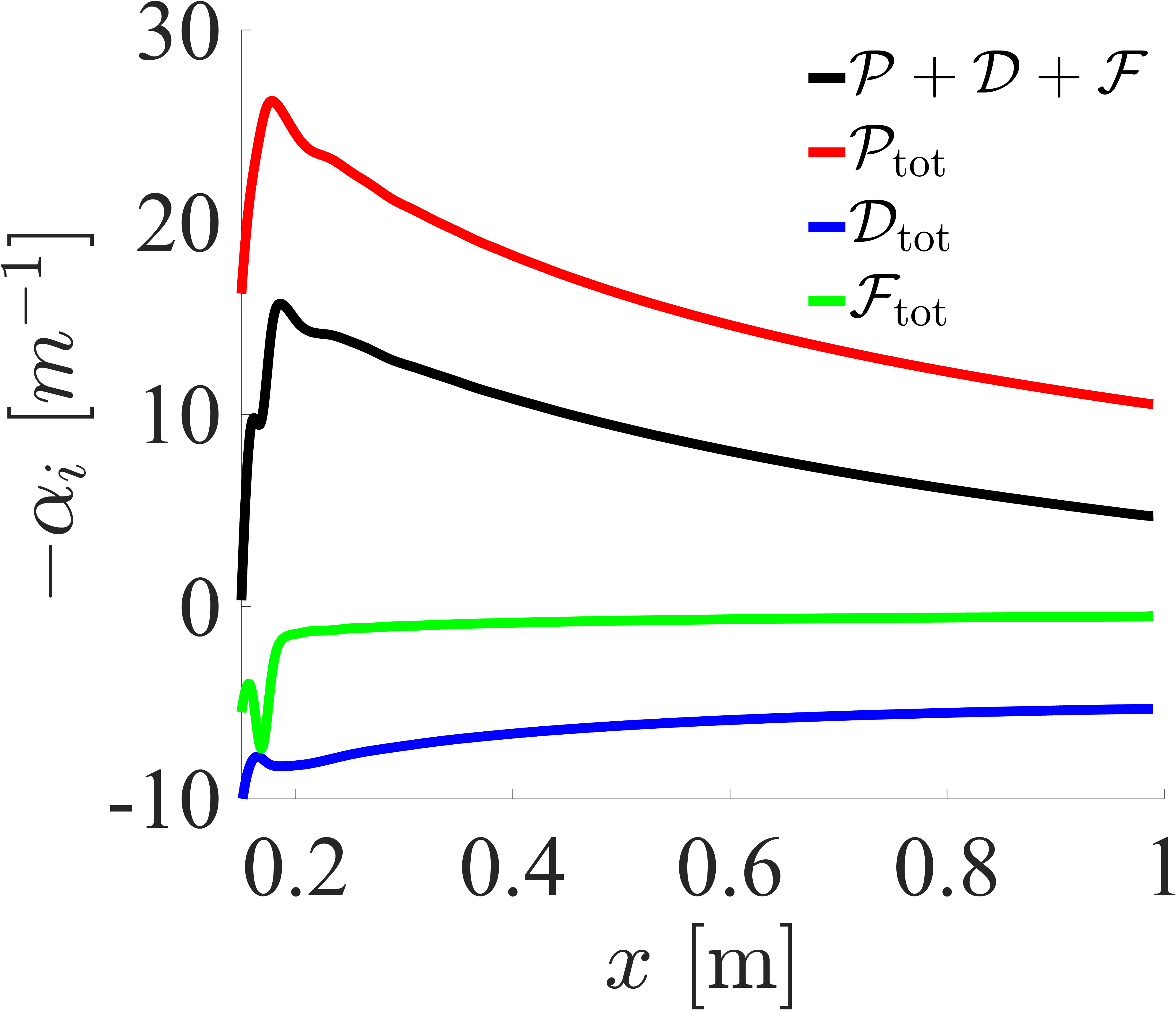}
\label{50kHzb538_RWtotalTerms}
}
\subfigure[Production terms]{
\centering 
\includegraphics[width=0.31\linewidth]{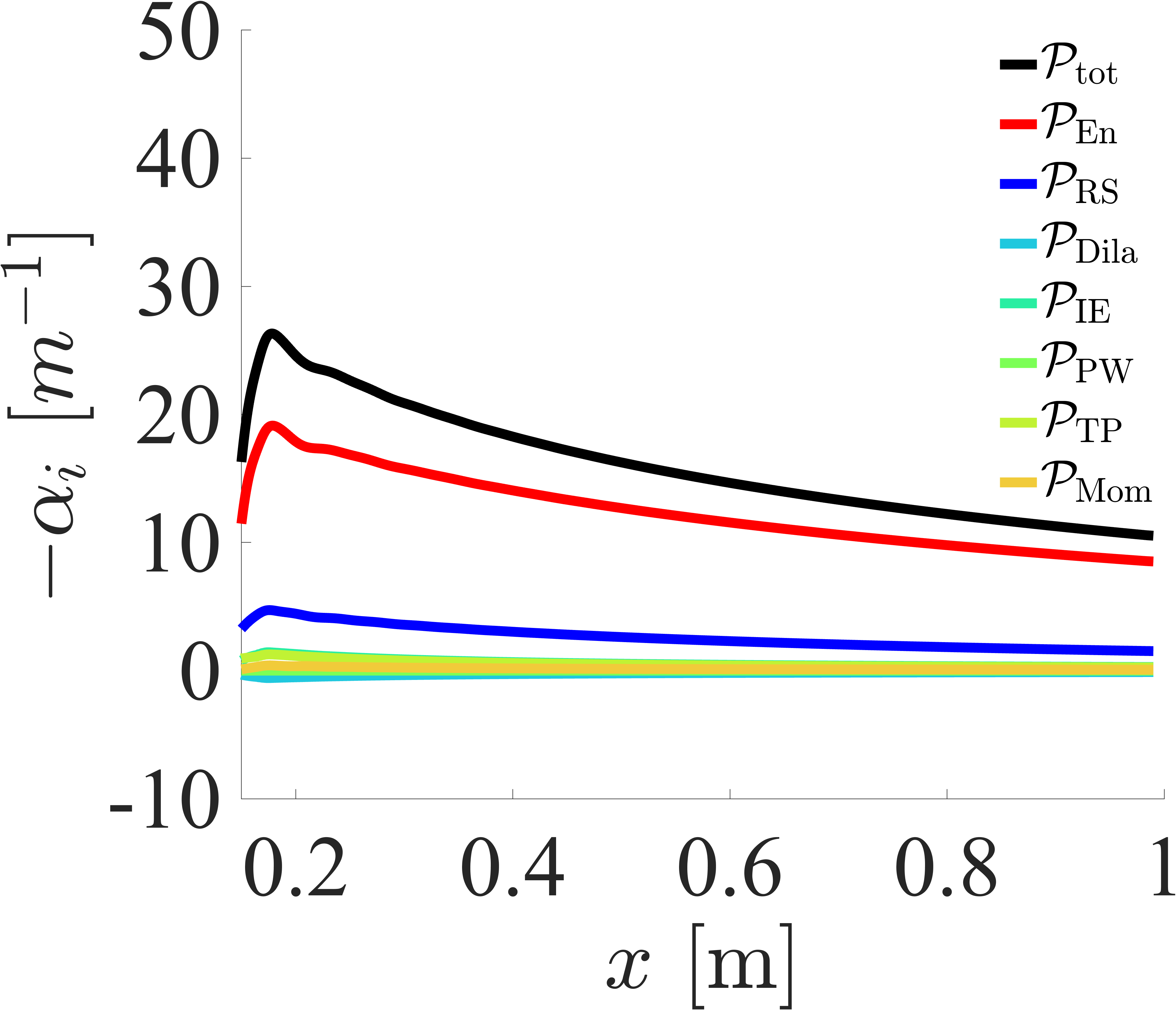}
\label{50kHzb538_RWprodTerms}
} 
\subfigure[Dissipation terms]{
\centering
\includegraphics[width=.31\linewidth]{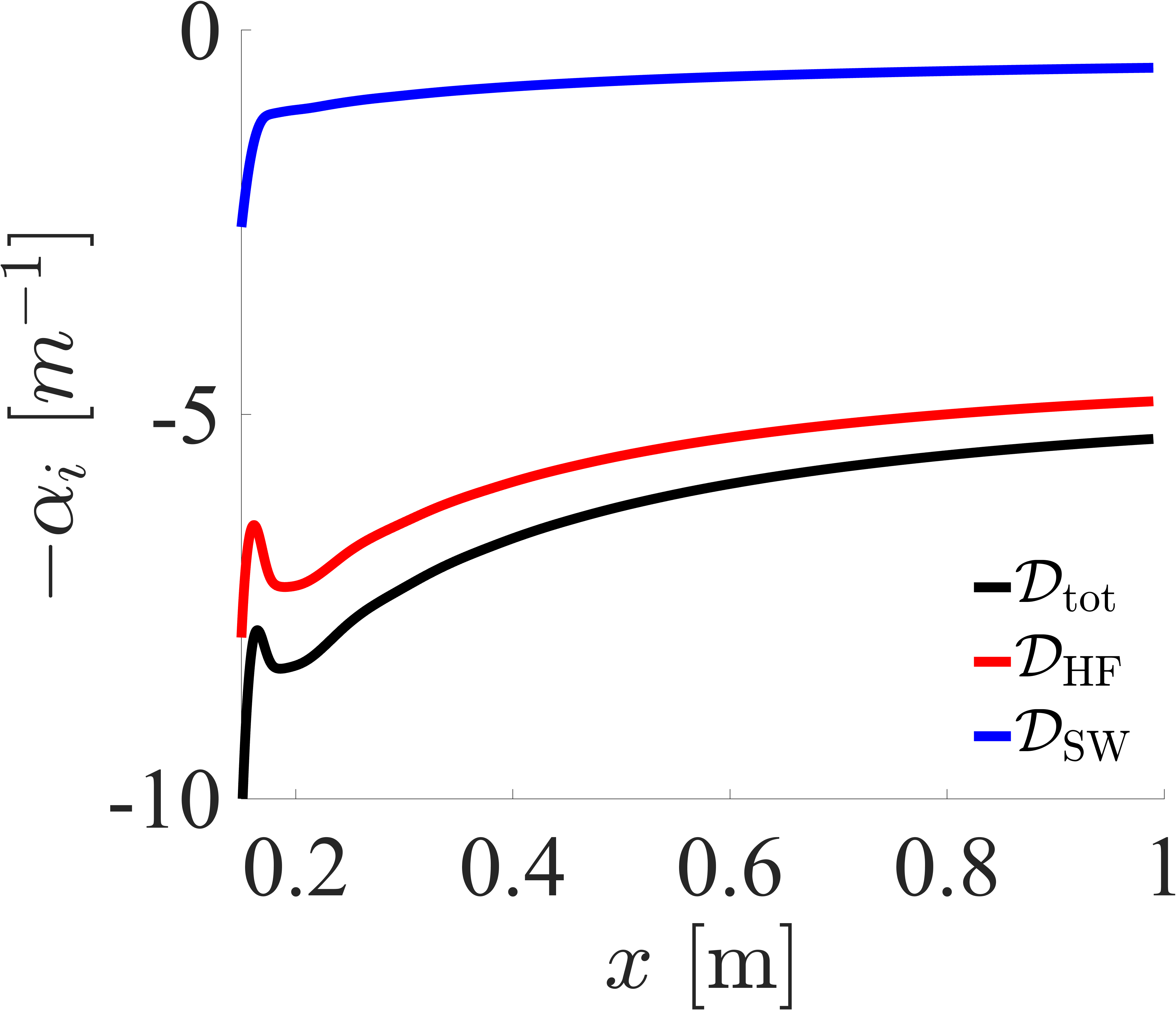}
\label{50kHzb538_RWdissTerms}
}
\subfigure[Total terms]
{
\hspace{-0.15cm}
\includegraphics[width=0.31\linewidth]{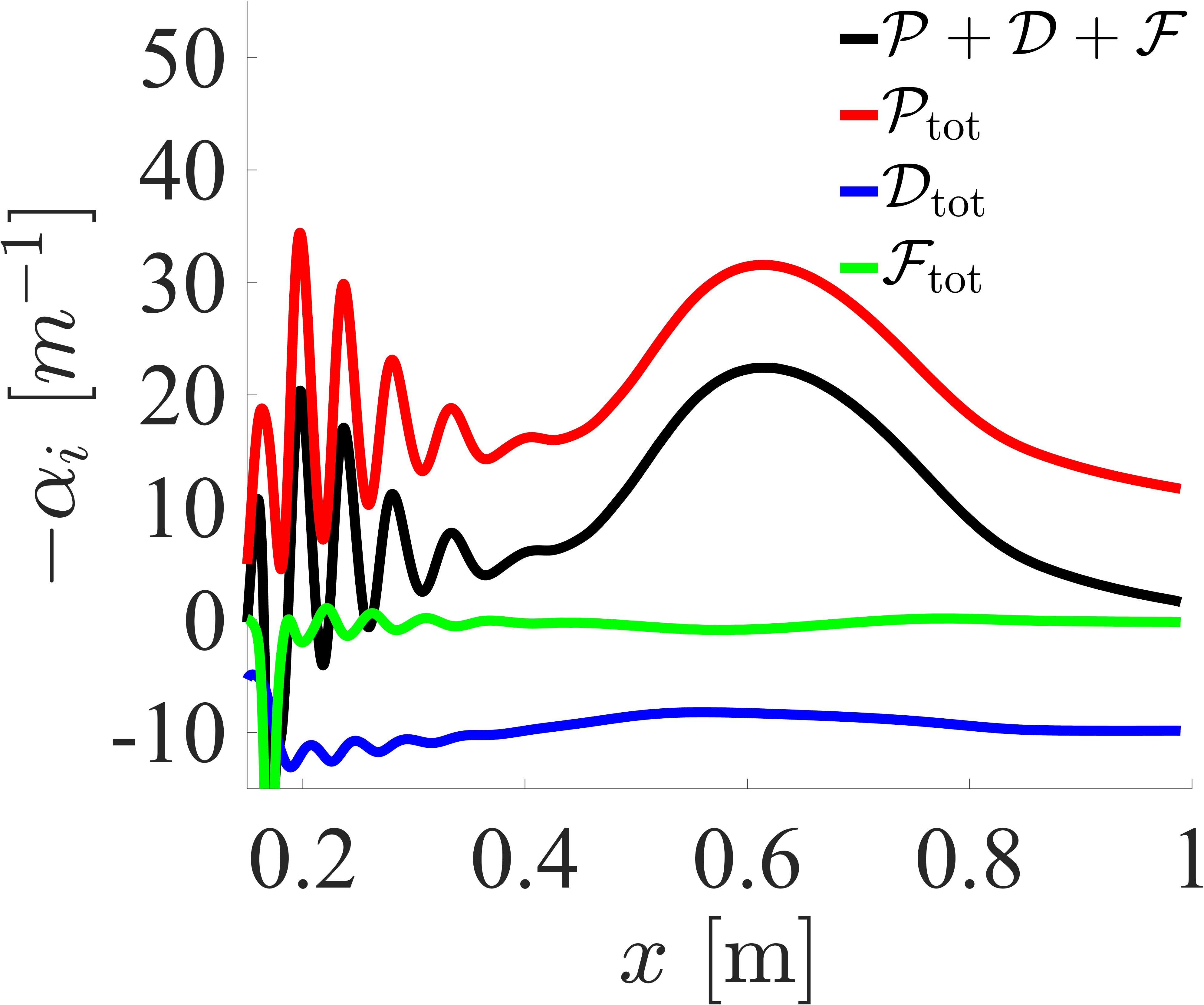}
\label{100kHzb0_RWtotalTerms}
}
\subfigure[Production terms]{
\centering 
\includegraphics[width=0.31\linewidth]{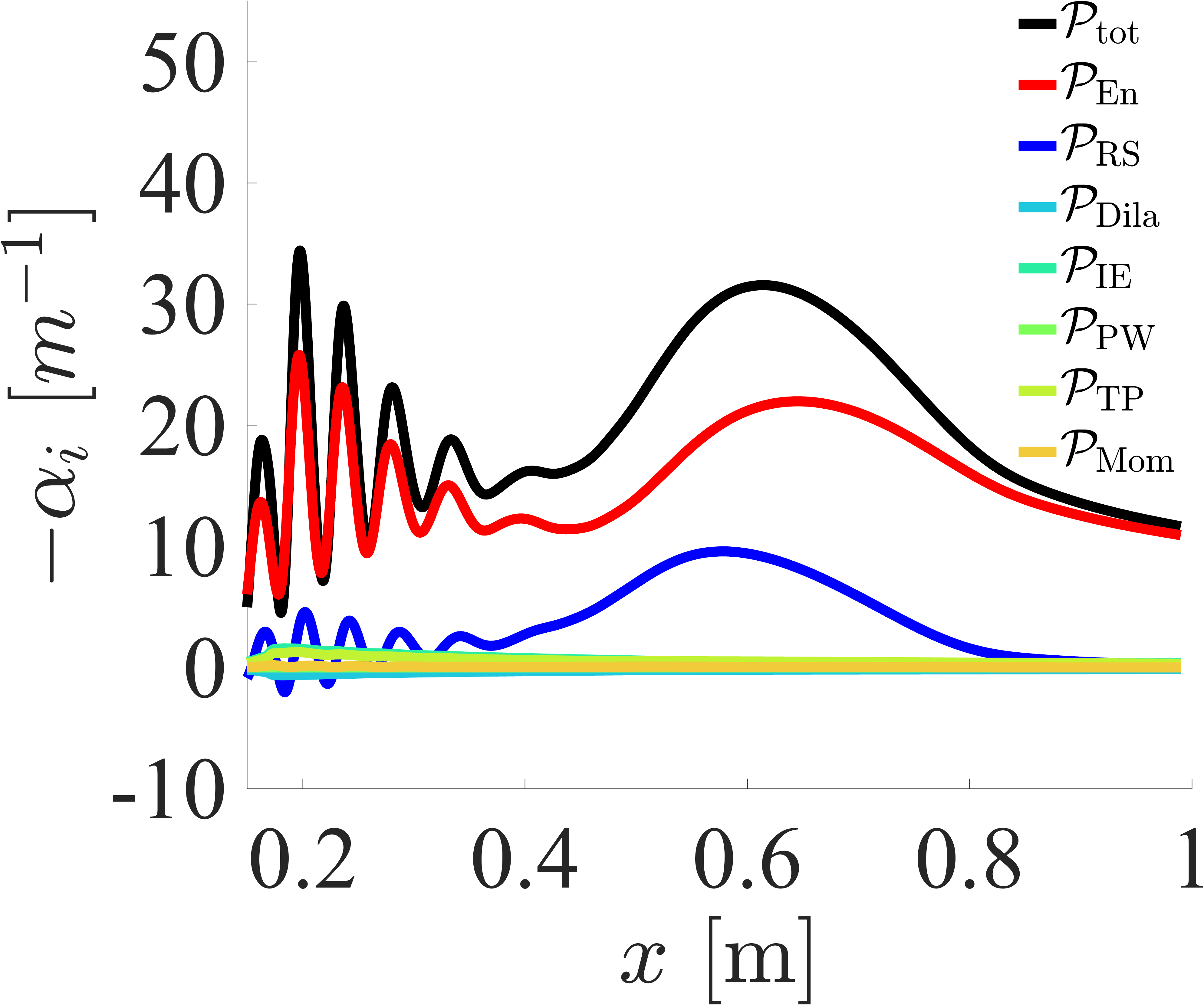}
\label{100kHzb0_RWprodTerms}
} 
\subfigure[Dissipation terms]{
\centering
\includegraphics[width=.31\linewidth]{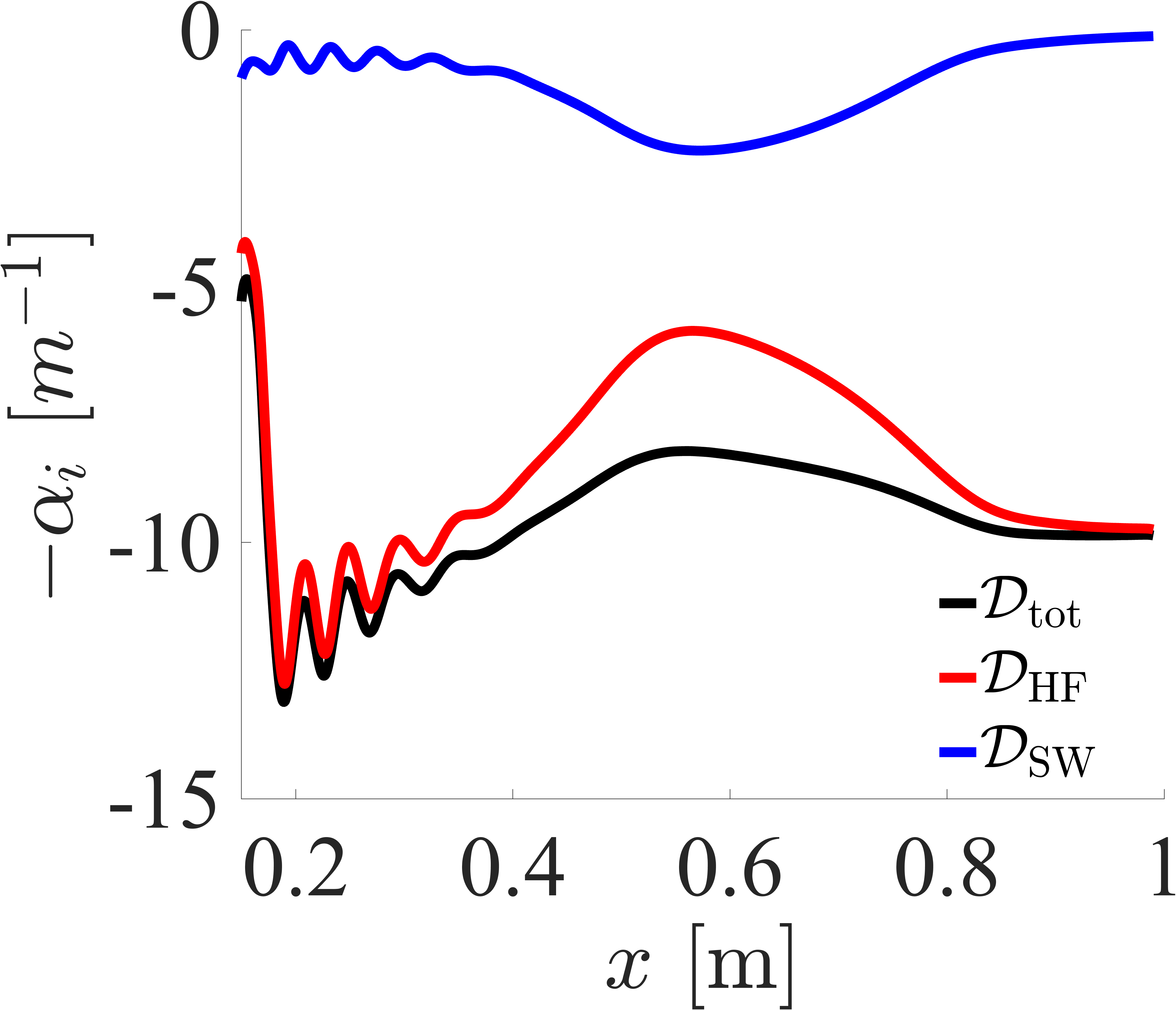}
\label{100kHzb0_RWdissTerms}
}
\end{center}
\caption{Normalized energy-budget contributions for the rigid-wall boundary layer flow. The top, middle and bottom rows correspond to the two-dimensional first mode at $50~\mathrm{kHz}$, the three-dimensional first mode at $50~\mathrm{kHz}$, and the two-dimensional second mode at $100~\mathrm{kHz}$, respectively. The left column shows the total budget terms, the middle column the individual production contributions, and the right column the individual dissipation contributions.}
\label{energyBudgetRigidWall}
\end{figure}

Figure~\ref{energyBudgetRigidWall} presents the normalized energy budgets for the three different disturbance types considered in this work over the rigid wall. The total production, transport and dissipation terms are shown in the left column, while their production and dissipation components are shown in the middle and right columns, respectively. For the two-dimensional first mode, figure~\ref{50kHzb0_RWtotalTerms} shows a pronounced maximum in total production shortly downstream of the inflow, following the initial receptivity region. Farther downstream, production decreases, whereas the magnitude of the normalized dissipation remains comparatively uniform. The decomposition of the production terms in figure~\ref{50kHzb0_RWprodTerms} shows that the entropy-related term, $\mathcal{P}_{\mathrm{En}}$, and the Reynolds-stress term, $\mathcal{P}_{\mathrm{RS}}$, provide the only appreciable contributions among the seven production mechanisms. The subsequent analysis of PSub effects therefore focuses primarily on these two terms. Heat-conduction dissipation, $\mathcal{D}_{\mathrm{HF}}$, dominates the total dissipation, as shown in figure~\ref{50kHzb0_RWdissTerms}.

The corresponding results for the three-dimensional first mode are shown in figures~\ref{50kHzb538_RWtotalTerms}--\ref{50kHzb538_RWdissTerms}. The total budget exhibits qualitatively similar behaviour to that of the two-dimensional first mode: the spatial amplification rate, $-\alpha_i$, is largest upstream and decreases downstream. However, its magnitude is approximately
twice that of the two-dimensional disturbance. The Reynolds-stress term provides a more appreciable contribution to production in this case, although the entropy-related term remains approximately an order of magnitude larger. Heat conduction again dominates the dissipation, with a smaller contribution from shear work. For the second mode, figure~\ref{100kHzb0_RWtotalTerms} shows a localized maximum in total production near $x=0.6~\mathrm{m}$. This localization is consistent with the frequency-selective resonant behaviour described by the thermoacoustic interpretation of \citet{kuehlh2018thermoacoustic}. In that interpretation, the second mode behaves as a resonant thermoacoustic disturbance confined within an impedance well between the rigid wall, where the normal acoustic impedance is infinite, and a secondary impedance maximum near the relative sonic line. Regions of negative thermoacoustic Reynolds stress within this well provide a mechanism for disturbance amplification. The resulting resonance depends on both the disturbance frequency and the local boundary-layer thickness. The individual production and dissipation contributions for the second mode are shown in figures~\ref{100kHzb0_RWprodTerms} and \ref{100kHzb0_RWdissTerms}, respectively. Compared with production, the normalized total dissipation varies less strongly over most of the streamwise domain. Heat conduction remains the dominant dissipative mechanism, although its contribution becomes less negative near the region of strongest amplification. Shear-work dissipation also becomes appreciable in this region.

\begin{figure}[]
\begin{center}
\vspace{-0.2cm}
\subfigure[]{
\centering 
\includegraphics[width=0.31\linewidth]{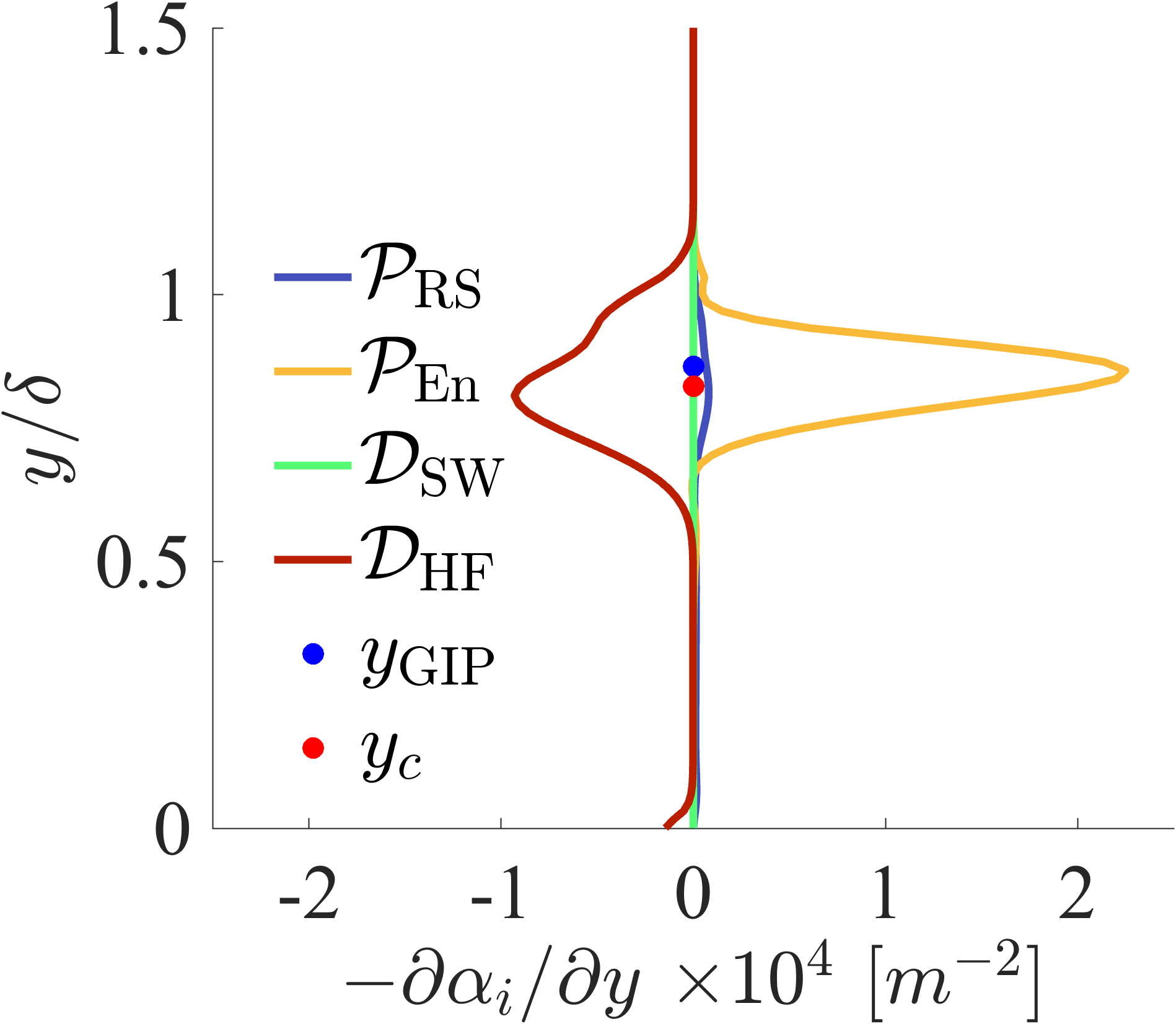}
\label{rw50kHzb0}
} 
\subfigure[]{
\centering
\includegraphics[width=.31\linewidth]{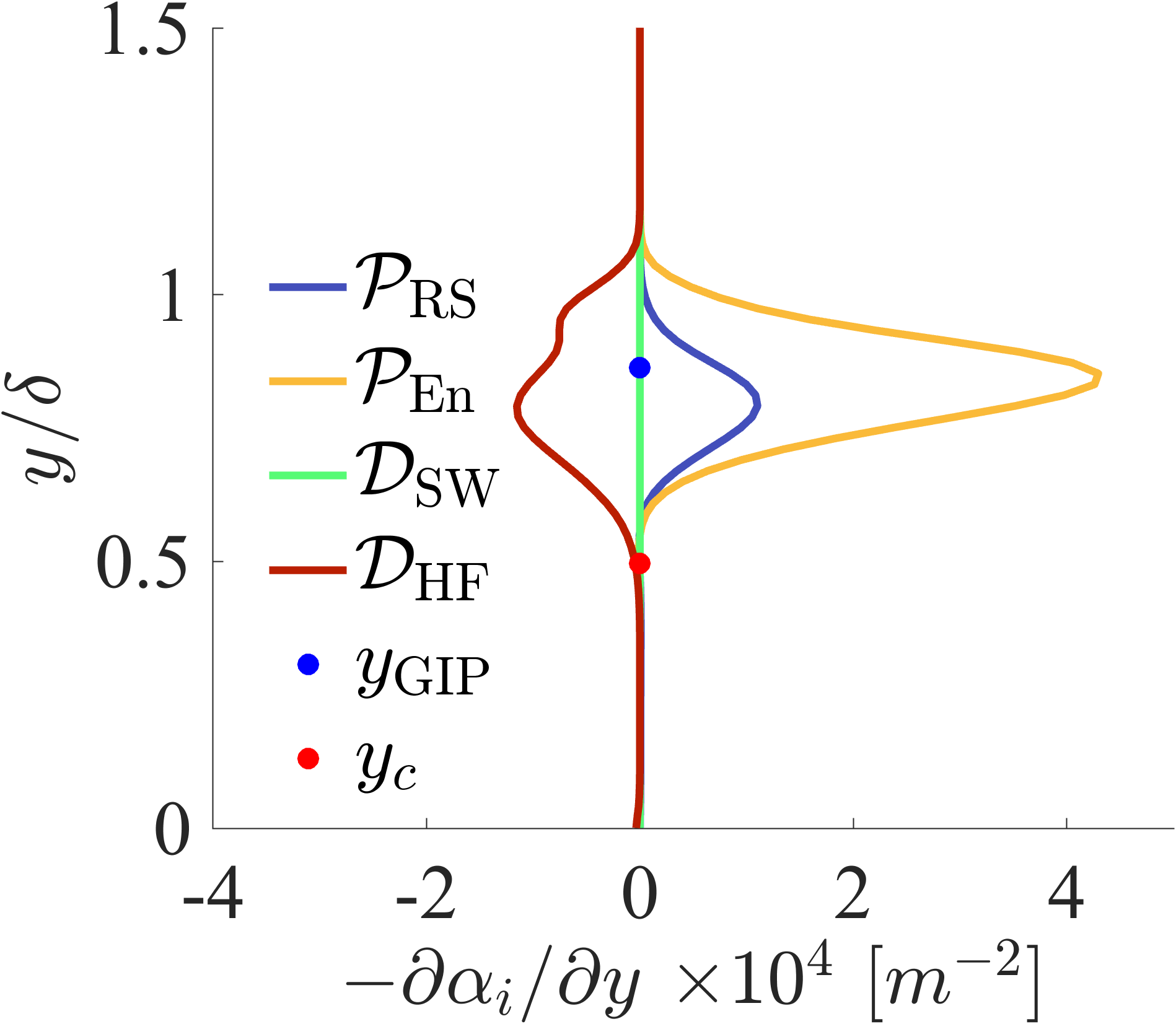}
\label{rw50kHzb538}
}
\subfigure[]
{
\hspace{-0.15cm}
\includegraphics[width=0.31\linewidth]{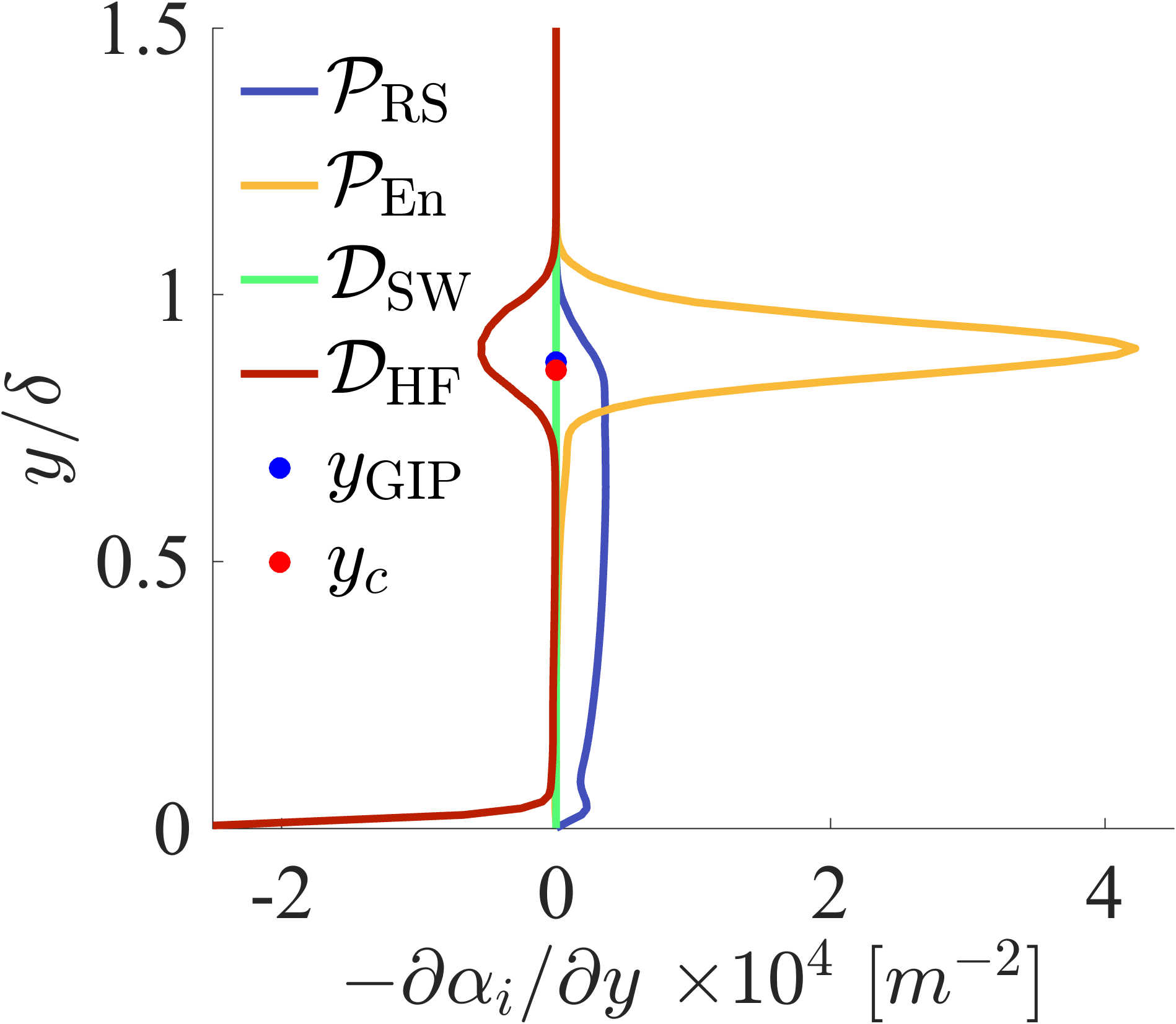}
\label{rw100kHz}
}
\end{center}
\caption{Wall-normal distributions of the local production and dissipation terms for the rigid-wall boundary layer: (a) the two-dimensional first mode at $50~\mathrm{kHz}$, evaluated at $x=0.33~\mathrm{m}$, (b) the three-dimensional first mode at $50~\mathrm{kHz}$ with $\beta=\beta_{\max(N)}$, evaluated at $x=0.202~\mathrm{m}$, and (c) the two-dimensional second mode at $100~\mathrm{kHz}$, evaluated at $x=0.55~\mathrm{m}$. Blue and red markers indicate the generalized inflection point and the critical layer, respectively.}
\label{diffProdDis}
\end{figure}

The wall-normal distributions in figure~\ref{diffProdDis} resolve the locations of disturbance-energy production and dissipation within the boundary layer. The profiles are extracted at $x=0.33~\mathrm{m}$, $0.202~\mathrm{m}$ and $0.55~\mathrm{m}$ for the two-dimensional first mode, three-dimensional first mode and second mode, respectively. These stations are selected to support the subsequent analysis of the localized attenuation produced by the PSubs.

The generalized inflection point, $y_g$, satisfies
\begin{equation}
\left.\frac{\partial}{\partial y}\left(\bar{\rho}\frac{\partial\bar{u}}{\partial y}\right)\right|_{y=y_g}=0,
\end{equation}
while the critical-layer location, $y_c$, is defined by
\begin{equation}
\bar{u}(x,y_c)=c_{\mathrm{ph}}(x,f,\beta),\qquad c_{\mathrm{ph}}(x,f,\beta) = \frac{\omega}{\alpha_r(x,f,\beta)},
\end{equation}
where $c_{\mathrm{ph}}$ is the local streamwise phase speed and $\alpha_r$ is the real part of the streamwise wavenumber.

For both first-mode disturbances, the dominant production terms are concentrated near the critical layer. This localization is consistent with the role of critical-layer dynamics in determining disturbance structure and phase \citep{maslowe1986critical}. The Reynolds-stress contribution depends on the amplitudes and relative phases of the velocity disturbances through $\operatorname{Re}[\hat{u}\hat{v}^{*}]$ and its interaction with the mean shear, $\frac{\partial\bar{u}_i}{\partial x_j}$. Similarly, the entropy-related contribution depends on correlations between the velocity, temperature and density disturbances in the presence of the base-flow temperature gradient. Both amplitude and phase variations therefore affect the local production. For the second mode, the local Reynolds-stress production, $\varphi_{\mathrm{RS}}$, remains positive over much of the wall-normal profile, indicating energy transfer from the base flow to the disturbance. The contribution associated with the wall-normal mean shear is proportional to $-\bar{\rho}\operatorname{Re}[\hat{u}\hat{v}^{*}]\,\partial\bar{u}/\partial y$, which directly connects production to the relative phase and amplitudes of the velocity disturbances. The entropy-related production, $\varphi_{\mathrm{En}}$, is enhanced near the generalized inflection point. Heat-conduction dissipation, $\delta_{\mathrm{HF}}$, is strongest near the wall, where large disturbance-temperature gradients produce strong thermal dissipation. Shear-work dissipation, $\delta_{\mathrm{SW}}$, is comparatively smaller, although it makes an appreciable local contribution for the second mode.

\section{Exploration of Growth Rate Suppression and Validation of LST}
\label{LSTValidation}

\begin{figure}[h]
\begin{center}
\includegraphics[trim=0.1in 3.0in 1.7in 2.9in, clip,width=0.9\textwidth]{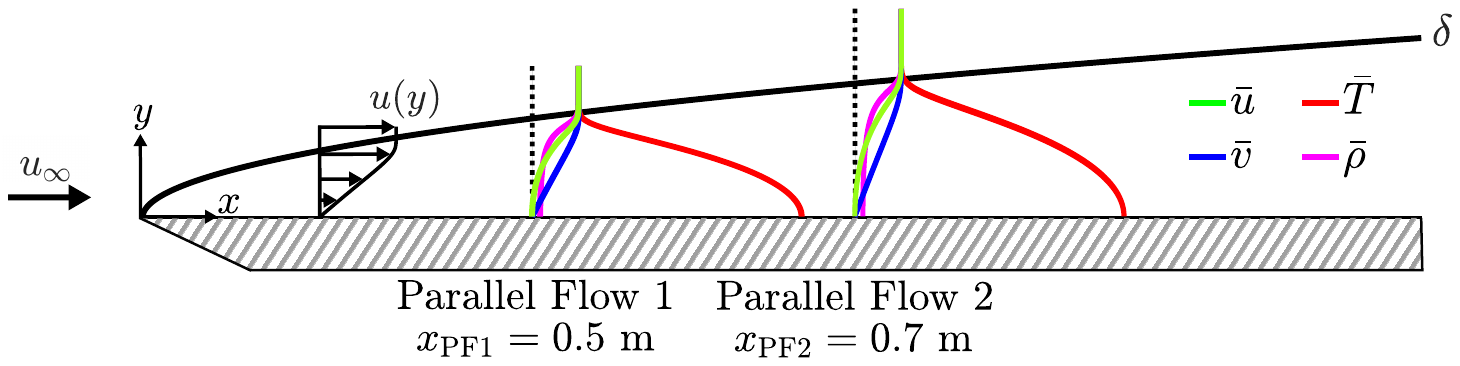}
\end{center}
\caption{Laminar boundary layer showing the stations used to construct parallel flows 1 and 2 at $x=0.5~\mathrm{m}$ and $x=0.7~\mathrm{m}$, respectively. The corresponding normalized velocity, temperature and density profiles are also shown.}
\label{ParflowGeneration}
\end{figure}

The PSub boundary condition implemented in the LST solver is assessed by comparing disturbance growth rates with those obtained from DNS. For this comparison, we consider base-flow profiles at two streamwise stations, $x=0.5~\mathrm{m}$ and $x=0.7~\mathrm{m}$. The corresponding normalized velocity, temperature and density profiles are shown in
figure~\ref{ParflowGeneration}. To facilitate comparison with the locally parallel LST predictions, two parallel-flow DNS configurations are constructed, hereafter referred to as parallel flows 1 and 2. For each configuration, a boundary-layer profile corresponding to the selected station is extruded over a streamwise domain of length $0.2~\mathrm{m}$. This length provides sufficient distance for the forced response to develop beyond the receptivity region and establish its characteristic spatial growth. The computational domain is discretized with 1301 grid points in the streamwise direction ensuring 55 points per wavelength, and 401 grid points in the wall-normal direction, with an outer boundary at $y=0.173~\mathrm{m}$. Wall-normal grid points are clustered near the surface to resolve the near-wall gradients. The first off-wall grid point is located at $y_1=2\times10^{-5}~\mathrm{m}$. Continuous harmonic forcing is applied, and each simulation is advanced until the initial transients have decayed and a time-periodic disturbance response is established. Temporal Fourier analysis is then used to isolate the response at the prescribed forcing frequency. The spatial amplification rate, $-\alpha_i$, is determined from the streamwise variation of the logarithm of the corresponding Fourier amplitude.

\begin{figure}[h]
\begin{center}
\vspace{-0.2cm}
\subfigure[]
{
\hspace{-0.15cm}
\includegraphics[width=0.4\linewidth]{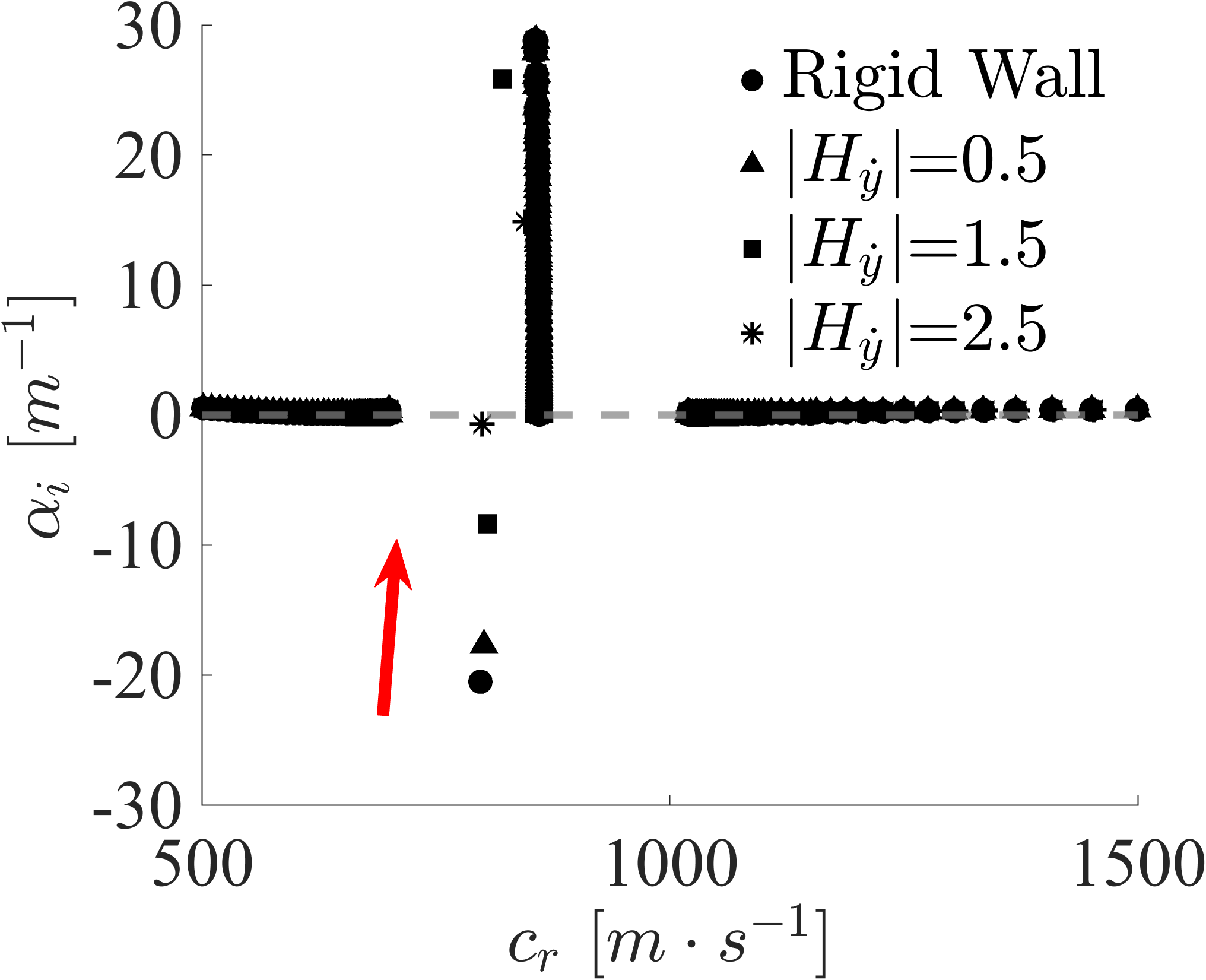}
\label{scatterEvalsVaryingAmp}
}
\hspace{0.5cm}
\subfigure[]{
\centering 
\includegraphics[width=0.4\linewidth]{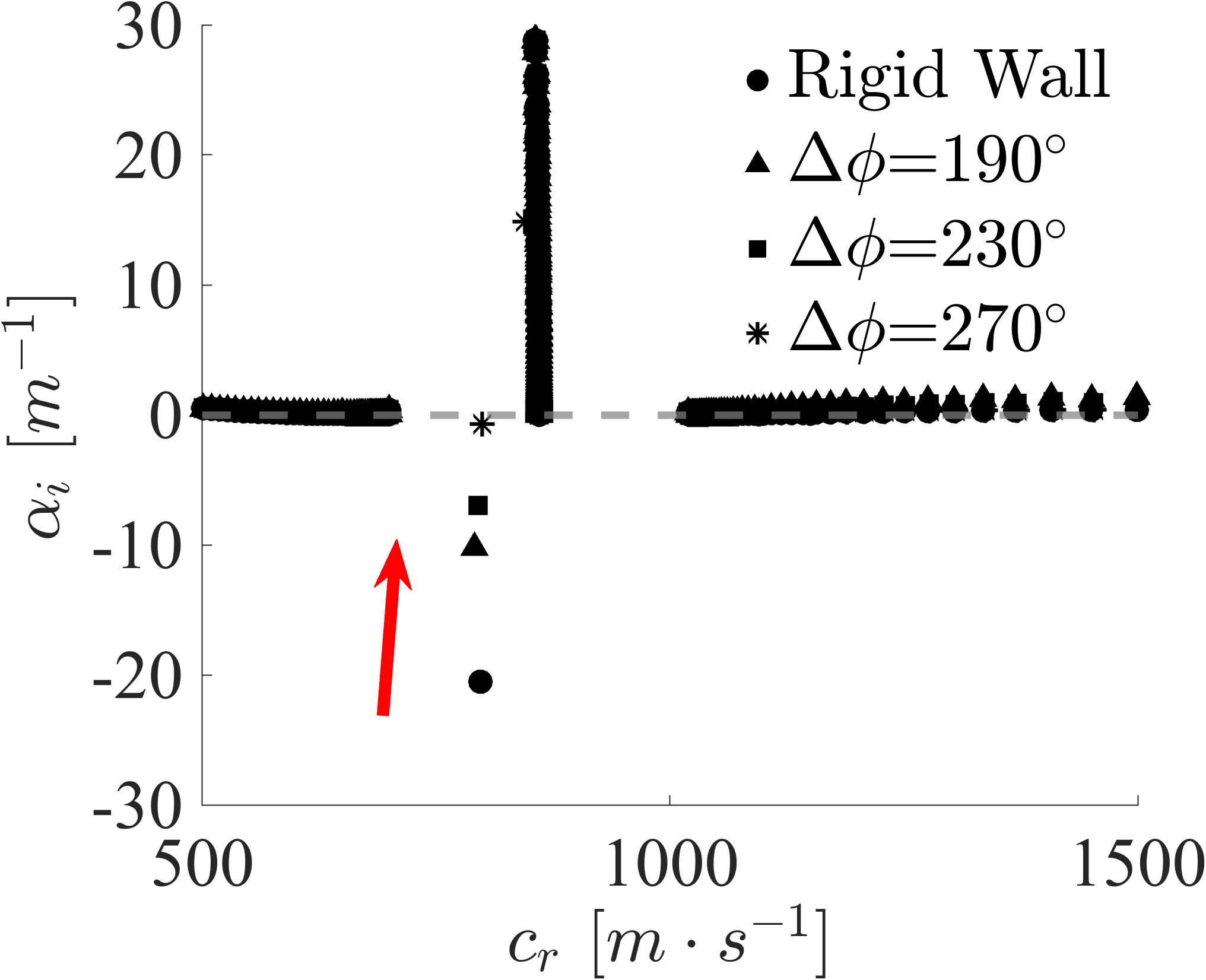}
\label{scatterEvalsVaryingPhase}
} 
\end{center}
\caption{Variation of the leading eigenvalue at $x=0.59~\mathrm{m}$ with varying PSub admittance magnitude and phase: (a) $|\mathcal{Y}_w|$ increases from $0.5$ to $2.5$ at a fixed phase difference of $\Delta\phi=270^\circ$ and (b) $\Delta\phi$ varies at a fixed admittance magnitude of $|\mathcal{Y}_w|=2.5$.}
\label{scatterEvals}
\end{figure}
The influence of the PSub response on the eigenvalue spectrum at $x=0.59~\mathrm{m}$ is examined in figure~\ref{scatterEvals}. In figure~\ref{scatterEvalsVaryingAmp}, the phase difference is fixed at $\Delta\phi=270^\circ$, while the nondimensional admittance magnitude, $|\mathcal{Y}_w|$, increases from $0.5$ to $2.5$. Increasing the admittance magnitude increases the wall-normal velocity response per unit pressure disturbance. For the phase and amplitude range considered, the tracked eigenvalue moves towards the neutral axis, $\alpha_i=0$: its imaginary part becomes less negative, and the spatial amplification rate, $-\alpha_i$, decreases. Figure~\ref{scatterEvalsVaryingPhase} shows the effect of varying the phase difference at a fixed admittance magnitude of $|\mathcal{Y}_w|=2.5$. Appropriate phase choices likewise move the eigenvalue towards the neutral curve, reducing disturbance amplification. These results demonstrate the importance of both the magnitude of the interface response and its phase relative to the pressure disturbance. Phase tuning therefore provides an additional means of stabilizing the mode at a fixed admittance magnitude.
\\
A monochromatic disturbance at $100~\mathrm{kHz}$ is introduced into each parallel flow through localized volume forcing. The forcing region begins at $x_0=0.02~\mathrm{m}$ downstream of the domain inlet and is centred at a wall-normal location $y_0$ within the boundary layer. The PSub boundary condition is imposed from $x_{\mathrm{s}}=0.05~\mathrm{m}$ to $x_{\mathrm{e}}=0.20~\mathrm{m}$. Different combinations of the non-dimensional admittance magnitude $|\mathcal{Y}_w|$ and phase difference $\Delta\phi$ are prescribed to assess their influence on disturbance amplification.

\begin{figure}[H]
\begin{center}
\vspace{-0.2cm}
\subfigure[]
{
\hspace{-0.15cm}
\includegraphics[trim=0.0in 0.0in 0in 0.0in, clip,width=0.38\linewidth]{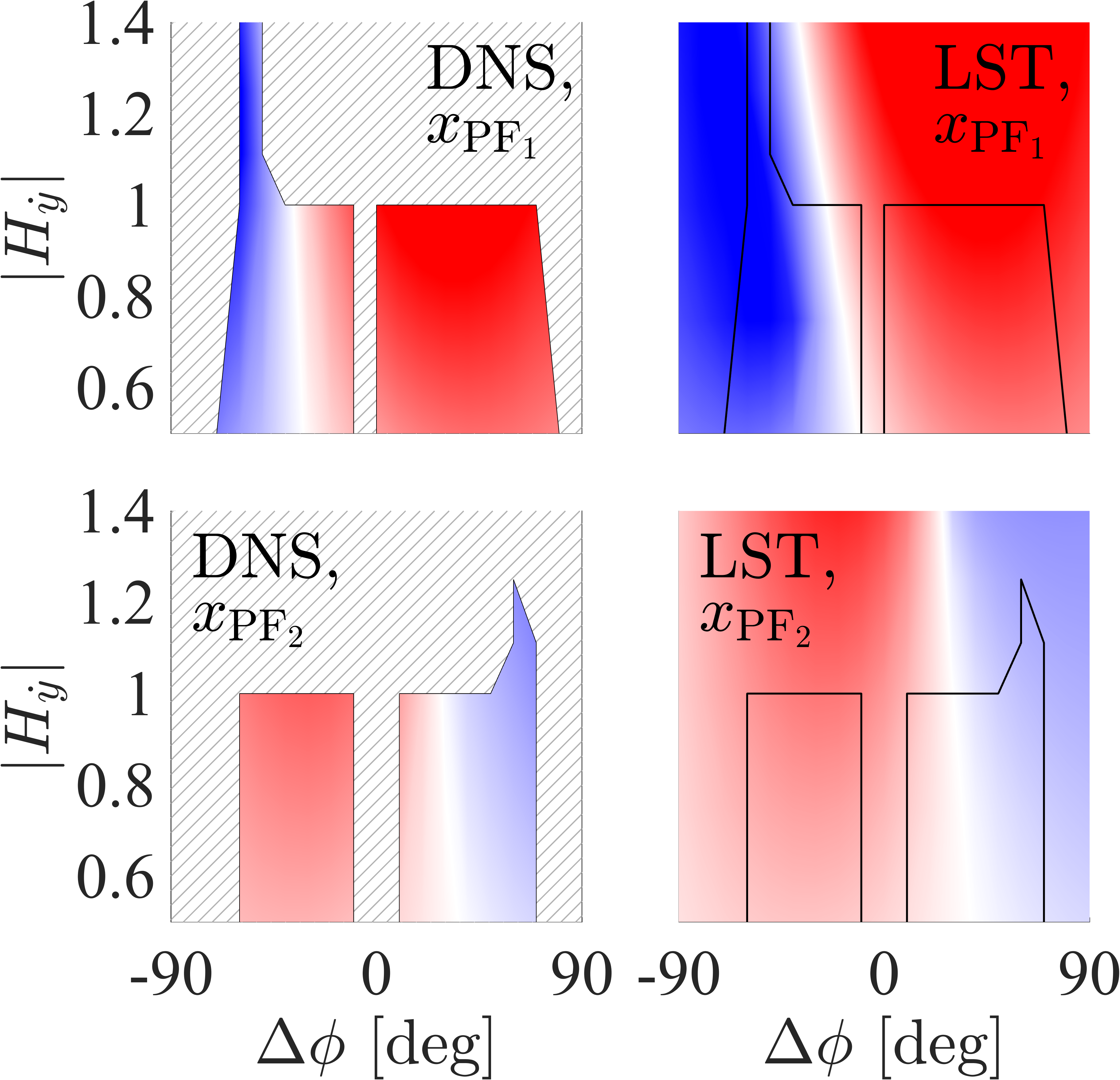}
\label{parflowLSTvDNS}
}
\subfigure[]{
\centering 
\includegraphics[width=0.54\linewidth]{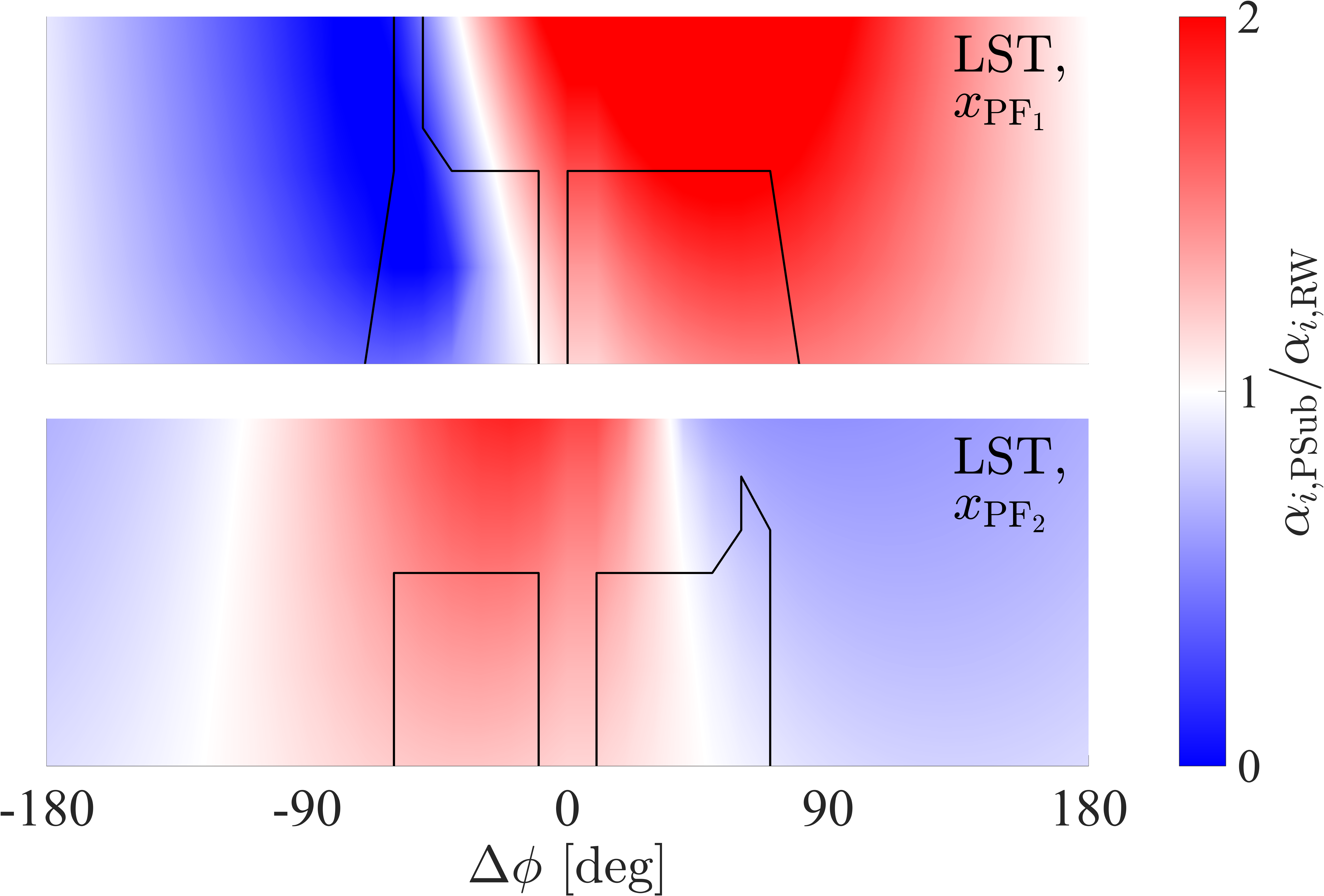}
\label{parflowLST}
} 
\end{center}
\caption{Spatial growth rates of the $100~\mathrm{kHz}$ second-mode disturbance. (a) Comparison between DNS (top row) and LST (bottom row) for parallel flow 1 (left column) and parallel flow 2 (right column), considering SDOF PSub responses with $\Delta\phi\in[0^\circ,90^\circ]\cup[270^\circ,360^\circ]$. Outlines on the LST contours indicate the regions covered by the DNS comparisons. (b) LST growth rates for parallel flow 1 (top) and parallel flow 2 (bottom) using prescription PSubs over the full phase range $\Delta\phi\in[0^\circ,360^\circ]$.}
\label{parflowAll}
\end{figure}

The effects of the PSub configurations on spatial disturbance growth are shown in figure~\ref{parflowAll}. The spatial amplification rate, $-\alpha_i$, is normalized by its corresponding rigid-wall value:
\begin{equation}
\mathcal{R}_g
=
\frac{\alpha_{i,\mathrm{PSub}}}
     {\alpha_{i,\mathrm{RW}}}.
\end{equation}
For an unstable rigid-wall reference,
$-\alpha_{i,\mathrm{RW}}>0$, the response is classified
as follows:
\begin{enumerate}[label=\alph*.]
    \item Unchanged growth rate, $\mathcal{R}_g=1$.
    \label{item:no_effect}

    \item Enhanced spatial amplification, $\mathcal{R}_g>1$.
    \label{item:amplify}

    \item Reduced spatial amplification,
    $0<\mathcal{R}_g<1$; the disturbance remains unstable.
    \label{item:reduce}

    \item Spatial decay, $\mathcal{R}_g<0$; the disturbance
    is stabilized.
    \label{item:stabilize}
\end{enumerate}
The limiting case $\mathcal{R}_g=0$ corresponds to neutral
stability and separates spatial amplification from decay.

For an unstable rigid-wall mode, $\alpha_{i,\mathrm{RW}}<0$, the stabilization criterion in item~\ref{item:stabilize} requires the PSub to shift the corresponding eigenvalue across the neutral boundary, $\alpha_i=0$, into the region $\alpha_{i,\mathrm{PSub}}>0$, where the disturbance decays spatially. DNS cases that did not attain a time-periodic forced response within the simulation interval are excluded from figure~\ref{parflowLSTvDNS}. These cases exhibited either sustained exponential growth of the disturbance amplitude or persistent amplitude modulation involving alternating growth and decay. Such behaviour may be associated with absolute instability, but this interpretation cannot be established from the observed temporal response alone. A dedicated analysis of these cases is beyond the scope of the present study. The SDOF PSub results are presented in figure~\ref{parflowLSTvDNS}. The upper row shows the normalized spatial amplification rates, $\mathcal{R}_g$, extracted from the converged time-periodic DNS responses, and the lower row shows the corresponding LST predictions. Black outlines on the LST contours delimit the parameter regions covered by the DNS comparisons. The left and right columns correspond to parallel flows 1 and 2, constructed from base-flow profiles at $x=0.5~\mathrm{m}$ and $x=0.7~\mathrm{m}$, respectively. In each panel, the normalized amplification rate is plotted against the phase difference, $\Delta\phi$, on the horizontal axis and the nondimensional admittance magnitude, $|\mathcal{Y}_w|$, on the vertical axis.
\\
For cases attaining a time-periodic response, the close agreement between LST and DNS supports the consistency of the PSub boundary-condition implementation within the parallel-flow framework. Both approaches identify regions of enhanced and reduced spatial amplification relative to the rigid-wall reference, separated by a narrow band in which $\mathcal{R}_g\approx1$. The preferred phase response differs between the two base flows. Within the SDOF phase range, parallel flow 1 exhibits reduced growth for approximately $270^\circ\leq\Delta\phi<330^\circ$, whereas parallel flow 2 exhibits reduced growth primarily for $30^\circ<\Delta\phi\leq90^\circ$. These results demonstrate that the effectiveness of a given PSub phase response depends on the local base flow. For an SDOF PSub, the attainable phase is governed by the forcing frequency relative to the natural frequency and by the damping ratio. The structural parameters must therefore be selected to provide a favourable response for the disturbance and base flow under consideration. The LST results for prescription PSubs are shown in figure~\ref{parflowLST}, with parallel flows 1 and 2 presented in the top and bottom panels, respectively. The extended phase range reveals regions of spatial stabilization, $\mathcal{R}_g<0$, in both configurations. At suitable admittance magnitudes, stabilization occurs over approximately $170^\circ\leq\Delta\phi\leq330^\circ$ for parallel flow 1 and $40^\circ\leq\Delta\phi\leq260^\circ$ for parallel flow 2. These intervals overlap part of the SDOF-accessible phase range, but also include stabilizing responses outside that range. Compared with the SDOF results in figure~\ref{parflowLSTvDNS}, the extended phase freedom of the prescription model permits greater reductions in disturbance amplification for the cases examined.

\section{Application to a developing non-parallel boundary layer}
\label{psubBoundaryLayer}

Following its assessment against parallel-flow DNS, the PSub admittance model is applied to a spatially developing boundary layer with a two-dimensional base flow. Local LST calculations are first used to map the disturbance growth rates and guide the selection of PSub designs for subsequent evaluation using DNS. The computational domain extends from $x=0.1~\mathrm{m}$ to $x=1.0~\mathrm{m}$, with the flow conditions specified in \S\ref{mean_and_dist_flow}. LST calculations are performed at 51 streamwise stations, whereas the DNS mesh contains 5851 streamwise grid points. Both calculations employ 401 grid points in the wall-normal direction. The three representative disturbances are selected to examine the dominant instability mechanisms. The first mode is considered at $50~\mathrm{kHz}$ for both two-dimensional and three-dimensional disturbances, with spanwise wavenumbers $\beta=0$ and $\beta=\beta_{\max(N)}=538~\mathrm{m}^{-1}$, respectively. The second mode is represented by a two-dimensional disturbance at $100~\mathrm{kHz}$ with $\beta=0$.

\subsection{LST growth-rate characterization}
\label{2DLST}

\begin{figure}[tbp]
\centering
\includegraphics[width=0.95\textwidth]{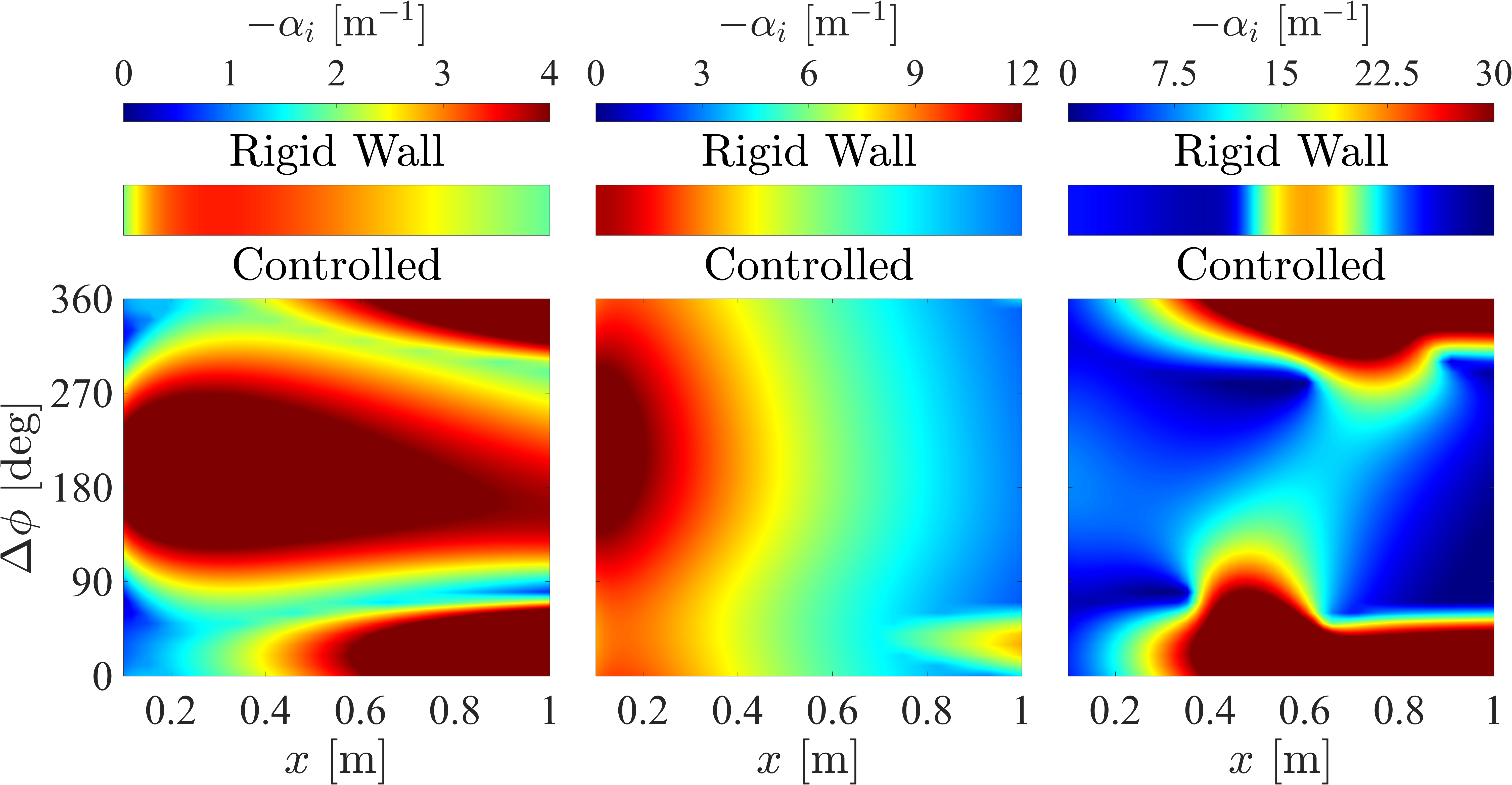}
\caption{LST spatial growth-rate distributions for (left to right) the two-dimensional first mode at $50~\mathrm{kHz}$ with $\beta=0$, the three-dimensional first mode at $50~\mathrm{kHz}$ with $\beta=\beta_{\max(N)}$, and the two-dimensional second mode at $100~\mathrm{kHz}$ with $\beta=0$. The upper row shows the rigid-wall results, and the lower row shows the results for prescription PSubs with $|\mathcal{Y}_w|=2.5$. In the lower panels, the vertical axis denotes the phase difference, $\Delta\phi\in[0^\circ,360^\circ]$.}
\label{LSTGRHM}
\end{figure}

For this parameter study, the non-dimensional admittance magnitude is fixed at $|\mathcal{Y}_w|=2.5$, and the phase difference is varied over $0^\circ\leq\Delta\phi\leq360^\circ$. For each prescribed phase, the PSub boundary condition is imposed at all streamwise LST stations. The resulting spatial growth-rate distributions for the three disturbances are shown in the lower row of figure~\ref{LSTGRHM}, with the corresponding rigid-wall results in the upper row for comparison.

The rigid-wall cases exhibit different streamwise distributions of the local spatial growth rate. Both first-mode disturbances attain their largest growth rates in the upstream portion of the domain, followed by a gradual decrease downstream. The second mode exhibits a more localized peak near the middle of the plate. The PSub substantially modifies these distributions, with the effect depending strongly on the prescribed phase difference, $\Delta\phi$. For the two-dimensional first mode, a lobe of enhanced amplification centred near $\Delta\phi=180^\circ$ is flanked by two bands of reduced amplification relative to the rigid-wall reference. The three-dimensional first mode exhibits a single region of reduced upstream amplification centred near $\Delta\phi=45^\circ$. For the second mode, enhanced amplification occurs primarily near $\Delta\phi=0^\circ$ (equivalently $360^\circ$), covering approximately the intervals $0^\circ\leq\Delta\phi<60^\circ$ and $300^\circ<\Delta\phi\leq360^\circ$.
\\
\indent The first mode exhibits a favorable response to amplitude ratios larger than the value $|H_{\dot{y}}|=2.5$ considered in the primary simulations. The corresponding growth-rate response is shown in Fig.~\ref{FMLSTGRHM} and discussed further in Appendix~\ref{appendix:FMstabWall}. As the amplitude ratio is increased, the upstream region of strong amplification is progressively reduced for phase values near $\Delta\phi=50^\circ$. These results suggest that sufficiently large surface-response amplitudes can provide substantial first-mode attenuation directly through the wall response, provided that the accompanying phase is selected appropriately.
\begin{figure}[]
\begin{center}
\vspace{-0.2cm}
\subfigure[]
{
\hspace{-0.15cm}
\includegraphics[width=0.31\linewidth]{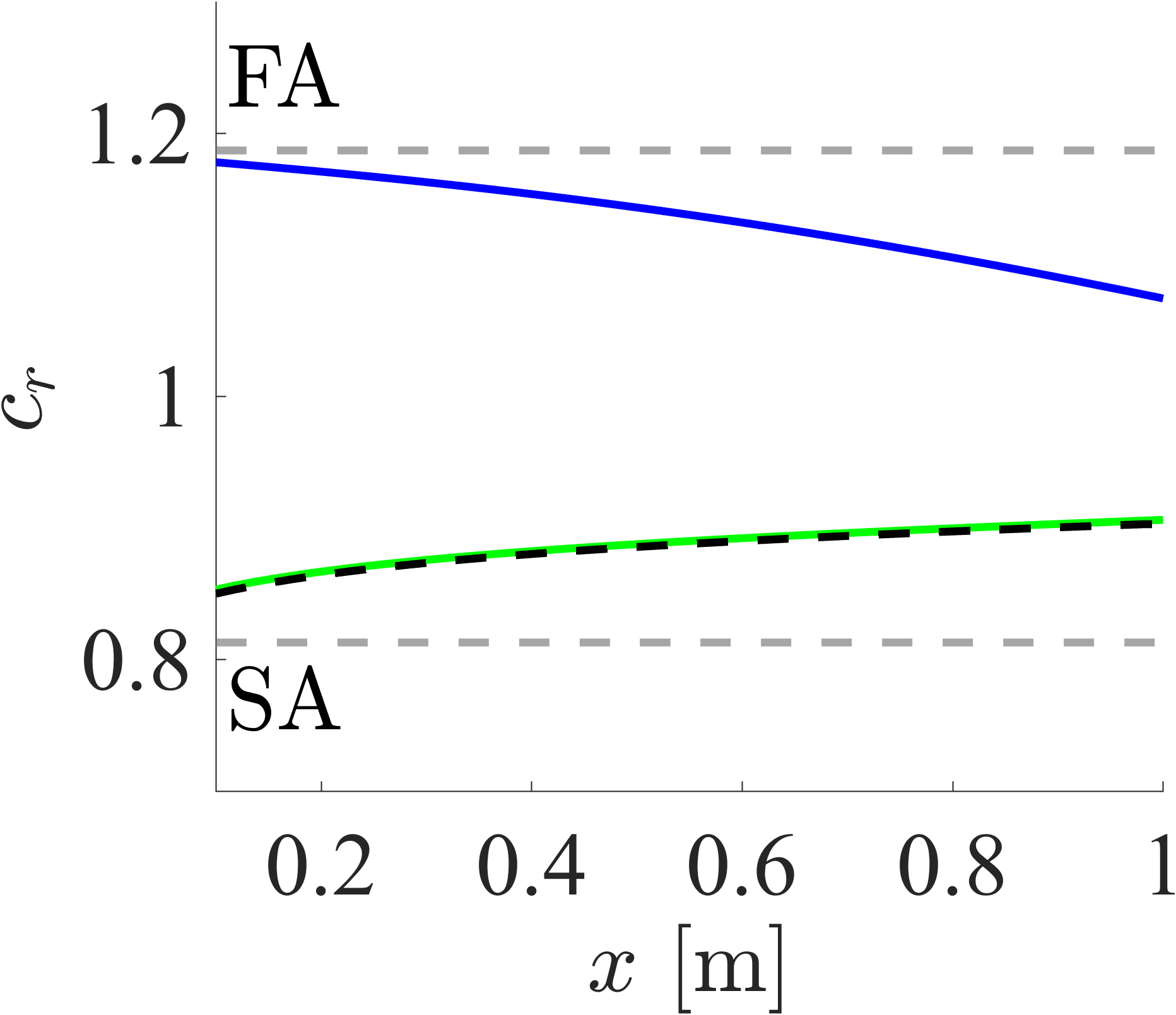}
\label{cr50b0}
}
\subfigure[]{
\centering 
\includegraphics[width=0.31\linewidth]{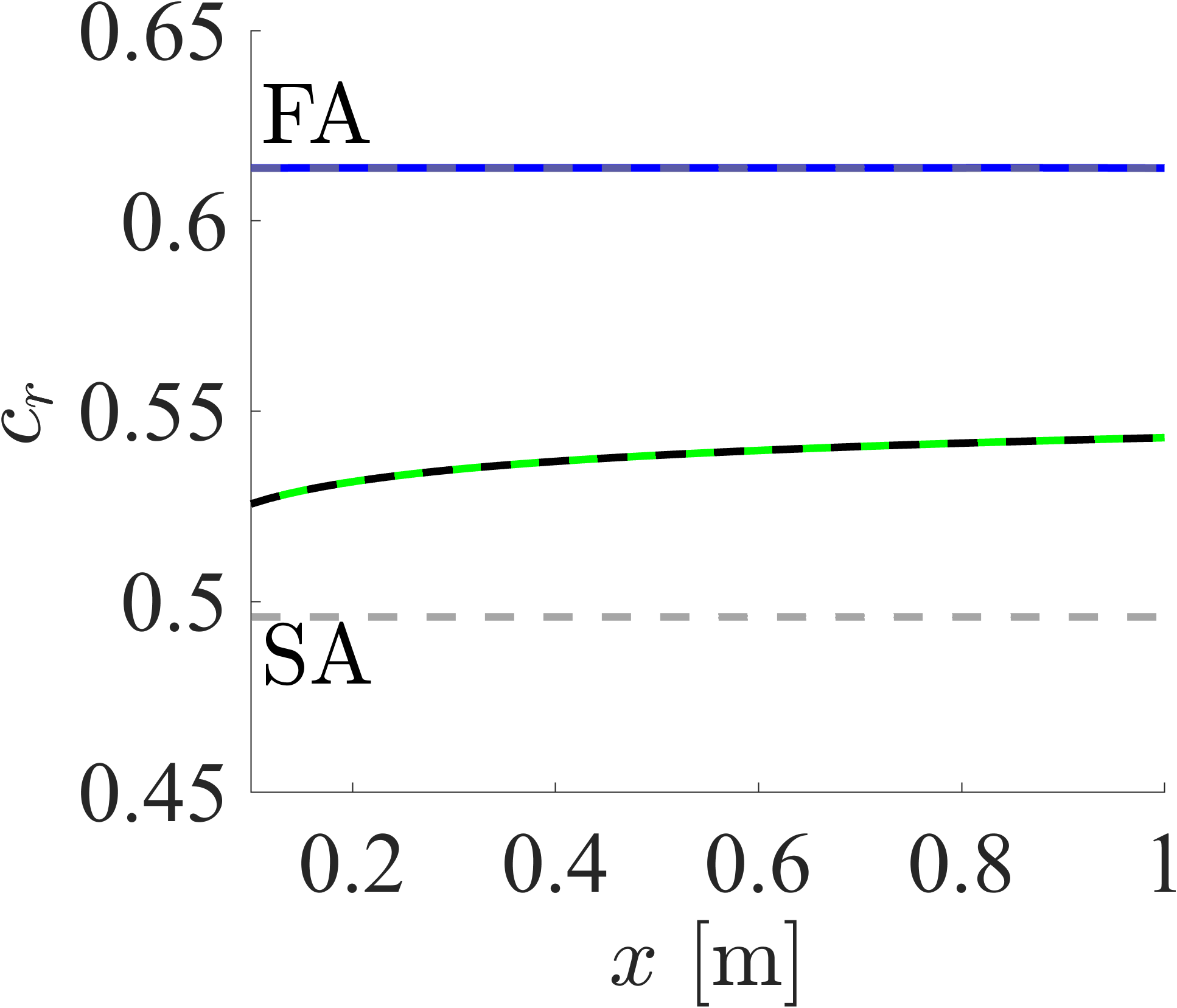}
\label{spectrum50b0rw}
} 
\subfigure[]{
\centering
\includegraphics[width=.31\linewidth]{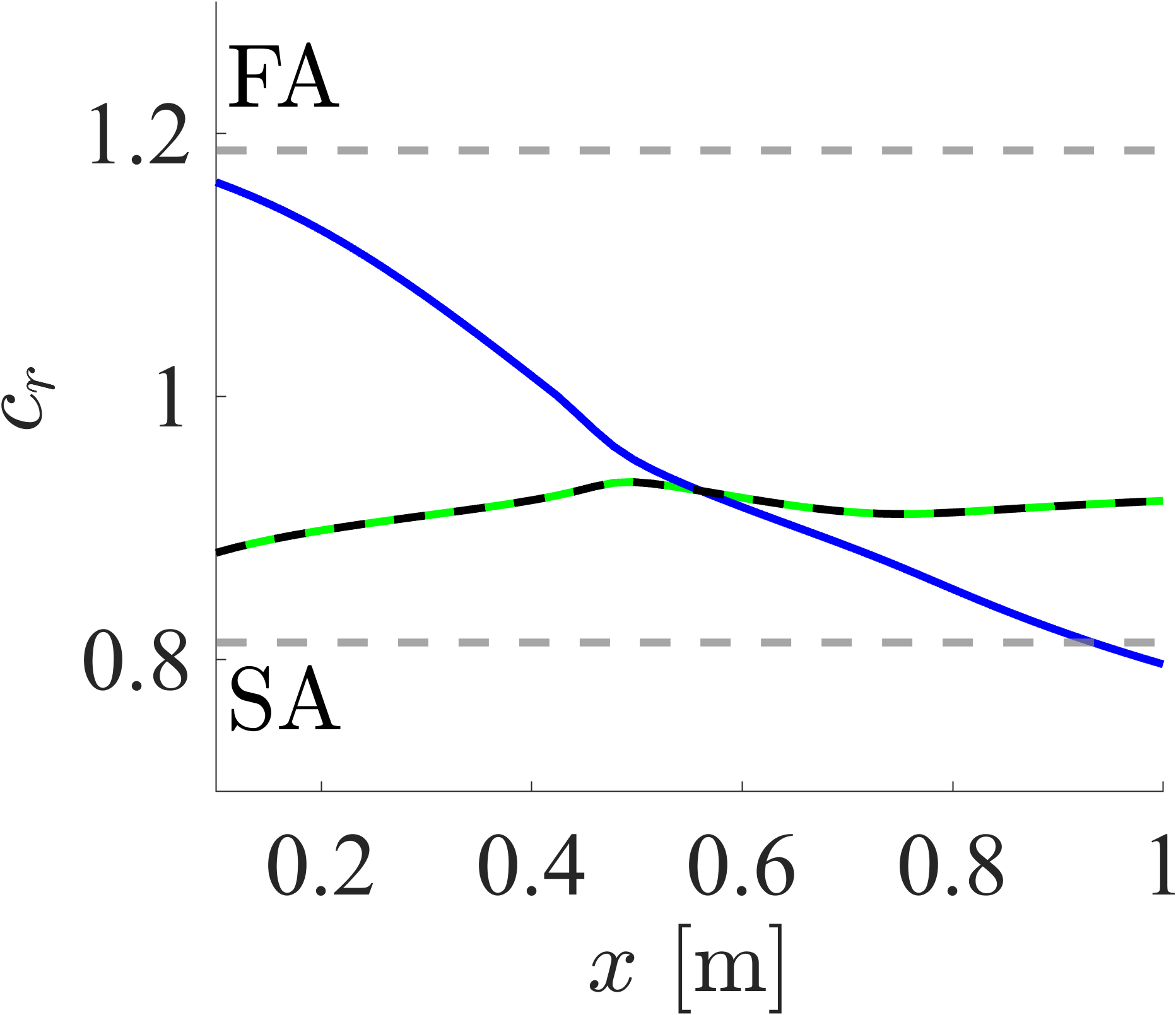}
\label{spectrum50b0psb}}
\subfigure[]
{
\hspace{-0.15cm}
\includegraphics[width=0.31\linewidth]{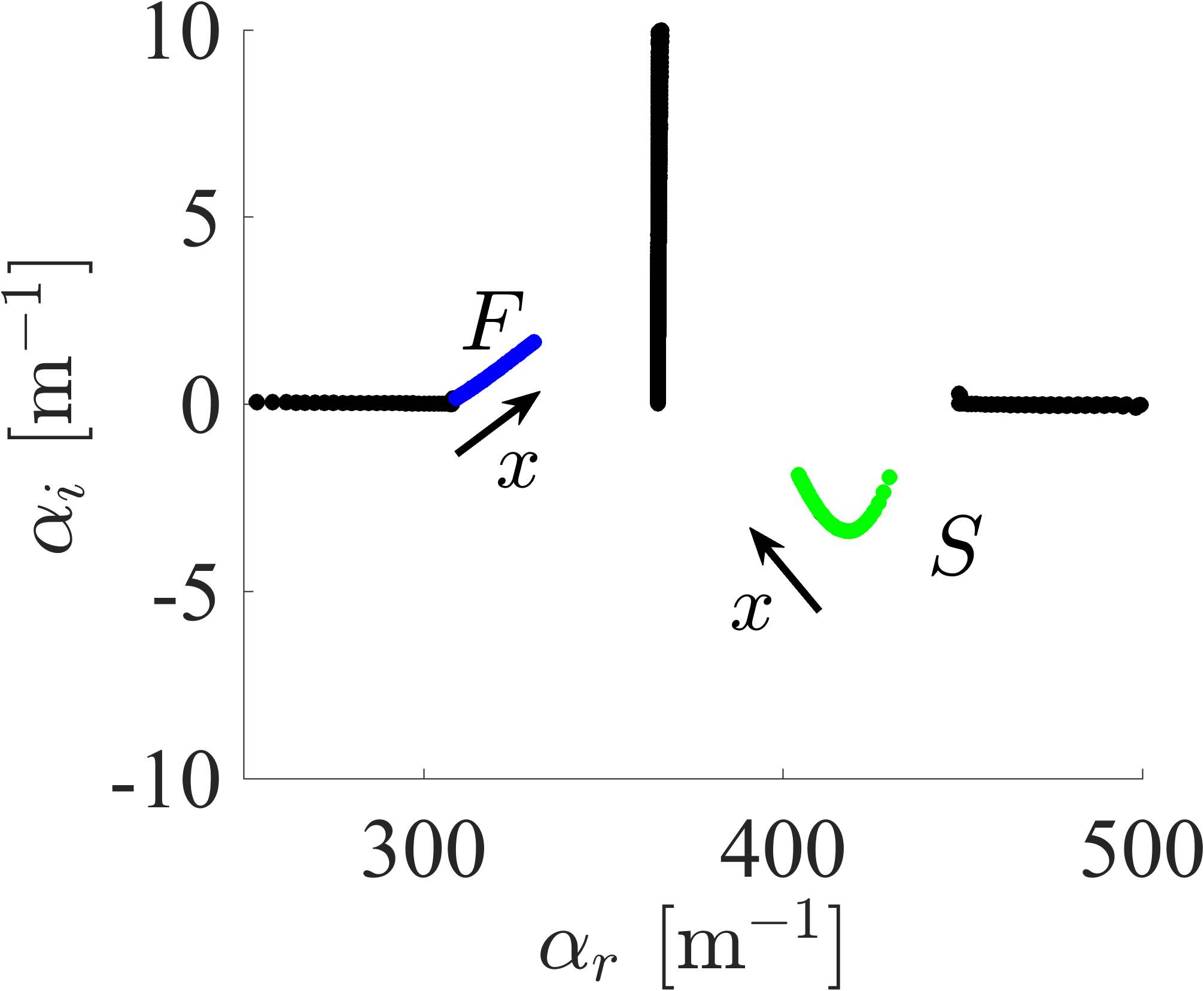}
\label{cr50b538}
}
\subfigure[]{
\centering 
\includegraphics[width=0.31\linewidth]{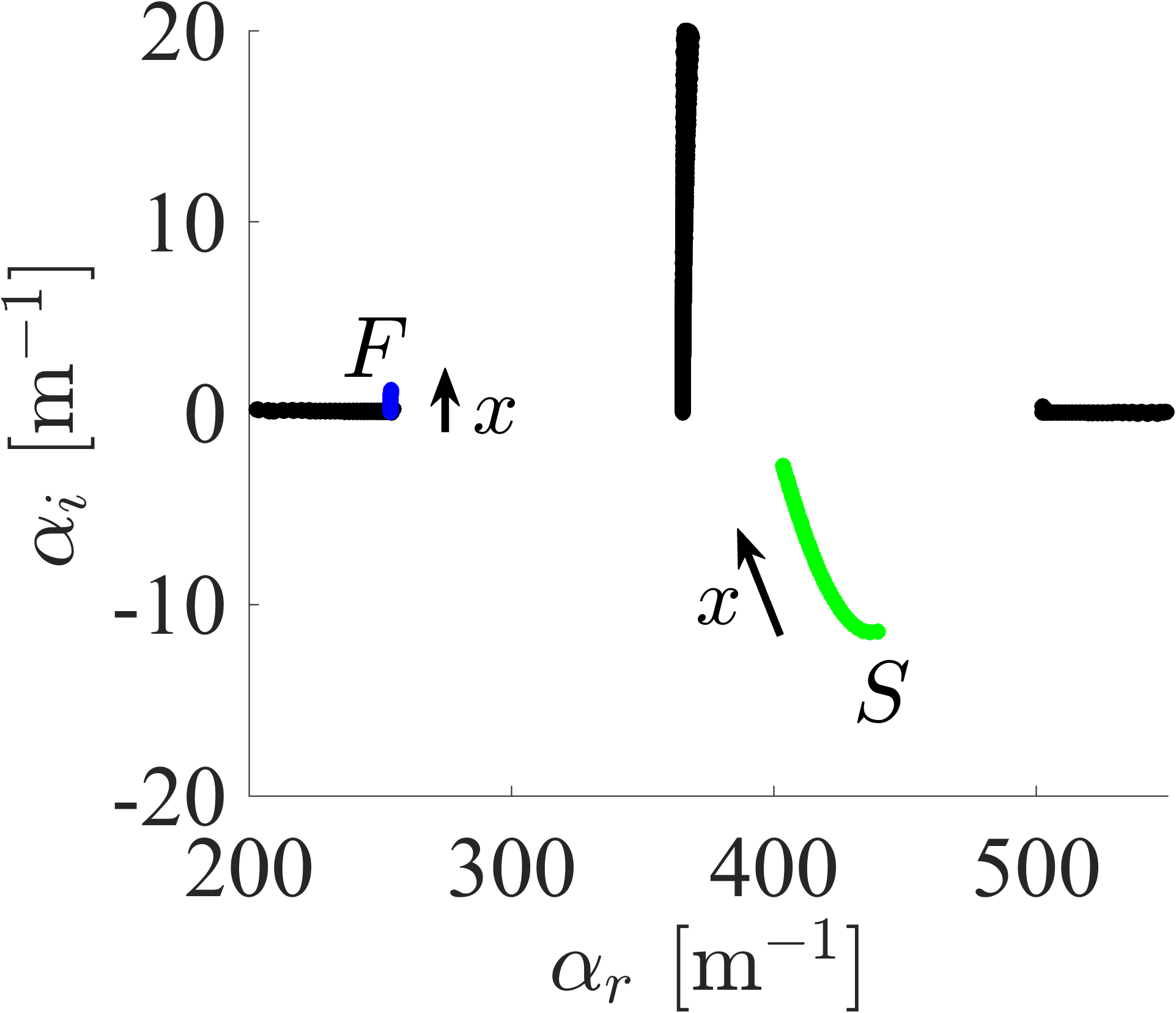}
\label{spectrum50b538rw}
} 
\subfigure[]{
\centering
\includegraphics[width=.31\linewidth]{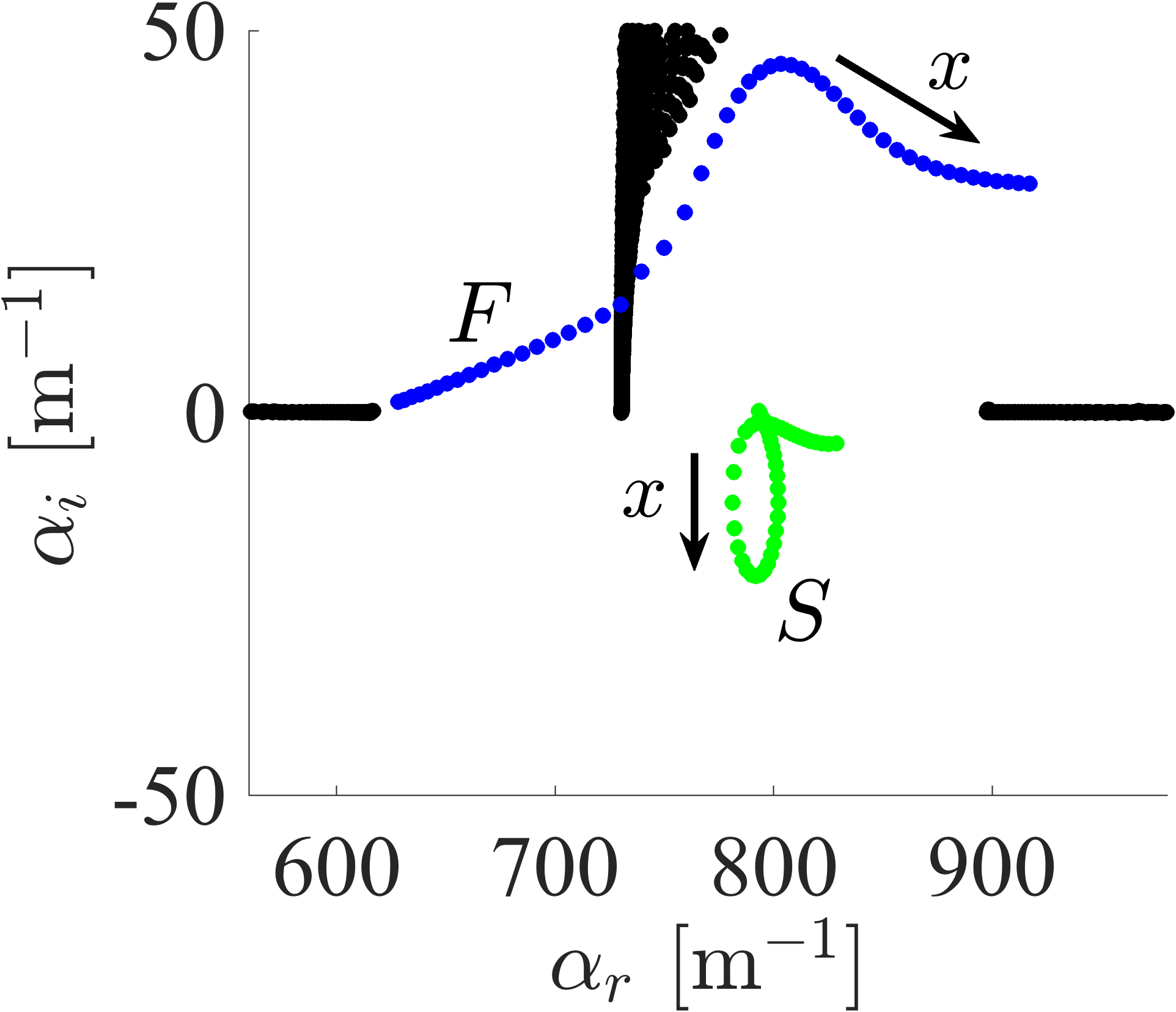}
\label{spectrum50b538psb}}
\subfigure[]
{
\hspace{-0.15cm}
\includegraphics[width=0.31\linewidth]{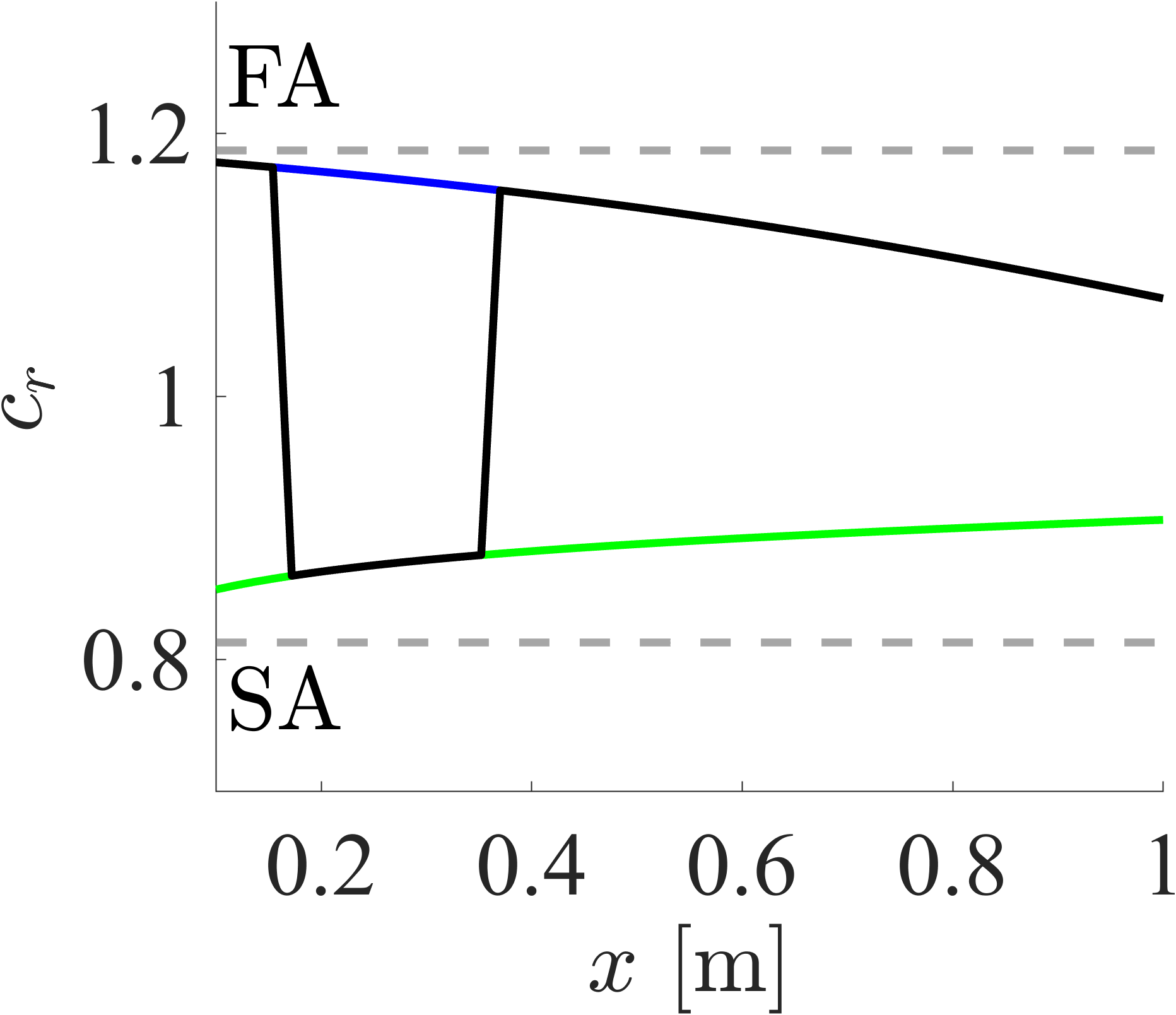}
\label{cr100b0}
}
\subfigure[]{
\centering 
\includegraphics[width=0.31\linewidth]{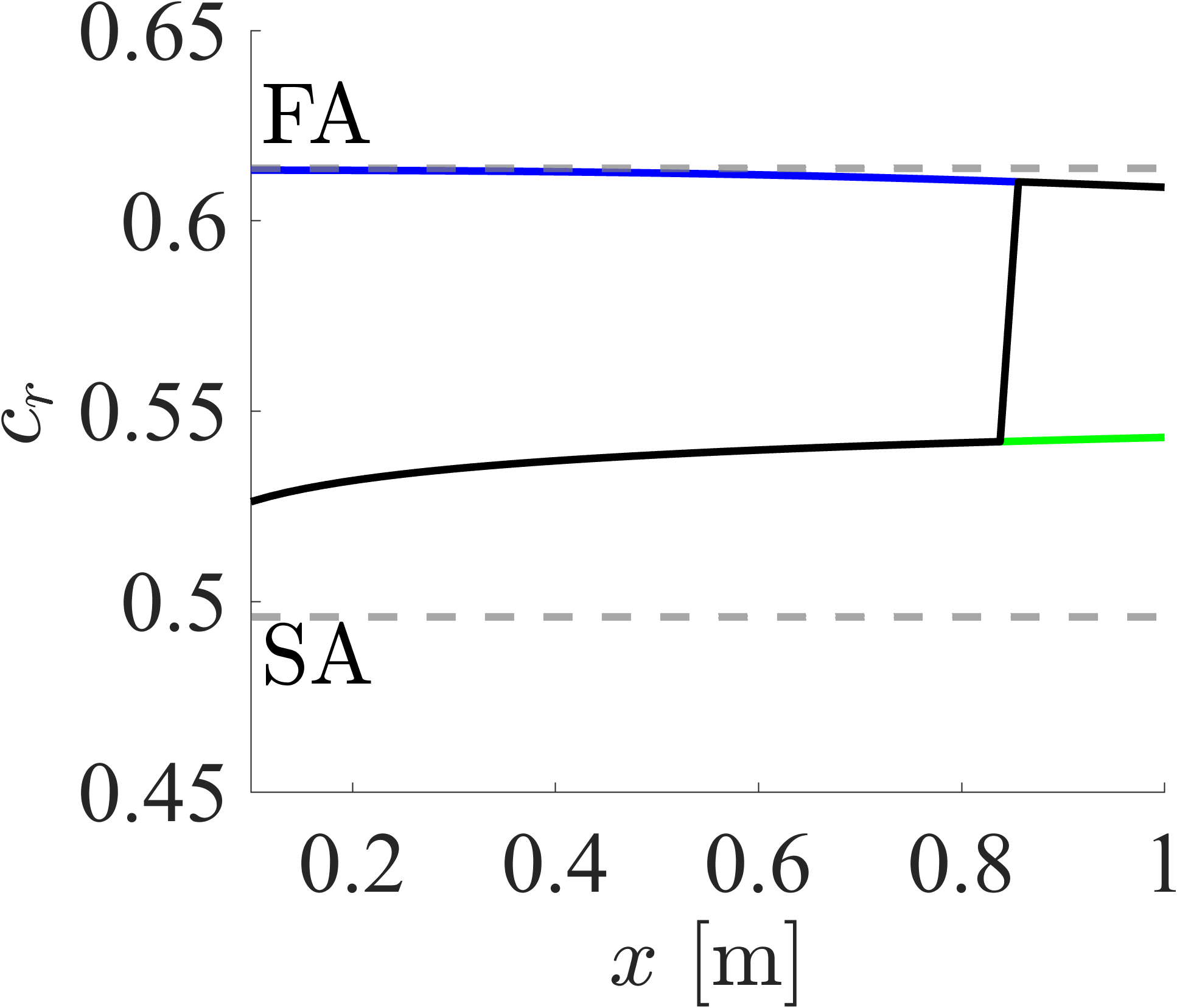}
\label{spectrum100rw}
} 
\subfigure[]{
\centering
\includegraphics[width=.31\linewidth]{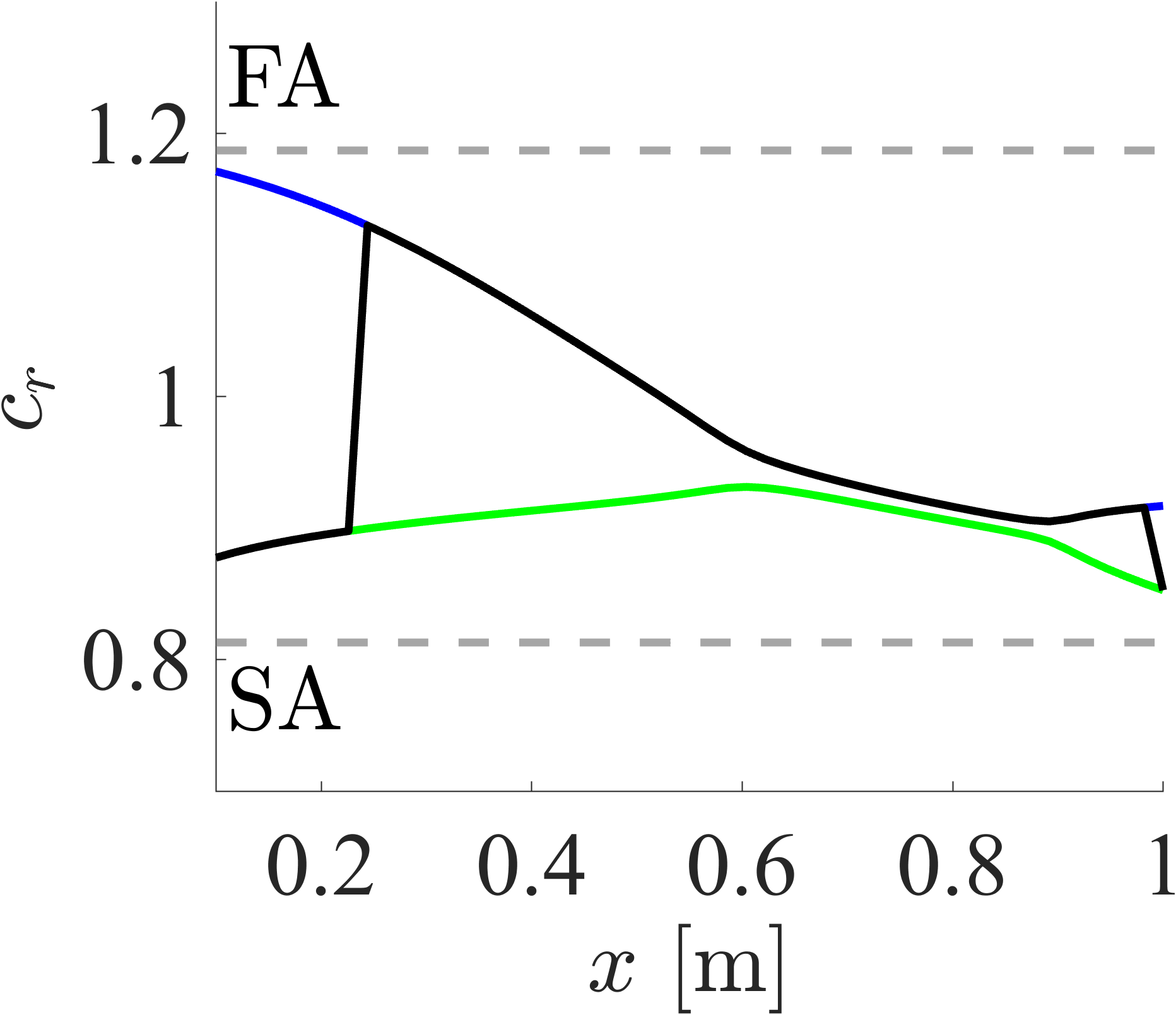}
\label{spectrum100psb}
}
\subfigure[]
{
\hspace{-0.15cm}
\includegraphics[width=0.31\linewidth]{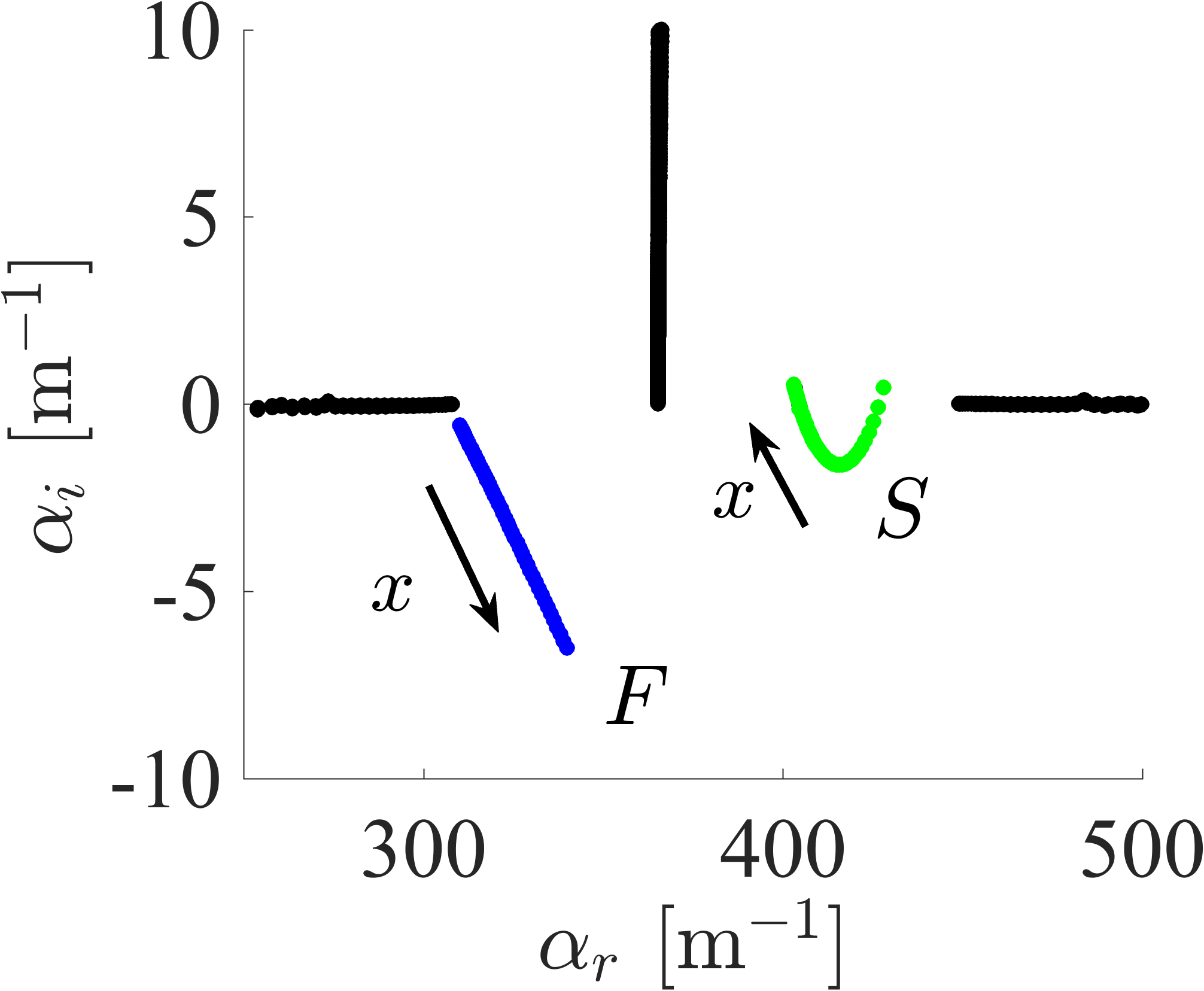}
\label{cr100b0}
}
\subfigure[]{
\centering 
\includegraphics[width=0.31\linewidth]{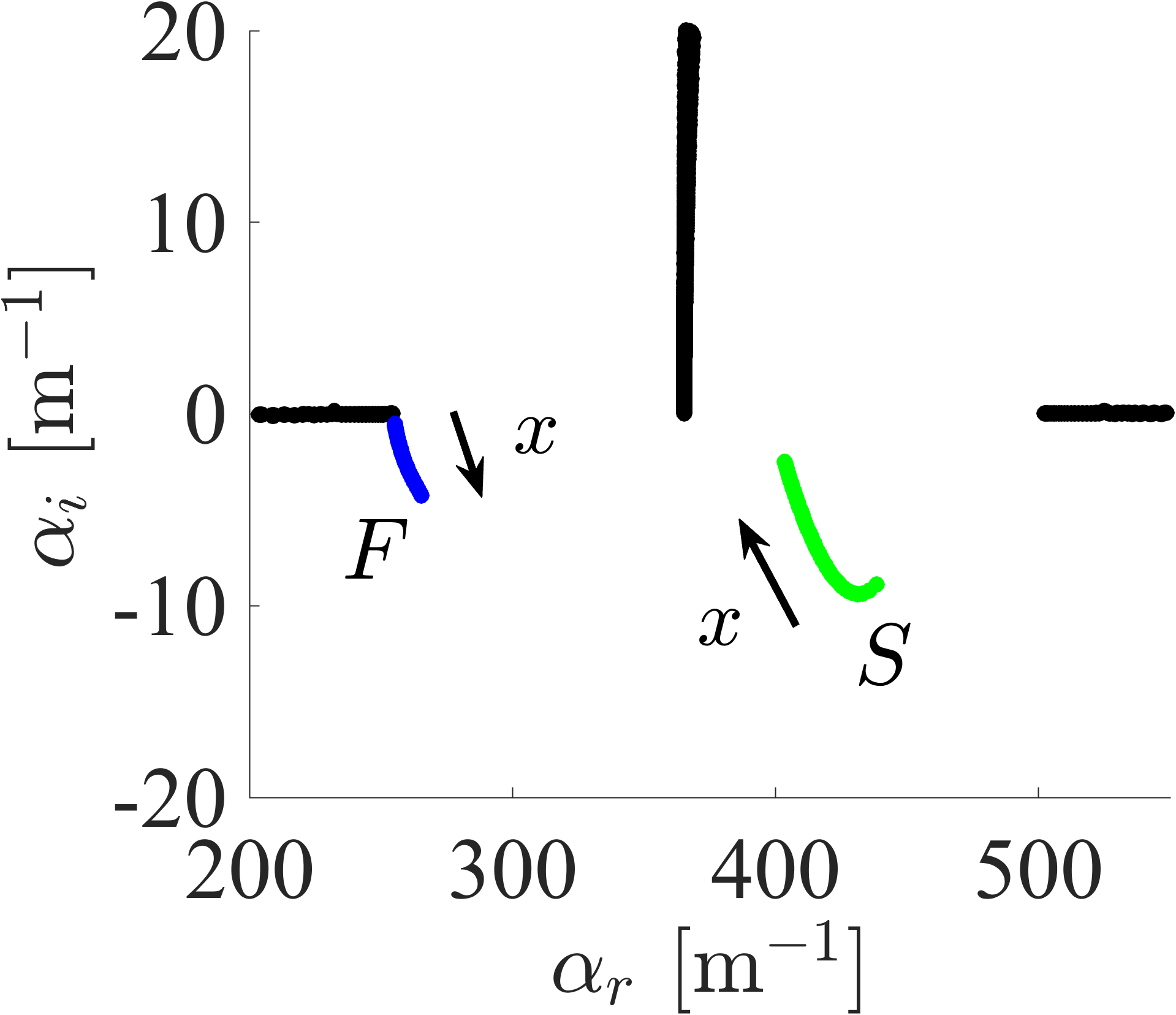}
\label{spectrum100rw}
} 
\subfigure[]{
\centering
\includegraphics[width=.31\linewidth]{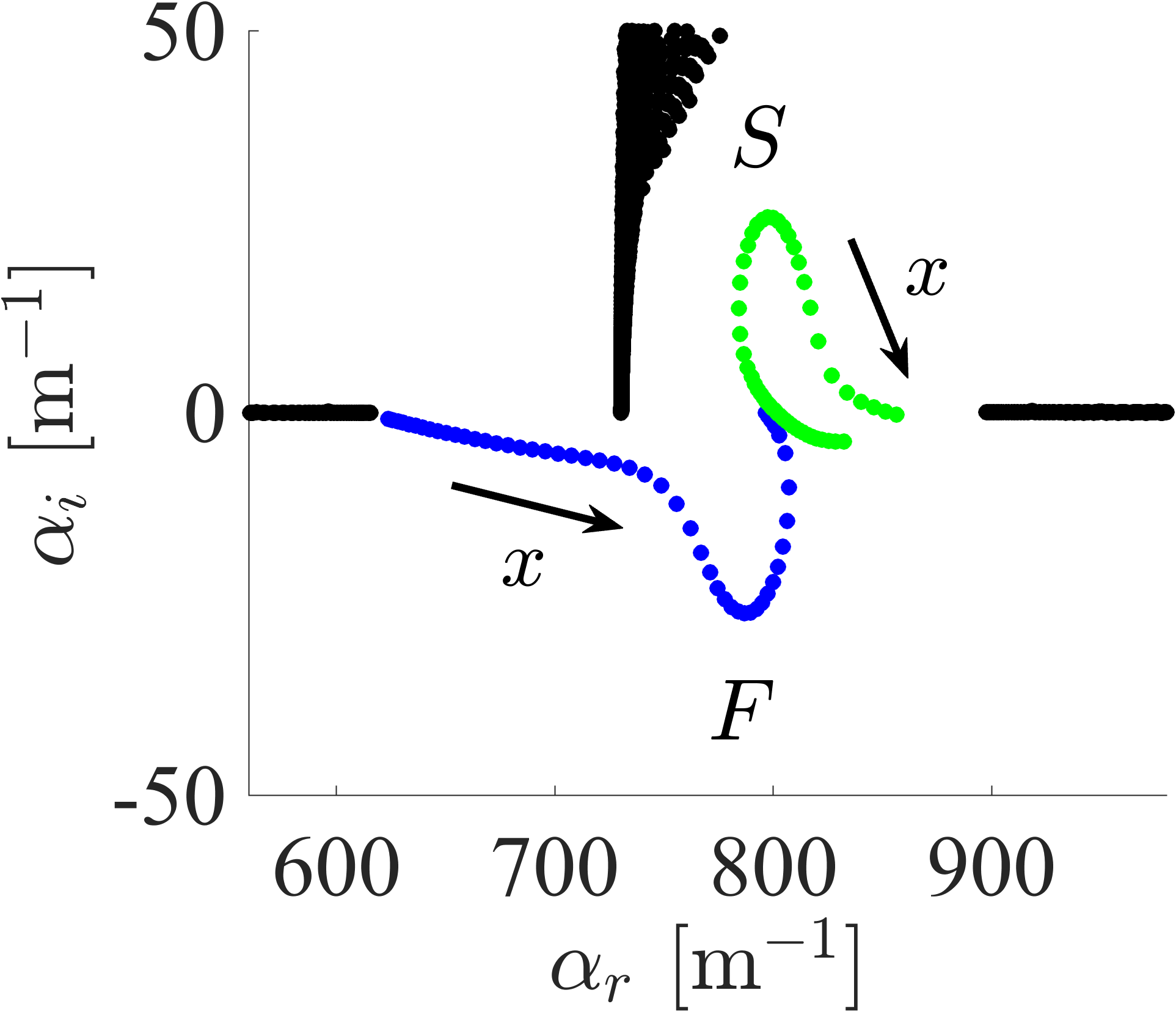}
\label{spectrum100psb}
}
\end{center}
\caption{Normalized phase speeds and eigenvalue trajectories obtained using LST for (left to right) the two-dimensional first mode at $50~\mathrm{kHz}$, the three-dimensional first mode at $50~\mathrm{kHz}$, and the two-dimensional second mode at $100~\mathrm{kHz}$. The first row shows the rigid-wall phase speeds, with modes $F$ and $S$ indicated in blue and green, respectively. Dashed grey lines mark the two-dimensional fast and slow acoustic reference values, $c_r=1\pm1/M$. The phase speed of the most unstable rigid-wall mode is indicated by a dashed curve. The second row shows the streamwise evolution of the eigenvalues associated with modes $F$ and $S$, using the same colour convention. The third row shows the PSub phase speeds as solid black curves, and the fourth row shows the corresponding eigenvalue trajectories.}
\label{spectraThreeCases}
\end{figure}
Figure~\ref{spectraThreeCases} compares the phase speeds and local LST eigenvalue trajectories for the rigid-wall and PSub configurations across the streamwise domain. The rigid-wall mode $F$ and mode $S$ branches are included for reference. For these calculations, the PSub boundary condition is imposed at all streamwise LST stations. The PSub substantially modifies the stability characteristics of the modal branches. For all three rigid-wall cases, the mode $F$ branch remains spatially stable, with $\alpha_i>0$. With the PSub boundary condition, portions of this branch become unstable, with $\alpha_i<0$, and provide the largest local amplification rates in the affected regions. The mode $S$ branch retains unstable portions for both first-mode cases, whereas it is largely stabilized for the second-mode case. These results demonstrate that attenuation of a targeted mode can be accompanied by destabilization of a competing branch. In regions of enhanced amplification, the phase speed of the most unstable mode departs from the rigid-wall mode $S$ trend and approaches that of mode $F$. These regions coincide with the increases in amplification shown in figure~\ref{LSTGRHM}. For the two-dimensional first mode with $\Delta\phi=61^\circ$, enhanced amplification occurs near $x=0.7~\mathrm{m}$. For the three-dimensional first mode with $\Delta\phi=52^\circ$, it occurs near $x=0.81~\mathrm{m}$. For the second mode with $\Delta\phi=295^\circ$, enhanced growth appears near $x=0.25~\mathrm{m}$. These observations suggest that the PSub can change which modal branch provides the largest local spatial amplification rate.

\subsection{Direct numerical simulations}
\label{2DDNS}

\begin{figure}[]
\begin{center}
\includegraphics[trim=0.in 0.0in 0.0in 0.0in, clip,width=0.9\textwidth]{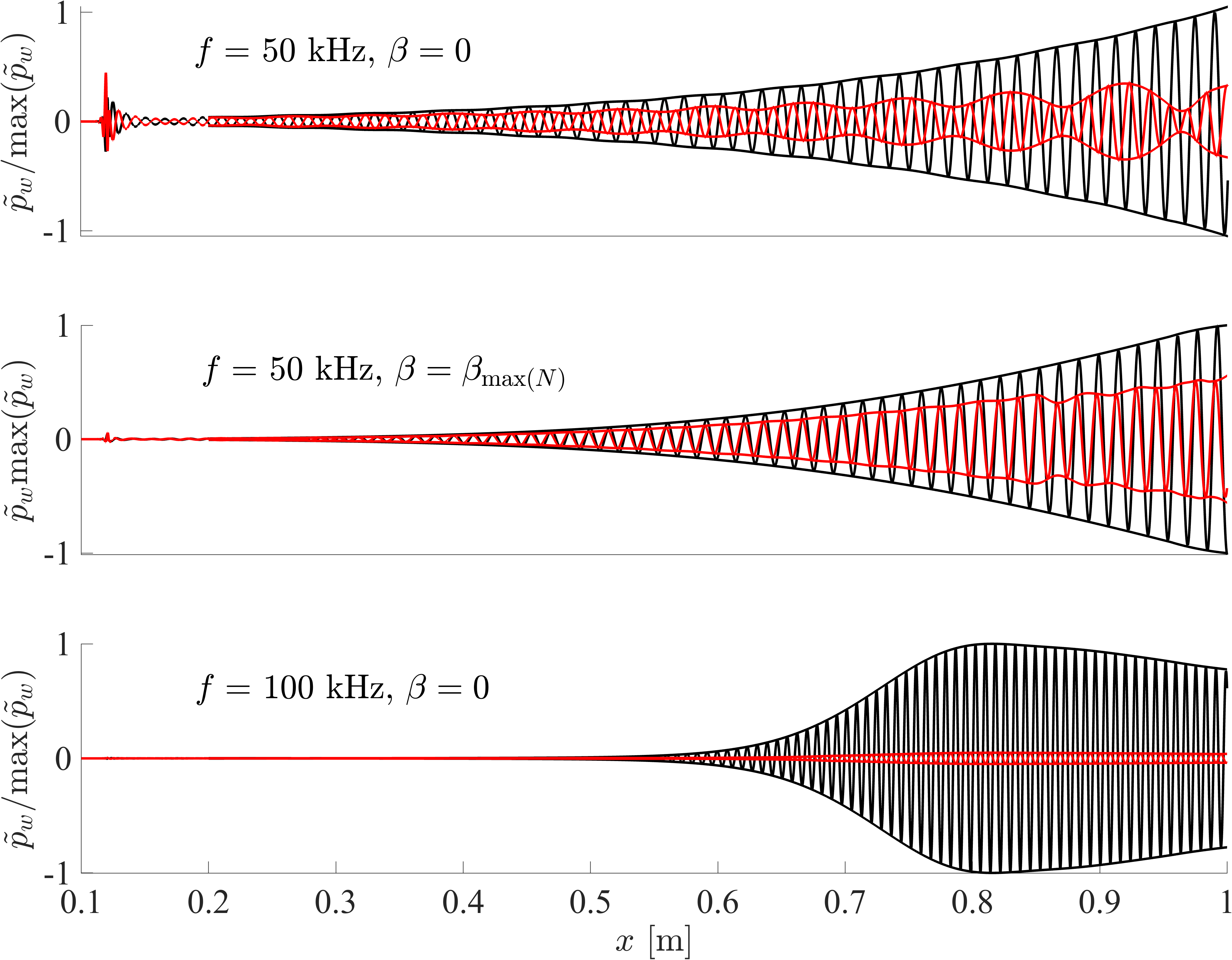}
\end{center}
\caption{Wall-pressure disturbance signals for the rigid-wall (black) and PSub-controlled (red) simulations: 2-D first mode (top), 3-D first mode (middle), and 2-D second mode (bottom). Each signal is normalized by the maximum wall-pressure disturbance amplitude in the corresponding rigid-wall simulation.}
\label{threeDNSSignals}
\end{figure}

Guided by the LST analysis in \S\ref{2DLST}, three PSub configurations are selected, each tailored to one of the three disturbances considered. The corresponding parameters are listed in table~\ref{tab:DNS_PSub}. The non-dimensional admittance magnitude is fixed at $|\mathcal{Y}_w|=2.5$ for all three cases. Monochromatic disturbances are introducedcthrough continuous harmonic forcing at the upstream location $x_0=0.12~\mathrm{m}$. For each case, the rigid-wall simulation is advanced until a time-periodic disturbance response is established before the PSub boundary condition is activated. Figure~\ref{threeDNSSignals} compares the instantaneous wall-pressure disturbance signals and their amplitude envelopes for the PSub and rigid-wall configurations, shown in black and red, respectively. For each disturbance, both configurations are normalized by the maximum rigid-wall pressure-disturbance amplitude over the computational domain.

The characteristic dimensional wall-pressure amplitudes, denoted by $A_w$, differ substantially among the three disturbances:
\begin{equation}
\begin{aligned}
A_w^{\mathrm{SM}} &= \mathcal{O}(1)~\mathrm{Pa}, \\
A_w^{\mathrm{FM,3D}} &= \mathcal{O}(10^{-1})~\mathrm{Pa}, \\
A_w^{\mathrm{FM,2D}} &= \mathcal{O}(10^{-2})~\mathrm{Pa},
\end{aligned}
\end{equation}
where SM and FM denote the second and first modes, respectively.

\begin{table}[h]
    \centering
    \caption{PSub design parameters for the three disturbances considered in the DNS.}
    \label{tab:DNS_PSub}
    \begin{tabular}{lcccccc}
        \hline
        Mode
        & $f$ [kHz]
        & $\beta$ [m$^{-1}$]
        & $x_{\mathrm{s}}$ [m]
        & $x_{\mathrm{e}}$ [m]
        & $|H_{\dot{y}}|$
        & $\Delta\phi$ [deg] \\
        \hline
        $1^{\mathrm{st}}$ (2-D)
        & 50
        & 0
        & 0.10
        & 1.00
        & 2.5
        & 52 \\
        
        $1^{\mathrm{st}}$ (3-D)
        & 50
        & 538
        & 0.10
        & 0.87
        & 2.5
        & 61 \\
        
        $2^{\mathrm{nd}}$ (2-D)
        & 100
        & 0
        & 0.357
        & 0.692
        & 2.5
        & 295 \\
        \hline
    \end{tabular}
\end{table}

\indent Among the three cases, the $100~\mathrm{kHz}$ second-mode disturbance exhibits the largest attenuation, with the wall-pressure amplitude at the downstream boundary approximately one order of magnitude smaller than the corresponding rigid-wall value. The amplitude remains below the rigid-wall level downstream of the PSub termination location, $x_{\mathrm{e}}$, demonstrating that the amplitude reduction persists beyond the control region. The 2-D and 3-D first-mode disturbances also exhibit substantial attenuation, with wall-pressure amplitudes approximately $50\%$ lower than their respective rigid-wall values at the downstream boundary. Although these reductions are smaller than that obtained for the second mode, the results demonstrate that appropriately selected PSub responses can attenuate both first- and second-mode disturbances in a spatially developing boundary layer. To the authors' knowledge, this represents the first demonstration of first-mode stabilization using a wall-based passive control approach of this type considering the full Navier-Stokes equations.
 
\begin{figure}[]
\begin{center}
\includegraphics[trim=0.in 0.0in 0.0in 0.0in, clip,width=0.8\textwidth]{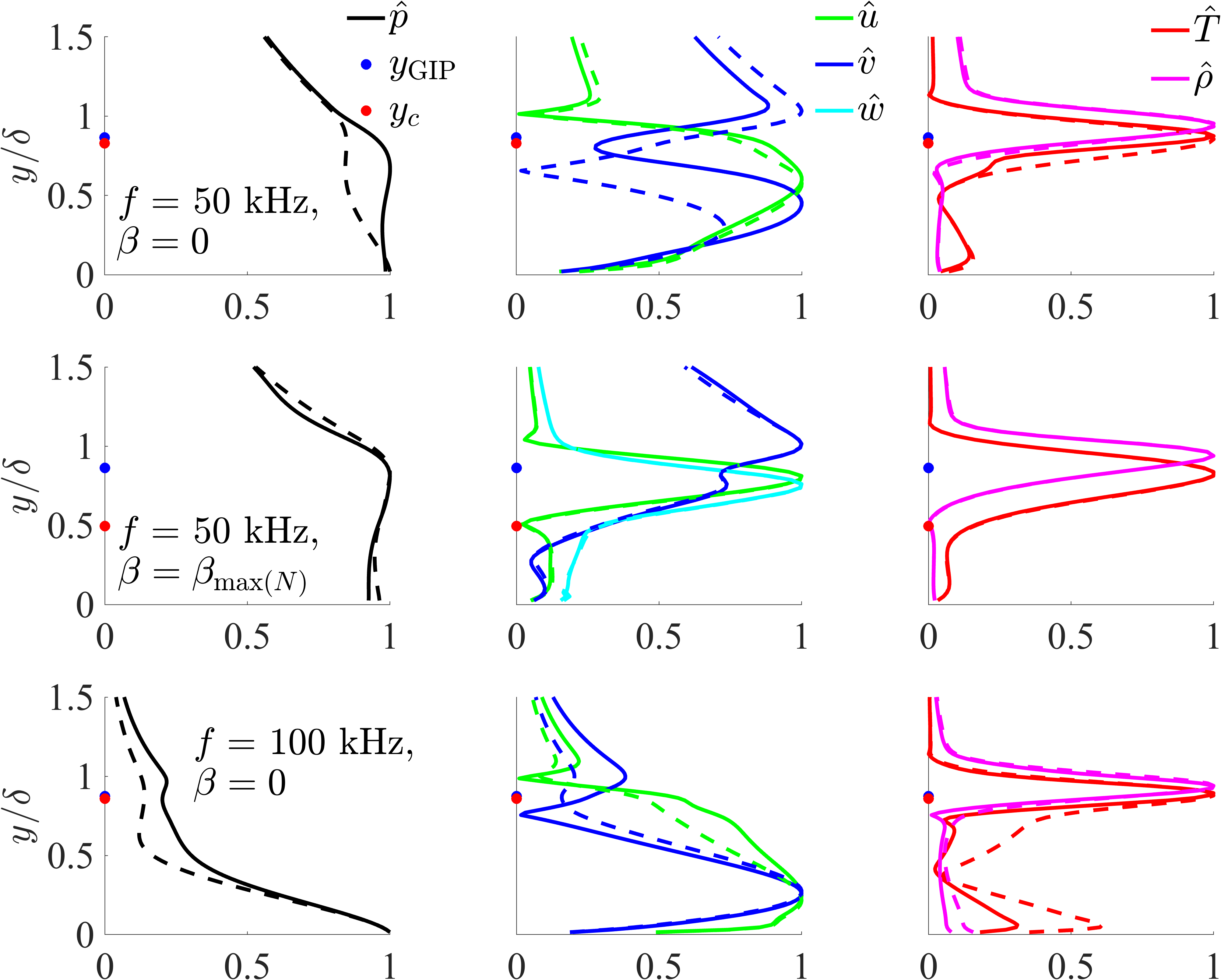}
\end{center}
\caption{Normalized wall-normal profiles of the Fourier amplitudes for the 2-D first mode (top row), 3-D first mode (middle row), and 2-D second mode (bottom row). From left to right: pressure, $\hat{p}$, velocity components, $\hat{\mathbf{u}}$, temperature, $\hat{T}$, and density, $\hat{\rho}$. Each profile is non-dimensionalized using freestream scales and normalized by its maximum magnitude. Dashed and solid lines denote the rigid-wall and PSub-controlled cases, respectively.}

\label{eigenmodes}
\end{figure}

\indent Once a time-periodic response is established, a fast Fourier transform (FFT) is applied to the disturbance flow field over one forcing period for both the PSub-controlled and rigid-wall cases. The Fourier coefficients at the forcing frequency are used to extract wall-normal profiles at $x=0.33~\mathrm{m}$, $0.202~\mathrm{m}$, and $0.55~\mathrm{m}$ for the 2-D first mode, 3-D first mode, and second mode, respectively. These locations are selected to examine PSub-induced changes in the disturbance profiles and phase distributions. The corresponding profiles are shown in Fig.~\ref{eigenmodes}, with the generalized inflection point, $y_{\mathrm{GIP}}$, and critical layer, $y_{\mathrm{c}}$, indicated by blue and red markers, respectively. Solid and dashed lines denote the PSub-controlled and rigid-wall cases, respectively. The Fourier amplitudes are non-dimensionalized using freestream quantities,
\begin{equation}
    \frac{\hat{p}}{\rho_\infty u_\infty^2}, \qquad
    \frac{\hat{\mathbf{u}}}{u_\infty}, \qquad
    \frac{\hat{T}}{T_\infty}, \qquad
    \frac{\hat{\rho}}{\rho_\infty},
\end{equation}
and each profile is subsequently normalized by its maximum magnitude to facilitate comparison of the wall-normal structure.

The normalized disturbance profiles are only weakly modified by the PSub. Small differences occur in the pressure, density, and wall-normal velocity profiles, while their overall structure remains largely unchanged. This behaviour is consistent with a localized adjustment of the wall-normal velocity disturbance, $\hat{v}$, whose normalized profile approaches its rigid-wall counterpart over a short distance from the surface \citep{klauss2026energetic}. At the wall, the PSub imposes an amplitude and phase relationship between the pressure and wall-normal velocity disturbances through its frequency response. Farther from the wall, the disturbance retains a structure similar to that of the rigid-wall case. This localized constraint may be interpreted as a ``leashing'' effect. The resulting oscillatory adjustment is qualitatively reminiscent of a Stokes boundary layer \citep{stokes1851pendulums}.

\begin{figure}[]
\begin{center}
\vspace{-0.2cm}
\subfigure[]{
\centering 
\includegraphics[width=0.31\linewidth]{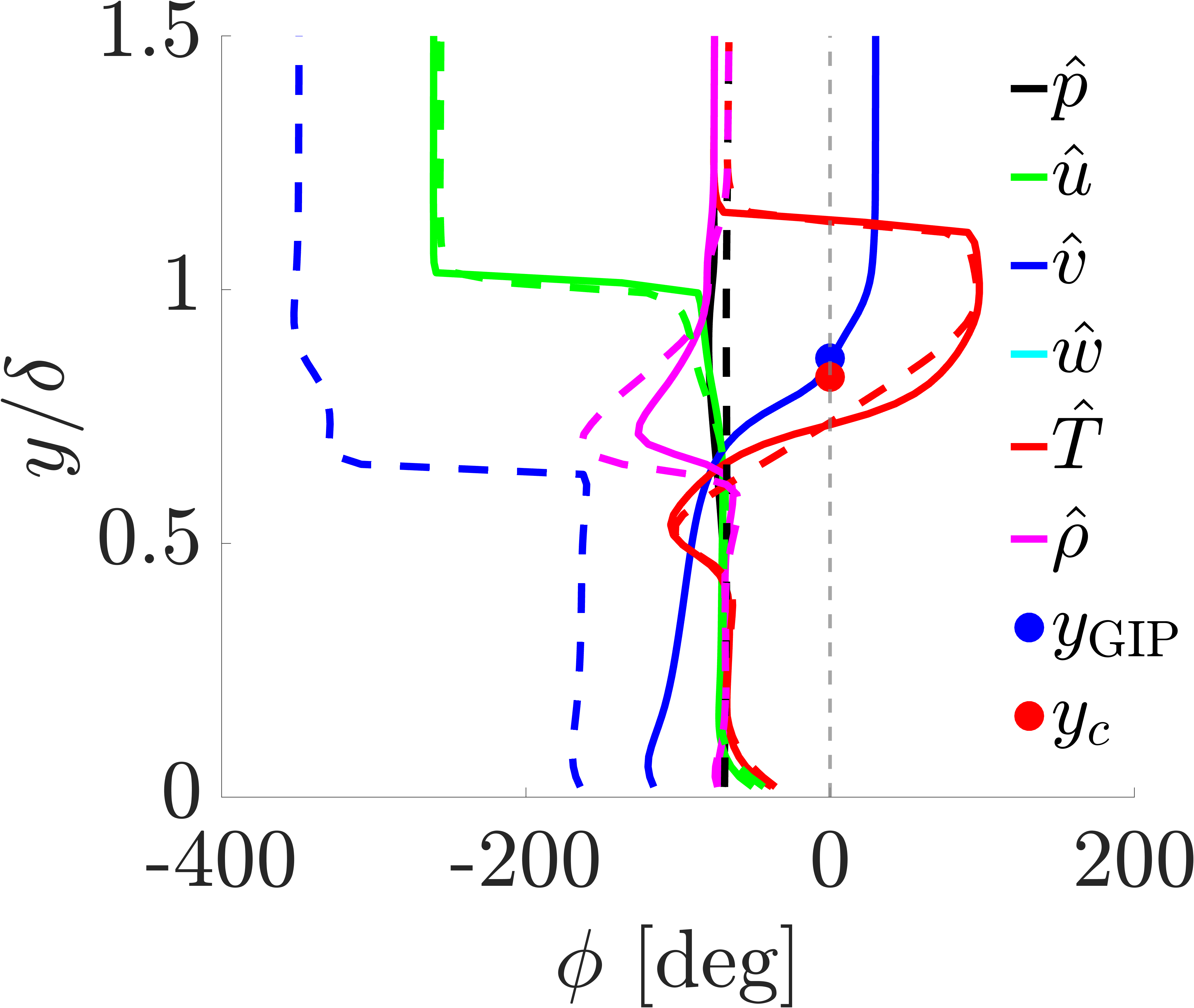}
\label{phases50b0}
} 
\subfigure[]{
\centering
\includegraphics[width=.31\linewidth]{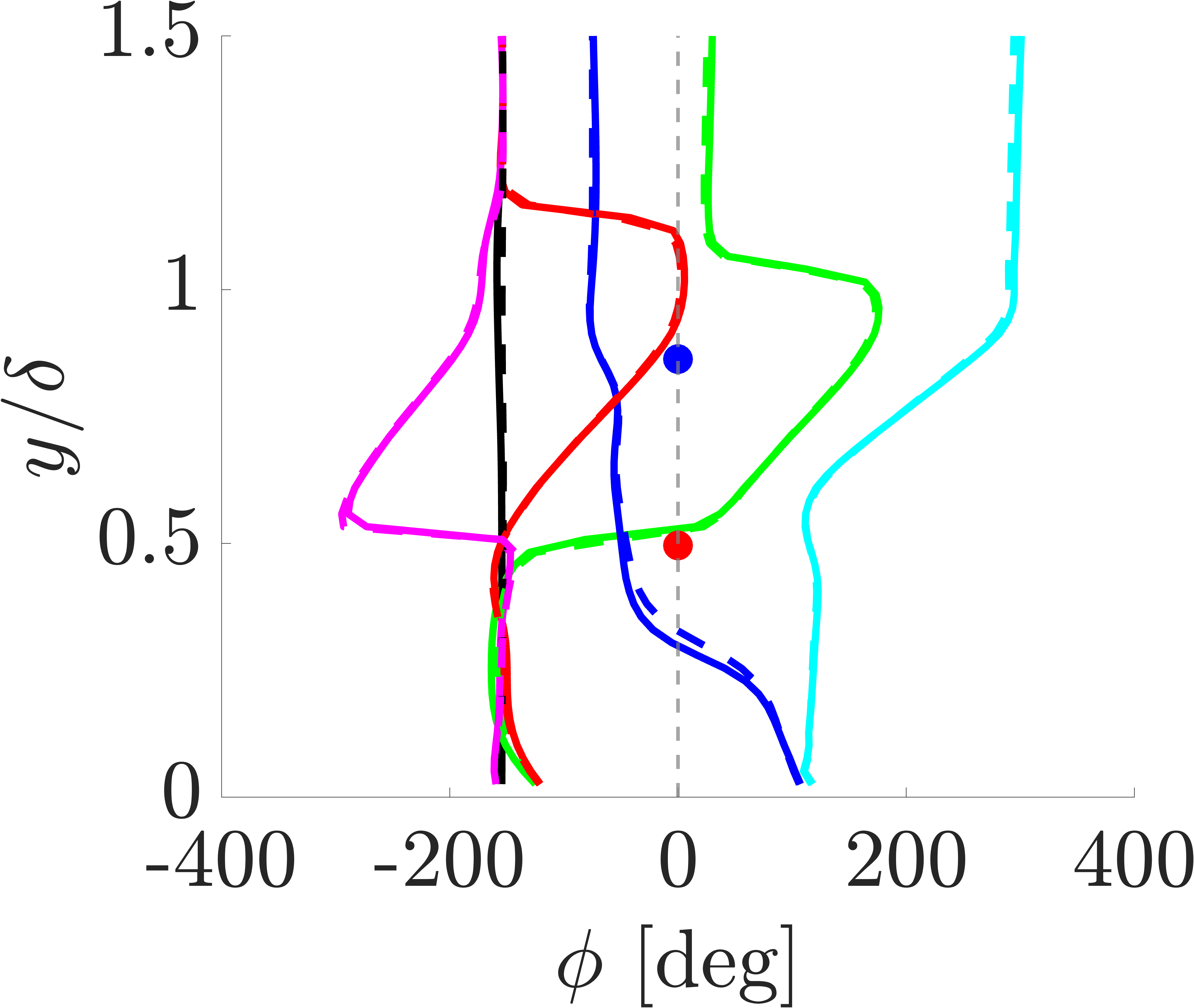}
\label{phases50b538}
}
\subfigure[]
{
\hspace{-0.15cm}
\includegraphics[width=0.31\linewidth]{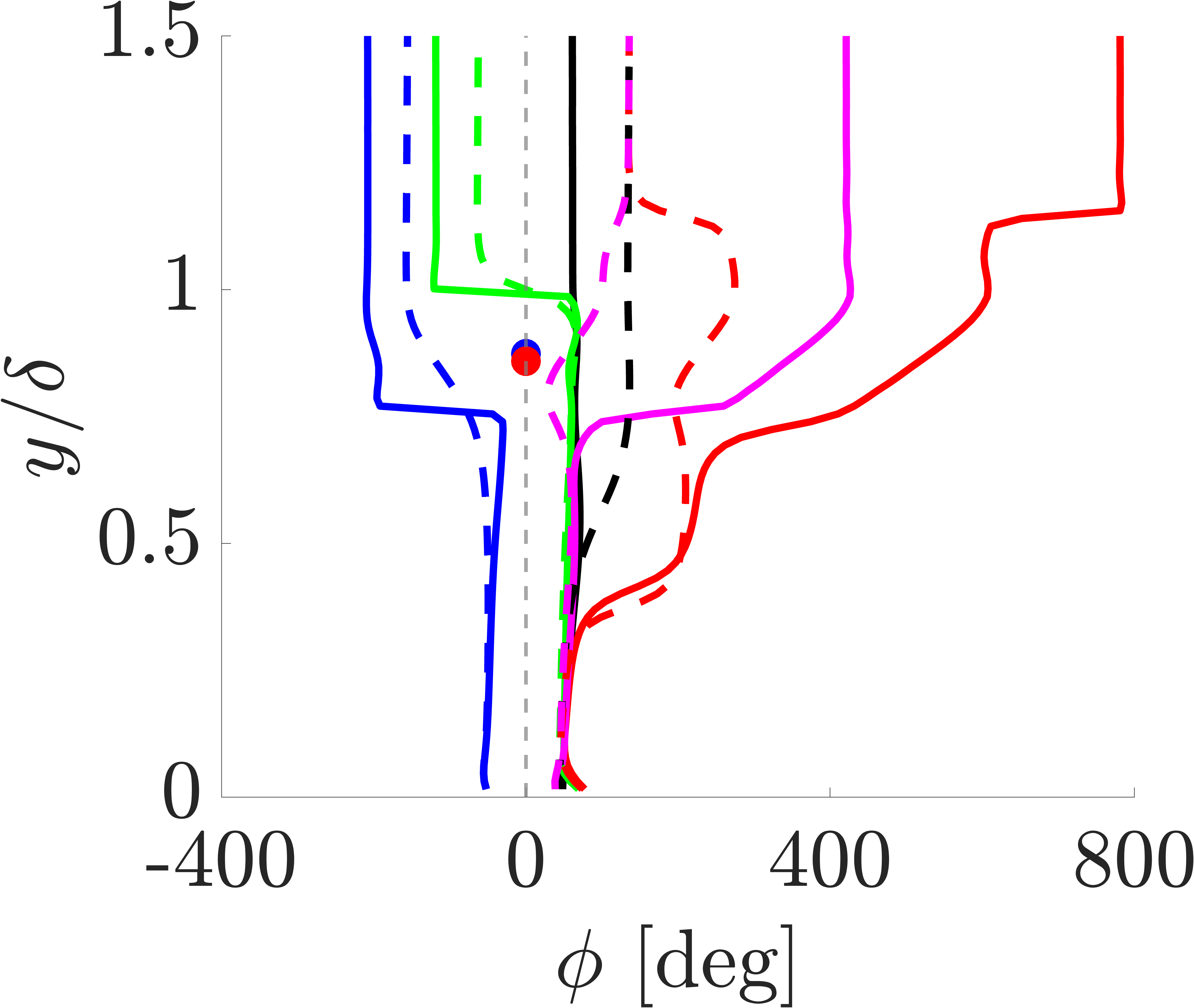}
\label{phases100}
}
\end{center}
\caption{Wall-normal phase distributions of the disturbance Fourier coefficients, $\hat{\mathbf{q}}$, for the 2-D first mode (left), 3-D first mode (middle), and 2-D second mode (right). The dashed grey line provides a visual reference for the wall-normal locations of the generalized inflection point, $y_{\mathrm{GIP}}$, and the critical layer, $y_{\mathrm{c}}$.}
\label{shiftedPhases}
\end{figure}
The wall-normal phase distributions of the disturbance Fourier coefficients are shown in Fig.~\ref{shiftedPhases}. Dashed and solid lines denote the rigid-wall and PSub-controlled cases, respectively. For the 2-D first mode, the PSub induces a pronounced phase shift in the wall-normal velocity disturbance, $\hat{v}$, relative to the rigid-wall solution, together with smaller changes in the density and temperature disturbances, $\hat{\rho}$ and $\hat{T}$. The phase distributions of the 3-D first mode are only weakly modified. For the second mode, the phase changes are more widespread, with discernible differences across all disturbance quantities.

\subsection{Impact of amplitude and phase on production}
\label{AmpPhaseProduction}

\begin{figure}[]
\begin{center}
\includegraphics[trim=0.in 0.0in 0.0in 0.0in, clip,width=1.0\textwidth]{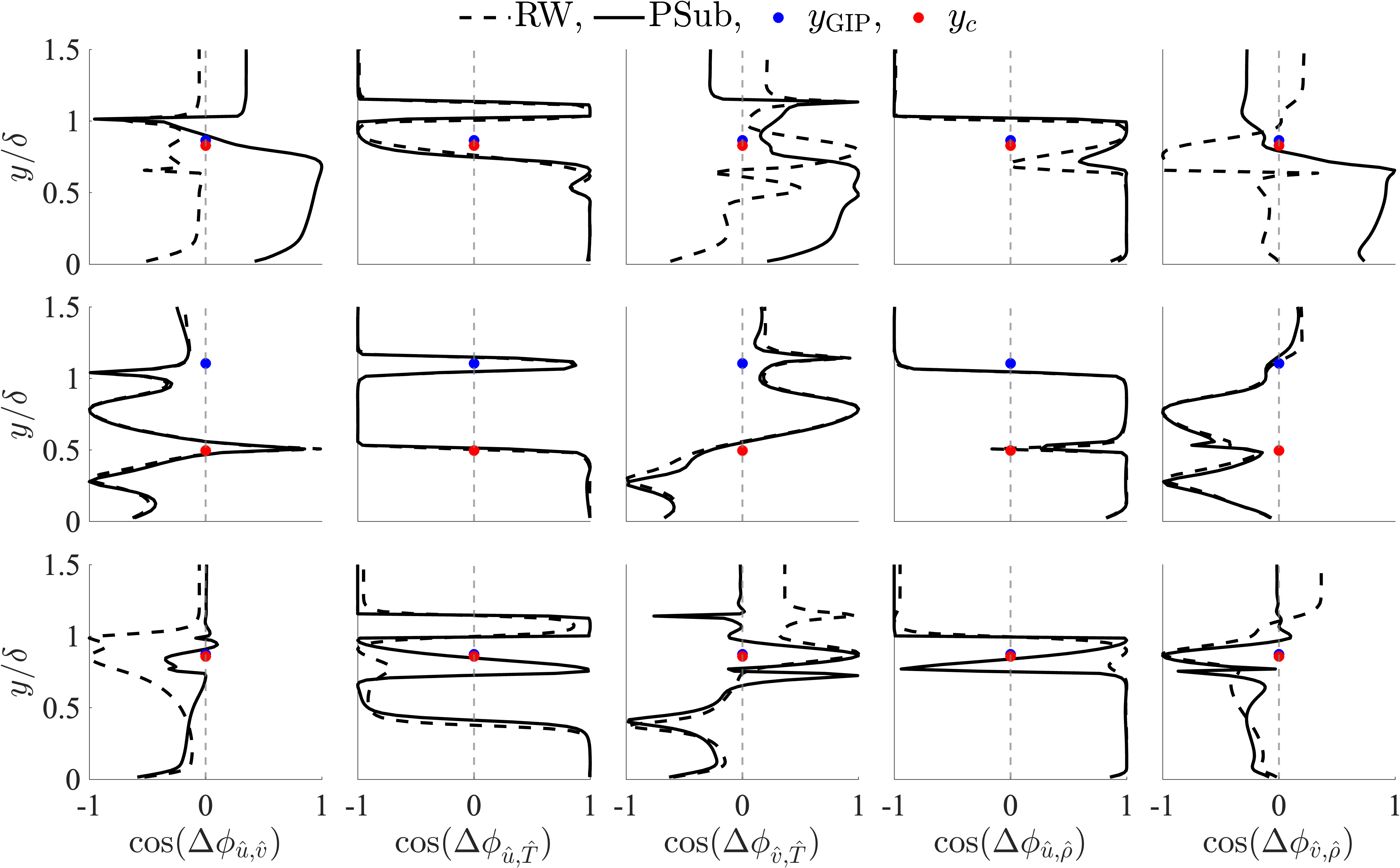}
\end{center}
\caption{Wall-normal distribution of the cosine of the phase differences in disturbance quantities for the 50 kHz $\beta=0$ (top), 50 kHz $\beta=\beta_{\mathrm{max}(N)}$ (middle), and 100 kHz (bottom) disturbances. The phase difference being plotted is specified at the bottom row of each column, where $\Delta\phi_{\hat{q}_i,\hat{q}_j}=\phi_{\hat{q}_i}-\phi_{\hat{q}_j}$ The locations of the generalized inflection point $y_{\mathrm{GIP}}$ and critical layer $y_c$ are included.}
\label{multiblockCosine}
\end{figure}

\indent Changes in disturbance-energy production may arise from changes in disturbance amplitudes, their wall-normal distributions, or their relative phases. For complex disturbance quantities $f(y_n)=f(\hat{\mathbf{q}})$ and $h(y_n)=h(\hat{\mathbf{q}})$, this relationship can be expressed as
\begin{equation}
    \Re\left[f(y_n)^*h(y_n)\right]
    =
    |f||h|\cos\left(\Delta\phi_{f,h}\right),
\end{equation}
where $\Delta\phi_{f,h}(y_n)=\arg(h(y_n))-\arg(f(y_n))$. The contribution to production therefore depends on both the amplitude product and the phase difference, together with their spatial overlap with the relevant base-flow gradients. To assess the role of the phase difference, the cosine factors associated with pairs of disturbance quantities appearing in the Reynolds-stress and entropy-production terms are examined. These pairs involve $\hat{u}$, $\hat{v}$, $\hat{T}$, and $\hat{\rho}$. The corresponding wall-normal profiles are shown in Fig.~\ref{multiblockCosine}. 
For the 2-D first mode, shown in the upper row, the PSub modifies the cosine profiles for nearly all pairs considered, with little change in $\cos(\Delta\phi_{\hat{u},\hat{T}})$. The 3-D first mode, shown in the middle row, is comparatively insensitive to the PSub, with the largest deviations from the rigid-wall case occurring between the velocity and thermodynamic disturbances.
The second mode, shown in the lower row, exhibits appreciable changes across all pairs considered. Although the PSub response is imposed through the wall-normal velocity boundary condition, its effects extend beyond the surface and modify the relative phases of both velocity and thermodynamic disturbances. 

\begin{figure}[htbp]
    \centering
    \includegraphics[
        trim=0in 0in 0in 0in,
        clip,
        width=0.99\textwidth
    ]{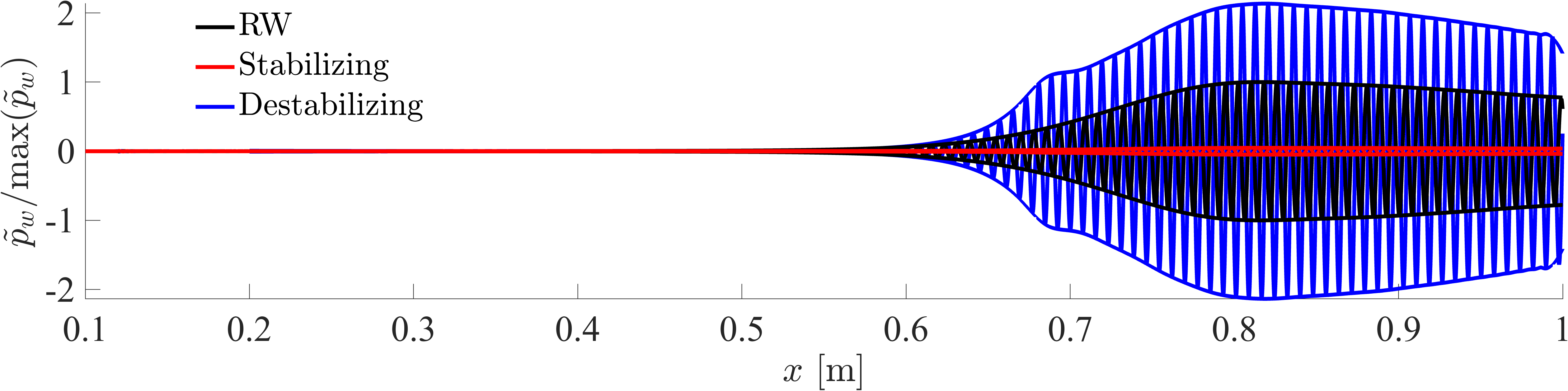}
    \caption{Wall-pressure disturbance signals for the continuously forced $100~\mathrm{kHz}$ second mode, comparing the rigid-wall case with an attenuating PSub ($\Delta\phi=295^\circ$) and an amplifying PSub ($\Delta\phi=325^\circ$). Both PSubs have an amplitude ratio of $|H_{\dot{y}}|=2.5$. All signals are normalized by the maximum wall-pressure disturbance amplitude in the rigid-wall case over the computational domain.}
    \label{destabPSub}
\end{figure}

Next, we examine the complex products $\hat{u}\hat{v}^{*}$ and $\hat{T}\hat{v}^{*}$, which contribute to Reynolds-stress and entropy-related production, respectively. Using the Chu-energy convention defined in \S\ref{EBA}, the corresponding production densities are
\begin{align}
\varphi_{\mathrm{RS},2}
&=
-2\bar{\rho}|\hat{u}||\hat{v}|
\cos\left(\Delta\phi_{\hat{u},\hat{v}}\right)
\frac{\partial\bar{u}}{\partial y},
\label{eq:varphiRS}
\\
\varphi_{\mathrm{En},2}
&=
-\frac{2\bar{\rho}R}{(\gamma-1)\bar{T}}
|\hat{T}||\hat{v}|
\cos\left(\Delta\phi_{\hat{T},\hat{v}}\right)
\frac{\partial\bar{T}}{\partial y}.
\label{eq:varphiEn}
\end{align}
%
Here, $\varphi_{\mathrm{En},2}$ denotes the temperature--velocity contribution. While the full entropy-related production term also includes a density--velocity contribution 
The Reynolds-stress contribution is weighted by the wall-normal gradient of the streamwise base-flow velocity, $\partial\bar{u}/\partial y>0$, which peaks at the wall. The temperature--velocity contribution is weighted by $\partial\bar{T}/\partial y$, which is non-positive and vanishes at the adiabatic wall. 
Both gradients approach zero at the boundary-layer edge. Consequently, a negative value of $\Re(\hat{u}\hat{v}^{*})$ contributes positively to Reynolds-stress production, whereas a positive value of $\Re(\hat{T}\hat{v}^{*})$ contributes positively to the temperature--velocity production term. For the cases considered, these terms provide the dominant contributions to Reynolds-stress and entropy-related production, respectively. For comparison and to illustrate this, an additional PSub configuration designed to amplify the $100~\mathrm{kHz}$ second-mode disturbance is considered. Its phase response is $\Delta\phi=325^\circ$, and all other parameters are identical to those of the second-mode PSub listed in Table~\ref{tab:DNS_PSub}. Figure~\ref{destabPSub} compares the corresponding wall-pressure disturbance signal with those obtained for the attenuating PSub and rigid-wall cases. All signals are normalized by the maximum wall-pressure disturbance amplitude in the rigid-wall case over the computational domain.

The $\varphi_{\mathrm{En},2}$ contribution is examined by separating the disturbance correlation into the amplitude product, $|\hat{T}||\hat{v}|$, and the phase factor, $\cos(\Delta\phi_{\hat{T},\hat{v}})$. The amplitude product is normalized by the disturbance-energy flux, $\int_0^\infty 2\bar{u}\hat{E}\,dy$, to allow for comparison with the rigid-wall and PSub-controlled cases. The magnitude of the mean temperature gradient, $|\partial\bar{T}/\partial y|$, peaks near $y\approx0.8\delta$ throughout the domain, close to the critical layer for both the 2-D first mode and the second mode. The contours of the normalized amplitude product also indicate the boundary-layer edge, the critical layer, and the wall-normal location of the maximum temperature-gradient magnitude. The phase difference between $\hat{T}$ and $\hat{v}$ is evaluated throughout the computational domain. Although the PSub boundary condition acts at the wall, appreciable changes in the off-wall phase relationships are observed, as shown in Fig.~\ref{shiftedPhases}. The full spatial distribution of $\Delta\phi_{\hat{T},\hat{v}}$ is provided in Appendix~\ref{appendix:phasePEn}. To summarize its wall-normal variation, $\cos(\Delta\phi_{\hat{T},\hat{v}})$ is integrated from the wall to the boundary-layer edge. This unweighted integral characterizes the balance of positive and negative phase factors across the boundary layer. Its relationship to the integrated energy-production contribution depends on the amplitude product and the base-flow weighting in Eq. (\ref{eq:varphiEn}). Where $\partial\bar{T}/\partial y<0$ and the disturbance amplitudes are non-zero, a positive value of $\cos(\Delta\phi_{\hat{T},\hat{v}})$ yields $\varphi_{\mathrm{En},2}>0$, and a negative value yields $\varphi_{\mathrm{En},2}<0$. These signs correspond to local production and removal of disturbance energy, respectively, through the temperature--velocity contribution.

\begin{figure}[]
\begin{center}
\subfigure[]{
\centering 
\includegraphics[width=0.47\linewidth]{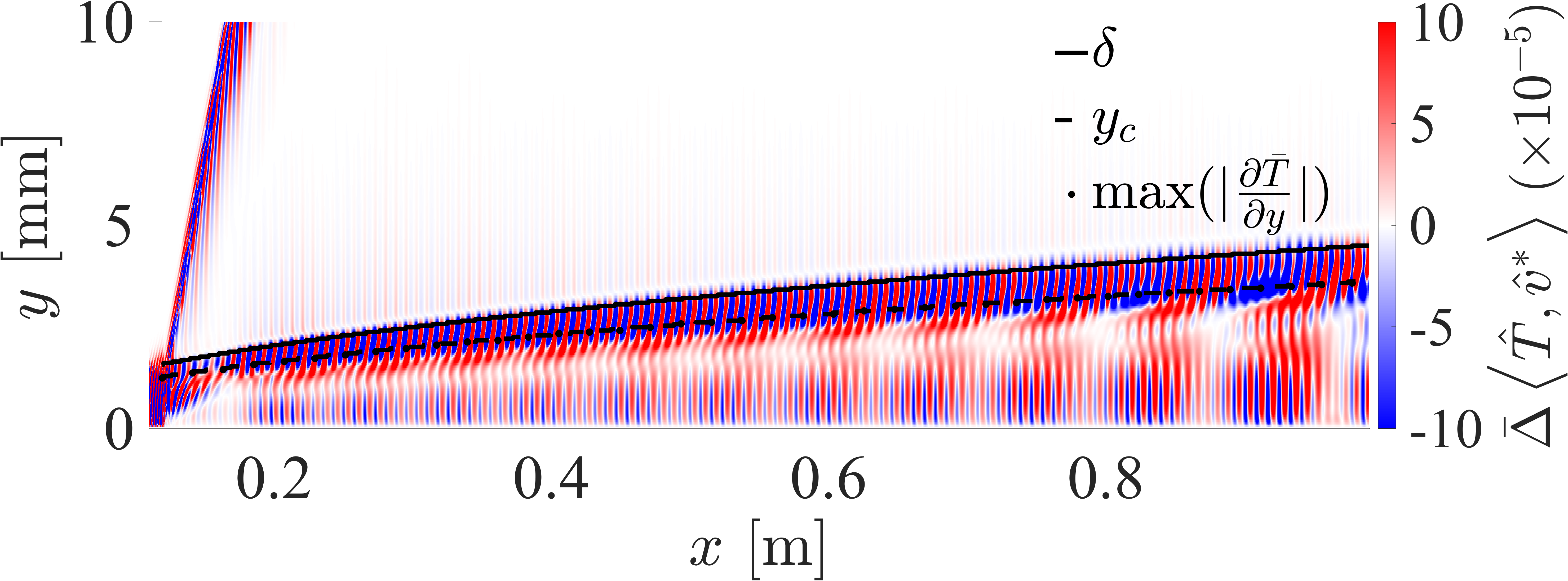}
\label{diff_Tv_FM2D}
} 
\subfigure[]{
\centering
\includegraphics[width=.47\linewidth]{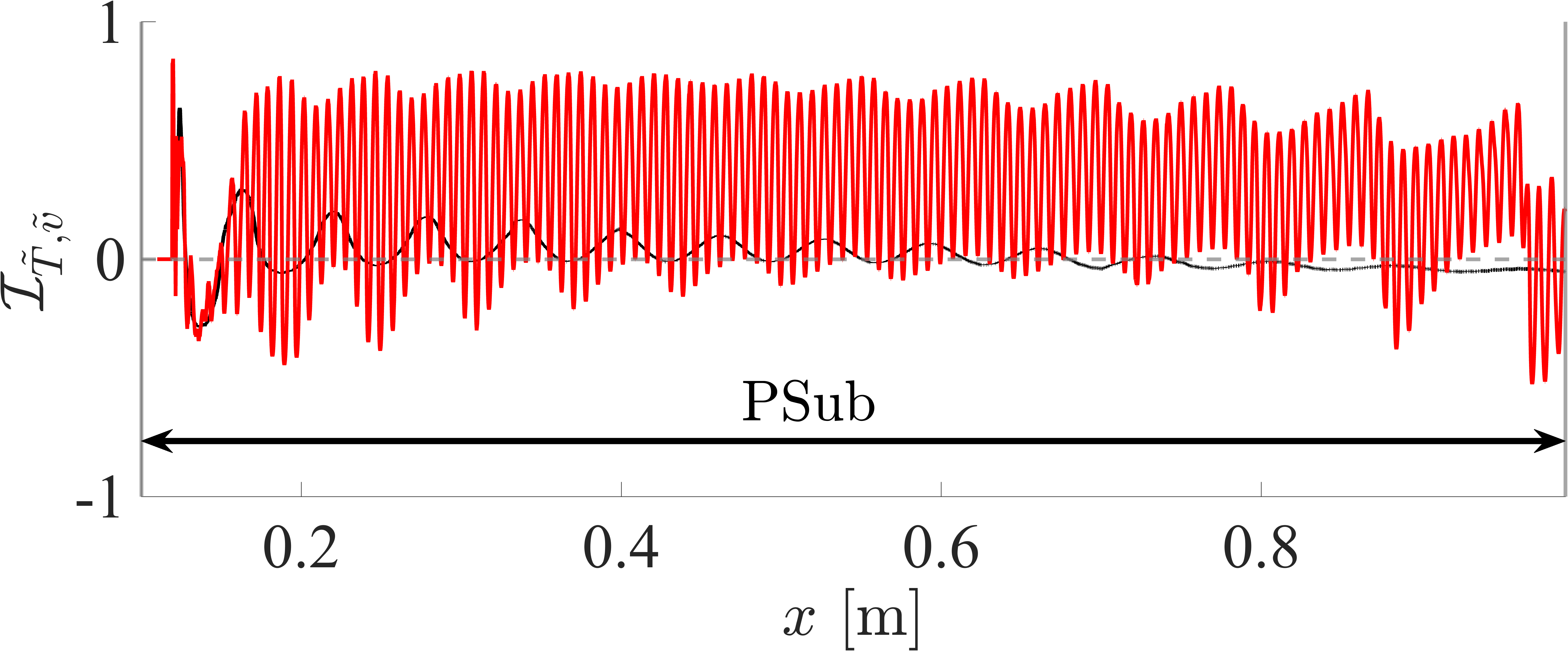}
\label{intPhase_Tv_2DFM}
}
\vspace{-0.2cm}
\subfigure[]{
\centering 
\includegraphics[width=0.47\linewidth]{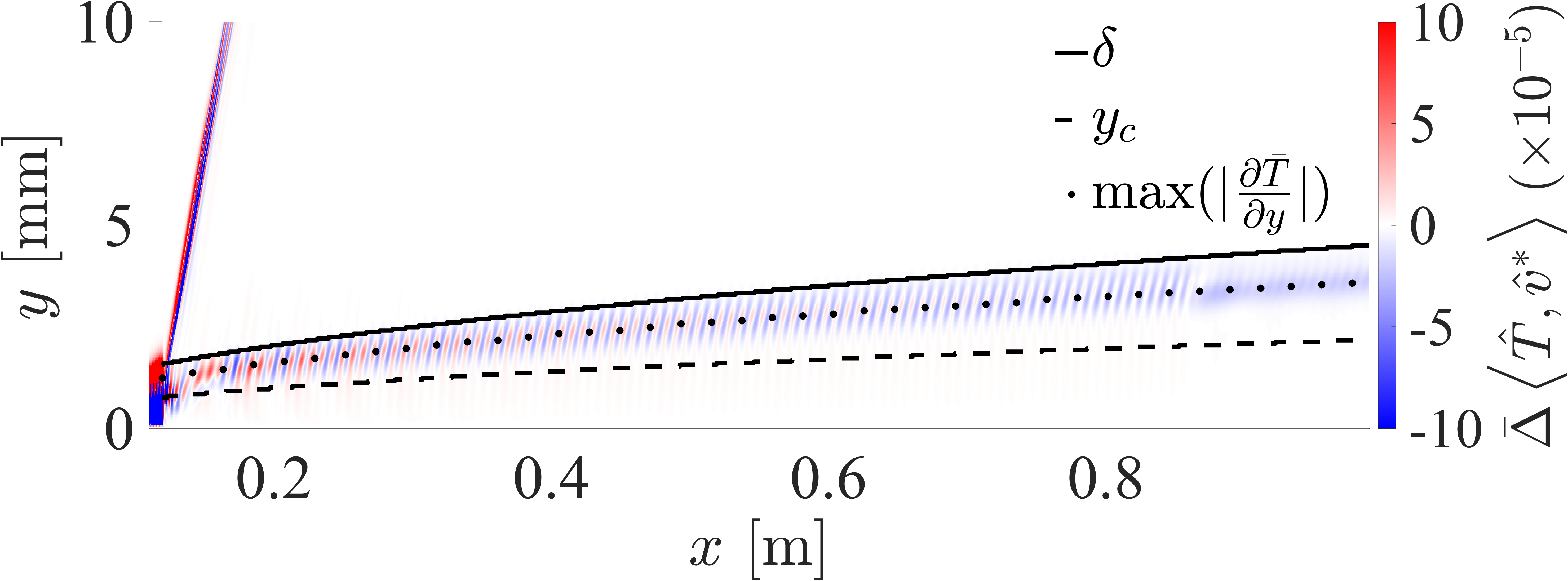}
\label{diff_Tv_FM3D}
} 
\subfigure[]{
\centering 
\includegraphics[width=0.47\linewidth]{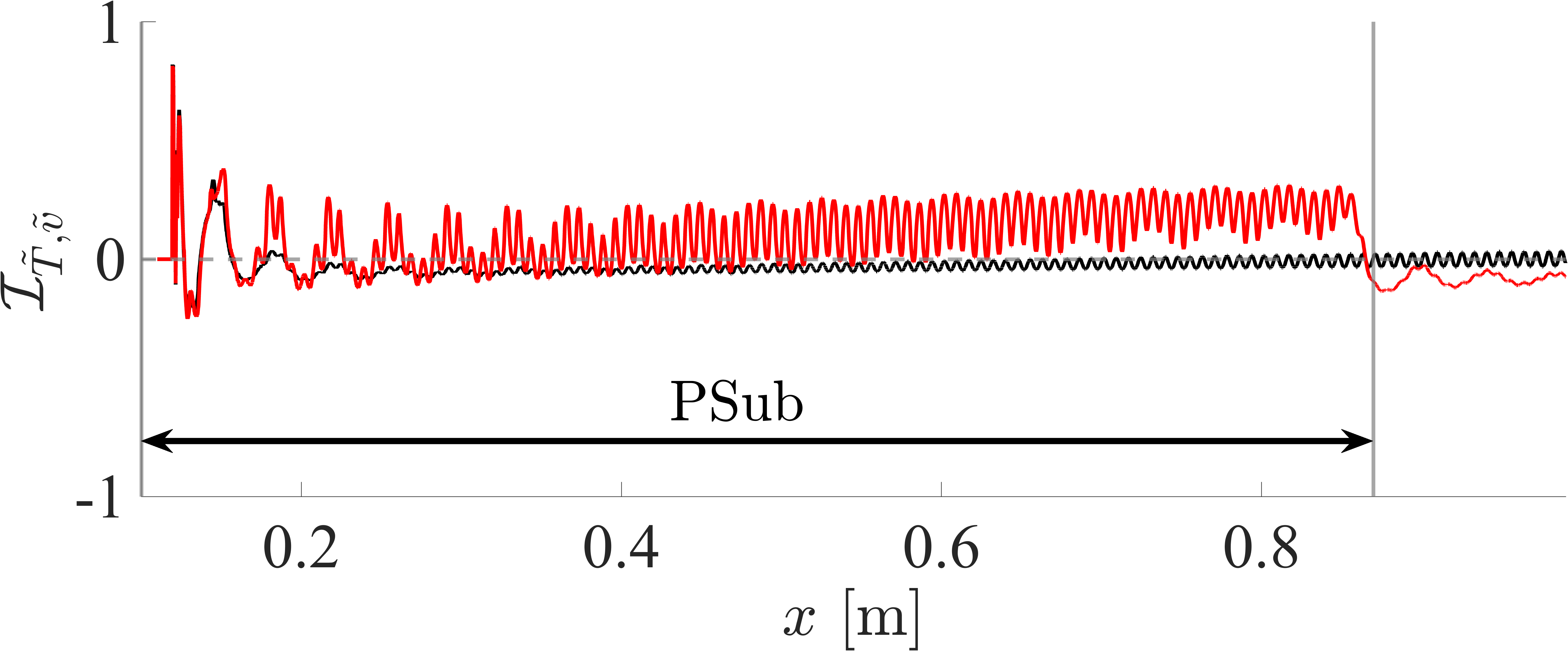}
\label{intPhase_Tv_3DFM}
} 
\subfigure[]{
\centering
\includegraphics[width=.47\linewidth]{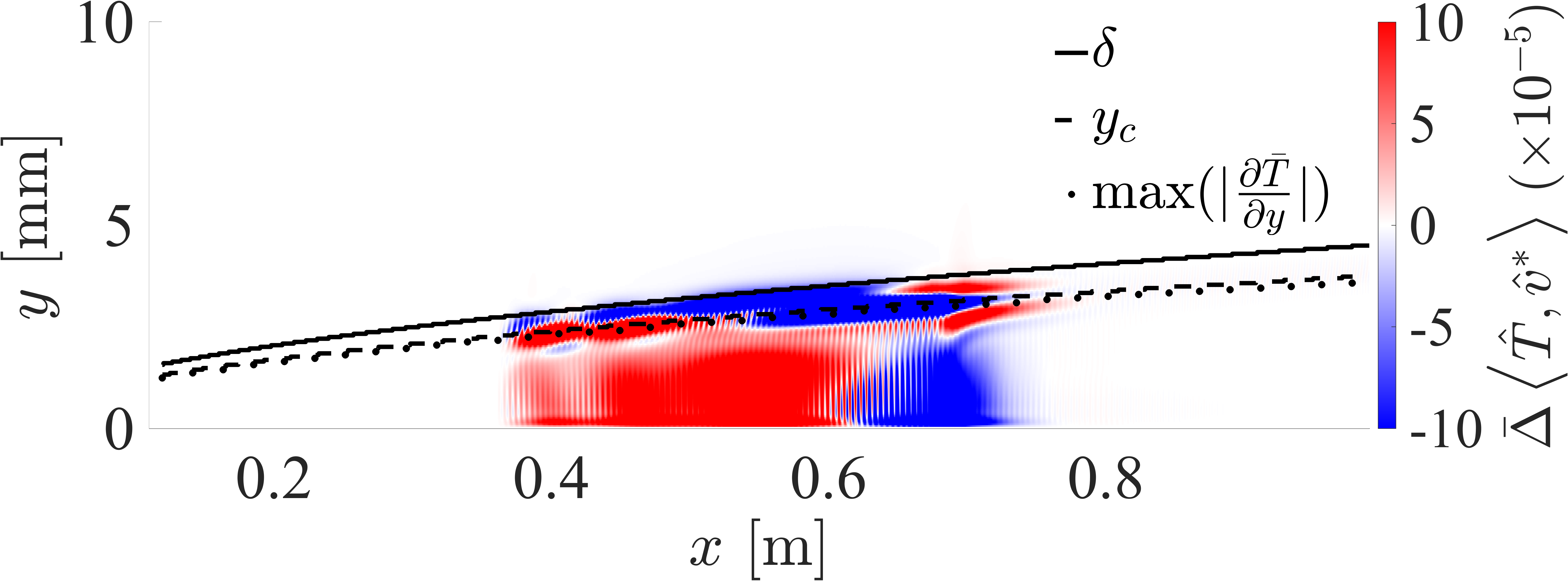}
\label{diff_Tv_SM}
}
\vspace{-0.2cm}
\subfigure[]{
\centering 
\includegraphics[width=0.47\linewidth]{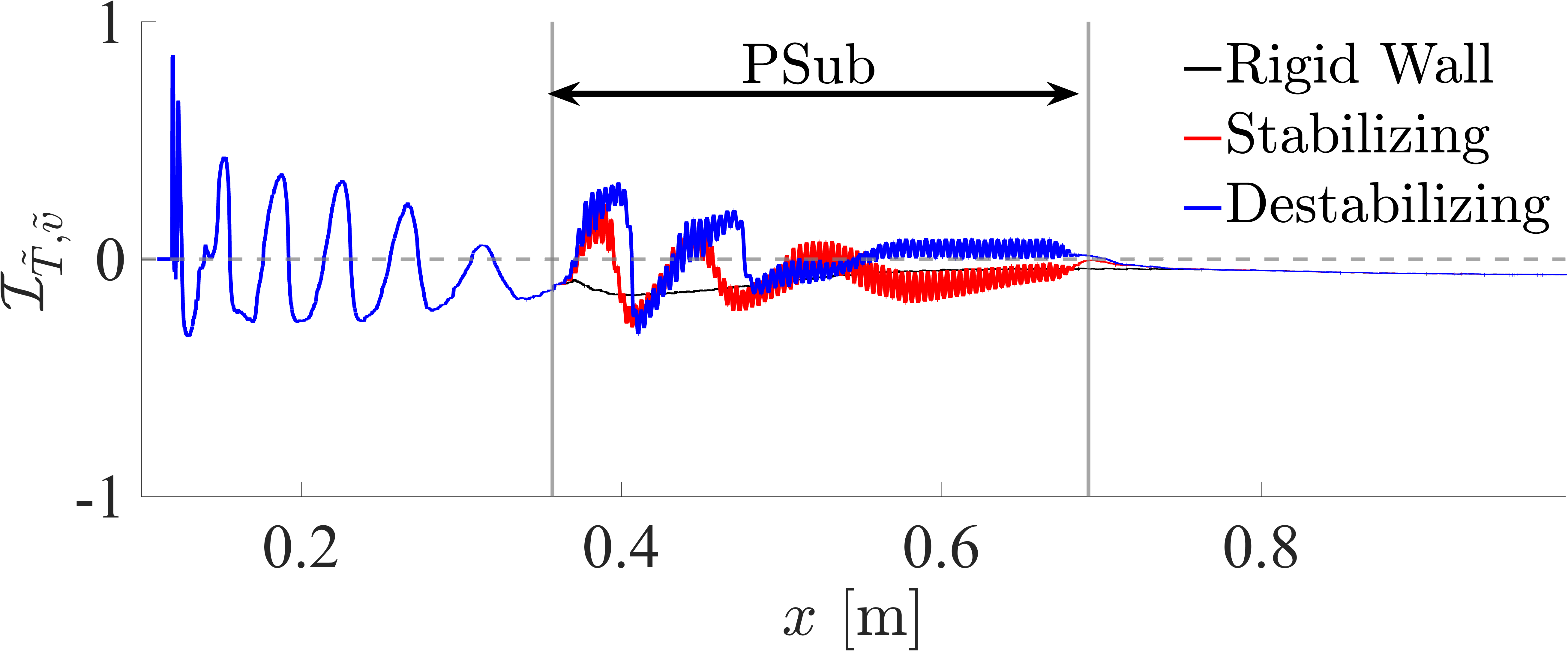}
\label{intPhase_Tv_SM}
} 
\end{center}
\caption{Amplitude and phase analysis of the 2-D first mode (a, b), 3-D first mode (c, d), and 2-D second mode (e, f). Left column: difference in the normalized amplitude product $|\hat{T}||\hat{v}|$ between the PSub-controlled and rigid-wall cases (PSub minus rigid wall). Curves indicate the boundary-layer edge, the critical layer, and the wall-normal location of the maximum temperature-gradient magnitude, $|\partial\bar{T}/\partial y|$. Right column: comparison of the wall-normal integrals $\int_0^\delta \cos(\Delta\phi_{\hat{T},\hat{v}})\,dy$ for the PSub-controlled and rigid-wall cases. The PSub extent is omitted from the left column for clarity.}
\label{diffTv}
\end{figure}
\indent The differences in the normalized temperature--velocity amplitude product between the PSub-controlled and rigid-wall cases are shown in the left column of Fig.~\ref{diffTv}. The plotted quantity is defined as
\begin{align}
\bar{\Delta}\left\langle \hat{T},\hat{v}^{*}\right\rangle&= \left[ \frac{|\hat{T}||\hat{v}|} {\displaystyle\int_0^\infty 2\bar{u}\hat{E}\,dy} \right]_{\mathrm{PSub}} - \left[ \frac{|\hat{T}||\hat{v}|} {\displaystyle\int_0^\infty 2\bar{u}\hat{E}\,dy} \right]_{\mathrm{RW}}.
\end{align}
For the 2-D first mode, shown in Fig.~\ref{diff_Tv_FM2D}, the PSub produces regions of both increased and decreased normalized amplitude product. Near the wall-normal location of the maximum mean temperature-gradient magnitude, however, the product is predominantly reduced, particularly farther downstream. This reduction is more consistent for the 3-D first mode, extending downstream along the locus of maximum temperature-gradient magnitude. For the second mode, shown in Fig.~\ref{diff_Tv_SM}, the normalized amplitude product generally increases below the critical layer but decreases substantially in its immediate vicinity. The integrated cosine factors are shown in the right column of Fig.~\ref{diffTv}, with the rigid-wall and PSub-controlled cases plotted in black and red, respectively. This quantity is defined as
\begin{equation}
\mathcal{I}_{\hat{T},\hat{v}}
=
\int_0^\delta
\cos\left(\Delta\phi_{\hat{T},\hat{v}}\right)\,dy.
\end{equation}
It summarizes the balance of positive and negative phase factors across the boundary layer. As an unweighted integral, it provides a qualitative indicator of the phase changes induced by the PSub. Determining the corresponding contribution to disturbance-energy production additionally requires the amplitude product and the base-flow weighting in Eq. (\ref{eq:varphiEn}).

For all three disturbances, shown in Figs.~\ref{intPhase_Tv_2DFM}, \ref{intPhase_Tv_3DFM}, and \ref{intPhase_Tv_SM}, the PSub shifts the integrated cosine factor toward more positive values relative to the rigid-wall case. Meanwhile, the normalized disturbance-product amplitude decreases near regions of strong mean temperature gradient. Together, these observations suggest an important role for amplitude redistribution in the observed reduction in entropy-related production, although the relative contributions of amplitude and phase changes require evaluation of the fully weighted production term. For the second mode, the prescribed PSub response can also promote amplification. As shown in Fig.~\ref{intPhase_Tv_SM}, the amplifying PSub produces positive values of the integrated cosine factor over approximately $x\in[0.55,0.70]~\mathrm{m}$, whereas the corresponding values for the rigid-wall and attenuating-PSub cases remain negative. This comparison highlights the sensitivity of the disturbance response to the prescribed PSub phase and the accompanying changes in temperature--velocity correlations. Their contribution to the increased production depends on their spatial overlap with the disturbance amplitudes and the mean temperature gradient.
\begin{figure}[H]
\begin{center}
\subfigure[]{
\centering 
\includegraphics[width=0.47\linewidth]{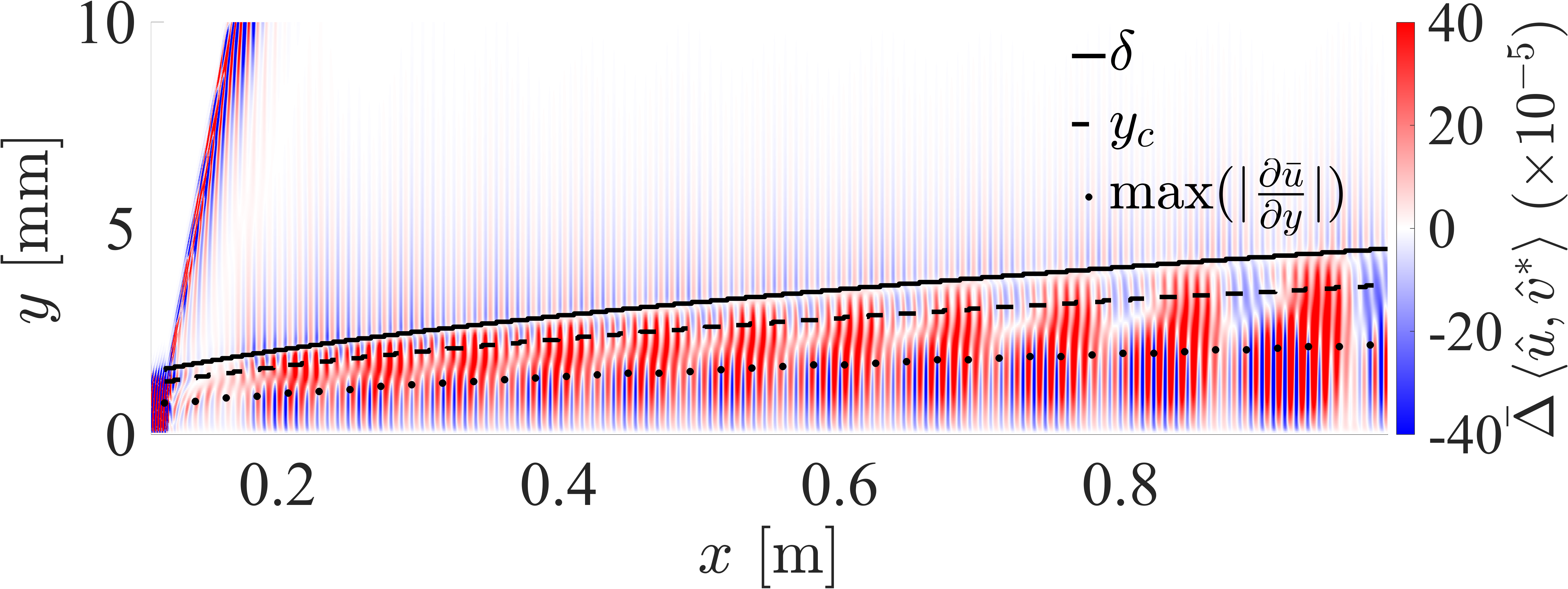}
\label{diff_uv_FM2D}
} 
\subfigure[]{
\centering
\includegraphics[width=.47\linewidth]{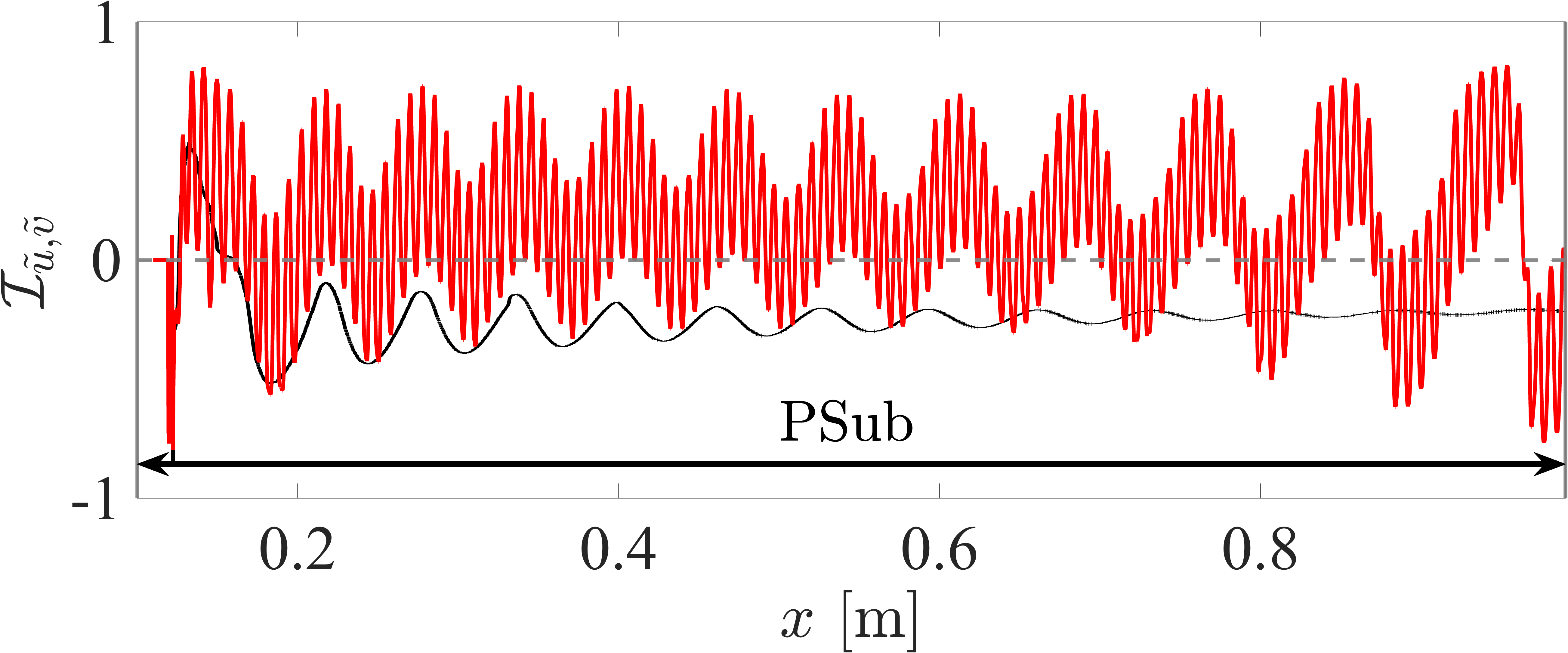}
\label{intPhase_uv_2DFM}
}
\vspace{-0.2cm}
\subfigure[]{
\centering 
\includegraphics[width=0.47\linewidth]{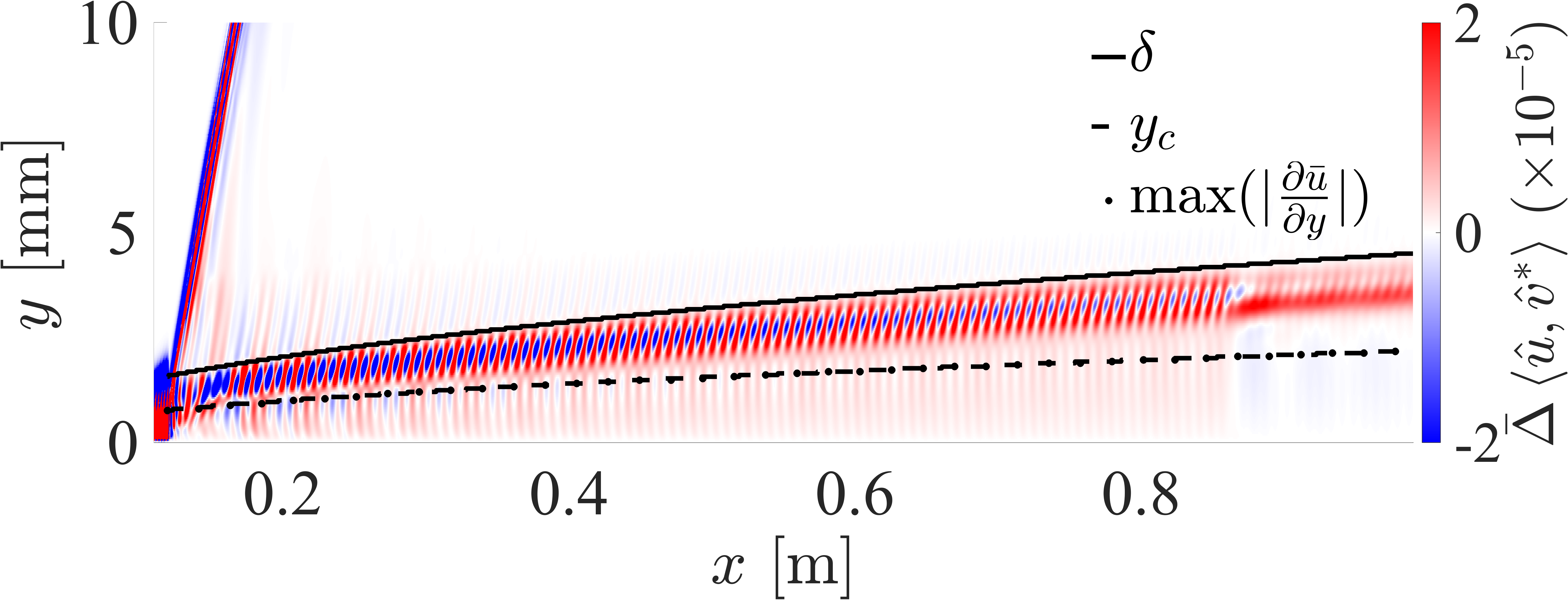}
\label{diff_uv_FM3D}
} 
\subfigure[]{
\centering 
\includegraphics[width=0.47\linewidth]{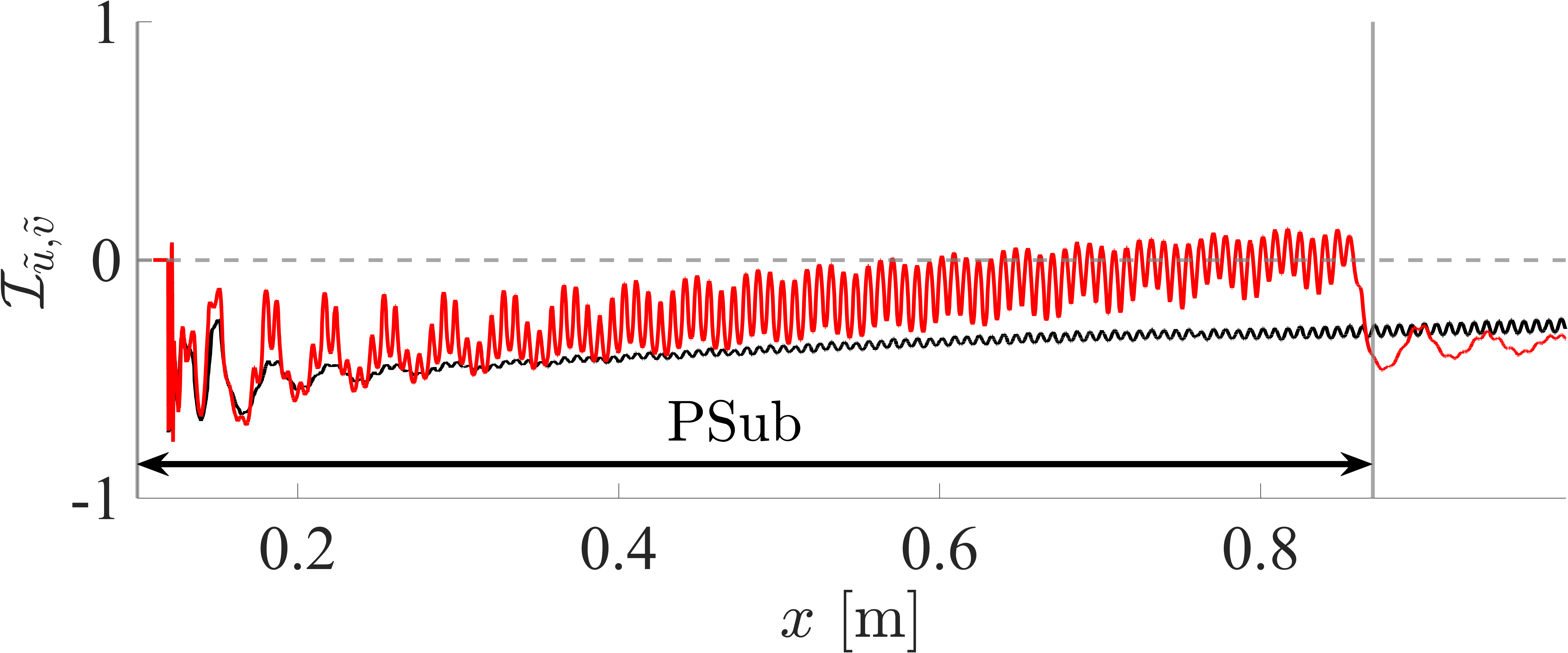}
\label{intPhase_uv_3DFM}
} 
\subfigure[]{
\centering
\includegraphics[width=.47\linewidth]{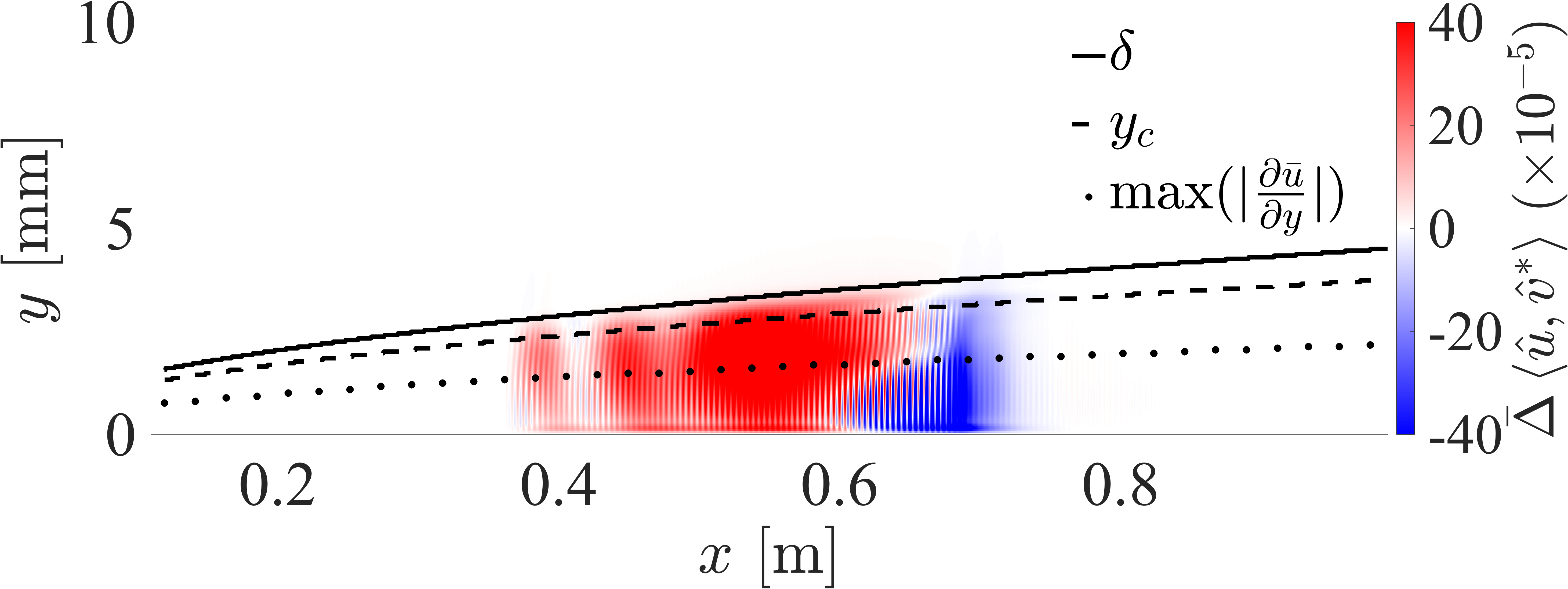}
\label{diff_uv_SM}
}
\vspace{-0.2cm}
\subfigure[]{
\centering 
\includegraphics[width=0.47\linewidth]{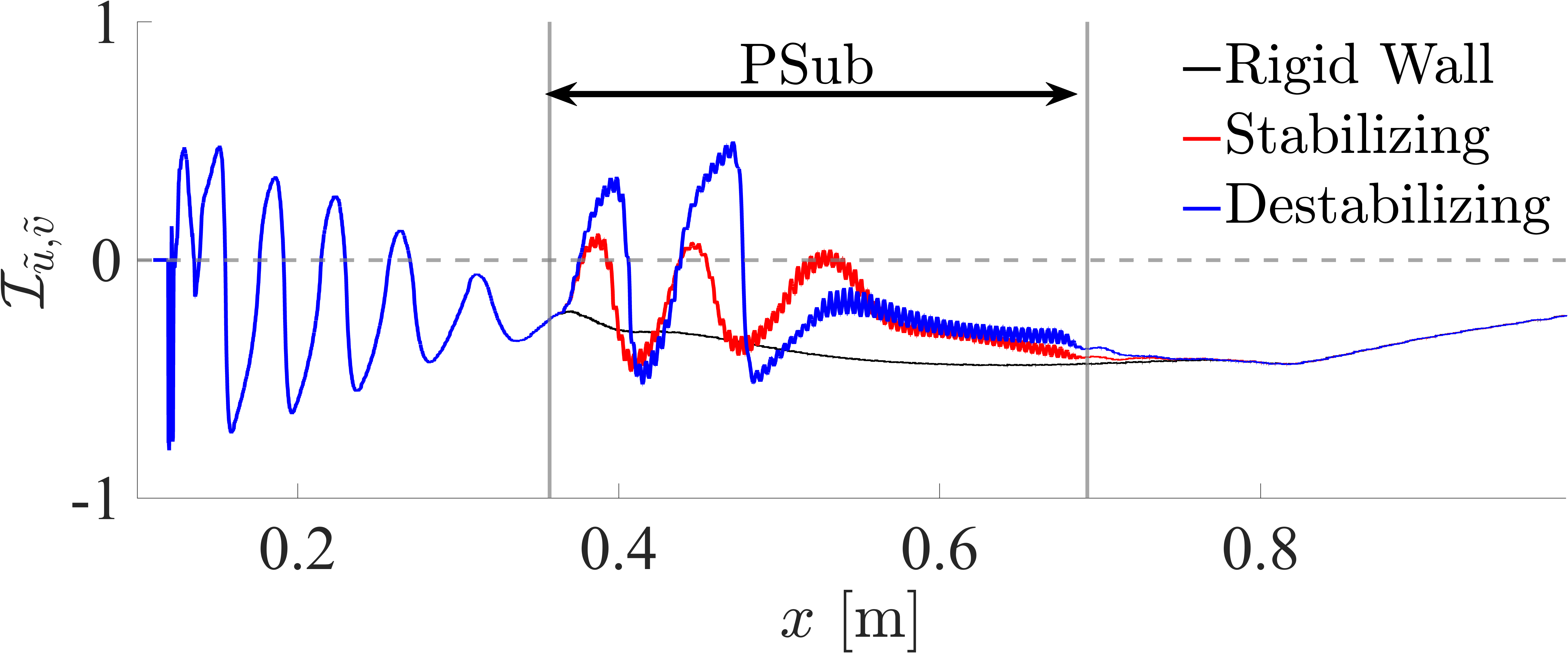}
\label{intPhase_uv_SM}
} 
\end{center}
\caption{Amplitude and phase analysis of the 2-D first mode (a, b), 3-D first mode (c, d), and 2-D second mode (e, f). Left column: difference in the normalized amplitude product $|\hat{u}||\hat{v}|$ between the PSub-controlled and rigid-wall cases (PSub minus rigid wall). Curves indicate the boundary-layer edge, the critical layer, and the wall-normal location of the maximum mean-shear magnitude, $|\partial\bar{u}/\partial y|$. Right column: comparison of the wall-normal integrals $\int_0^\delta \cos(\Delta\phi_{\hat{u},\hat{v}})\,dy$ for the PSub-controlled and rigid-wall cases. The PSub extent is omitted from the left column for clarity.}
\label{diffuv}
\end{figure}

\indent Next, we examine the Reynolds-stress production term in Eq.~\ref{eq:varphiRS} using the same decomposition. To compare the disturbance-product amplitudes between the PSub and rigid-wall cases, the normalized difference is defined as
\begin{align}
\bar{\Delta} \left\langle \hat{u},\hat{v}^{*}\right\rangle &= \left[ \frac{ \left|\left\langle \hat{u},\hat{v}^{*}\right\rangle\right| }{\displaystyle \int_0^\infty 2\bar{u}\hat{E}\,dy} \right]_{\mathrm{PSub}} - \left[ \frac{ \left|\left\langle \hat{u},\hat{v}^{*}\right\rangle\right| }{ \displaystyle \int_0^\infty 2\bar{u}\hat{E}\,dy } \right]_{\mathrm{RW}}.
\end{align}
\noindent
For the present base flow, the mean wall-normal velocity gradient satisfies $\partial\bar{u}/\partial y>0$, which leads to the opposite sign dependence from that of the entropy-production contribution considered above. Specifically, whenc$\cos\left(\Delta\phi_{\hat{u},\hat{v}}\right)>0$, the contribution $\varphi_{\mathrm{RS},2}<0$, thereby reducing Reynolds-stress production. Conversely, when $\cos\left(\Delta\phi_{\hat{u},\hat{v}}\right)<0$, $\varphi_{\mathrm{RS},2}>0$, corresponding to enhanced Reynolds-stress production.

\indent The differences between the rigid-wall and PSub disturbance-product amplitudes are shown in the left column of Fig.~\ref{diffuv} for the three disturbances. The boundary-layer edge, critical layer, and wall-normal location of $\max\left(\left|\partial\bar{u}/\partial y\right|\right)$ are included for reference. In all three cases, the PSub predominantly increases the magnitude of $\left\langle\hat{u},\hat{v}^{*}\right\rangle$ relative to the rigid-wall solution. For the two-dimensional first mode, shown in Fig.~\ref{diff_uv_FM2D}, narrow regions of both reduced and enhanced disturbance-product amplitude occur near the locus of $\max\left(\left|\partial\bar{u}/\partial y\right|\right)$. The three-dimensional first mode, shown in Fig.~\ref{diff_uv_FM3D}, likewise exhibits an overall increase in amplitude, with a narrow region of reduction immediately below the boundary-layer edge. A similar trend is observed for the second mode in Fig.~\ref{diff_uv_SM}, although a localized region of reduced amplitude appears immediately downstream of the PSub termination near $x=0.69~\mathrm{m}$.

\indent The phase contribution associated with $\left\langle\hat{u},\hat{v}^{*}\right\rangle$ is shown in the right column of Fig.~\ref{diffuv}. To quantify the net phase relationship across the boundary layer, the cosine of the phase difference is integrated according to
\begin{align}
\mathcal{I}_{\hat{u},\hat{v}}(x)= \int_0^{\delta(x)}\cos\left(\Delta\phi_{\hat{u},\hat{v}}\right)\,dy.
\end{align}
\noindent
For all three disturbances, the PSub shifts
$\mathcal{I}_{\hat{u},\hat{v}}$
toward more positive values relative to the rigid-wall case. Given the sign convention in Eq.~\ref{eq:varphiRS} and the positive mean velocity gradient, this shift acts to reduce Reynolds-stress production. Thus, although the PSub generally increases the amplitude of the velocity disturbance product, the accompanying phase modification acts in the stabilizing direction and can offset this amplitude increase. For the destabilizing second-mode case shown in Fig.~\ref{intPhase_uv_SM}, the integrated cosine term is likewise shifted toward more positive values, indicating that the Reynolds-stress phase contribution remains locally stabilizing. This favorable contribution is nevertheless insufficient to stabilize the disturbance, as it is outweighed by the destabilizing changes associated with the $\cos\left(\Delta\phi_{\hat{T},\hat{v}}\right)$ contribution to the entropy-production term.

\subsection{Energetics of PSub Stabilization}
\label{psubEnergetics}

\indent
In this section, the energy-budget decomposition introduced in \S\ref{EBA} is applied to the three stabilizing PSub configurations. The flux contributions are generally negligible and, aside from comparisons involving the total flux term, $\mathcal{F}_{\mathrm{tot}}$, are not discussed further. This result is noteworthy because the PSub directly manipulates the phase relationship between the wall-pressure disturbance and the wall-normal surface velocity, which might suggest an important role for the pressure-work flux term, $\mathcal{F}_{\mathrm{PW}}$. The budget analysis shows, however, that $\mathcal{F}_{\mathrm{PW}}$ remains small and does not play an in important role for either stabilization or destabilization of the disturbances. Thus, the effectiveness of the PSub is not governed simply by whether the wall-pressure and wall-normal-velocity fluctuations are locally in or out of phase. Instead, stabilization arises through the manner in which the imposed wall response modifies the disturbance field within the boundary layer and, consequently, the production and dissipation mechanisms associated with the instability.

\begin{figure}[]
\begin{center}
\vspace{-0.2cm}
\subfigure[Total terms]
{
\hspace{-0.15cm}
\includegraphics[width=0.31\linewidth]{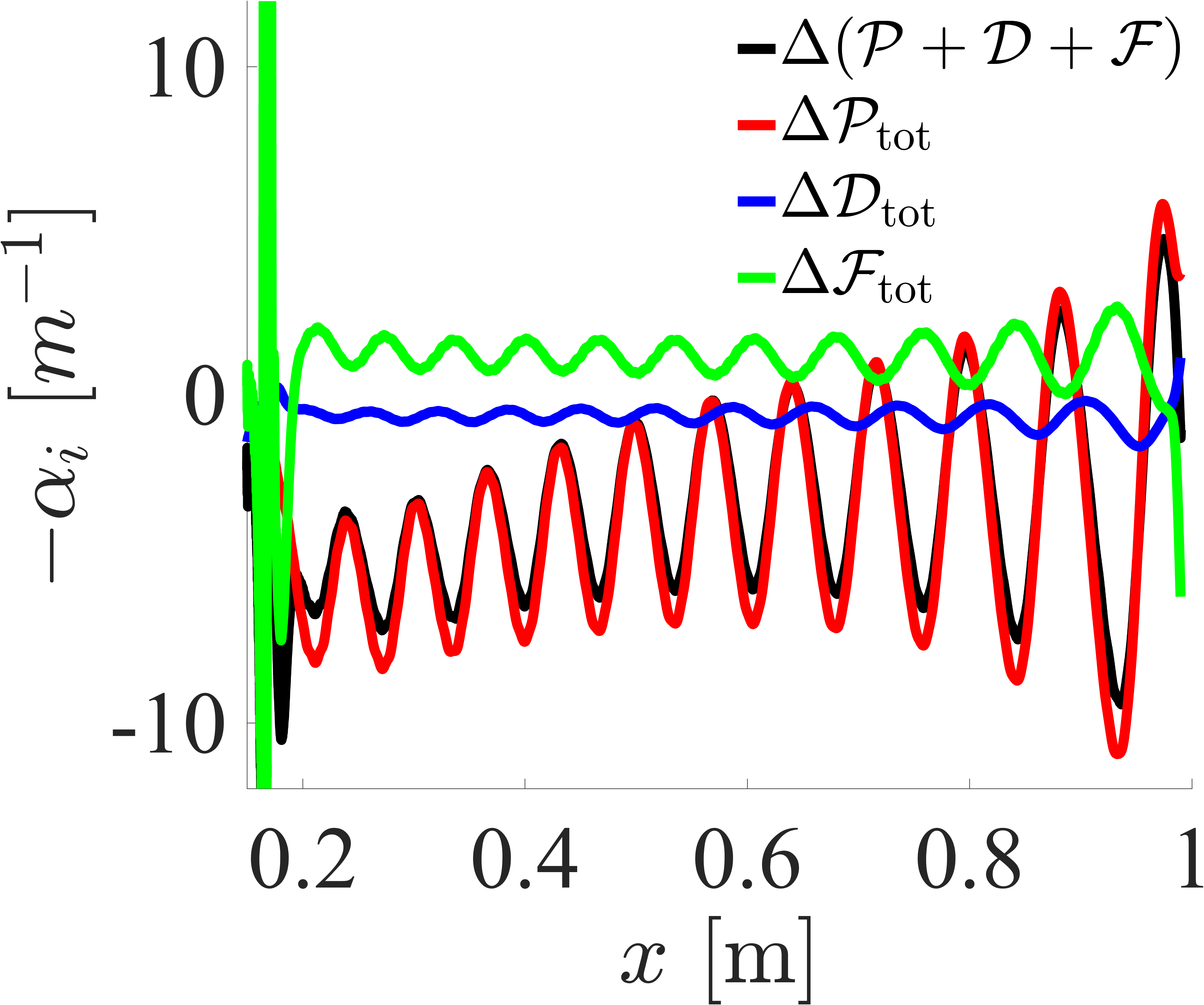}
\label{50kHzB0PDFT}
}
\subfigure[Production terms]{
\centering 
\includegraphics[width=0.31\linewidth]{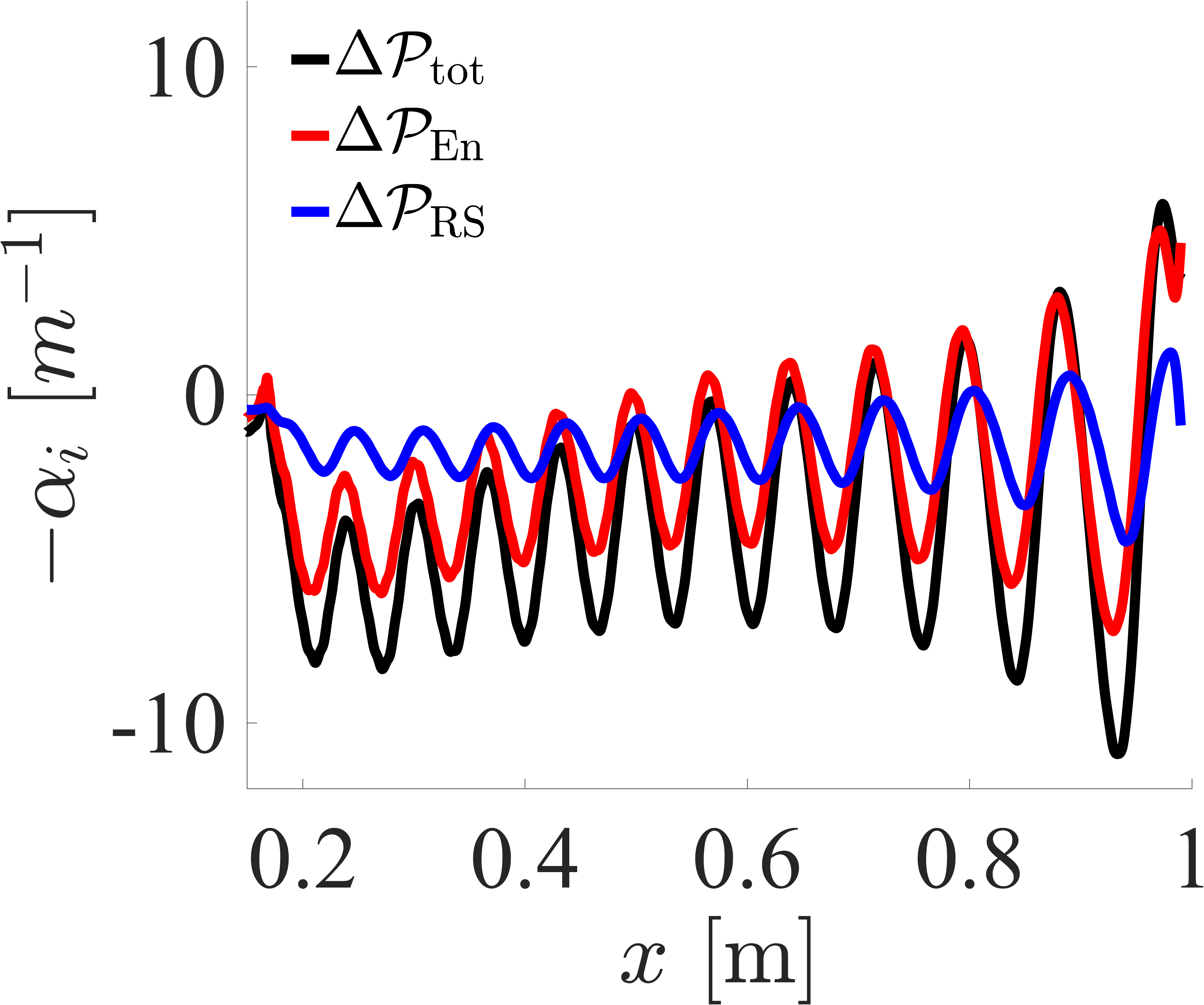}
\label{50kHzB0Prod}
} 
\subfigure[Dissipation terms]{
\centering
\includegraphics[width=.31\linewidth]{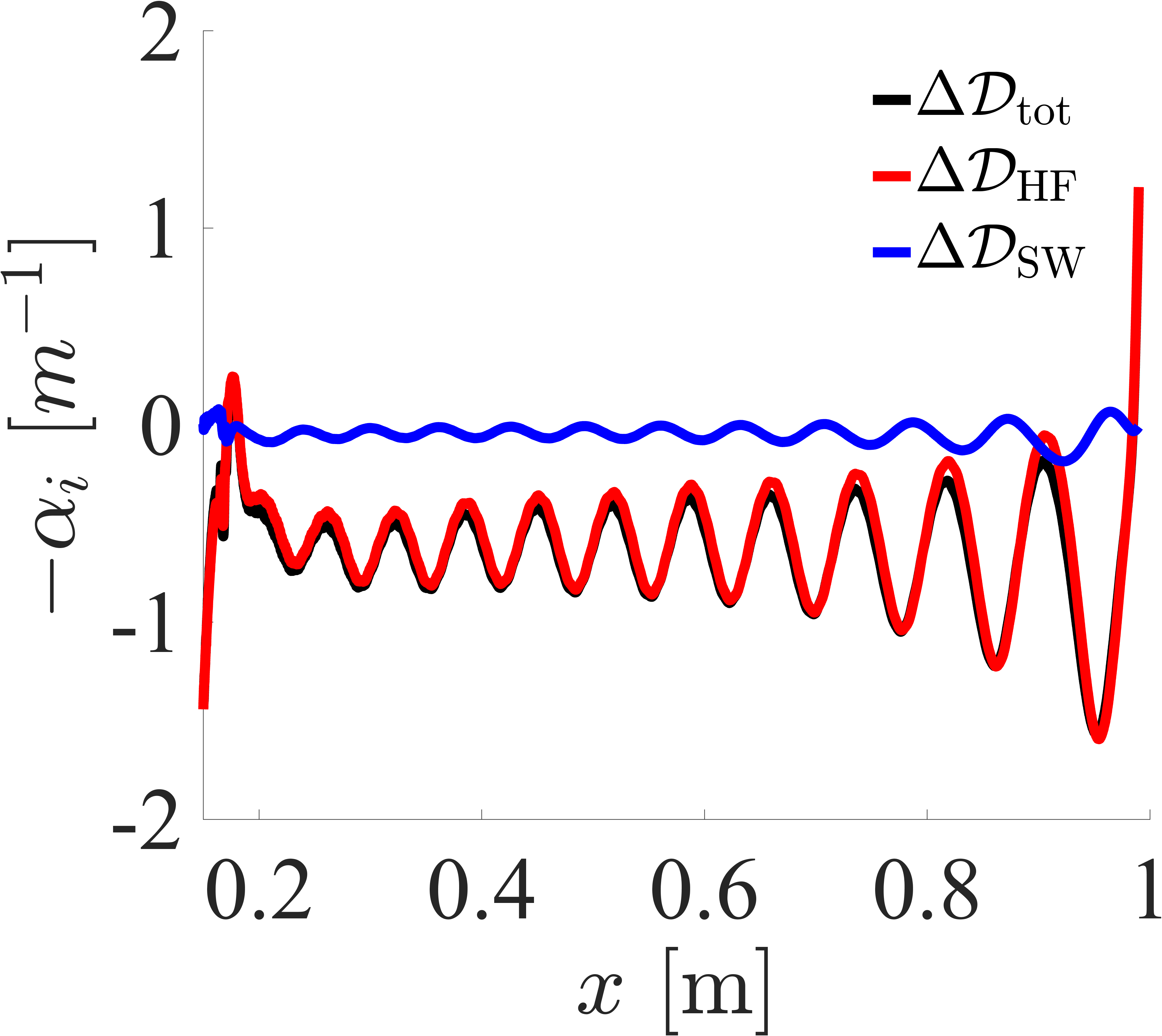}
\label{50kHzB0Dis}}
\subfigure[Total terms]
{
\hspace{-0.15cm}
\includegraphics[width=0.31\linewidth]{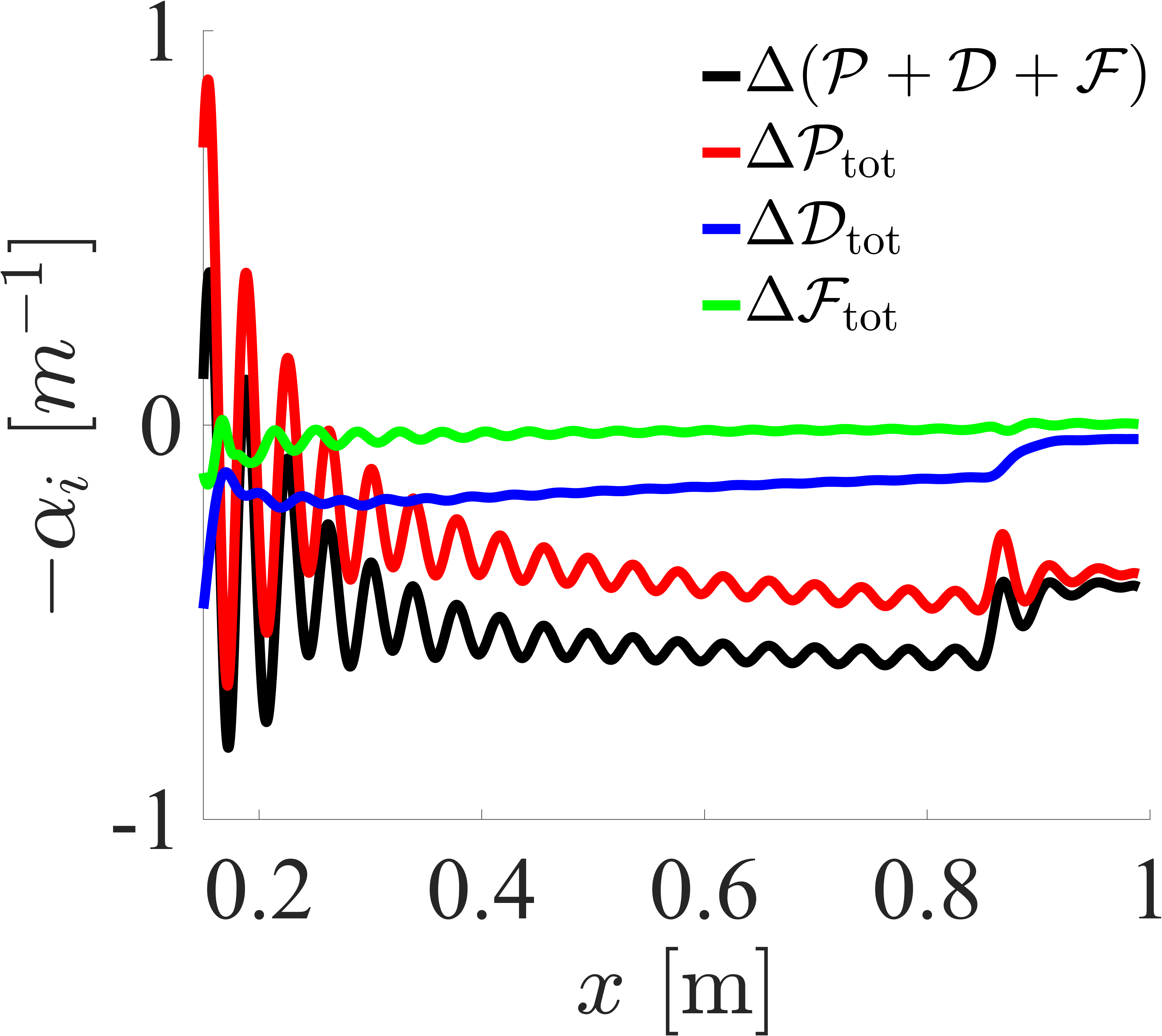}
\label{50kHzB538PDFT}
}
\subfigure[Production terms]{
\centering 
\includegraphics[width=0.31\linewidth]{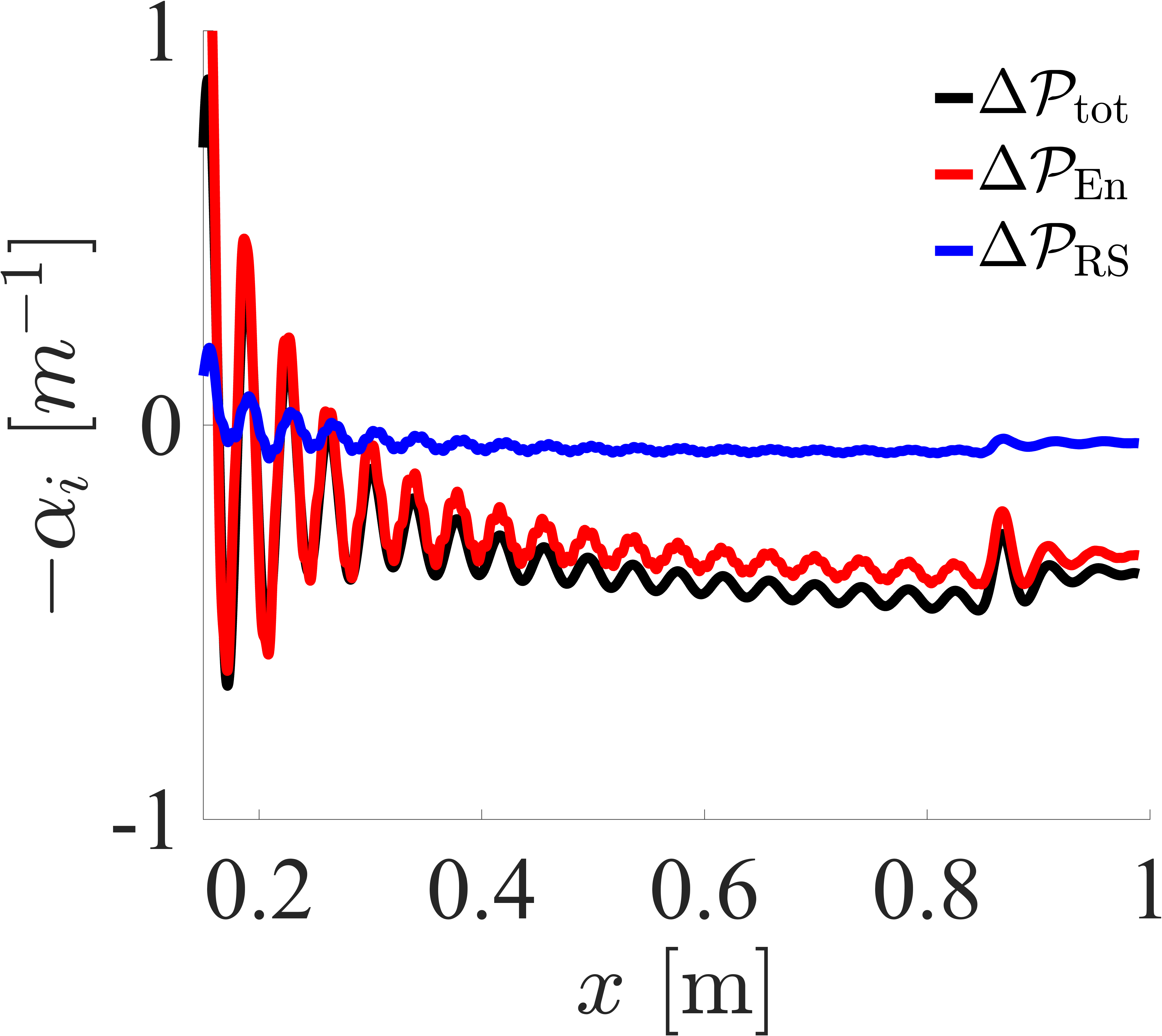}
\label{50kHzB538Prod}
} 
\subfigure[Dissipation terms]{
\centering
\includegraphics[width=.31\linewidth]{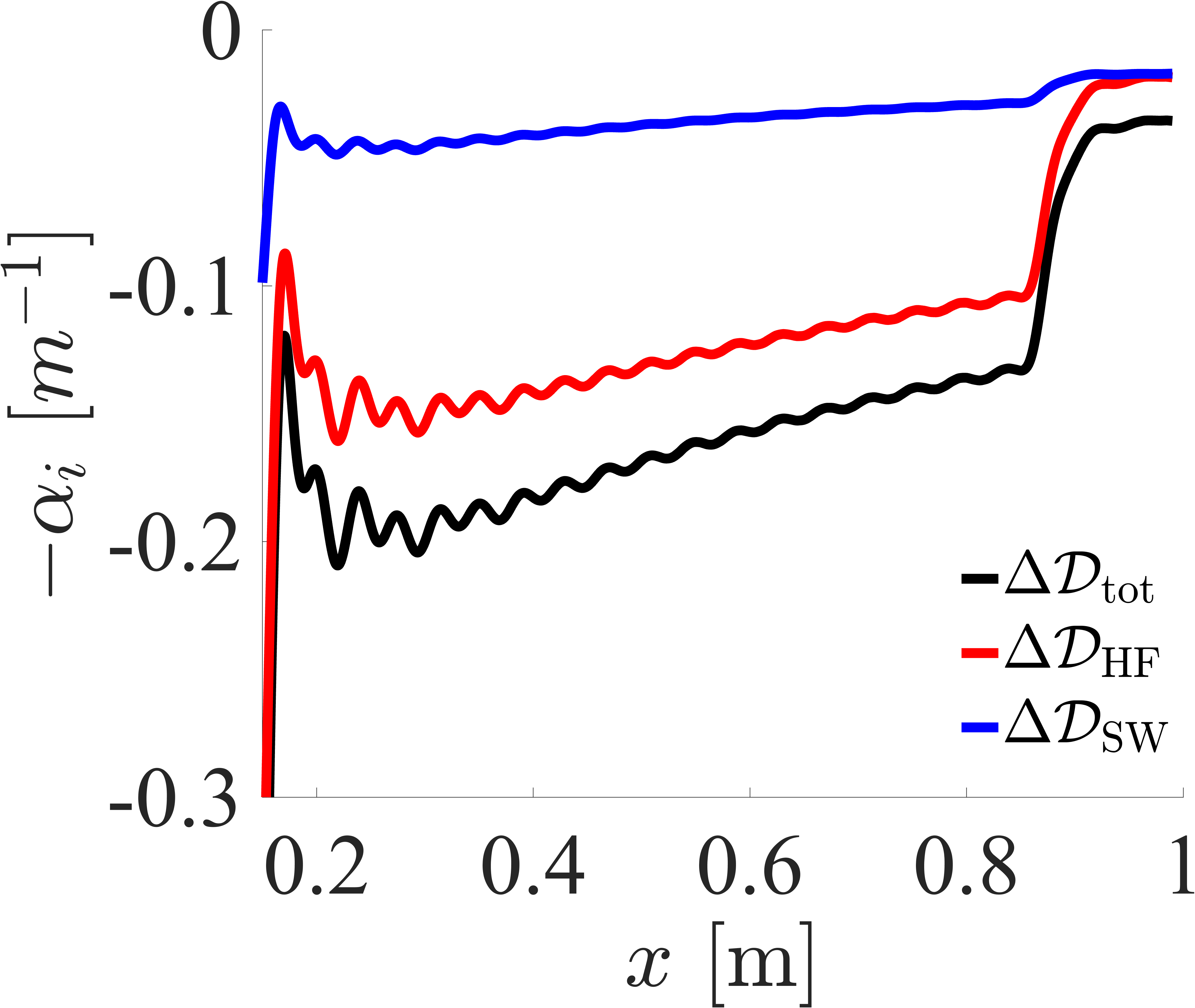}
\label{50kHzB538Dis}}
\subfigure[Total terms]
{
\hspace{-0.15cm}
\includegraphics[width=0.31\linewidth]{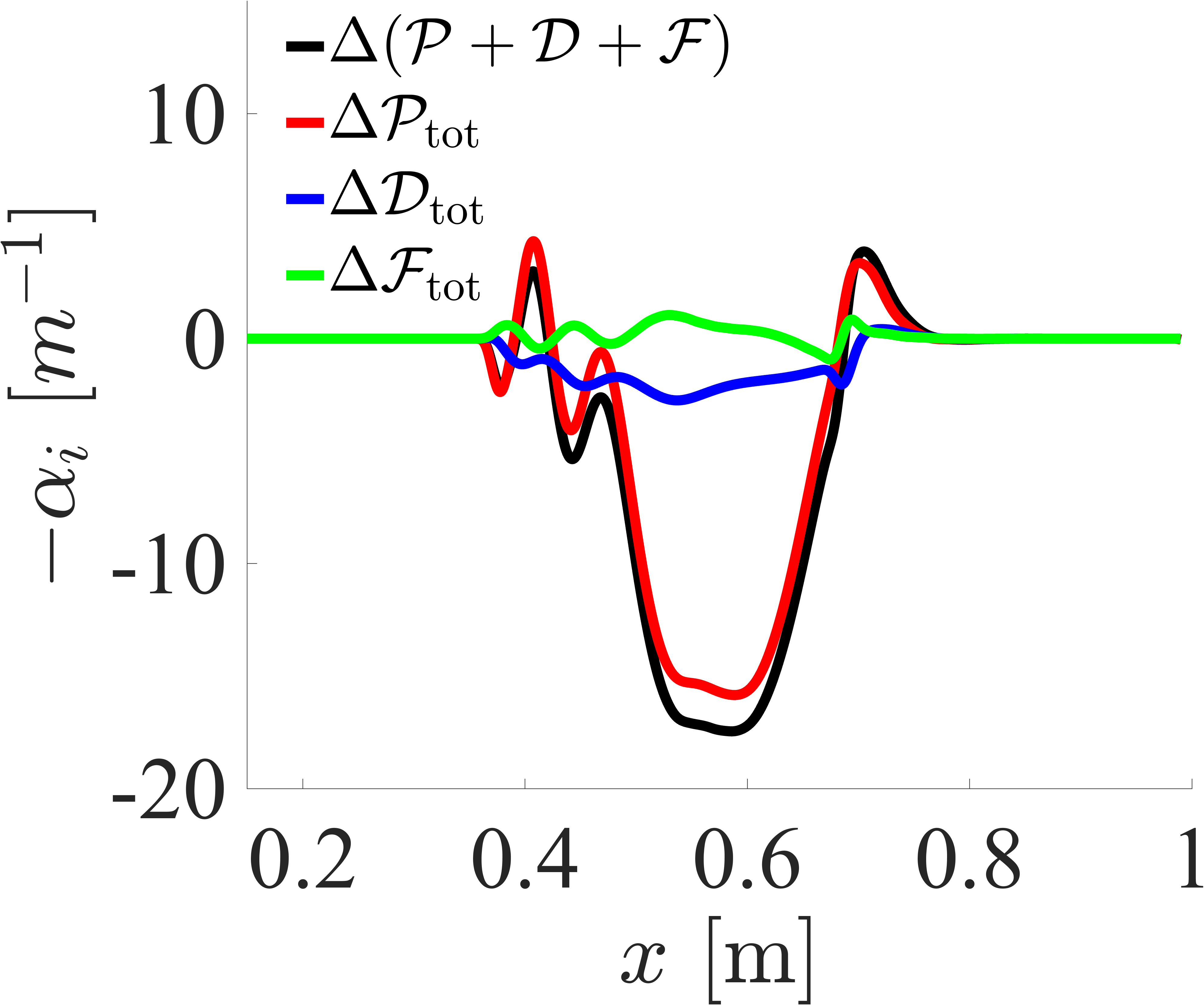}
\label{100kHzPDFT}
}
\subfigure[Production terms]{
\centering 
\includegraphics[width=0.31\linewidth]{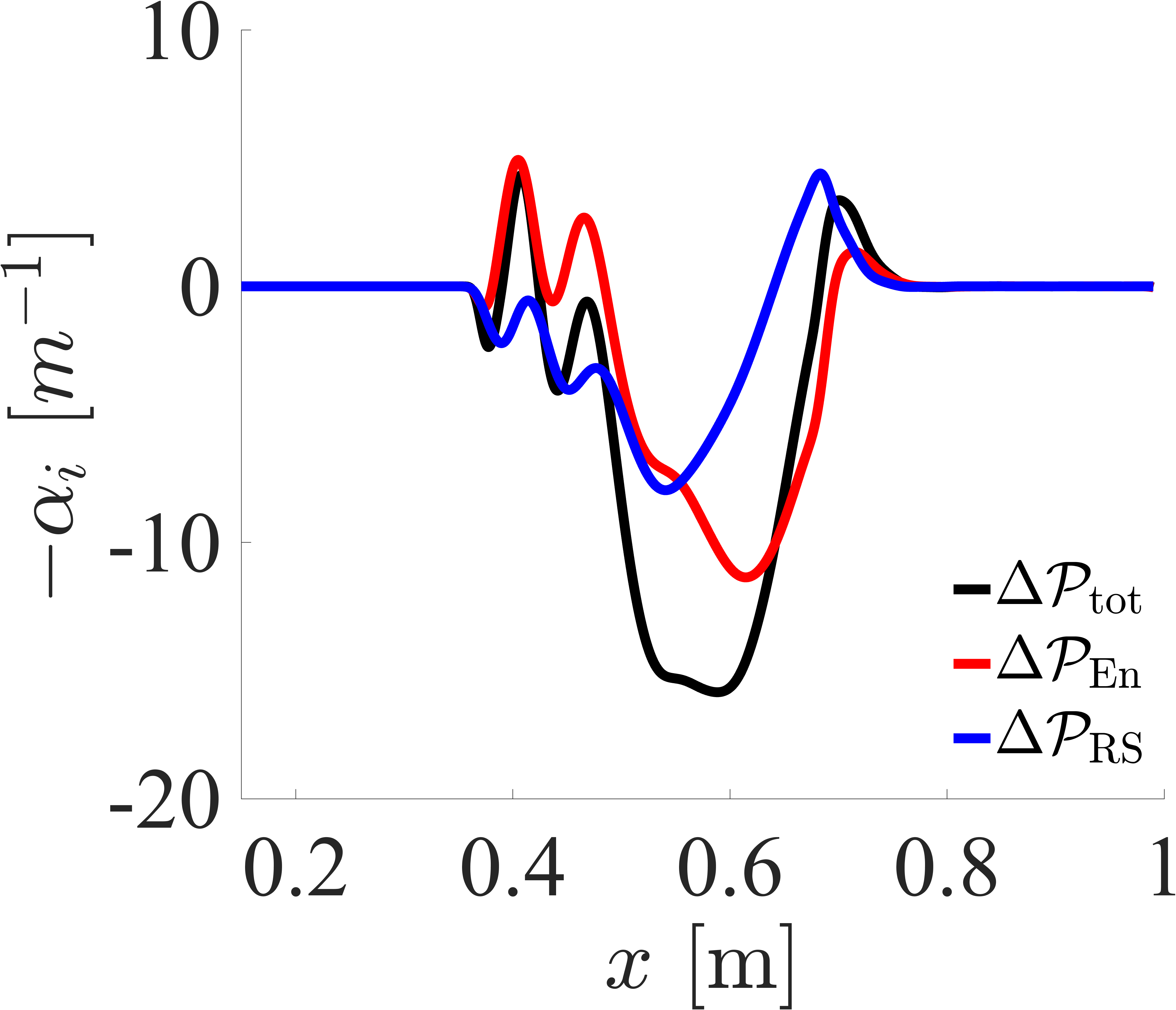}
\label{100kHzProd}
} 
\subfigure[Dissipation terms]{
\centering
\includegraphics[width=.31\linewidth]{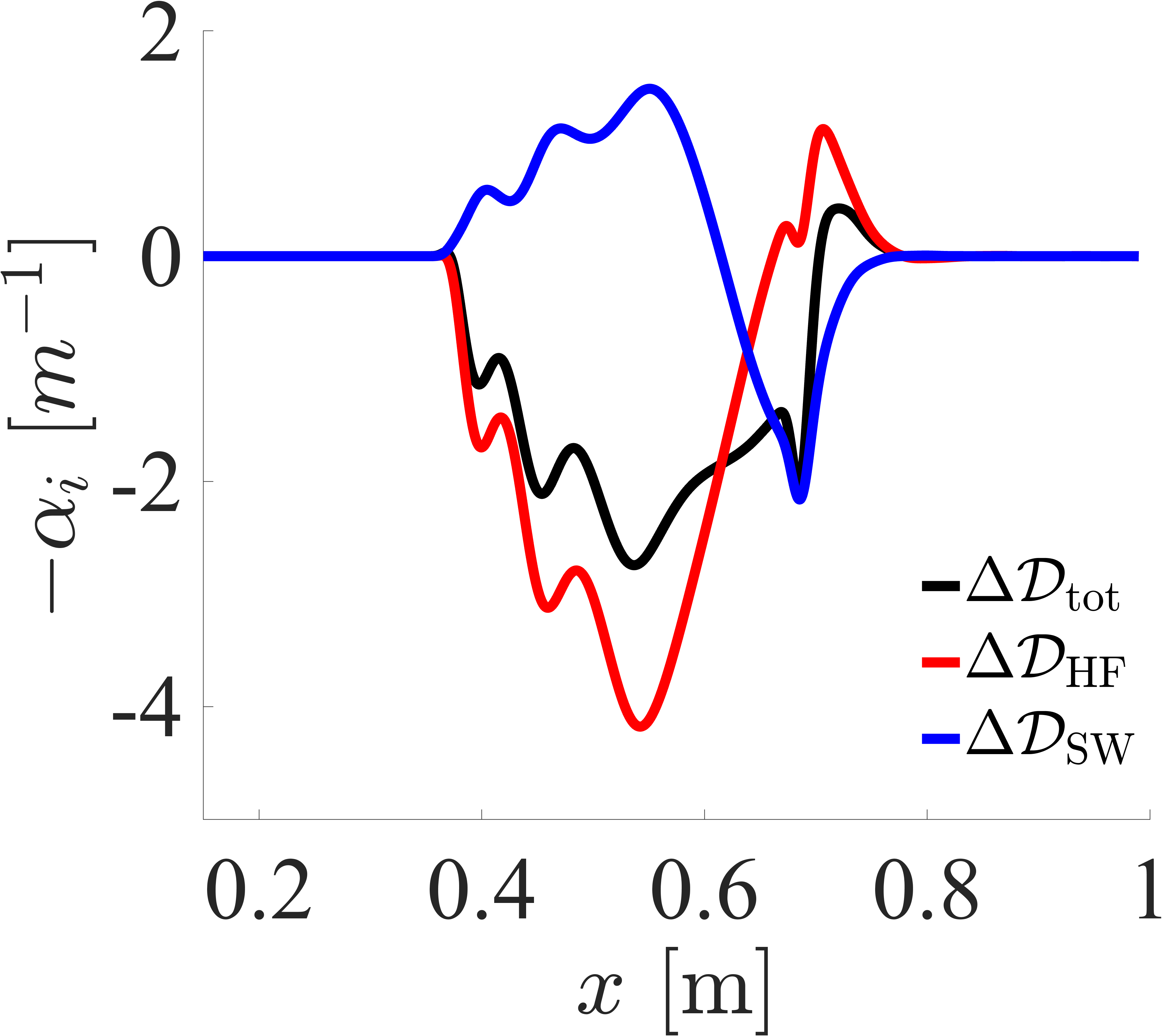}
\label{100kHzDis}}
\end{center}
\caption{Budget differences for the three disturbances considered. (Top row) Two-dimensional $50~\mathrm{kHz}$ first-mode disturbance over a PSub with $|H_{\dot{y}}|=2.5$ and $\Delta\phi_{p^{\prime}v^{\prime}}=61^\circ$. (Middle row) Three-dimensional $50~\mathrm{kHz}$ first-mode disturbance over a PSub with $|H_{\dot{y}}|=2.5$ and $\Delta\phi_{p^{\prime}v^{\prime}}=52^\circ$. (Bottom row) Two-dimensional $100~\mathrm{kHz}$ second-mode disturbance over a PSub with $|H_{\dot{y}}|=2.5$ and $\Delta\phi_{p^{\prime}v^{\prime}}=295^\circ$.}
\label{energyBudgetDifferences}
\end{figure}

As in the rigid-wall cases, the dominant contributions to disturbance-energy production arise from the Reynolds-stress and entropy terms, while dissipation is governed primarily by the shear-work and heat-flux contributions. A comparison of the total streamwise budget terms is shown in Fig.~\ref{energyBudgetDifferences} for the two-dimensional first mode (top row), three-dimensional first mode (middle row), and second mode (bottom row). For both first-mode disturbances, the PSub reduces the total production while producing a modest increase in the magnitude of the total dissipation, i.e., shifting the dissipation contribution toward more negative values. The three-dimensional first mode exhibits the smaller overall change of the two first-mode cases; nevertheless, reduced production and enhanced dissipation persist over the streamwise extent of the PSub. These results indicate that first-mode stabilization arises from a combination of suppressed disturbance-energy production and increased dissipation, with the reduction in production providing the more substantial contribution.

The total production, dissipation, flux, and summed budget terms for the second-mode disturbance are shown in Fig.~\ref{100kHzPDFT}. The corresponding dominant production and dissipation contributions are shown in Figs.~\ref{100kHzProd} and \ref{100kHzDis}, respectively. The PSub increases the magnitude of the total dissipation, primarily through a more negative heat-flux contribution, $\mathcal{D}_{\mathrm{HF}}$, while producing an even more pronounced reduction in the dominant production terms. To quantify the PSub-induced changes in the individual budget contributions, the difference between the controlled and rigid-wall cases is defined as
\begin{align}
    \Delta \mathcal{T}
    =
    \mathcal{T}_{\mathrm{PSub}}
    -
    \mathcal{T}_{\mathrm{RW}}.
\end{align}
With this convention, $\Delta\mathcal{T}<0$ indicates that the corresponding PSub contribution is shifted toward more negative values relative to the rigid-wall case. For the dissipation terms, which are themselves negative, $\Delta\mathcal{D}<0$ therefore corresponds to enhanced dissipation, whereas $\Delta\mathcal{D}>0$ indicates reduced dissipation. For the production terms, $\Delta\mathcal{P}<0$ corresponds directly to reduced disturbance-energy production.

The resulting differences in the production terms for the two-dimensional and three-dimensional first modes are shown in Figs.~\ref{50kHzB0Prod} and \ref{50kHzB538Prod}, respectively. In both cases, the Reynolds-stress production term is only weakly modified by the PSub, whereas the entropy-production term exhibits a more substantial reduction. This behavior is consistent with the preceding phase analysis and further indicates that changes in the coupling between the velocity and thermodynamic disturbance quantities play an important role in suppressing disturbance-energy production. The corresponding differences in the dissipation terms are shown in Figs.~\ref{50kHzB0Dis} and \ref{50kHzB538Dis}, where the heat-flux contribution, $\mathcal{D}_{\mathrm{HF}}$, exhibits the strongest response to the PSub.

\begin{figure}[]
\begin{center}
\vspace{-0.2cm}
\subfigure[]{
\centering 
\includegraphics[width=0.31\linewidth]{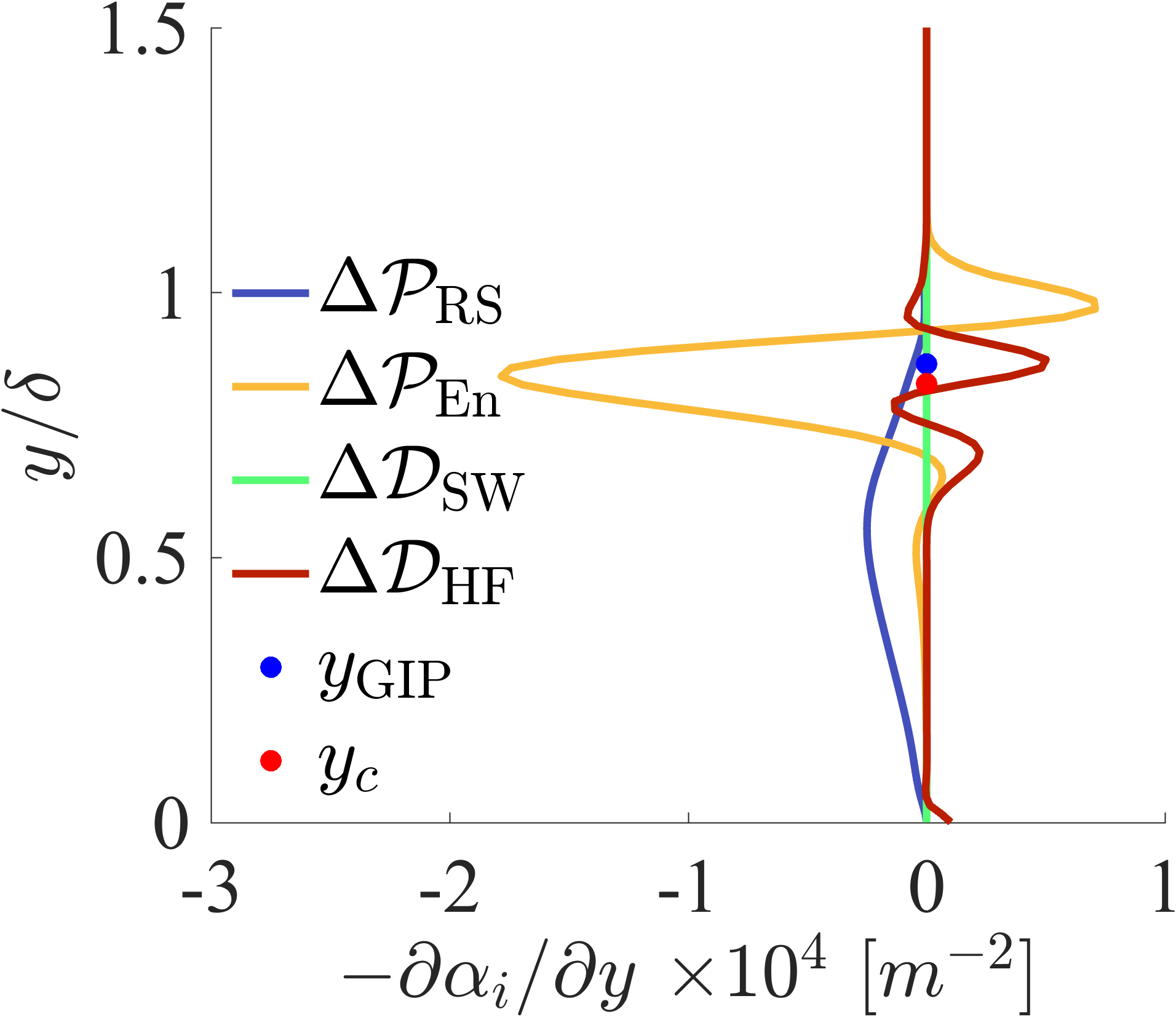}
\label{diff50kHzb0}
} 
\subfigure[]{
\centering
\includegraphics[width=.31\linewidth]{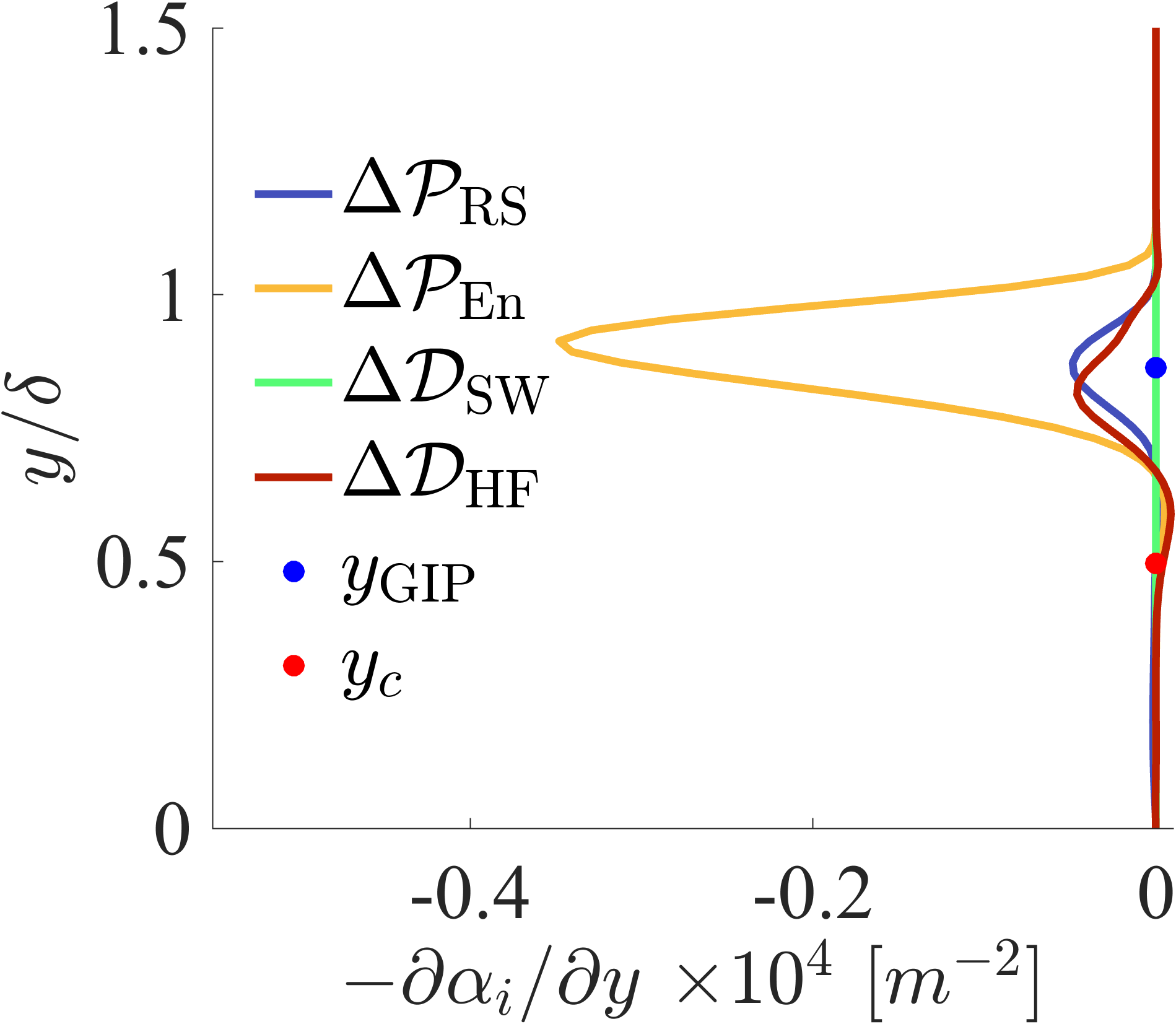}
\label{diff50kHzb538}
}
\subfigure[]
{
\hspace{-0.15cm}
\includegraphics[width=0.31\linewidth]{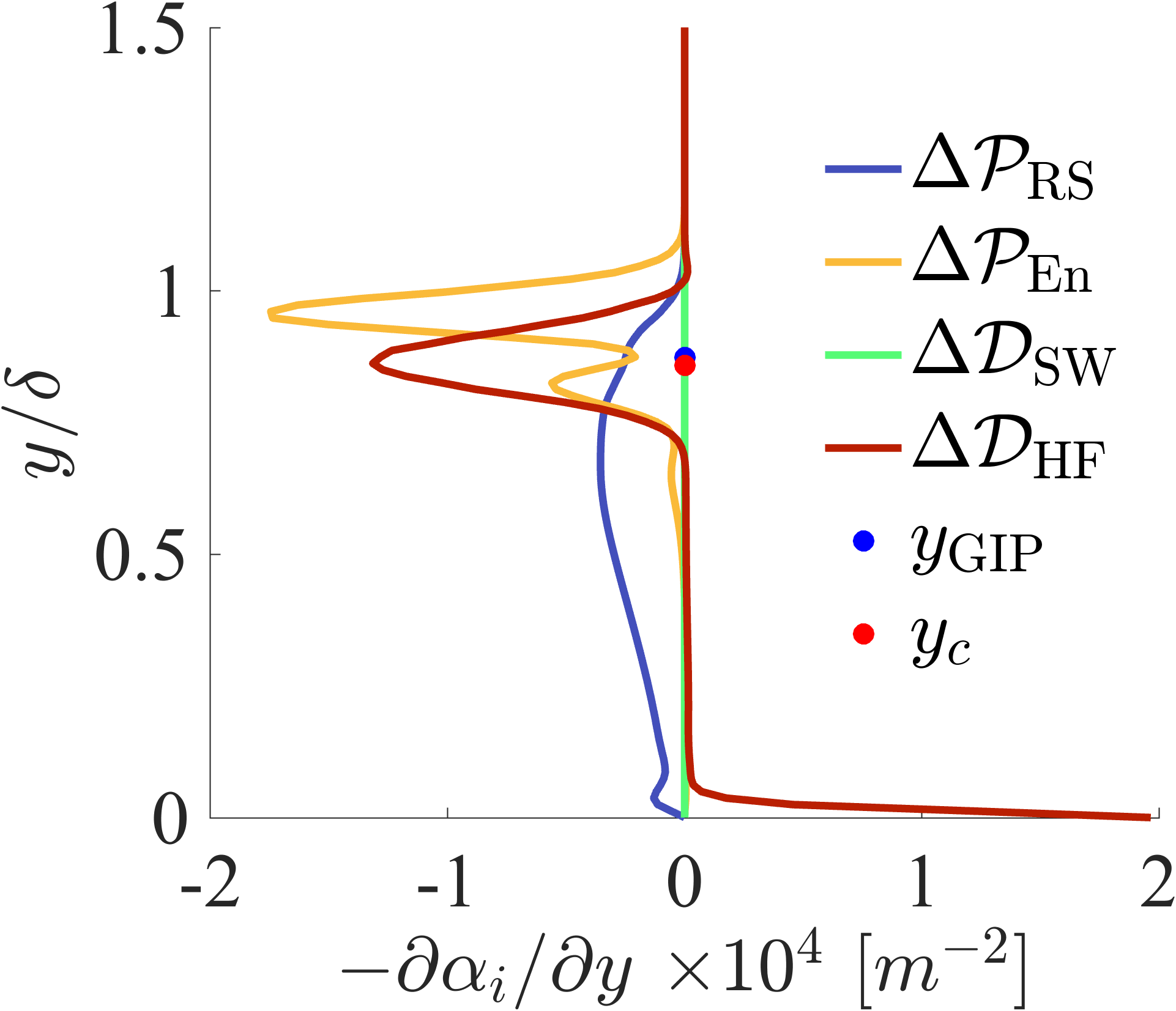}
\label{diff100kHz}
}
\end{center}
\caption{Left to right: difference in wall-normal production and dissipation quantities for  50 kHz $\beta=0$ (a), 50 kHz $\beta=\beta_{\mathrm{max}(N)}$ (b), and 100 kHz (c) disturbances.}
\label{diffProdDisPSub}
\end{figure}

The differences in the second-mode budget terms are shown in Figs.~\ref{100kHzPDFT}, \ref{100kHzProd}, and \ref{100kHzDis}. Among the three disturbances considered, the PSub produces the strongest overall modification of the second mode, characterized by both enhanced dissipation and a substantial reduction in total production. Near the leading edge of the PSub, both the Reynolds-stress and entropy-production terms are reduced relative to the rigid-wall case. Farther downstream, $\mathcal{P}_{\mathrm{RS}}$ increases progressively toward the trailing edge of the PSub. Beyond this location, however, $\mathcal{P}_{\mathrm{En}}$ continues to decrease, thereby sustaining the reduction in total production. The shear-work dissipation term exhibits the opposite trend: its magnitude is initially reduced near the leading edge and increases only farther downstream, near the same streamwise location at which $\mathcal{P}_{\mathrm{RS}}$ changes behavior. The heat-flux dissipation term is also strongly modified over much of the controlled region. Differences in the wall-normal production and dissipation profiles are shown in Fig.~\ref{diffProdDisPSub}, with the profiles extracted at the same streamwise locations used in Fig.~\ref{diffProdDis}. For the two-dimensional first mode, shown in Fig.~\ref{diff50kHzb0}, the PSub produces a substantial reduction in $\mathcal{P}_{\mathrm{En}}$ near the boundary-layer edge, followed by a narrow region in which the PSub contribution exceeds that of the rigid-wall case. The Reynolds-stress production term, $\mathcal{P}_{\mathrm{RS}}$, is reduced throughout most of the boundary layer. The heat-flux dissipation term, $\mathcal{D}_{\mathrm{HF}}$, is likewise modified by the PSub, with positive differences near the wall and the largest changes occurring in the vicinity of the critical layer, $y_c$. Given the definition $\Delta\mathcal{D}=\mathcal{D}_{\mathrm{PSub}}-\mathcal{D}_{\mathrm{RW}}$, these positive differences indicate locally reduced dissipation, whereas negative differences correspond to enhanced dissipation. The shear-work dissipation term, $\mathcal{D}_{\mathrm{SW}}$, remains largely unaffected.

For the three-dimensional first mode, shown in Fig.~\ref{diff50kHzb538}, the PSub has only a weak influence on the budget terms below approximately $y/\delta=0.5$. Immediately above this location, a narrow region is observed in which the PSub production exceeds that of the rigid-wall case. Farther from the wall, however, $\mathcal{P}_{\mathrm{En}}$ is substantially reduced, accompanied by a more modest reduction in $\mathcal{P}_{\mathrm{RS}}$. The heat-flux dissipation term, $\mathcal{D}_{\mathrm{HF}}$, also exhibits a negative difference across the critical-layer region, corresponding to enhanced dissipation in the presence of the PSub. In contrast, the shear-work dissipation term, $\mathcal{D}_{\mathrm{SW}}$, remains largely unchanged. The corresponding difference profiles for the $100~\mathrm{kHz}$ second-mode disturbance are shown in Fig.~\ref{diff100kHz}. The heat-flux dissipation term exhibits a pronounced positive difference immediately adjacent to the wall, indicating that $\mathcal{D}_{\mathrm{HF}}$ is less negative for the PSub than for the rigid-wall case and that heat-flux dissipation is therefore locally reduced. Moving away from the wall toward the critical layer, the difference changes sign and becomes negative, indicating enhanced heat-flux dissipation relative to the rigid-wall case. Both production terms, $\mathcal{P}_{\mathrm{RS}}$ and $\mathcal{P}_{\mathrm{En}}$, are reduced throughout much of the boundary layer, while $\mathcal{D}_{\mathrm{SW}}$ remains comparatively insensitive to the PSub.

\section{Discussion}
\label{sec::discussion}

\noindent The present results extend the established frequency-dependent amplitude--phase framework for PSub control by demonstrating that the phase relationship between the surface response and the disturbance can be exploited as a continuous design variable, rather than being limited to in-phase and out-of-phase conditions. This added degree of freedom is particularly important because the effectiveness of a given amplitude--phase combination is strongly mode dependent. The three disturbances considered here---a two-dimensional $50~\mathrm{kHz}$ first mode, a three-dimensional $50~\mathrm{kHz}$ first mode, and a two-dimensional $100~\mathrm{kHz}$ second mode---respond distinctly to the same surface characteristics, indicating that no single amplitude--phase pair can be assumed to provide uniform stabilization across the instability spectrum. The LST and DNS results nevertheless show that PSub configurations can be selected to reduce the amplification of each disturbance in a spatially developing boundary layer. The second-mode wall-pressure amplitude is reduced by approximately one order of magnitude by the downstream end of the domain, while the two first-mode disturbances are each reduced by approximately $50\%$. These results are particularly significant for the first mode, whose stabilization through passive wall-based control strategies has not previously been demonstrated and has even been considered physically impossible without modification of the mean flow. More broadly, they demonstrate that successful PSub design requires matching the complex surface response to the specific instability mechanism being targeted.\\
\indent The PSub response is characterized by four primary design parameters: the streamwise start and end locations of the controlled region, the normalized response amplitude $|H_{\dot{y}}|$, and the phase response $\Delta\phi$ between the disturbance wall pressure, $\hat{p}_w$, and the wall-normal surface velocity, $\hat{v}_w$. In the present implementation, a PSub unit is applied at each computational grid point within the prescribed streamwise control domain. Increasing $|H_{\dot{y}}|$ generally strengthens the interaction between the surface and the disturbance. However, a larger response amplitude does not necessarily imply improved stabilization. The growth-rate maps show that sufficiently strong responses can become highly destabilizing when combined with an unfavorable phase. The specific choice of phase, within the full attainable phase range offered by the PSub design space, is a primary control parameter. This phase dependence is also strongly mode- and location-dependent. For the two-dimensional first mode, phase values attainable with SDOF PSubs can produce substantial amplification over portions of the domain, whereas phase values outside the SDOF-accessible range, but attainable through prescription designs, provide greater attenuation. The second mode exhibits a similarly strong sensitivity to phase. For the three-dimensional first mode, a phase that produces stabilization upstream may become destabilizing farther downstream as the local boundary-layer state evolves. Consequently, a PSub optimized at a single streamwise location cannot necessarily be expected to remain optimal throughout a spatially developing boundary layer. These behaviors suggest that effective broadband control will require transfer functions that account for the disturbance mechanism, its spectrum, and the streamwise evolution of the base flow.

\indent The eigenspectrum provides further insight into the destabilizing behavior associated with unfavorable PSub designs. For both the two-dimensional and three-dimensional first modes, the PSub destabilizes portions of the fast acoustic branch. At selected downstream locations, eigenvalues associated with this branch become more unstable than those of the slow acoustic branch, while the disturbance phase speed shifts toward that of the fast acoustic mode. These transitions coincide with regions of enhanced spatial amplification identified in the LST growth-rate maps. The PSub therefore appears capable of modifying not only the growth rate of an existing instability, but also the dominant modal character of the disturbance by promoting interaction with a different acoustic branch. Although the PSub boundary condition directly prescribes only the relationship between $\tilde{p}_w$ and $\tilde{v}_w$ at the wall, its influence extends throughout the boundary layer. The wall-normal disturbance velocity adjusts rapidly away from the surface, such that the normalized mode shapes remain comparatively unchanged. In contrast, appreciable modifications are observed in the phase relationships among the disturbance quantities. This distinction is important because it indicates that the PSub does not primarily stabilize the disturbances through large changes in their wall-normal structure. Instead, its influence is manifested more subtly through changes in the relative phase of the fluctuating quantities, which in turn alter the energetic coupling between the disturbance and the base flow.

\indent These off-wall phase modifications directly influence disturbance-energy production. Changes in the relationship between $\tilde{T}$ and $\tilde{v}$ alter the entropy-production contribution, while changes in the phase between the streamwise and wall-normal velocity disturbances modify Reynolds-stress production. For the stabilizing configurations considered here, the reduction in entropy production is associated primarily with changes in the amplitude of the relevant disturbance products, whereas phase modifications in the velocity field provide an additional reduction in Reynolds-stress production. The destabilizing second-mode configuration demonstrates that these effects are not intrinsically stabilizing and can reverse when an unfavorable wall phase is prescribed. Thus, although the PSub acts only through a boundary condition at the wall, its influence propagates into the boundary layer and modifies the pathways through which energy is exchanged between the mean flow and the disturbance. The energy-budget analysis further supports this interpretation. For all three controlled disturbances, the PSub generally increases the magnitude of the total dissipation, shifting the dissipation contribution toward more negative values. The dominant stabilizing effect, however, arises from a reduction in total disturbance-energy production. Changes in the entropy-production term are especially important, with additional contributions from modified Reynolds-stress production. This behavior differs from that typically associated with porous surfaces, for which attenuation is commonly linked primarily to enhanced viscous and thermal dissipation. The PSub therefore provides a distinct stabilization mechanism in which the principal effect is to alter the energetic coupling between the disturbance and the base flow, rather than to rely predominantly on dissipative absorption.

\begin{figure}[h]
    \centering
    \includegraphics[
        trim=0.0in 0.0in 0.0in 0.0in,
        clip,
        width=0.7\textwidth
    ]{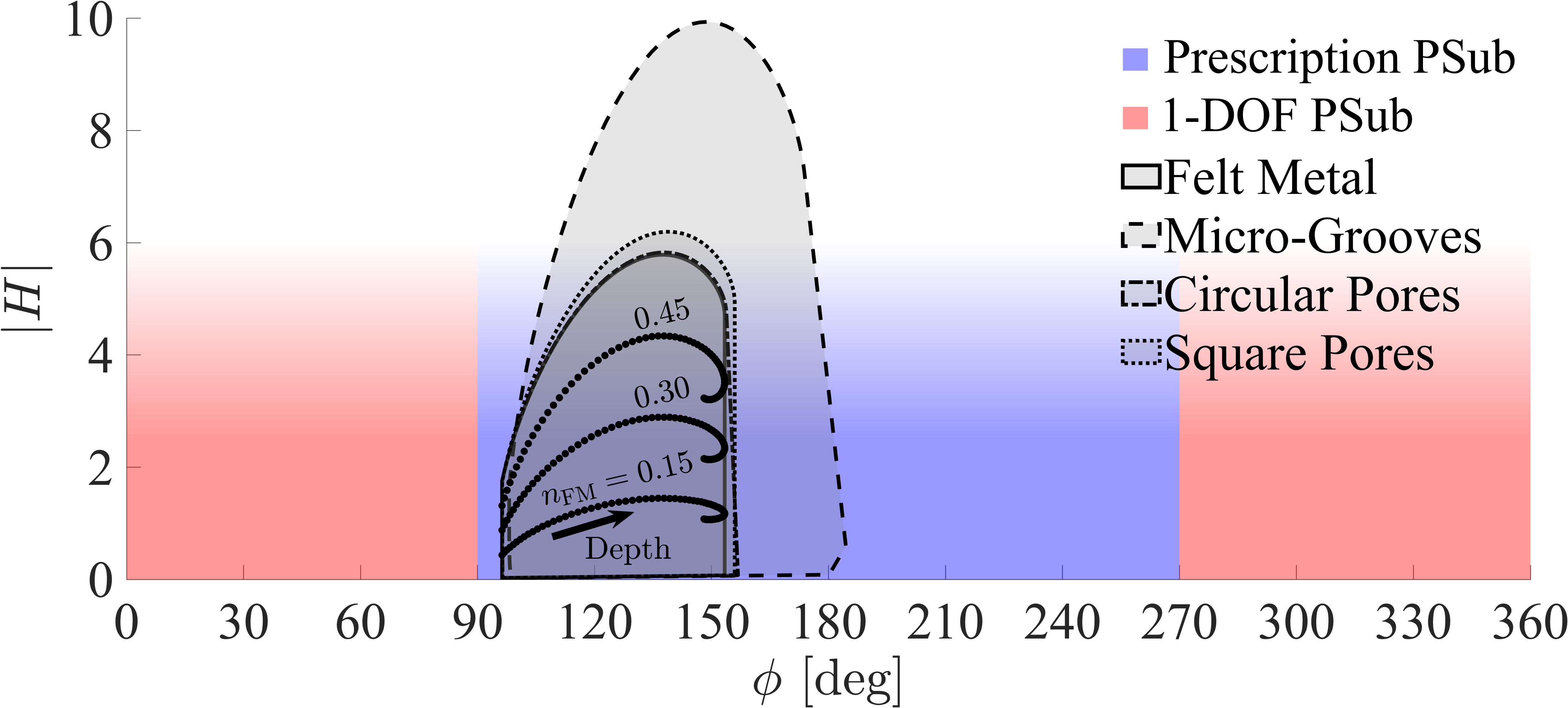}
    \caption{Amplitude $|H|$ and phase $\phi$ responses of the porous and reflection-controlled metasurfaces considered for a $100~\mathrm{kHz}$ disturbance in a Mach~5.35 boundary layer. The realizable response regions for SDOF and prescription PSubs are also shown.}
    \label{PSubInContext}
\end{figure}

\indent This distinction motivates a broader comparison between PSubs and other wall-based surface engineering concepts. Two established classes are considered here: porous surfaces and reflection-controlled metasurfaces. Although their physical implementations differ substantially, each can be described through the relationship between the wall-pressure disturbance, $\tilde{p}_w$, and the resulting wall-normal velocity response, $\tilde{v}_w$. For porous and reflection-controlled surfaces, $\tilde{v}_w$ arises predominantly from fluid motion within pores, cavities, or internal channels, whereas for a PSub it results from the dynamic vibration of the surface. Despite these different physical mechanisms, the wall response in each case can be represented by a complex transfer function characterized by both an amplitude and a phase. Several representative porous and metasurface models are evaluated for the Mach~5.35 boundary layer considered here, including the porous felt-metal model of \citet{fedorov2001porous}, the two-dimensional micro-groove configuration of \citet{zhao2018optimalporous}, and the circular and square reflection-controlled models of \citet{zhao2020theoretical}. Their corresponding transfer-function amplitudes and phase responses are shown in Fig.~\ref{PSubInContext}, where the transfer-function magnitude is denoted by $|H|$ for generality. The porous configurations are evaluated using a characteristic pore radius of $r=70~\mu\mathrm{m}$, pore depths spanning $h=10^{-4}$--$10^{-3}~\mathrm{m}$, and porosities ranging from $n=0.01$ to $0.6$. Results are shown for a $100~\mathrm{kHz}$ disturbance. Reducing the frequency into the first-mode range decreases the attainable response amplitude but does not substantially alter the realizable phase range of the porous models. The limiting response curves of the different surface concepts are shown together with the response regions attainable using SDOF and prescription PSubs.

\indent The realizable regions of the porous models exhibit similar regions in amplitude--phase space. At fixed pore depth, increasing the porosity increases the response amplitude, consistent with the interpretation of $|H|$ as a measure of surface admittance. As the pore depth increases, the phase response traverses a bounded range before reversing direction. For the felt-metal model, selected porosities are included to illustrate the combined effects of pore depth and porosity. The two-dimensional micro-groove configuration produces the largest response amplitudes and broadest phase excursion, reaching values approaching $|H|\approx10$ with approximately $95^\circ\lesssim\phi\lesssim180^\circ$, while the three-dimensional porous structures remain largely within $|H|\lesssim6$ and $95^\circ\lesssim\phi\lesssim155^\circ$. These realizable phase ranges remain comparatively insensitive to frequency, even as the attainable response amplitude changes. Comparison with the growth-rate maps in Fig.~\ref{LSTGRHM} highlights an important limitation of conventional porous surfaces. Their realizable phase responses overlap strongly with regions that stabilize the second mode, but can coincide with destabilizing regions for first-mode disturbances. This observation provides a possible explanation for the strong historical performance of porous surfaces in attenuating second-mode disturbances and their more limited effectiveness against the first mode. In these conventional designs, the phase response is largely dictated by the geometry and viscous--thermal behavior of the porous medium rather than being independently prescribed as a design target.

\indent The present results therefore suggest that porous and metasurface design for hypersonic laminar-flow control should be formulated in terms of the full complex transfer function rather than through response amplitude or admittance magnitude alone. A large response amplitude can strengthen the interaction between the surface and an instability, but whether that interaction is stabilizing or destabilizing depends critically on the accompanying phase response. This consideration becomes especially important in broadband environments, where multiple instability mechanisms coexist and may favor substantially different phase responses. The broader phase space accessible through PSubs, particularly through prescription architectures, provides additional design freedom for addressing these competing requirements and offers a pathway toward passive surfaces capable of simultaneously controlling multiple hypersonic instability mechanisms.

\section{Conclusions}
\label{conclusions}

\noindent This work demonstrates the ability of phononic subsurfaces (PSubs) to passively control multiple instability mechanisms within a Mach~5.35 hypersonic boundary layer. Using a combination of linear stability theory and direct numerical simulation, PSub configurations were identified that reduce the amplification of two-dimensional and three-dimensional first-mode disturbances as well as a two-dimensional second-mode disturbance. The controlled second mode exhibited approximately an order-of-magnitude reduction in wall-pressure amplitude, while the two first-mode disturbances were each reduced by approximately $50\%$ by the downstream end of the computational domain.

\indent Building on the established amplitude--phase framework for PSub control, the present results demonstrate that phase can be treated as a continuous design variable rather than being restricted to the in-phase and out-of-phase conditions considered in earlier investigations. The response to a given amplitude--phase combination is strongly mode dependent, with the two-dimensional and three-dimensional first modes and the two-dimensional second mode exhibiting distinct regions of stabilization and destabilization across the response space. Energy-budget analysis shows that stabilization is governed primarily by a reduction in disturbance-energy production, consistent with earlier subsonic PSub studies, while the present hypersonic analysis additionally reveals contributions from enhanced dissipation and mode-dependent changes in the underlying production mechanisms. Although the PSub acts directly only through the wall-normal velocity response at the surface, its influence extends throughout the boundary layer by modifying the phase relationships among the velocity and thermodynamic disturbance quantities.

\indent The present results also provide a common framework for comparing PSubs with porous and reflection-controlled metasurfaces through the full complex transfer function relating wall-pressure fluctuations to the wall-normal surface response. This comparison highlights the importance of considering both response amplitude and phase in the design of hypersonic laminar-flow-control surfaces. The broader phase space accessible through PSubs provides design flexibility that is not readily available with conventional porous surfaces or metasurfaces and enables the targeting of instability mechanisms with substantially different response characteristics. These findings establish PSubs as a promising framework for broadband passive control of hypersonic boundary-layer transition.

\clearpage

\section*{Acknowledgments}
The authors express their profound appreciation for the generous financial support provided by Office of Naval Research under MURI Grant Number N000142412682 with Dr. Eric Marineau and Dr. Jonathan Sosa serving as program managers. The authors are very grateful for the tremendous effort put forth by Dr. Vincenzo Russo in the early stages of this work.

\section*{Declaration of AI use}

Generative AI tools were used solely to assist with language editing, grammar, and clarity of presentation. All scientific content, analysis, interpretation, and conclusions are those of the authors.

 \section*{Declaration of interests}
 The authors report no conflict of interest.

\appendix

\vspace{-0.3cm}

\section{First-Mode Stabilization from the Wall}
\label{appendix:FMstabWall}

\begin{figure}[H]
\centering
\includegraphics[width=0.99\textwidth]{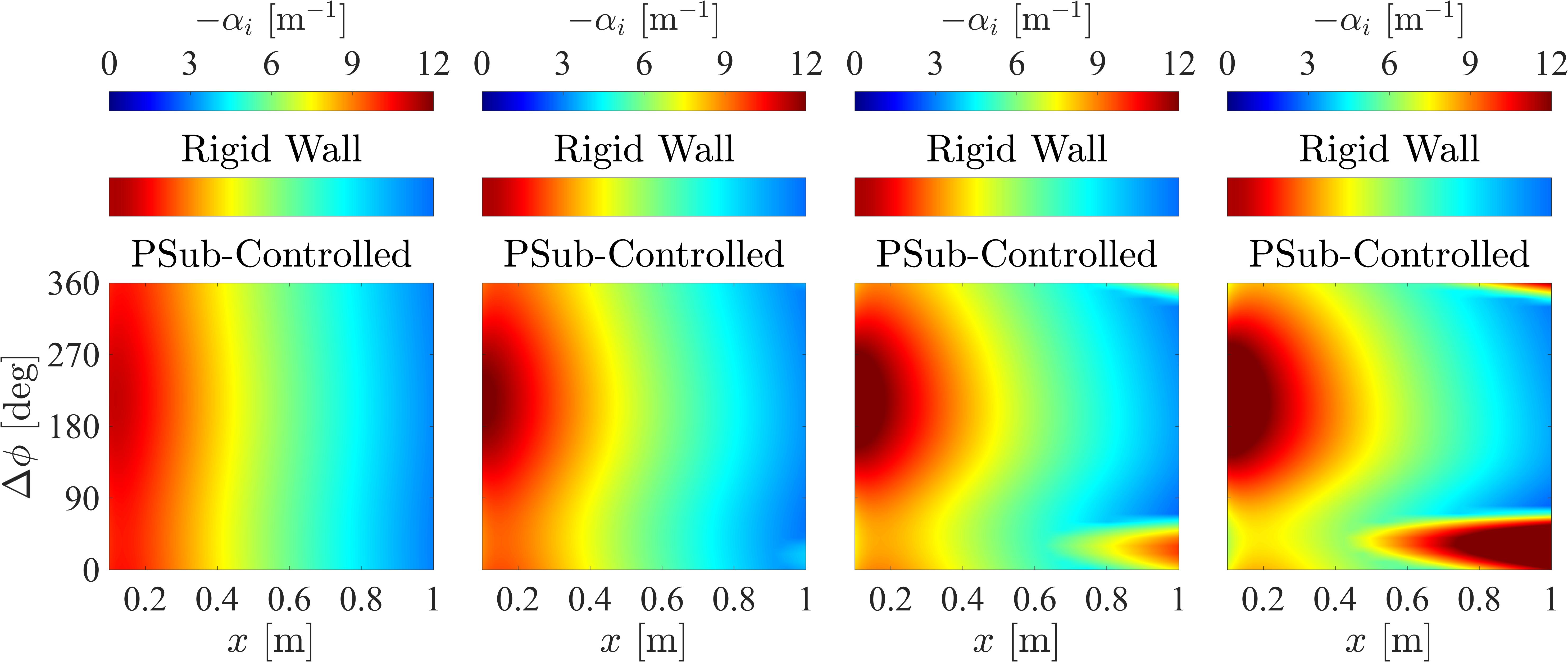}
\caption{LST spatial growth-rate distributions for the 3-D 50 kHz first mode with spanwise wavenumber $\beta=\beta_{\max{(N)}}$. (Left to right) Wall-based PSub amplitude response increases from $|H_{\dot{y}}|=[0.5,1.5,2.5,3.5]$. The upper row shows the rigid-wall results, and the lower row shows the results for prescription PSubs.}
\label{FMLSTGRHM}
\end{figure}

\noindent The growth-rate landscape for the three-dimensional $50~\mathrm{kHz}$ first mode with spanwise wavenumber $\beta=538~\mathrm{m}^{-1}$ is shown in Fig.~\ref{FMLSTGRHM} for a range of PSub configurations computed using linear stability theory. As in the preceding analysis, the PSub phase response, $\Delta\phi$, is shown along the vertical axis, while the streamwise location along the flat plate is shown along the horizontal axis. From left to right, the PSub response amplitude is increased through $|H_{\dot{y}}|=[0.5,1.5,2.5,3.5]$. The corresponding rigid-wall growth-rate distribution is included in the upper row for reference. As the response amplitude increases, progressively stronger stabilization of the first mode is observed at small phase values over the upstream portion of the plate, approximately $x<0.4~\mathrm{m}$. This increased upstream attenuation is accompanied, however, by substantial destabilization farther downstream, particularly for $x>0.4~\mathrm{m}$. The results therefore further illustrate that increasing the PSub response amplitude does not uniformly improve stabilization throughout a spatially developing boundary layer; rather, the effectiveness of a given amplitude--phase combination depends strongly on the local flow state and streamwise position.

\section{Phase difference $\Delta\phi_{\hat{T},\hat{v}}$ in the Reynolds stress production}
\label{appendix:phasePEn}

\begin{figure}[H]
\begin{center}
\subfigure[]{
\centering 
\includegraphics[width=0.47\linewidth]{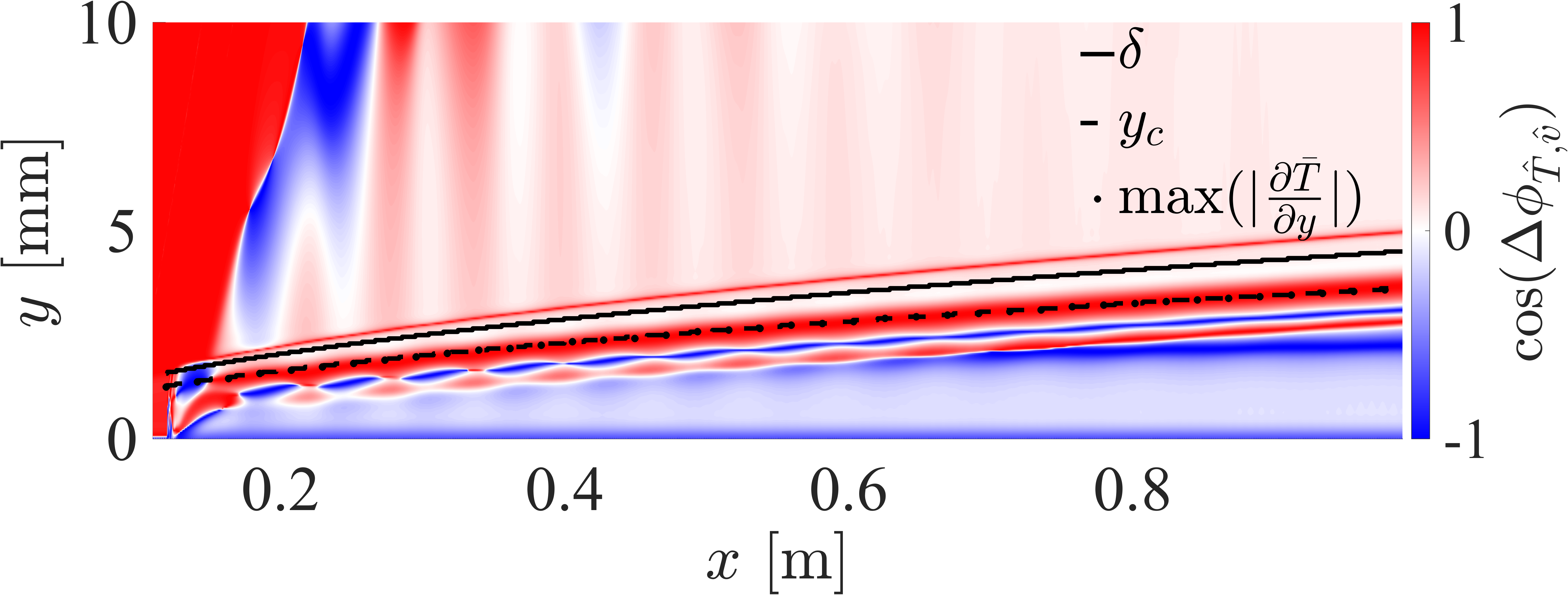}
\label{rw_cosTv_2dFM}
} 
\subfigure[]{
\centering
\includegraphics[width=.47\linewidth]{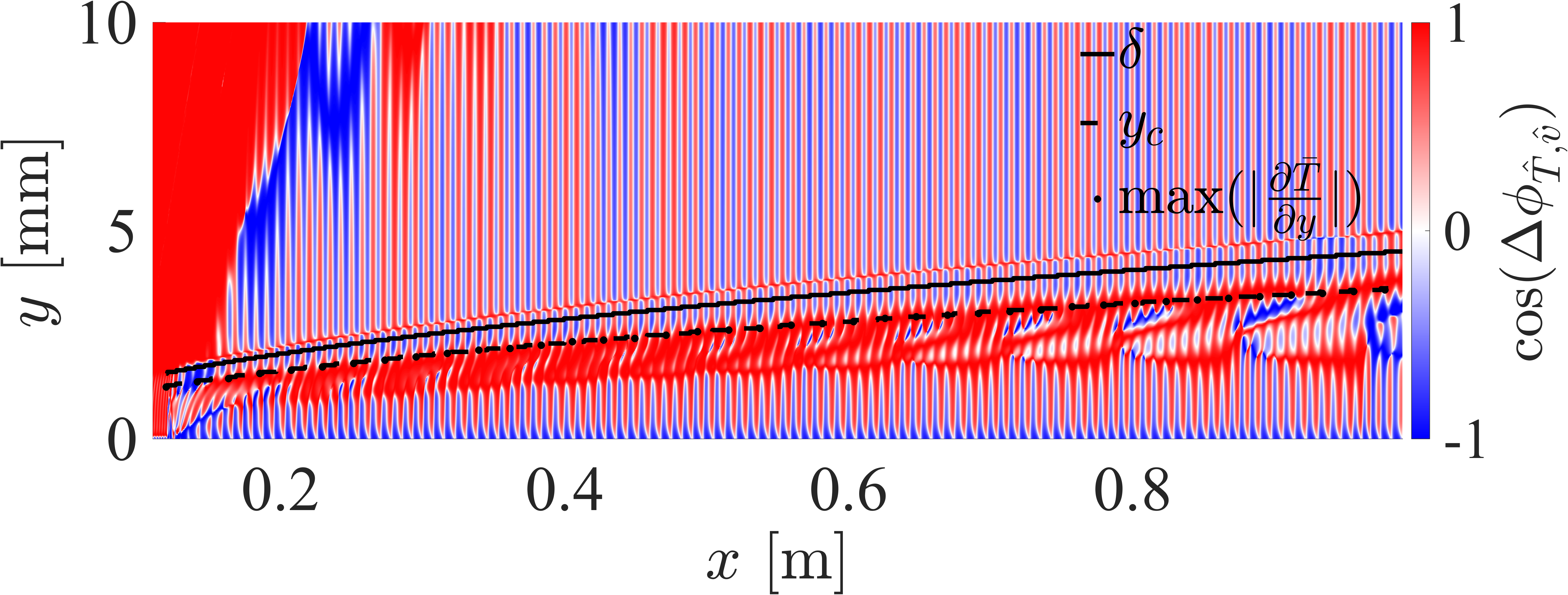}
\label{psb_cosTv_2dFM}
}
\vspace{-0.2cm}
\subfigure[]{
\centering 
\includegraphics[width=0.47\linewidth]{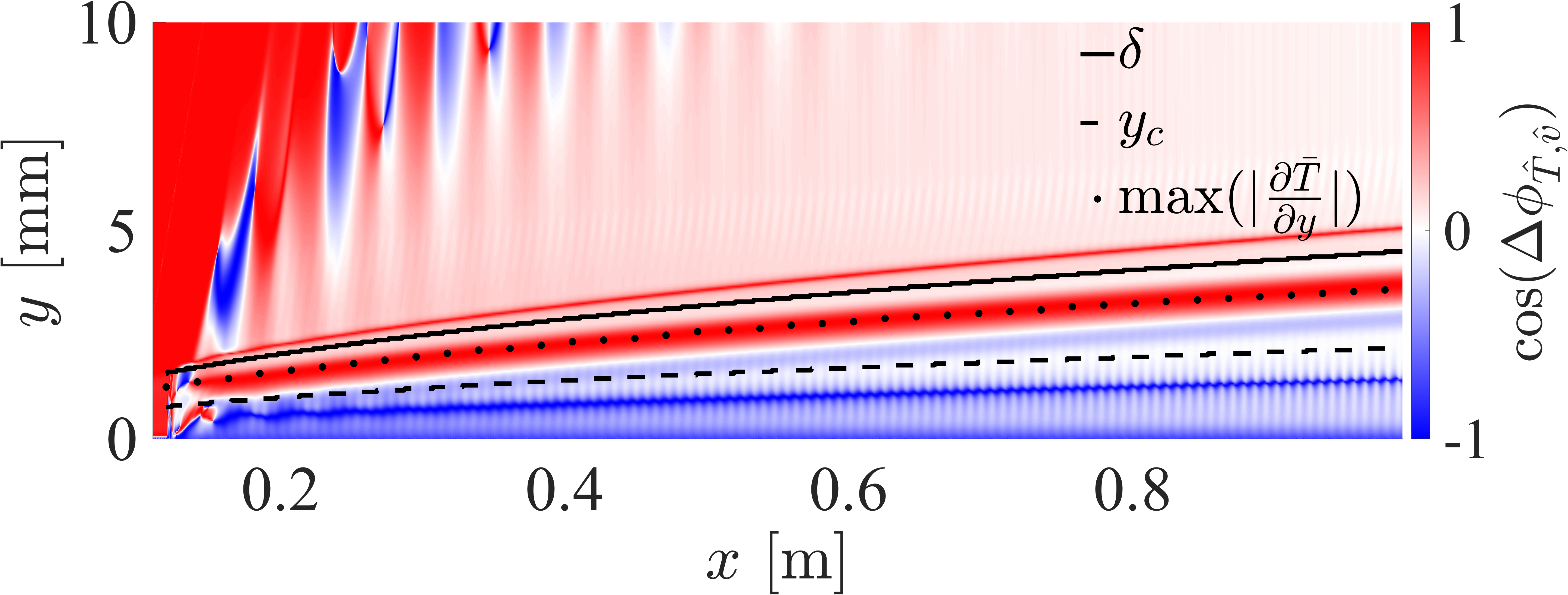}
\label{rw_cosTv_3dFM}
} 
\subfigure[]{
\centering
\includegraphics[width=.47\linewidth]{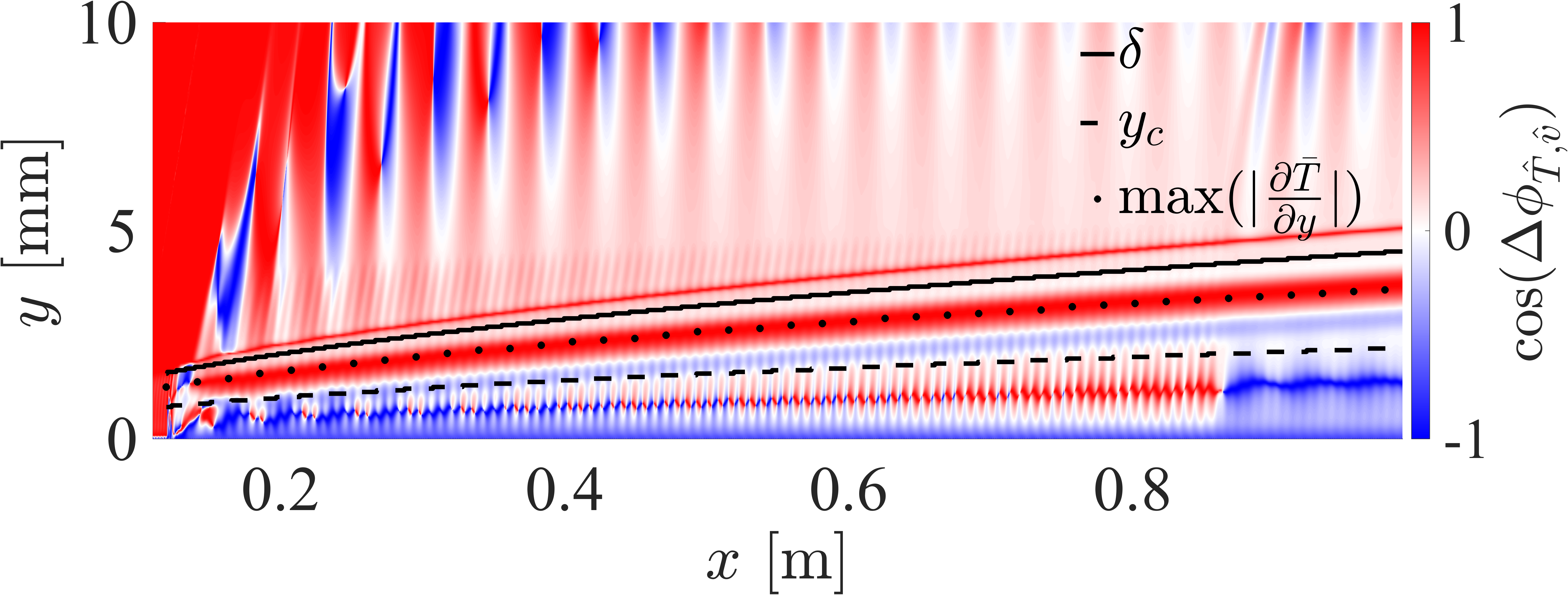}
\label{psb_cosTv_3dFM}
}
\vspace{-0.2cm}
\subfigure[]{
\centering 
\includegraphics[width=0.47\linewidth]{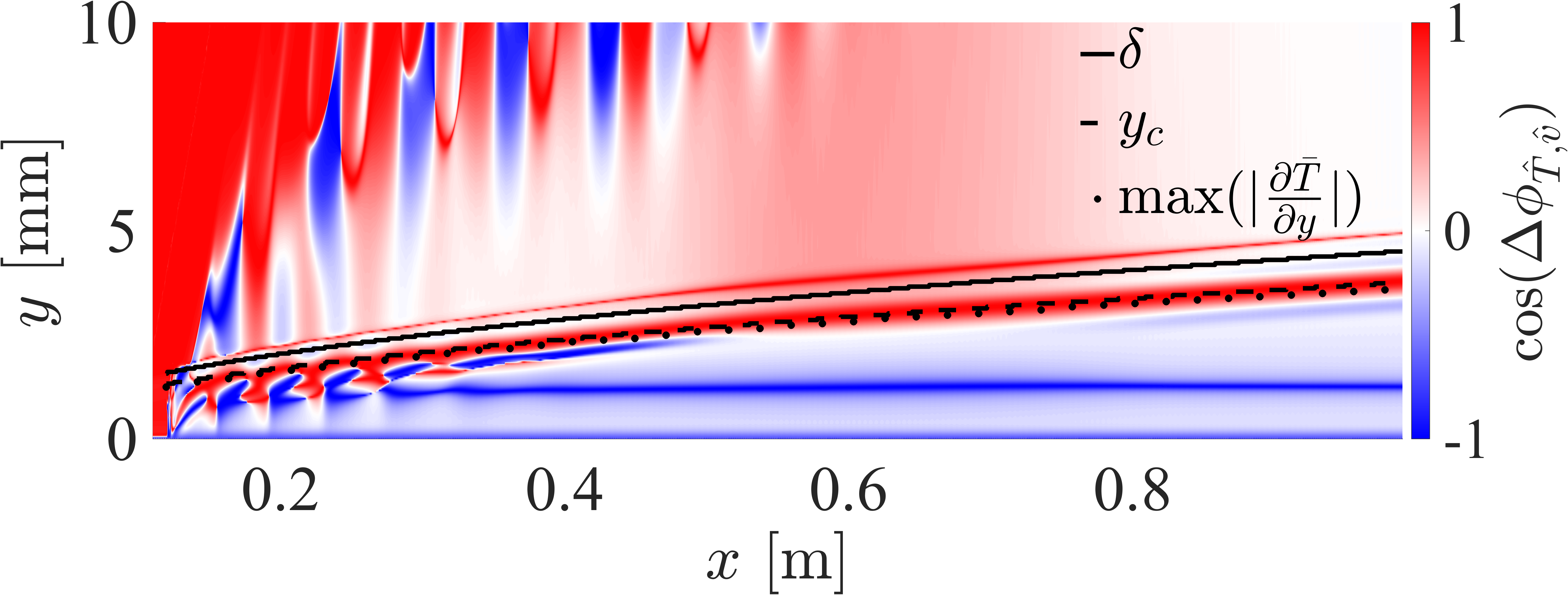}
\label{rw_cosTv_SM}
} 
\subfigure[]{
\centering
\includegraphics[width=.47\linewidth]{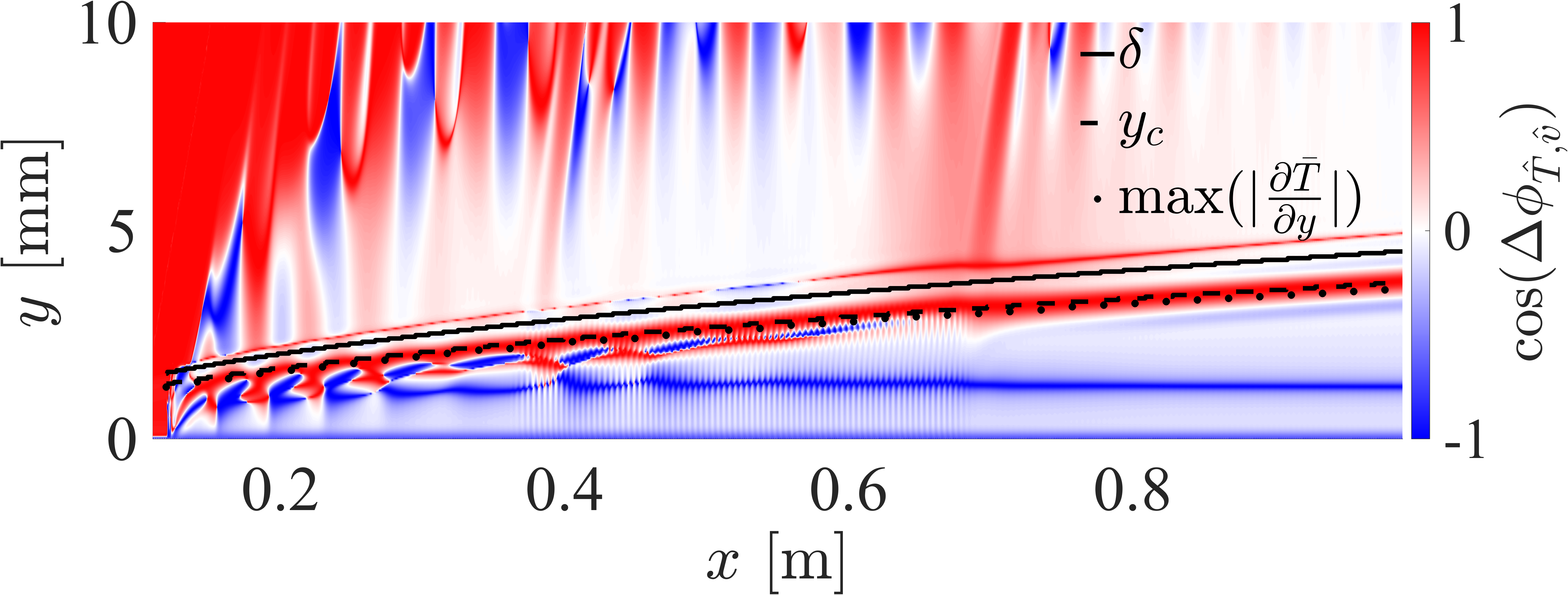}
\label{psb_cosTv_SM}
}
\end{center}
\caption{Contours of $\cos(\Delta\phi_{\hat{T},\hat{v}})$ for the three disturbance types: 2-D 50 kHz (a,b), 3-D 50 kHz (c,d), 100 kHz (e,f). In the left column are the rigid wall contours, right column are with the applied PSubs.}
\label{cosTvFullDomain}
\end{figure}

\indent The $\cos(\Delta\phi_{\hat{T},\hat{v}})$ distribution is shown for the entire domain in figure \ref{cosTvFullDomain}, with the rigid wall simulations  shown in the left column and the PSub cases in the right. With this broad view it becomes clear that phase effect of the PSub is a highly local phenomenon, and wall-normal extractions do not fully characterize the interaction. Within the boundary layer, the cosine term for the 2-D first mode (figure \ref{rw_cosTv_2dFM}) experiences phases between -1 and 0 for the rigid wall.

\section{Phase difference $\Delta\phi_{\hat{u},\hat{v}}$ in the Reynolds stress production}
\label{appendix:phasePRS}

\begin{figure}[H]
\begin{center}
\subfigure[]{
\centering 
\includegraphics[width=0.47\linewidth]{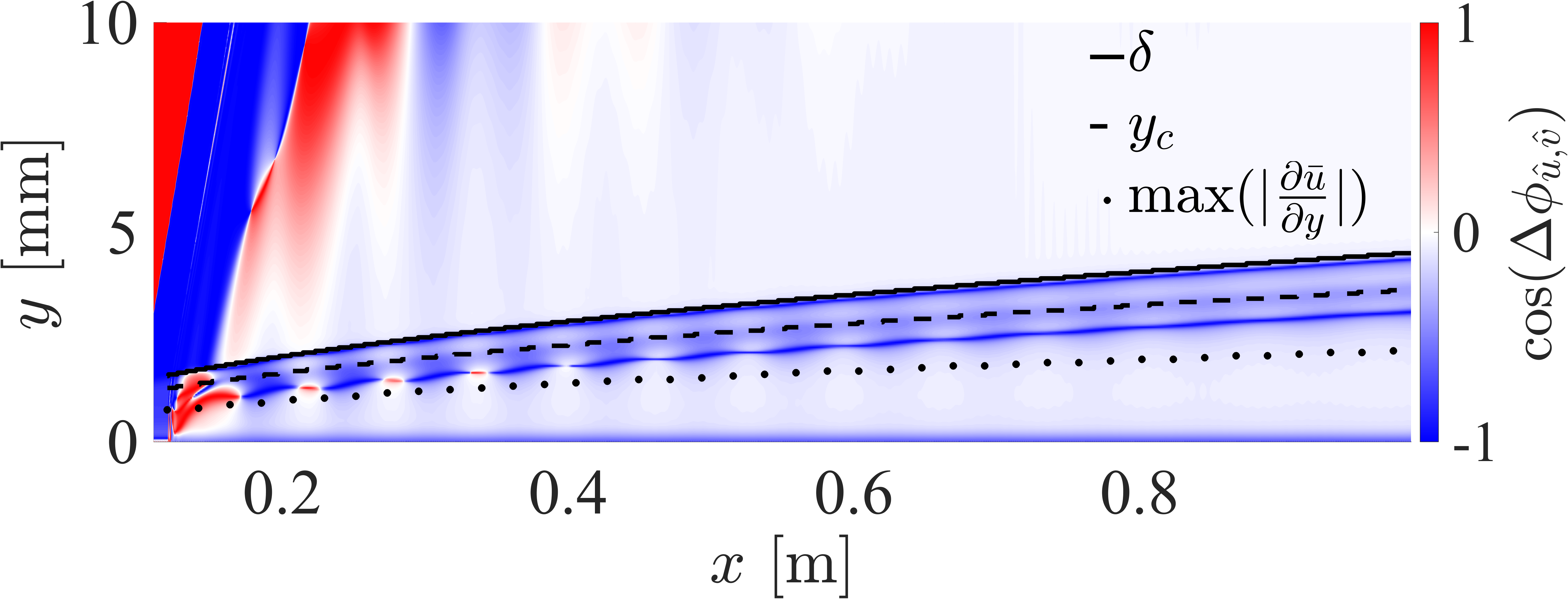}
\label{rw_cosuv_2dFM}
} 
\subfigure[]{
\centering
\includegraphics[width=.47\linewidth]{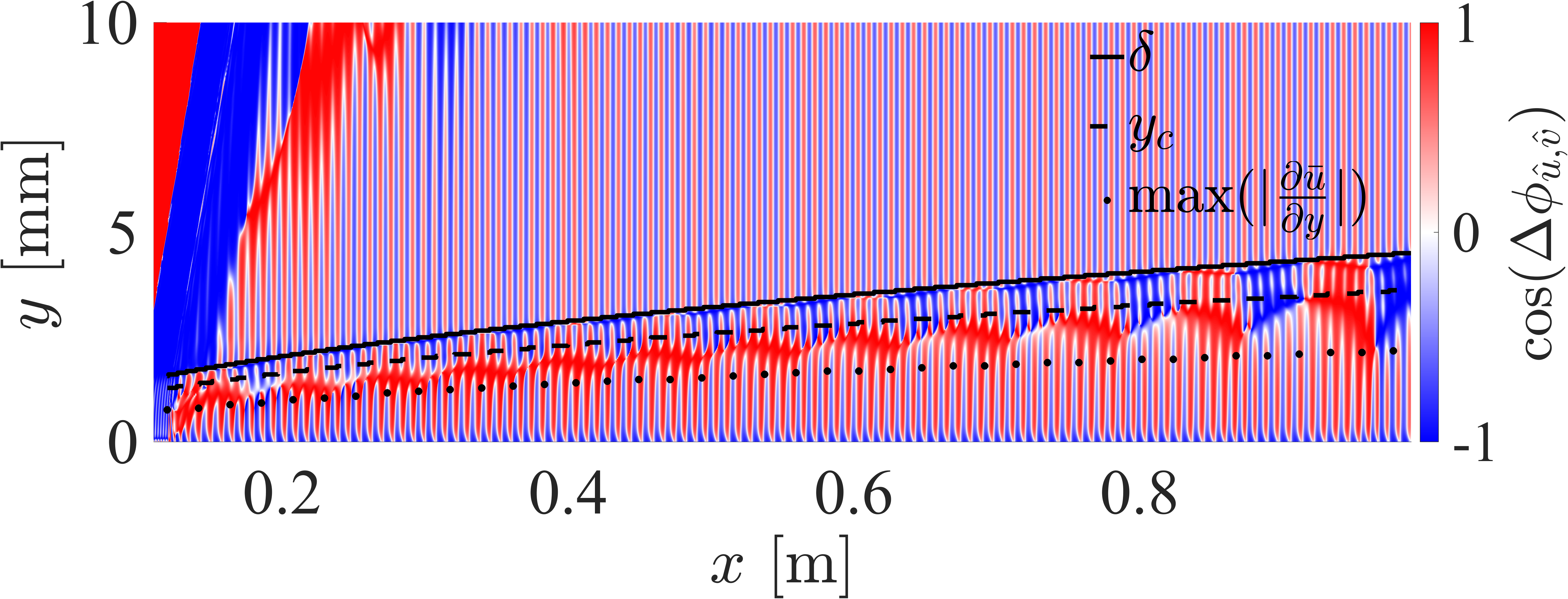}
\label{psb_cosuv_2dFM}
}
\vspace{-0.2cm}
\subfigure[]{
\centering 
\includegraphics[width=0.47\linewidth]{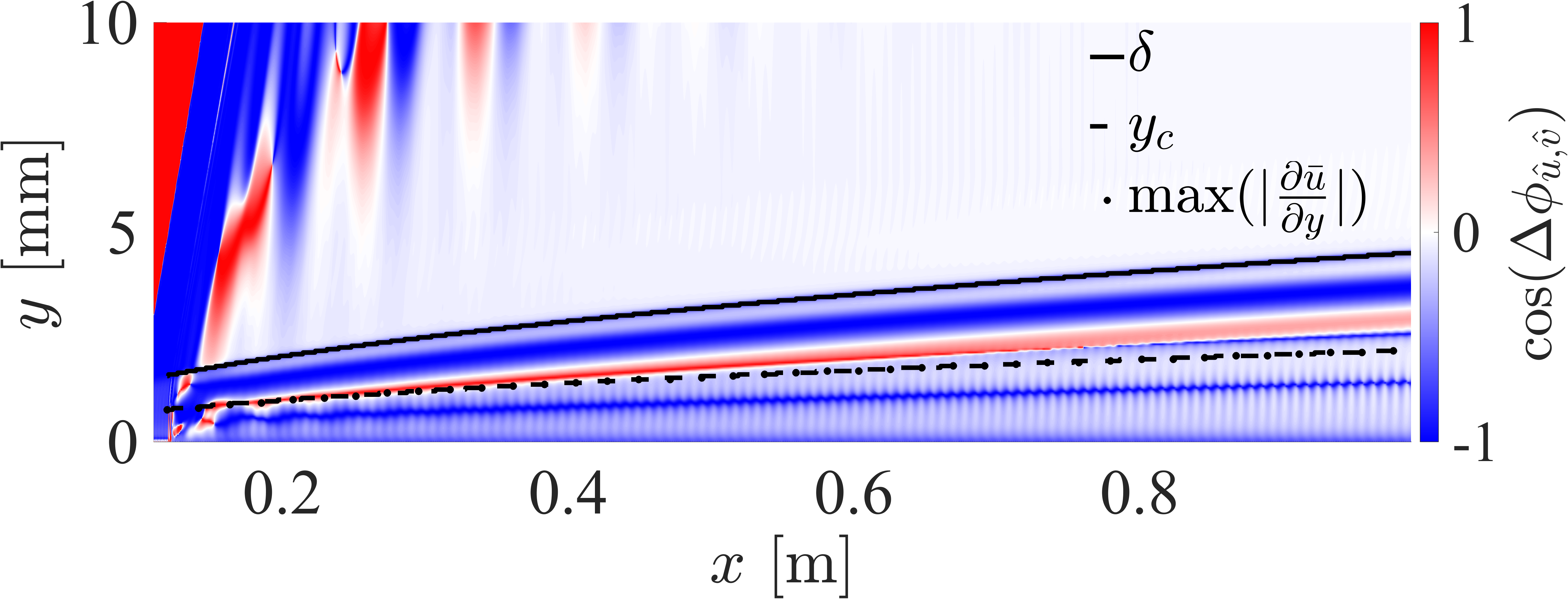}
\label{rw_cosuv_3dFM}
} 
\subfigure[]{
\centering
\includegraphics[width=.47\linewidth]{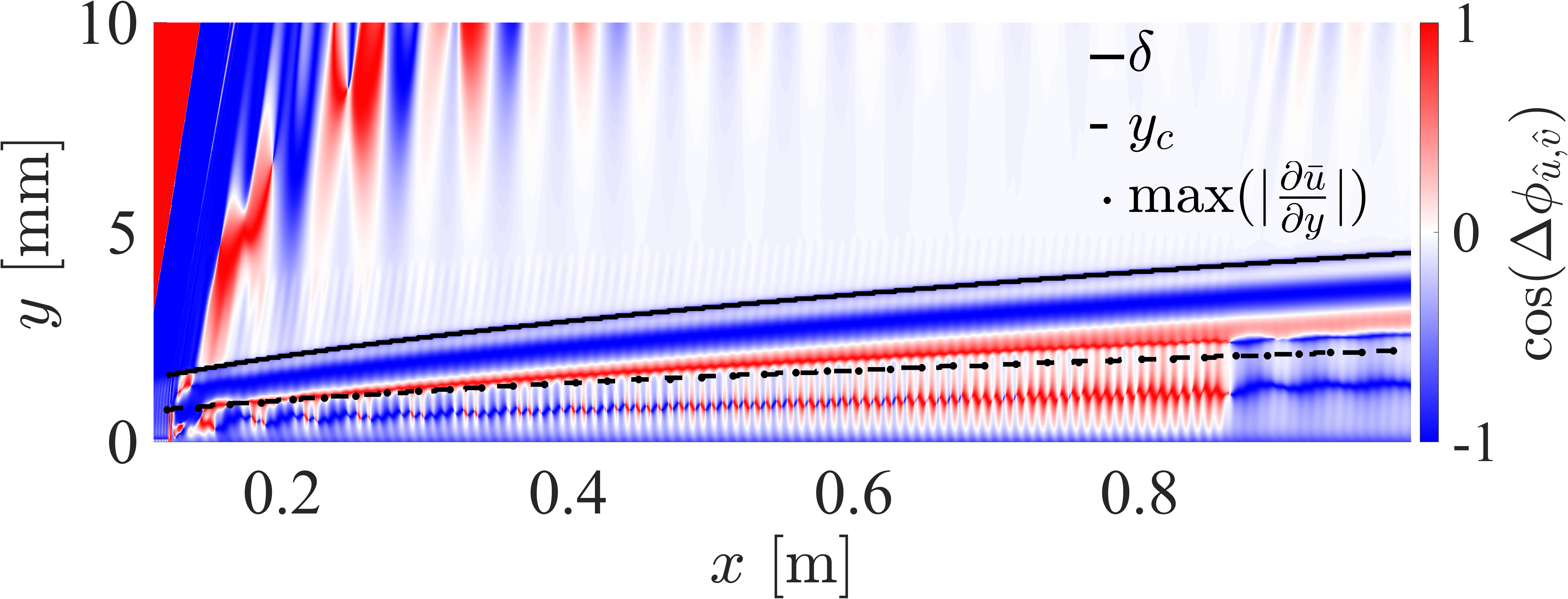}
\label{psb_cosuv_3dFM}
}
\vspace{-0.2cm}
\subfigure[]{
\centering 
\includegraphics[width=0.47\linewidth]{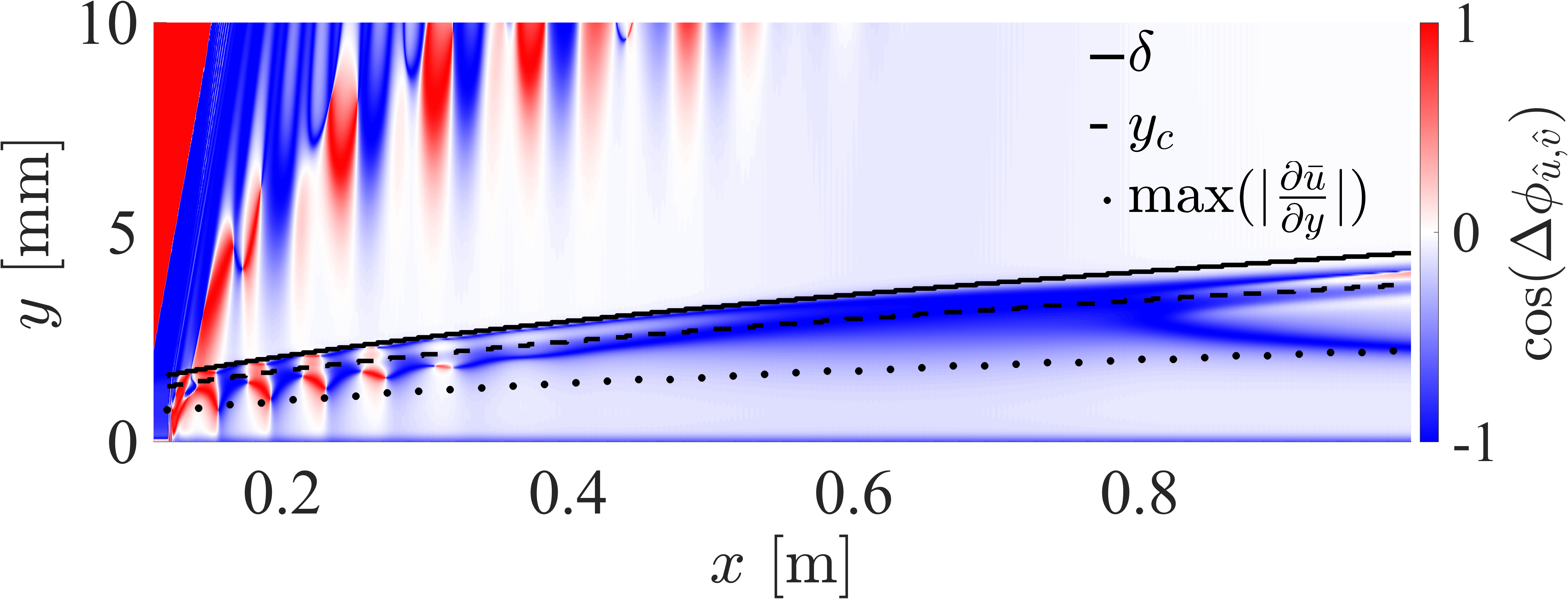}
\label{rw_cosuv_SM}
} 
\subfigure[]{
\centering
\includegraphics[width=.47\linewidth]{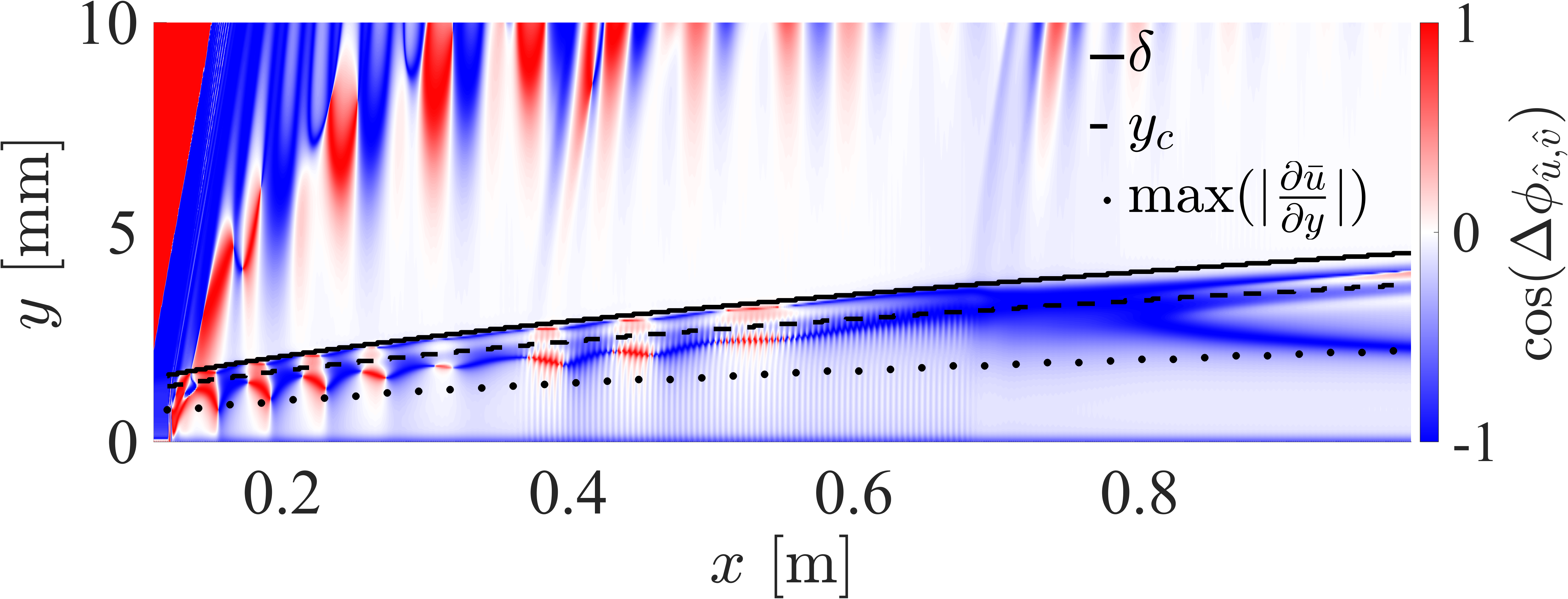}
\label{psb_cosuv_SM}
}
\end{center}
\caption{Contours of $\cos(\Delta\phi_{\hat{u},\hat{v}})$ for the three disturbance types: 2-D 50 kHz (a,b), 3-D 50 kHz (c,d), 100 kHz (e,f). In the left column are the rigid wall contours, right column are with the applied PSubs. The boundary layer edge and the critical layer are indicated by solid and dashed lines, respectively.}
\label{cosuvFullDomain}
\end{figure}

\indent The $\cos(\Delta\phi_{\hat{u},\hat{v}})$ distribution is shown for the entire domain in figure \ref{cosuvFullDomain}, with the rigid wall simulations  shown in the left column and the PSub cases in the right. In the rigid wall instance, the 3-D first mode (figure \ref{rw_cosuv_3dFM}) shows a strong in-phase region just above the critical layer, followed by the aforementioned phase shift preceding the boundary layer edge (\citet{maslowe1986critical}). The introduction of the PSub induces a phase change beneath the critical layer $y<y_c$, where much of the inner boundary layer over the PSub is shifted to a positive cosine value, corresponding to a reduced production.

\section{Linear Stability equations }\label{appA}

The x-momentum \eqref{x_eq}, y-momentum \eqref{y_eq}, energy equation \eqref{en_eq} and continuity equation \eqref{rho_eq} for the small amplitude disturbances are presented below.

 \vspace{-0.1cm}

 \begin{align}
   \bar{\rho}\left(\frac{\partial \tilde{u}}{\partial t}+\bar{u} \frac{\partial \tilde{u}}{\partial x}+\tilde{u} \frac{\partial \bar{u}}{\partial x} + \bar{v} \frac{\partial \tilde{u}}{\partial y}+ \tilde{v} \frac{\partial \bar{u}}{\partial y}\right)+\tilde{\rho}\left(\bar{u} \frac{\partial \bar{u}}{\partial x} +\bar{u} \frac{\partial \tilde{u}}{\partial x}+\bar{v} \frac{\partial \bar{u}}{\partial y}+\bar{v} \frac{\partial \tilde{u}}{\partial y}+\tilde{u} \frac{\partial \bar{u}}{\partial x} + \tilde{v} \frac{\partial \bar{u}}{\partial y} \right)  \notag &\\  + \frac{\partial \tilde{p}}{\partial x} -\bar{\mu}\left(2\frac{\partial^{2} \tilde{u}}{\partial x^{2}}+\frac{\partial^{2} \tilde{u}}{\partial y^2}+\frac{\partial^{2} \tilde{v}}{\partial x \partial y}\right) -\bar{\lambda}\left(\frac{\partial^{2} \tilde{u}}{\partial x^{2}}+\frac{\partial^{2} \tilde{v}}{\partial x \partial y}\right) -2 \frac{\mathrm{d} \bar{\mu}}{\mathrm{d} \bar{T}} \left(\frac{\partial \tilde{u}}{\partial x} \frac{\partial \bar{T}}{\partial x} +  \frac{\partial \tilde{T}}{\partial x} \frac{\partial \bar{u}}{\partial x} \right) \notag &\\ -2 \frac{\mathrm{d} \bar{\mu}}{\mathrm{d} \bar{T}}   \tilde{T}\left(2\frac{\partial^{2} \bar{u}}{\partial x^{2}}+\frac{\partial^{2} \bar{u}}{\partial y^{2}} + \frac{\partial^{2} \bar{v}}{\partial x \partial y}\right) -\frac{\mathrm{d} \bar{\mu}}{\mathrm{d} \bar{T}} \left[\frac{\partial \bar{T}}{\partial y}\left(\frac{\partial \tilde{v}}{\partial x}+      \frac{\partial \tilde{u}}{\partial y}\right) + \frac{\partial \tilde{T}}{\partial y}\left(\frac{\partial \bar{v}}{\partial x}+      \frac{\partial \bar{u}}{\partial y}\right)\right] \notag & \\ -  \frac{\mathrm{d} \bar{\lambda}}{\mathrm{d} \bar{T}} \left[\frac{\partial \bar{T}}{\partial x}\left(\frac{\partial \tilde{u}}{\partial x}+ \frac{\partial \tilde{v}}{\partial y}\right) + \frac{\partial \tilde{T}}{\partial x}\left(\frac{\partial \bar{u}}{\partial x}+ \frac{\partial \bar{v}}{\partial y}\right) + \tilde{T}\left (\frac{\partial ^{2} \bar{u}}{\partial x^2} + \frac{\partial ^{2} \bar{v}}{\partial x \partial y} \right) \right] \notag  &\\ - \left[\left ( \frac{\partial \bar{u}}{\partial y} + \frac{\partial \bar{v}}{\partial x}\right)\frac{\partial \bar{T}}{\partial y} + 2\frac{\partial \bar{T}}{\partial x} \frac{\partial \bar{u}}{\partial x} \right ]\frac{\partial^{2} \bar{\mu}}{\partial \bar{T}^{2}}\tilde{T} - \left(\frac{\partial \bar{u}}{\partial x} + \frac{\partial \bar{v}}{\partial y}\right) \frac{\partial^{2} \bar{\lambda}}{\partial \bar{T}^{2}}\frac{\partial \bar{T}}{\partial x} \tilde{T} = 0,\label{x_eq}\\
   \bar{\rho}\left(\frac{\partial \tilde{v}}{\partial t}+\bar{u} \frac{\partial \tilde{v}}{\partial x}+\tilde{u} \frac{\partial \bar{v}}{\partial x} + \bar{v} \frac{\partial \tilde{v}}{\partial y}+\tilde{v} \frac{\partial \bar{v}}{\partial y}\right)+\tilde{\rho}\left(\bar{u} \frac{\partial \bar{v}}{\partial x} +\bar{v} \frac{\partial \tilde{v}}{\partial y} \right) + \frac{\partial \tilde{p}}{\partial y} -\bar{\mu}\left(\frac{\partial^{2} \tilde{v}}{\partial x^{2}}+2\frac{\partial^{2} \tilde{v}}{\partial y^2}+\frac{\partial^{2} \tilde{u}}{\partial x \partial y}\right) \notag &\\ -
   \bar{\lambda}\left(\frac{\partial^{2} \tilde{v}}{\partial y^{2}}+\frac{\partial^{2} \tilde{u}}{\partial x \partial y}\right) - \frac{\mathrm{d} \bar{\mu}}{\mathrm{d} \bar{T}} \left[\left(\frac{\partial \tilde{u}}{\partial y}  + \frac{\partial \tilde{v}}{\partial x} \right)\frac{\partial \bar{T}}{\partial x} + \left(\frac{\partial \bar{u}}{\partial y}  + \frac{\partial \bar{v}}{\partial x} \right)\frac{\partial \tilde{T}}{\partial x}+ \tilde{T}\left(\frac{\partial^{2} \bar{v}}{\partial x^{2}} +2\frac{\partial^{2} \bar{v}}{\partial y^{2}}+ \frac{\partial^{2} \bar{u}}{\partial x \partial y}\right)\right]  \notag &\\
   - 2 \frac{\mathrm{d} \bar{\mu}}{\mathrm{d} \bar{T}} \left( \frac{\partial \bar{T}}{\partial y} \frac{\partial \tilde{v}}{\partial y}+ \frac{\partial \tilde{T}}{\partial y} \frac{\partial \bar{v}}{\partial y}\right) -  \frac{\mathrm{d} \bar{\lambda}}{\mathrm{d} \bar{T}} \left[\frac{\partial \bar{T}}{\partial y}\left(\frac{\partial \tilde{u}}{\partial x}+ \frac{\partial \tilde{v}}{\partial y}\right) + \frac{\partial \tilde{T}}{\partial y}\left(\frac{\partial \bar{u}}{\partial x}+ \frac{\partial \bar{v}}{\partial y}\right) + \tilde{T}\left (\frac{\partial ^{2} \bar{v}}{\partial y^2} + \frac{\partial ^{2} \bar{u}}{\partial x \partial y} \right) \right] \notag \\
   - \left(\frac{\partial \bar{u}}{\partial x} + \frac{\partial \bar{v}}{\partial y}\right) \frac{\partial^{2} \bar{\lambda}}{\partial \bar{T}^{2}}\frac{\partial \bar{T}}{\partial y} \tilde{T}  - \left[\left ( \frac{\partial \bar{u}}{\partial y} + \frac{\partial \bar{v}}{\partial x}\right)\frac{\partial \bar{T}}{\partial x} + 2\frac{\partial \bar{T}}{\partial y} \frac{\partial \bar{v}}{\partial y} \right ]\frac{\partial^{2} \bar{\mu}}{\partial \bar{T}^{2}}\tilde{T} = 0,\label{y_eq}\\
   \bar{\rho} C_v \left (\frac{\partial \tilde{T}}{\partial t}+\bar{u} \frac{\partial \tilde{T} }{\partial x}+\tilde{u} \frac{\partial \bar{T}}{\partial x}+\bar{v} \frac{\partial \tilde{T}}{\partial y}+ \tilde{v} \frac{\partial \bar{T}}{\partial y} \right)+ \tilde{\rho}C_v\left(\bar{u}\frac{\partial \bar{T}}{\partial x} + \bar{v}\frac{\partial \bar{T}}{\partial y}\right) + \tilde{p} \left( \frac{\partial \bar{u}}{\partial x} + \frac{\partial \bar{v}}{\partial y}\right)  \notag &\\ + \bar{p} \left( \frac{\partial \tilde{u}}{\partial x} + \frac{\partial \tilde{v}}{\partial y}\right) + \frac{\partial \tilde{q}_x}{\partial x}  + \frac{\partial \tilde{q}_y}{\partial y} -\bar{\tau}_{xx}\frac{\partial \tilde{u}}{\partial x}  -\tilde{\tau}_{xx}\frac{\partial \bar{u}}{\partial x} -\left (\frac{\partial \bar{u}}{\partial y}+ \frac{\partial \bar{v}}{\partial x}\right)\tilde{\tau}_{xy} \notag &\\- \left (\frac{\partial \tilde{u}}{\partial y}+ \frac{\partial \tilde{v}}{\partial x}\right)\bar{\tau}_{xy}  - \bar{\tau}_{yy}\frac{\partial \tilde{v}}{\partial y}  -\tilde{\tau}_{yy}\frac{\partial \bar{v}}{\partial y}=0, \label{en_eq}
\end{align}

\begin{align}
    \frac{\partial \tilde{\rho}}{\partial t}+\bar{\rho}\left(\frac{\partial \tilde{u}}{\partial x}+\frac{\partial \tilde{v}}{\partial y}\right)+\tilde{\rho}\left(\frac{\partial \bar{v}}{\partial y}+\frac{\partial \bar{u}}{\partial x}\right)+  \bar{u} \frac{\partial \tilde{\rho}}{\partial x}+\bar{v} \frac{\partial \tilde{\rho}}{\partial y}+ \tilde{u} \frac{\partial \bar{\rho}}{\partial x}+ \tilde{v} \frac{\partial \bar{\rho}}{\partial y} =0.  \label{rho_eq} 
\end{align}

 \vspace{0.1cm}
The heat flux and the components of the shear stress tensor can be expressed as
\vspace{0.1cm}
$$
\quad \tilde{q}_{x}=-\bar{k} \frac{\partial \tilde{T}}{\partial x}-\tilde{k} \frac{\partial \bar{T}}{\partial x},\quad \tilde{q}_{y}=-\bar{k} \frac{\partial \tilde{T}}{\partial y}-\tilde{k} \frac{\partial \bar{T}}{\partial y},
$$
$$
\quad \tilde{\tau}_{x x}  =(2 \bar{\mu}+\bar{\lambda}) \frac{\partial \tilde{u}}{\partial x}+\bar{\lambda}\frac{\partial \tilde{v}}{\partial y} + (2 \tilde{\mu}+\tilde{\lambda}) \frac{\partial \bar{u}}{\partial x}+\tilde{\lambda}\frac{\partial \bar{v}}{\partial y},
$$
$$
\quad \tilde{\tau}_{yy}  =(2 \bar{\mu}+\bar{\lambda}) \frac{\partial \tilde{v}}{\partial y}+\bar{\lambda}\frac{\partial \tilde{u}}{\partial x} + (2 \tilde{\mu}+\tilde{\lambda}) \frac{\partial \bar{v}}{\partial y}+\tilde{\lambda}\frac{\partial \bar{u}}{\partial x},
$$
$$
\tilde{\tau}_{xy} = \bar{\mu} \left(\frac{\partial \tilde{u}}{\partial y}+ \frac{\partial \tilde{v}}{\partial x} \right)+ \tilde{\mu} \left(\frac{\partial \bar{u}}{\partial y}+ \frac{\partial \bar{v}}{\partial x} \right).
 $$

\section{Derivation of the Energy Budget}\label{appB}
To derive the total energy transfer equation, the disturbance continuity, $x$-momentum, $y$-momentum, and the energy equation are multiplied by the coefficients of the Chu's energy norm, which are $R\bar{T}\tilde{\rho}/\bar{\rho}$,$\tilde{u}$,$\tilde{v}$, and $\tilde{T}/\bar{T}$, respectively. The budget equation in terms of the total production $P_{tot}$, dissipation $D_{tot}$, and the flux term $F_{tot}$ can be written as

\begin{align}
    \frac{\partial\hat{E}}{\partial t}+\bar{\rho}\bar{u}\left(
    \hat{u}\frac{\partial\tilde{u}}{\partial x}+\hat{v}\frac{\partial\tilde{v}}{\partial x}\right)+
    \bar{\rho}\bar{v}\left(\hat{u}\frac{\partial\tilde{u}}{\partial y}+\hat{v}\frac{\partial\tilde{v}}{\partial y} \right)+
    \frac{\bar{P}\tilde{T}}{(\gamma-1)\bar{T}^2}\left(
    \bar{u}\frac{\partial\tilde{T}}{\partial x} + \bar{v}\frac{\partial\tilde{T}}{\partial y}\right)+\notag \\
    \frac{\bar{P}\tilde{\rho}}{\bar{\rho}^2}\left(
    \bar{u}\frac{\partial\tilde{\rho}}{\partial x} + \bar{v}\frac{\partial\tilde{\rho}}{\partial y}\right)
    =\mathcal{P}_{\mathrm{tot}}+\mathcal{D}_{\mathrm{tot}}+\mathcal{F}_{\mathrm{tot}}\notag
    \\
    \Rightarrow \frac{\partial\hat{E}}{\partial t}+\mathcal{P}_{\mathrm{conv}}=\mathcal{P}_{\mathrm{tot}}+\mathcal{D}_{\mathrm{tot}}+\mathcal{F}_{\mathrm{tot}}\notag \\
    \Rightarrow \frac{D\hat{E}}{D t}-\frac{(\hat{u}^2+\hat{v}^2)}{2}\left(\bar{u}\frac{\partial\tilde{\rho}}{\partial x} + \bar{v}\frac{\partial\tilde{\rho}}{\partial y}\right)-
    \frac{R\hat{T}^2}{2(\gamma-1)\bar{T}}\left[
    \bar{u}\left(\frac{\partial\bar{\rho}}{\partial x}-
    \frac{\bar{\rho}}{\bar{T}}\frac{\partial\bar{T}}{\partial x}
    \right)+\bar{v}\left(\frac{\partial\bar{\rho}}{\partial y}-
    \frac{\bar{\rho}}{\bar{T}}\frac{\partial\bar{T}}{\partial y}
    \right)\right]-\notag \\
    \frac{R\hat{\rho}^2}{2\bar{\rho}}\left[
    \bar{u}\left(\frac{\partial\bar{T}}{\partial x}-\frac{\bar{T}}{\bar{\rho}}\frac{\partial\bar{\rho}}{\partial x}\right)+\bar{v}\left(\frac{\partial\bar{T}}{\partial y}-\frac{\bar{T}}{\bar{\rho}}\frac{\partial\bar{\rho}}{\partial y}
    \right)\right]=\mathcal{P}_{\mathrm{tot}}+\mathcal{D}_{\mathrm{tot}}+\mathcal{F}_{\mathrm{tot}}
    \label{rho_eq} 
\end{align}
\\
\noindent Here,
\\
\begin{align}
    \tilde{E}=\frac{1}{2}\left(\frac{\bar{P}}{\bar{\rho}^2}\tilde{\rho}\tilde{\rho}^*+\bar{\rho}\tilde{u}_i\tilde{u}_i^*+\frac{\bar{P}}{(\gamma-1)\bar{T}^2}\tilde{T}\tilde{T}^*\right),\notag
\end{align}
\begin{align}
    \mathcal{P}_{\mathrm{conv}}=\bar{\rho}\bar{u}\left(\hat{u}\frac{\partial\tilde{u}}{\partial x}+\hat{v}\frac{\partial\tilde{v}}{\partial x}
    \right)+\bar{\rho}\bar{v}\left(
    \hat{u}\frac{\partial\tilde{u}}{\partial y}+\hat{v}\frac{\partial\tilde{v}}{\partial y}\right)+\frac{\bar{P}\tilde{T}}{(\gamma-1)\bar{T}^2}\left(
    \bar{u}\frac{\partial\tilde{T}}{\partial x}+\bar{v}\frac{\partial\tilde{T}}{\partial y}
    \right)+\frac{\bar{P}\tilde{\rho}}{\bar{\rho}^2}\left(
    \bar{u}\frac{\partial\tilde{\rho}}{\partial x}+\bar{v}\frac{\partial\tilde{\rho}}{\partial y}\right)\notag
\end{align}
\begin{align}
    \mathrm{LHS_{extra}}=-\frac{(\hat{u}^2+\hat{v}^2)}{2}\left(\bar{u}\frac{\partial\bar{\rho}}{\partial x}+\bar{v}\frac{\partial\bar{\rho}}{\partial y}
    \right)-\frac{R\hat{T}^2}{2(\gamma-1)\bar{T}}\left[
    \bar{u}\left(\frac{\partial\bar{\rho}}{\partial x}-\frac{\bar{\rho}}{\bar{T}}\frac{\partial\bar{T}}{\partial x}
    \right)+\bar{v}\left(\frac{\partial\bar{\rho}}{\partial y}-\frac{\bar{\rho}}{\bar{T}}\frac{\partial\bar{T}}{\partial y}
    \right)\right]- \notag\\
    \frac{R\hat{\rho}}{2\bar{\rho}}\left[\bar{u}\left(
    \frac{\partial\bar{T}}{\partial x}-\frac{\bar{T}}{\bar{\rho}}\frac{\partial\bar{\rho}}{\partial x}
    \right)+\bar{v}\left(\frac{\partial\bar{T}}{\partial y}-\frac{\bar{T}}{\bar{\rho}}\frac{\partial\bar{\rho}}{\partial y}
    \right)\right];\notag
\end{align}
\begin{align}
    \mathcal{P}_{\mathrm{tot}}&=\mathcal{P}_{\mathrm{RS}}+\mathcal{P}_{\mathrm{Mom}}+\mathcal{P}_{\mathrm{En}}+\mathcal{P}_{\mathrm{PW}}+\mathcal{P}_{\mathrm{Dila}}+\mathcal{P}_{\mathrm{IE}}+\mathcal{P}_{\mathrm{TP}},\notag \\
    \mathcal{D}_{\mathrm{tot}}&=\mathcal{D}_{\mathrm{HF}}+\mathcal{D}_{\mathrm{SW}},\notag \\
    \mathcal{F}_{\mathrm{tot}}&=\mathcal{F}_{\mathrm{TP}}+\mathcal{F}_{\mathrm{HF}}+\mathcal{F}_{\mathrm{PW}}+\mathcal{F}_{\mathrm{SW}}.\notag
\end{align}
\\
\noindent In addition,
\\
\begin{align}
    \frac{D\hat{E}}{Dt}&=\frac{\partial\hat{E}}{\partial t}+\bar{u}\frac{\partial\hat{E}}{\partial x}+\bar{v}\frac{\partial\hat{E}}{\partial y},\notag\\
    \frac{\partial\hat{E}}{\partial t}&=0,\notag\\
    \bar{u}\frac{\partial\hat{E}}{\partial x}&=A+B,\notag\\
    A&=\frac{\bar{u}}{2}\left(\frac{\tilde{\rho}\tilde{\rho}^*}{\bar{\rho}^2}\frac{\partial\bar{P}}{\partial x}-\frac{\tilde{\rho}\tilde{\rho}^*\bar{P}}{\bar{\rho}^3}\frac{\partial \bar{\rho}}{\partial x}+\tilde{u}_i\tilde{u}_i^*\frac{\partial\bar{\rho}}{\partial y}+\frac{\tilde{T}\tilde{T}^*}{(\gamma-1)\bar{T}^2}\frac{\partial\bar{P}}{\partial x}-\frac{\tilde{T}\tilde{T}^*\bar{P}}{(\gamma-1)\bar{T}^3}\frac{\partial\bar{T}}{\partial x}
    \right),\notag\\
    B&=-2\alpha_i\bar{u}\hat{E},\notag\\
    C=\bar{v}\frac{\partial\hat{E}}{\partial y}&=\frac{\bar{v}}{2}\left(
    \frac{\tilde{\rho}\tilde{\rho}^*}{\bar{\rho}^2}\frac{\partial\bar{P}}{\partial y}-\frac{\tilde{\rho}\tilde{\rho}^*\bar{P}}{\bar{\rho}^3}\frac{\partial \bar{\rho}}{\partial y}+\tilde{u}_i\tilde{u}_i^*\frac{\partial\bar{\rho}}{\partial y}+\frac{\tilde{T}\tilde{T}^*}{(\gamma-1)\bar{T}^2}\frac{\partial\bar{P}}{\partial y}-\frac{\tilde{T}\tilde{T}^*\bar{P}}{(\gamma-1)\bar{T}^3}\frac{\partial\bar{T}}{\partial y}
    \right)\notag\\
    &+\frac{\bar{v}}{2}\left[
    \frac{\bar{P}}{\bar{\rho}^2}\left(
    \tilde{\rho}\frac{\partial\tilde{\rho}^*}{\partial y}+\tilde{\rho}^*\frac{\partial\tilde{\rho}}{\partial y}
    \right)
    +\bar{\rho}\left(
    \tilde{u}_i\frac{\partial \tilde{u}_i^*}{\partial y}+
    \tilde{u}_i^*\frac{\partial \tilde{u}_i}{\partial y}
    \right)
    +\frac{\bar{P}}{(\gamma-1)\bar{T}^2}\left(
    \tilde{T}\frac{\partial\tilde{T}^*}{\partial y}+
    \tilde{T}^*\frac{\partial\tilde{T}}{\partial y}
    \right)
    \right];\notag\\
    \mathrm{LHS_{add}}&=A+B+C+\mathrm{LHS_{extra}}.\notag
\end{align}
\begin{align}
 \mathrm{P_{RS}}&=-\bar{\rho}\left(
 \tilde{u}\tilde{u}\frac{\partial \bar{u}}{\partial x}+
 \tilde{u}\tilde{v}\frac{\partial \bar{u}}{\partial y}+
  \tilde{v}\tilde{u}\frac{\partial \bar{v}}{\partial x}+
 \tilde{v}\tilde{v}\frac{\partial \bar{v}}{\partial y}
 \right),\notag\\
\mathrm{P_{Mom}}&=-\left[
 \tilde{\rho}\tilde{u}\left(
 \bar{u}\frac{\partial\bar{u}}{\partial x}+
 \bar{v}\frac{\partial\bar{u}}{\partial y}
 \right)+
 \tilde{\rho}\tilde{v}\left(
 \bar{u}\frac{\partial\bar{v}}{\partial x}+
 \bar{v}\frac{\partial\bar{v}}{\partial y}
 \right)+\tilde{\rho}\tilde{w}\left(
 \bar{u}\frac{\partial\bar{u}}{\partial x}+
 \bar{v}\frac{\partial\bar{v}}{\partial y}
 \right)
 \right],\notag\\
 \mathrm{P_{En}}&=-\left[
 \bar{\rho}R\left(
 \frac{\tilde{T}}{(\gamma-1)\bar{T}}-\frac{\tilde{\rho}}{\bar{\rho}}
 \right)\left(
 \tilde{u}\frac{\partial\bar{T}}{\partial x}+\tilde{v}\frac{\partial\bar{T}}{\partial y}
 \right)
 \right],\notag\\
  \mathrm{P_{PW}}&=-\frac{\tilde\rho}{\bar{\rho}}\left(
 \tilde{u}\frac{\partial\bar{P}}{\partial x}+\tilde{v}\frac{\partial\bar{P}}{\partial y}
 \right),\notag\\
 \mathrm{P_{IE}}&=-\frac{\tilde{\rho}C_v\tilde{T}}{\bar{T}}\left(
 \bar{u}\frac{\partial\bar{T}}{\partial x}+\bar{v}\frac{\partial\bar{T}}{\partial y}
 \right),\notag\\
 \mathrm{P_{TP}}&=
 \left(
 2\bar{\mu}-\frac{d\bar{\mu}}{d\bar{T}}\bar{T}
 \right)\Bigg[
 \frac{\partial\bar{v}}{\partial x}\left(
 \frac{\partial\tilde{u}}{\partial y}+\frac{\partial\tilde{v}}{\partial x}
 \right)\notag\\
 &+\frac{\partial\bar{u}}{\partial y}\left(
 \frac{\partial\tilde{u}}{\partial y}+\frac{\partial\tilde{v}}{\partial x}
 \right)\notag\\
 &+2\frac{\partial\bar{u}}{\partial x}\frac{\partial\tilde{u}}{\partial x}
 +2\frac{\partial\bar{v}}{\partial y}\frac{\partial\tilde{v}}{\partial y}\notag\\
 &+\left(
 2\bar{\lambda}-\frac{d\bar{\lambda}}{d\bar{T}}\bar{T}
 \right)
 \left(
 \frac{\partial\bar{v}}{\partial y}+\frac{\partial\bar{u}}{\partial x}
 \right)
  \left(
 \frac{\partial\tilde{v}}{\partial y}+\frac{\partial\tilde{u}}{\partial x}
 \right)\frac{\tilde{T}}{\bar{T}}\notag\\
 &+\frac{d\bar{\mu}}{d\bar{T}}\tilde{T}
 \Bigg[
 2\left(\frac{\partial\bar{u}}{\partial x}\right)^2+
2\left(\frac{\partial\bar{u}}{\partial y}\right)^2\notag\\
&+2\left(\frac{\partial\bar{v}}{\partial x}\right)^2+
 2\left(\frac{\partial\bar{v}}{\partial y}\right)^2\notag\\
&+
2\frac{\partial\bar{u}}{\partial y}\frac{\partial\bar{v}}{\partial x}+
\Bigg]
 \frac{\tilde{T}}{\bar{T}}\\
 &+\frac{d\bar{\lambda}}{d\bar{T}}\tilde{T}\left[
 \left(\frac{\partial\bar{u}}{\partial x}\right)^2+\left(\frac{\partial\bar{v}}{\partial y}\right)^2+
 2\frac{\partial\bar{u}}{\partial x}\frac{\partial\bar{v}}{\partial y}+
 \right]\frac{\tilde{T}}{\bar{T}}\\
 &+\frac{\bar{k}}{\bar{T}}\left(
 \frac{\partial\bar{T}}{\partial x}\frac{\partial\tilde{T}}{\partial x}+\frac{\partial\bar{T}}{\partial y}\frac{\partial\tilde{T}}{\partial y}
 \right)\frac{\tilde{T}}{\bar{T}}\\
 &+\left[
 \frac{\partial}{\partial x}\left(
 \tilde{T}\frac{d\bar{k}}{d\bar{T}}\frac{\partial\bar{T}}{\partial x}
 \right)+\frac{\partial}{\partial y}\left(
 \tilde{T}\frac{d\bar{k}}{d\bar{T}}\frac{\partial\bar{T}}{\partial y}
 \right) 
 \right]\frac{\tilde{T}}{\bar{T}},\notag\\
 \mathrm{P_{Dila}}&=-\left(
 \frac{\tilde{P}\tilde{T}}{\bar{T}}+\frac{\bar{P}\tilde{\rho}^2}{\bar{\rho}^2}
 \right)\left(
 \frac{\partial\bar{u}}{\partial x}+\frac{\partial\bar{v}}{\partial y}
 \right),\notag\\
 \mathrm{D_{SW}}&=-\left[
 \tilde{\tau}_{xx_1}\frac{\partial\tilde{u}}{\partial x}+\tilde{\tau}_{yy_1}\frac{\partial \tilde{v}}{\partial y}
 +\tilde{\tau}_{xy_1}
 \left(
 \frac{\partial\tilde{v}}{\partial x}+\frac{\partial\tilde{u}}{\partial y}
 \right)+
 \tilde{\tau}_{xz_1}
 \left(
 \frac{\partial\tilde{w}}{\partial x}
 \right)+
 \tilde{\tau}_{yz_1}
 \left(\frac{\partial\tilde{w}}{\partial y}
 \right)
 \right],\notag\\
 \mathrm{D_{HF}}&=-\frac{1}{\bar{T}}\left(
 \bar{k}\frac{\partial\tilde{T}}{\partial x}
 \frac{\partial \tilde{T}}{\partial x}+\bar{k}\frac{\partial\tilde{T}}{\partial y}\frac{\partial \tilde{T}}{\partial y}
 \right),\notag\\
 \end{align}
 \begin{align}
 \mathrm{F_{TP}}&=2\frac{\partial}{\partial x}\left(
\tilde{\mu}\tilde{u}\frac{\partial\bar{u}}{\partial x}
 \right)+\frac{\partial}{\partial x}\left(
 \tilde{\lambda}\tilde{u}
\frac{\partial\bar{u}}{\partial x} \right)
+\frac{\partial}{\partial x}\left(
 \tilde{\mu}\tilde{v}
\frac{\partial\bar{v}}{\partial x} \right)
+
\notag\\
&\frac{\partial}{\partial y}\left(
 \tilde{\mu}\tilde{u}
\frac{\partial\bar{v}}{\partial x} \right)+
\frac{\partial}{\partial x}\left(
 \tilde{\lambda}\tilde{u}
\frac{\partial\bar{v}}{\partial y} \right)
+\notag\\
&\frac{\partial}{\partial x}\left(
 \tilde{\mu}\tilde{v}
\frac{\partial\bar{u}}{\partial y}\right)
+
\frac{\partial}{\partial y}\left(
 \tilde{\lambda}\tilde{v}
\frac{\partial\bar{u}}{\partial x} \right)
+\notag\\
&2\frac{\partial}{\partial y}\left(
 \tilde{\mu}\tilde{v}
\frac{\partial\bar{v}}{\partial y} \right)
+\frac{\partial}{\partial y}\left(
 \tilde{\lambda}\tilde{v}
\frac{\partial\bar{v}}{\partial y} \right)+\frac{\partial}{\partial y}\left(
 \tilde{\mu}\tilde{u}
\frac{\partial\bar{u}}{\partial y} \right),\notag\\
 \mathrm{F_{PW}}&=-\left[
 \frac{\partial}{\partial x}(\tilde{u}\tilde{P})+
 \frac{\partial}{\partial y}(\tilde{v}\tilde{P})
 \right],\notag\\
  \mathrm{F_{HF}}&=-\left[
 -\frac{\partial}{\partial x}\left(\frac{\tilde{T}}{\bar{T}}
 \bar{k}\frac{\partial\tilde{T}}{\partial x}
 \right)-\frac{\partial}{\partial y}\left(\frac{\tilde{T}}{\bar{T}}
 \bar{k}\frac{\partial\tilde{T}}{\partial y}
 \right)
 \right],\notag\\
 \mathrm{F_{SW}}&=\frac{\partial}{\partial x}\left(\tilde{u}\tilde{\tau}_{xx_1}
\right)+
\frac{\partial}{\partial y}\left(\tilde{u}\tilde{\tau}_{xy_1}
\right)\notag\\
&+\frac{\partial}{\partial x}\left(\tilde{v}\tilde{\tau}_{xy_1}
\right)+
\frac{\partial}{\partial y}\left(\tilde{v}\tilde{\tau}_{yy_1}
\right)\notag\\
&+\frac{\partial}{\partial x}\left(\tilde{w}\tilde{\tau}_{xz_1}
\right)+
\frac{\partial}{\partial y}\left(\tilde{w}\tilde{\tau}_{yz_1}
\right).\notag\\
\end{align}

Components of the shear terms denoted $\hat{\tau}_{{x_i x_j}_1}$ are

\begin{align}
    \hat{\tau}_{xx_1} &=
    \left(2\bar{\mu}+\bar{\lambda}\right)
    \frac{\partial \tilde{u}}{\partial x}
    + \bar{\lambda}
    \frac{\partial \tilde{v}}{\partial y},
    \notag\\
    \hat{\tau}_{yy_1} &=
    \left(2\bar{\mu}+\bar{\lambda}\right)
    \frac{\partial \tilde{v}}{\partial y}
    + \lambda
    \frac{\partial \tilde{u}}{\partial x},
    \notag\\
    \hat{\tau}_{xy_1} &=
    \bar{\mu}
    \left(
        \frac{\partial \tilde{u}}{\partial y}
        + \frac{\partial \tilde{v}}{\partial x}
    \right),
    \notag\\
    \hat{\tau}_{yz_1} &=
    \bar{\mu}
    \frac{\partial \tilde{w}}{\partial x},
    \notag\\
    \hat{\tau}_{xz_1} &=
    \bar{\mu}
    \frac{\partial \tilde{w}}{\partial y}.
\end{align}

\bibliographystyle{jfm}
\bibliography{JFM}

@article{mcquaid2024heat,
  title={Heat flux predictions for hypersonic flows with an overset near body solver on an adaptive block-structured Cartesian off-body grid},
  author={McQuaid, Joel A and Brehm, Christoph},
  journal={Computers \& Fluids},
  volume={269},
  pages={106121},
  year={2024},
  publisher={Elsevier}
}

@techreport{hamilton1992nasa,
  author      = {Hamilton, H. Harris, II and Millman, Daniel R. and Greendyke, Robert B.},
  title       = {Finite-Difference Solution for Laminar or Turbulent Boundary Layer Flow over Axisymmetric Bodies with Ideal Gas, {CF4}, or Equilibrium Air Chemistry},
  institution = {National Aeronautics and Space Administration},
  type        = {NASA Technical Paper},
  number      = {NASA-TP-3271},
  year        = {1992},
  month       = Dec
}

@article{saikia2025parametric, 
    title={On the stability characteristics of a hypersonic boundary-layer flow over parametrised sinusoidal surface roughness}, 
    volume={1008}, 
    DOI={10.1017/jfm.2025.226}, 
    journal={Journal of Fluid Mechanics}, 
    author={Saikia, Bijaylakshmi and Brehm, Christoph}, 
    year={2025},
    pages={A52}
}

@article{lu2026firstmode,
    title = {Stabilization mechanisms of first Mack mode in supersonic flat plate flows},
    journal = {Aerospace Science and Technology},
    volume = {176},
    pages = {112076},
    year = {2026},
    issn = {1270-9638},
    doi = {https://doi.org/10.1016/j.ast.2026.112076},
    author = {Jiachen Lu and Rui Zhao and Ken Chun Kit Uy and Chihyung Wen}
}

@article{navarro2025sbli,
    title = {Stabilization of hypersonic shockwave/boundary-layer interactions with phononic metamaterials},
    journal = {Matter},
    volume = {8},
    number = {7},
    pages = {102089},
    year = {2025},
    issn = {2590-2385},
    doi = {https://doi.org/10.1016/j.matt.2025.102089},
    author = {Juan David Navarro and David Balderas and Elijah J. LaLonde and Juan C. Velasquez-Gonzalez and Eugene N. Hoffman and Christopher S. Combs and David Restrepo}
}

@article{fabbiane2025phononic, 
    title={Phononic compliant surfaces for the suppression of travelling-wave flutter instabilities in boundary-layer flows}, 
    volume={1020}, 
    DOI={10.1017/jfm.2025.10655}, 
    journal={Journal of Fluid Mechanics}, 
    author={Fabbiane, Nicolò and Marquet, Olivier and Pierpaoli, Lorenzo and Cottereau, Régis and Couliou, Marie}, 
    year={2025}, 
    pages={A47}
}

@article{zhao2022broadband,
  author  = {Zhao, Rui and Liu, Xiao and Wen, Chihyung and Wang, Xiaoyong},
  title   = {Broadband design of acoustic metasurfaces for the stabilization of a Mach 4 boundary layer flow},
  journal = {Advances in Aerodynamics},
  year    = {2022},
  volume  = {4},
  number  = {1},
  pages   = {15},
  doi     = {10.1186/s42774-022-00106-0}
}

@article{jahanbakhshi2021heatflux, 
    title={Optimal heat flux for delaying transition to turbulence in a high-speed boundary layer}, 
    volume={916}, 
    DOI={10.1017/jfm.2021.210}, 
    journal={Journal of Fluid Mechanics}, 
    author={Jahanbakhshi, Reza and Zaki, Tamer A.}, 
    year={2021}, 
    pages={A46}
}

@article{sharma2019oblique, 
    title={Control of oblique-type breakdown in a supersonic boundary layer employing streaks}, 
    volume={873}, 
    DOI={10.1017/jfm.2019.435}, 
    journal={Journal of Fluid Mechanics}, 
    author={Sharma, Sushank and Shadloo, Mostafa S. and Hadjadj, Abdellah and Kloker, Markus J.}, 
    year={2019}, 
    pages={1072–1089}
}

@article{fedorov2011transition,
   author = "Fedorov, Alexander",
   title = "Transition and Stability of High-Speed Boundary Layers", 
   journal= "Annual Review of Fluid Mechanics",
   year = "2011",
   volume = "43",
   number = "Volume 43, 2011",
   pages = "79-95",
   publisher = "Annual Reviews",
   issn = "1545-4479",
   type = "Journal Article",
  }

@article{ng1992instabilities,
    author = {Ng, Lian L. and Erlebacher, Gordon},
    title = {Secondary instabilities in compressible boundary layers},
    journal = {Physics of Fluids A: Fluid Dynamics},
    volume = {4},
    number = {4},
    pages = {710-726},
    year = {1992},
    month = {04}
}

@MISC{morkovin1987nasareport,
       author = {{Morkovin}, Mark V.},
        title = "{Transition at hypersonic speeds}",
         howpublished = {Final Report National Aeronautics and Space Administration. Langley Research Center, Hampton, VA.},
         year = 1987,
         month = May
}

@article{stokes1851pendulums,
    author = {{Stokes}, G.~G.},
    title = "{On the Effect of the Internal Friction of Fluids on the Motion of Pendulums}",
    journal = {Transactions of the Cambridge Philosophical Society},
     year = 1851,
    month = jan,
    volume = {9},
    pages = {8},
}

@article{nibourel2026robust,
  title={Robust reactive control of 3-D instabilities in a supersonic boundary layer},
  author={Nibourel, Pierre and Leclercq, Colin and Demourant, Fabrice and Garnier, Eric and Sipp, Denis},
  journal={Journal of Fluid Mechanics},
  volume={1040},
  pages={A20},
  year={2026},
  publisher={Cambridge University Press}
}

@article{zhao2020theoretical,
    author = {Zhao, R. and Zhang, X. X. and Wen, C. Y.},
    title = {Theoretical Modeling of Porous Coatings with Simple Microstructures for Hypersonic Boundary-Layer Stabilization},
    journal = {AIAA Journal},
    volume = {58},
    number = {2},
    pages = {981-986},
    year = {2020},
    doi = {10.2514/1.J058403}
}

@article{harris2026superresonance,
  title = {Super-resonance: Breaking the Bandwidth Limit of Resonant Modes and Its Application to Flow Control},
  author = {Harris, Adam R. and Kianfar, Armin and Roca, David and Yago, Daniel and Brehm, Christoph and Hussein, Mahmoud I.},
  journal = {Phys. Rev. X},
  volume = {16},
  issue = {2},
  pages = {021045},
  numpages = {21},
  year = {2026},
  month = {May},
  publisher = {American Physical Society},
}

@article{maslowe1986critical,
   author = "Maslowe, S A",
   title = "Critical Layers in Shear Flows", 
   journal= "Annual Review of Fluid Mechanics",
   year = "1986",
   volume = "18",
   number = "Volume 18, 1986",
   pages = "405-432",
   publisher = "Annual Reviews",
   issn = "1545-4479",
   type = "Journal Article",
  }

@article{kuehlh2018thermoacoustic,
    author = {Kuehl, Joseph J.},
    title = {Thermoacoustic Interpretation of Second-Mode Instability},
    journal = {AIAA Journal},
    volume = {56},
    number = {9},
    pages = {3585-3592},
    year = {2018}
}

@article{hader2013porous,
    author = {Hader, Christoph and Brehm, C. and Fasel, H.},
    year = {2013},
    month = {01},
    pages = {},
    title = {Numerical investigation of transition delay in a Mach 6 boundary layer using porous walls},
    journal = {43rd Fluid Dynamics Conference}
}

@conference{wartemann1998microporous,
    author = {Viola Wartemann and Heinrich Lüdeke and Neil Sandham},
    year = {2009},
    month = {10},
    pages = {},
    booktitle = {16th AIAA/DLR/DGLR International Space Planes and Hypersonic Systems and Technologies Conference},
    title = {Stability Analysis of Hypersonic Boundary Layer Flow over Microporous Surfaces},
}

@conference{malmuth1998control,
    author = {Norman Malmuth and Alexander Fedorov and Vladimir Shalaev and Julian Cole and Michael Hites and David Williams and Andrei Khokhlov},
    year = {1998},
    month = {06},
    pages = {98-2995},
    booktitle = {AIAA Paper},
    title = {Problems in high speed flow prediction relevant to control},
}

@article{liu2017absorptive,
    author = {Liu, Tuo and Liang, Shanjun and Chen, Fei and Zhu, Jie},
    title = {Inherent losses induced absorptive acoustic rainbow trapping with a gradient metasurface},
    journal = {Journal of Applied Physics},
    volume = {123},
    number = {9},
    pages = {091702},
    year = {2017},
    month = {12}
}

@article{schwan2017dispersionrelation,
    author = {Schwan, Logan and Geslain, Alan and Romero-García, Vicente and Groby, Jean-Philippe},
    title = {Complex dispersion relation of surface acoustic waves at a lossy metasurface},
    journal = {Applied Physics Letters},
    volume = {110},
    number = {5},
    pages = {051902},
    year = {2017},
    month = {01}
}

@article{wu2000profileddiffuser,
    author = {Wu, T and Cox, Trevor and Lam, Yiu},
    year = {2000},
    month = {09},
    pages = {643-50},
    title = {From a profiled diffuser to an optimized absorber},
    volume = {108},
    journal = {The Journal of the Acoustical Society of America}
    }

@conference{saikia2021parametric,
    author = {Bijaylakshmi Saikia and Leonard Dueñas and Niclas Dotzauer and Christoph Brehm},
    title = {Effect of Parametric Variation of Sinusoidal Surface Roughness on High-Speed Boundary Layer Stability},
    year = {2021},
    month = {08},
    pages = {},
    booktitle = {AIAA AVIATION 2021 FORUM},
}

@article{selig1995nlfairfoil,
    author = {Selig, Michael S. and Maughmer, Mark D. and Somers, Dan M.},
    title = {Natural-laminar-flow airfoil for general-aviation applications},
    journal = {Journal of Aircraft},
    volume = {32},
    number = {4},
    pages = {710-715},
    year = {1995},
}

@conference{klauss2022vgs,
    author = {Klauss, Connor and Pederson, Clark and Paredes, Pedro and Choudhari, Meelan and Diskin, Boris},
    year = {2022},
    month = {06},
    pages = {},
    booktitle = {AIAA Aviation 2022 Forum},
    title = {Stability Analysis of Streaks Induced by Optimized Vortex Generators},
}

@article{hwang2004microblowing,
    title = {Review of research into the concept of the microblowing technique for turbulent skin friction reduction},
    journal = {Progress in Aerospace Sciences},
    volume = {40},
    number = {8},
    pages = {559-575},
    year = {2004},
    issn = {0376-0421},
    author = {Danny Hwang},
}

@article{zhuang2024suctionblowing, 
    title={Instability and transition control by steady local blowing/suction in a hypersonic boundary layer}, 
    volume={990}, 
    DOI={10.1017/jfm.2024.539}, 
    journal={Journal of Fluid Mechanics}, 
    author={Zhuang, Guo-Hui and Wan, Zhen-Hua and Liu, Nan-Sheng and Sun, De-Jun and Lu, Xi-Yun}, 
    year={2024}, 
}

@article{yates2020plasmaLFC,
    author = {Yates, Harrison and Matlis, Eric and Juliano, Thomas and Tufts, Matthew},
    year = {2020},
    month = {01},
    pages = {1-16},
    title = {Plasma-Actuated Flow Control of Hypersonic Crossflow-Induced Boundary-Layer Transition},
    volume = {58},
    journal = {AIAA Journal},
}

@conference{sivasubramanian2011transitioninitiatedbylocaldisturbance,
    author = {Jayahar Sivasubramanian and Hermann Fasel},
    title = {Transition Initiated by a Localized Disturbance in a Hypersonic Flat-Plate Boundary Layer},
    booktitle = {49th AIAA Aerospace Sciences Meeting including the New Horizons Forum and Aerospace Exposition},
    year = {2011},
}

@article{zhao2022acousticmetasurfacereview,
    author = {Rui Zhao and Chihyung Wen and Yu Zhou and Guohua Tu and Juanmian Lei},
    title = {Review of acoustic metasurfaces for hypersonic boundary layer stabilization},
    journal = {Progress in Aerospace Sciences},
    volume = {130},
    pages = {100808},
    year = {2022},
}

@article{willey2023mimophononicsubsurfaces,
    author = {Carson L. Willey and Caleb J. Barnes and Vincent W. Chen and Kevin Rosenberg and Albert Medina and Abigail T. Juhl},
    title = {Multi-input multi-output phononic subsurfaces for passive boundary layer transition delay},
    journal = {Journal of Fluids and Structures},
    volume = {121},
    pages = {103936},
    year = {2023},
}

@article{zhao2021controlreflectedwaves,
    author = {Zhao, Rui and Dong, Ying and Zhang, Xinxin and Wen, Chihyung and Long, Tiehan and Yuan, Wu},
    title = {Control of Reflected Waves with Acoustic Metasurfaces for Hypersonic Boundary-Layer Stabilization},
    journal = {AIAA Journal},
    volume = {59},
    number = {6},
    pages = {1893-1898},
    year = {2021},
}

@article{jia2024maxacousticbandgap,
author = {Jia, Zhiyuan and Bao, Yuhao and Luo, Yangjun and Wang, Dazhi and Zhang, Xiaopeng and Kang, Zhan},
year = {2024},
month = {02},
pages = {109107},
title = {Maximizing acoustic band gap in phononic crystals via topology optimization},
volume = {270},
journal = {International Journal of Mechanical Sciences},
}

@article{kianfar2023subwavelength_metamaterials,
   title={Phononic-subsurface flow stabilization by subwavelength locally resonant metamaterials},
   volume={25},
   ISSN={1367-2630},
   url={http://dx.doi.org/10.1088/1367-2630/accbe5},
   DOI={10.1088/1367-2630/accbe5},
   number={5},
   journal={New Journal of Physics},
   publisher={IOP Publishing},
   author={Kianfar, Armin and Hussein, Mahmoud I},
   year={2023},
   month=may, 
   pages={053021},
}

@article{hussein2015flowstab,
author = {Hussein, Mahmoud and Biringen, Sedat and Bilal, Osama and Kucala, A.},
year = {2015},
month = {05},
pages = {20140928},
title = {Flow stabilization by subsurface phonons},
volume = {471},
journal = {Proceedings of the Royal Society of London A: Mathematical, Physical and Engineering Sciences}
}

@article{hussein2014phononicsreview,
author = {Hussein, Mahmoud and Leamy, Michael and Ruzzene, Massimo},
year = {2014},
month = {07},
pages = {040802},
title = {Dynamics of Phononic Materials and Structures: Historical Origins, Recent Progress, and Future Outlook},
volume = {66},
journal = {Applied Mechanics Reviews}
}

@article{zhao2018optimalporous,
author = {Zhao, R. and Liu, T. and Wen, C. Y. and Zhu, J. and Cheng, L.},
title = {Theoretical Modeling and Optimization of Porous Coating for Hypersonic Laminar Flow Control},
journal = {AIAA Journal},
volume = {56},
number = {8},
pages = {2942-2946},
year = {2018}
}

@article{lim2023porous,
author = {Lim, Jiseop and Kim, Minwoo and Bae, Hajun and Lin, Ray-Sing and Jee, Solkeun},
title = {Turbulent Transition Control Using Porous Surfaces in Hypersonic Boundary Layer},
journal = {International Journal of Aeronautical and Space Sciences},
volume = {24},
number = {4},
pages = {972-984},
year = {2023},
}

@article{fedorov2001porous,
author = {Fedorov, Alexander V. and Malmuth, Norman D. and Rasheed, Adam and Hornung, Hans G.},
title = {Stabilization of Hypersonic Boundary Layers by Porous Coatings},
journal = {AIAA Journal},
volume = {39},
number = {4},
pages = {605-610},
year = {2001},
}

@article{al2023biorthogonal,
  title={Biorthogonal decomposition of the disturbance flow field generated by particle impingement on a hypersonic boundary layer},
  author={Al Hasnine, SMA and Russo, V and Tumin, A and Brehm, C},
  journal={Journal of Fluid Mechanics},
  volume={969},
  pages={A1},
  year={2023},
  doi={https://d oi.org/10.1017/jfm.2023.531 }
}

@article{Brehm2015CAF,
  title={A comparison of higher-order finite-difference shock capturing schemes},
  author={Brehm, Christoph and Barad, Michael F and Housman, Jeffrey A and Kiris, Cetin C},
  journal={Computers \& Fluids},
  volume={122},
  pages={184--208},
  year={2015},
  publisher={Elsevier},
  DOI ="10.1016/j.compfluid.2015.08.023"
}

@article{holloway1964,
  title={Effect of controlled surface roughness on boundary-layer transition and heat transfer at mach numbers of 4.8 and 6.0},
  author={Holloway, Paul F and Sterrett, James R},
  year={1964},
  journal={TN D-2054, NASA}
}

@article{chu1965energy,
  title={On the energy transfer to small disturbances in fluid flow (Part {I})},
  author={Chu, Boa-Teh},
  journal={Acta Mechanica},
  volume={1},
  number={3},
  pages={215--234},
  year={1965},
  publisher={Springer}
}

@inproceedings{russo2024stability,
  title={Stability Investigation of High Enthalpy Boundary Layer Flow With Gas Injection Using Energy Budget Analysis},
  author={Russo, Vincenzo and Saikia, Bijaylakshmi and Brehm, Christoph},
  booktitle={AIAA Aviation Forum and Ascend 2024},
  pages={4061},
  year={2024}
}

@article{browne2022nonlinear,
  title={A nonlinear compressible flow disturbance formulation for adaptive mesh refinement wavepacket tracking in hypersonic boundary-layer flows},
 author={Browne, O. M. and Haas, A. P. and Fasel, H. F. and Brehm, C.},
  journal={Computers \& Fluids},
  pages={105395},
  year={2022},
  doi={https://doi.org/10.1016/j.compfluid.2022.105395},
  publisher={Elsevier}
}

@article{haas2020time,
  title={A time-spectral approximate Jacobian based linearized compressible Navier-Stokes solver for high-speed boundary-layer receptivity and stability},
  author={Haas, Anthony P and Browne, Oliver MF and Fasel, Hermann F and Brehm, Christoph},
  journal={Journal of Computational Physics},
  volume={405},
  pages={108978},
  year={2020},
  doi={https://doi.org/10.1016/j.jcp.2019.108978},
  publisher={Elsevier}
}

@article{brehm2017_bndyWENO,
  title={On Consistent Boundary Closures for Compact Finite-Difference WENO schemes},
  author={Brehm, Christoph},
  journal={Journal of Computational Physics},
  volume={334},
  pages={573-581},
  year={2017},
  doi = {10.1016/j.jcp.2016.12.057}
}

@book{mack1969boundary,
  title={Boundary-layer stability theory},
  author={Mack, Leslie M},
  year={1969},
  publisher={Jet Propulsion Laboratory}
}

@article{bilal2011ultrawide,
  title={Ultrawide phononic band gap for combined in-plane and out-of-plane waves},
  author={Bilal, Osama R and Hussein, Mahmoud I},
  journal={Physical Review E—Statistical, Nonlinear, and Soft Matter Physics},
  volume={84},
  number={6},
  pages={065701},
  year={2011},
  publisher={APS}
}

@article{sigmund2003systematic,
  title={Systematic design of phononic band-gap materials and structures by topology optimization},
  author={Sigmund, Ole and Jensen, Jakob S{\o}ndergaard},
  journal={Philosophical Transactions: Mathematical, Physical and Engineering Sciences},
  pages={1001--1019},
  year={2003},
  publisher={JSTOR}
}

@inproceedings{barnes2021initial,
  title={Initial computational investigation toward passive transition delay using a phononic subsurface},
  author={Barnes, Caleb J and Willey, Carson L and Rosenberg, Kevin and Medina, Albert and Juhl, Abigail T},
  booktitle={AIAA scitech 2021 forum},
  pages={1454},
  year={2021}
}

@article{michelis2023attenuation,
  title={Attenuation of Tollmien--Schlichting waves using resonating surface-embedded phononic crystals},
  author={Michelis, T and Putranto, AB and Kotsonis, M},
  journal={Physics of Fluids},
  volume={35},
  number={4},
  year={2023},
  publisher={AIP Publishing}
}

@article{schmidt2025perturbation,
  title={Perturbation energy extraction from a fluid via a subsurface acoustic diode with sustained downstream attenuation},
  author={Schmidt, R and Yousef, H and Roy, I and Scalo, C and Nouh, M},
  journal={Journal of Applied Physics},
  volume={137},
  number={5},
  year={2025},
  publisher={AIP Publishing}
}

@article{ramakrishnan2026framework,
  title={A framework to systematically study the nonlinear fluid-structure interaction of phononic materials with aerodynamic flows},
  author={Ramakrishnan, Vinod and Burgos, Arturo Machado and Park, Sangwon and Matlack, Kathryn H and Goza, Andres},
  journal={Journal of Fluids and Structures},
  volume={145},
  pages={104569},
  year={2026},
  publisher={Elsevier}
}

@article{brehm2026phonon,
  title={Phonon-mediated stabilization of first and second modes in hypersonic boundary-layer flows},
  author={Brehm, Christoph and Klauss, Connor W and Hussein, Mahmoud I},
  journal={arXiv preprint arXiv:2606.19673},
  year={2026}
}

@article{hussein2025scatterless,
  title={Scatterless interferences: delay of laminar-to-turbulent flow transition by a lattice of subsurface phonons},
  author={Hussein, Mahmoud I and Roca, David and Harris, Adam R and Kianfar, Armin},
  journal={arXiv preprint arXiv:2503.18835},
  year={2025}
}

@article{jin2021physics,
  title={Physics of surface vibrational resonances: pillared phononic crystals, metamaterials, and metasurfaces},
  author={Jin, Yabin and Pennec, Yan and Bonello, Bernard and Honarvar, Hossein and Dobrzynski, Leonard and Djafari-Rouhani, Bahram and Hussein, Mahmoud I},
  journal={Reports on progress in physics},
  volume={84},
  number={8},
  pages={086502},
  year={2021},
  publisher={IOP Publishing}
}

@article{rosa2023material,
  title={Material vs. structure: Topological origins of band-gap truncation resonances in periodic structures},
  author={Rosa, Matheus IN and Davis, Bruce L and Liu, Liao and Ruzzene, Massimo and Hussein, Mahmoud I},
  journal={Physical Review Materials},
  volume={7},
  number={12},
  pages={124201},
  year={2023},
  publisher={APS}
}

@article{yousef2026deep,
  title={A deep dive into Tollmien-Schlichting wave control via passive wall deformations: The battle between local and downstream stabilization, lessons learned, and implications for phononic subsurfaces},
  author={Yousef, H and Hassan, H and Roy, I and Toki, T and Scalo, C and Nouh, M},
  journal={arXiv preprint arXiv:2609.16144},
  year={2026}
}

@inproceedings{klauss2026energetic,
  title={Energetic Analysis of Tollmien-Schlichting Wave Suppression Using Phononic Subsurfaces},
  author={Klauss, Connor W and Hussein, Mahmoud I and Brehm, Christoph},
  booktitle={AIAA Aviation 2026 Forum},
  pages={4361},
  year={2026}
}

@book{deymier2013acoustic,
  title={Acoustic metamaterials and phononic crystals},
  author={Deymier, Pierre A},
  year={2013},
  publisher={Springer science \& Business media}
}

@book{schlichting2016boundary,
  title={Boundary-layer theory},
  author={Schlichting, Hermann and Gersten, Klaus},
  year={2016},
  publisher={Springer}
}

@article{hussein2009theory,
  title={Theory of damped Bloch waves in elastic media},
  author={Hussein, Mahmoud I},
  journal={Physical Review B—Condensed Matter and Materials Physics},
  volume={80},
  number={21},
  pages={212301},
  year={2009},
  publisher={APS}
}

\end{document}